\documentclass[11pt,letterpaper]{article}
\usepackage{lmodern}
\usepackage{amsfonts}
\usepackage{amsmath}
\usepackage{amssymb}
\usepackage{amsthm}
\IfFileExists{bbm.sty}{\usepackage{bbm}}{}
\IfFileExists{stmaryrd.sty}{\usepackage{stmaryrd}}{}
\usepackage{changepage}
\usepackage{parskip}
\usepackage[colorlinks=true, linkcolor=blue, citecolor=blue, urlcolor=blue, hypertexnames=false]{hyperref}
\usepackage[nameinlink,capitalise,noabbrev]{cleveref}
\usepackage[margin=0.95in]{geometry}
\usepackage{mathtools}
\usepackage{mathrsfs}
\usepackage{setspace}
\usepackage{tcolorbox}
\usepackage{tikz-cd}
\usepackage{enumitem}
\usepackage[nopatch=footnote]{microtype}

\numberwithin{equation}{section}

\theoremstyle{plain}
\newtheorem*{theorem*}{Theorem}
\newtheorem{theorem}{Theorem}[section]
\newtheorem{lemma}[theorem]{Lemma}
\newtheorem{corollary}[theorem]{Corollary}
\newtheorem{proposition}[theorem]{Proposition}

\newtheorem{fact}[theorem]{Fact}
\theoremstyle{definition}
\newtheorem{definition}[theorem]{Definition}
\newtheorem{remark}[theorem]{Remark}
\crefname{fact}{Fact}{Facts}
\Crefname{fact}{Fact}{Facts}

\newcounter{question}
\crefname{question}{Question}{Questions}
\Crefname{question}{Question}{Questions}
\newenvironment{question}{%
  \refstepcounter{question}%
  \begin{center}\begin{minipage}{0.86\linewidth}\centering\itshape
  \textup{\textbf{Question \thequestion.}}\enspace\ignorespaces}{%
  \end{minipage}\end{center}}

\newcommand{\mcA}{\mathcal{A}}
\newcommand{\mcB}{\mathcal{B}}
\newcommand{\mcE}{\mathcal{E}}
\newcommand{\mcG}{\mathcal{G}}
\newcommand{\mcH}{\mathcal{H}}

\newcommand{\mcK}{\mathcal{K}}
\newcommand{\mcL}{\mathcal{L}}
\newcommand{\mcN}{\mathcal{N}}
\newcommand{\mcQ}{\mathcal{Q}}
\newcommand{\mcR}{\mathcal{R}}
\newcommand{\mcS}{\mathcal{S}}
\newcommand{\mcT}{\mathcal{T}}
\newcommand{\mcU}{\mathcal{U}}

\newcommand{\msP}{{\mathscr{P}}}

\DeclarePairedDelimiterX{\cbrak}[2]{[}{]}{{#1}\,\delimsize|\,{#2}}

\DeclarePairedDelimiter{\bra}{\langle}{\vert}
\DeclarePairedDelimiter{\ket}{\vert}{\rangle}
\DeclarePairedDelimiterX{\braket}[2]{\langle}{\rangle}{{#1}\delimsize\vert{#2}}
\DeclarePairedDelimiterX{\ketbra}[2]{\vert}{\vert}{{#1}\delimsize\rangle\!\delimsize\langle{#2}}
\DeclarePairedDelimiterX{\matrixel}[3]{\langle}{\rangle}{{#1}\delimsize\vert{#2}\delimsize\vert{#3}}

\newcommand{\R}{\mathbb{R}}
\newcommand{\C}{\mathbb{C}}
\newcommand{\F}{\mathbb{F}}

\newcommand{\id}{\mathrm{id}}
\newcommand{\Hom}{\operatorname{Hom}}
\newcommand{\End}{\operatorname{End}}

\newcommand{\Tr}{\operatorname{Tr}}
\newcommand{\im}{\operatorname{im}}
\newcommand{\supp}{\operatorname{supp}}
\newcommand{\rank}{\operatorname{rank}}

\newcommand{\EE}{\mathop{\mathbb{E}}}

\newcommand{\eps}{\varepsilon}
\DeclareMathOperator{\dir}{dir}
\DeclareMathOperator{\codir}{codir}
\DeclareMathOperator{\adj}{adj}

\DeclareMathOperator{\Ad}{Ad}

\usepackage{booktabs,array}
\usepackage[font=small,labelfont=bf,skip=6pt]{caption}
\usetikzlibrary{arrows.meta,positioning,calc,decorations.pathreplacing}
\definecolor{memoryink}{HTML}{244B72}
\definecolor{processorink}{HTML}{12635C}
\tikzset{
  overview/.style={font=\small, line width=.65pt, >=Latex},
  memory/.style={draw=memoryink, fill=memoryink!6, text=memoryink},
  processor/.style={draw=processorink, fill=processorink!6, text=processorink},
  op/.style={draw=black!75, fill=white, align=center, inner sep=5pt},
  wire/.style={draw=black!75, line width=.7pt},
  cwire/.style={draw=black!70, double, double distance=1.2pt, line width=.5pt},
  note/.style={font=\footnotesize, text=black!85},
  brace above/.style={decorate, decoration={brace, amplitude=4.5pt},
                      draw=black!65, line width=.5pt},
  brace below/.style={decorate, decoration={brace, amplitude=4.5pt, mirror},
                      draw=black!65, line width=.5pt}
}
\hypersetup{linkcolor=memoryink,citecolor=processorink,urlcolor=memoryink,
  pdftitle={Fault-Tolerant Quantum Computation with a Constant Fraction of Adversarial Errors},
  pdfsubject={Exact simulation of unitary and adaptive quantum circuits},
  pdfdisplaydoctitle=true,bookmarksnumbered=true}
\AtBeginDocument{\setlength{\parskip}{0.38\baselineskip plus 1.5pt}}
\makeatletter
\renewcommand\section{\@startsection{section}{1}{\z@}%
  {-2.6ex \@plus -.8ex \@minus -.2ex}{1.5ex \@plus .2ex}%
  {\normalfont\Large\bfseries}}
\renewcommand\subsection{\@startsection{subsection}{2}{\z@}%
  {-2.2ex \@plus -.8ex \@minus -.2ex}{1.0ex \@plus .2ex}%
  {\normalfont\large\bfseries}}
\renewcommand\paragraph{\@startsection{paragraph}{4}{\z@}%
  {2.0ex \@plus .8ex \@minus .2ex}{-1em}%
  {\normalfont\normalsize\bfseries}}
\g@addto@macro\normalsize{%
  \setlength\abovedisplayskip{8pt plus 2pt minus 4pt}%
  \setlength\belowdisplayskip{8pt plus 2pt minus 4pt}%
  \setlength\abovedisplayshortskip{0pt plus 2pt}%
  \setlength\belowdisplayshortskip{4pt plus 2pt minus 2pt}}
\makeatother
\normalsize
\title{Fault-Tolerant Quantum Computation with\\
  a Constant Fraction of Adversarial Errors}
\author{
William Gay\thanks{University of Illinois Urbana-Champaign. Email: \texttt{\{whgay2,granha\}@illinois.edu}} \and 
Fernando Granha Jeronimo\footnotemark[1]
}
\date{\today}

\begin{document}
\maketitle
\thispagestyle{empty}

\begin{flushright}
\begin{minipage}{0.79\linewidth}
\small\raggedleft
\lq\lq Error is viewed \ldots\ as an essential part of the process under
consideration\ldots''\par
\smallskip
--- John von Neumann, 1956
\end{minipage}
\end{flushright}

\begin{abstract}
How much noise can a quantum computer withstand when the noise is chosen
by an adversary? We prove that universal quantum computation can tolerate
adversarial faults on a constant fraction of all physical qubits at every
time step, with constant space overhead. The adversary may choose its
targets adaptively, act coherently and keep a quantum memory, and the
simulation is nevertheless exact. We assume encoded inputs, ideal final
decoding and free noiseless classical computation. This gives an
adversarial counterpart of the constant-overhead quantum fault-tolerance
theorem.

In fact the space overhead can be made arbitrarily close to one. For
every fixed $0<\eps\le1/2$ and all sufficiently large $L$, every unitary
Clifford--Toffoli circuit on $L$ qubits with $t$ Toffoli gates has an
exact encoded simulation on $N\le(1+\eps)L$ physical qubits, ancillas
included, with depth $\eps^{-O(1)}(L+t)$, that tolerates a fault budget
of $\eps^{O(1)}N$ at input and in every layer. Previously, Breuckmann,
Golowich, and Vazirani achieved an almost-linear fault budget with
polynomial width, so that the guaranteed fraction of faults vanishes as
the computer grows. We raise the fraction to a constant and reduce the
width to $(1+\eps)L$, at the cost of a sequential simulation.
\end{abstract}

\clearpage
\pagenumbering{roman}
{\small\setstretch{0.9}\tableofcontents}
\clearpage
\pagenumbering{arabic}

\section{Introduction}
\label{sec:introduction}

The quantum fault-tolerance theorem establishes that reliable quantum computation is possible with imperfect components~\cite{Sho96,ABO08,Kit97,KLZ98,AGP06}. Two directions have shaped the development of fault tolerance since then, one seeking to reduce the physical resources required for reliable computation and the other to weaken the assumptions on the faults themselves.

In the first direction, the framework of Gottesman~\cite{Got14}, realized with quantum LDPC codes by Fawzi, Grospellier, and Leverrier~\cite{FGL18}, makes constant space overhead possible under sufficiently weak stochastic noise. In the second direction, recent progress on adversarial fault tolerance culminates in the work of Breuckmann, Golowich, and Vazirani (BGV)~\cite{BGV26}, which tolerates an almost-linear number of adversarial faults per time step. These advances leave open whether universal quantum computation can tolerate a constant fraction of adversarial faults, and, if so, how little physical space is needed to do so. We answer both questions.

In the adversarial model we constrain only the support of faults, leaving their probabilities and strength unrestricted. At input and at every physical time step, each Kraus operator of the adversary's channel may be a coherent sum of terms, each acting on at most $p$ physical qubits and a private quantum environment. The supports may differ between terms, and the channel may depend on the preceding history. We place no bound on the total number of faults.

We call $p$ the \emph{fault budget}. A simulation is \emph{exact} if, after ideal decoding, the faulty encoded computation realizes precisely the channel of the target circuit, whatever the adversary does within its budget. Throughout, $L$ is the number of logical qubits, $N$ the number of physical qubits including all ancillas, and $T_{\mathrm{phys}}$ the physical depth.

Circuits use the gates $H,S,\mathrm{CX},\mathrm{CCX}$, where $\mathrm{CCX}$ is Toffoli, and we call them Clifford--Toffoli circuits. Already $H$ and Toffoli suffice for universal quantum computation via the standard real simulation~\cite[Theorem~1.1]{Shi03}. Approximation of other unitaries by circuits over this universal gate library is a separate synthesis task.

\subsection{Constant-fraction adversarial fault tolerance}

Single-shot code switching, pioneered by Bomb\'{\i}n~\cite{Bom16} and extended to high-rate quantum LDPC codes by Tan et al.~\cite[Section~8]{THL25}, yields a distance-dependent budget of adversarial Pauli faults per gadget. Breuckmann, Golowich, and Vazirani~\cite{BGV26} obtain an almost-linear fault budget per time step. For every fixed $\gamma>0$ and sufficiently large $L$, their Theorem~1.1 simulates a width-$L$, depth-$T$ circuit with $N\le L^{5+\gamma}$ physical qudits and depth at most $T\,2^{O(\sqrt{\log L})}$, tolerating $N/2^{O(\sqrt{\log L})}$ corruptions per step under their qudit and gate conventions. The guaranteed fraction still vanishes as the width grows.
\begin{question}
\label[question]{q:constant-fraction}
Can universal quantum computation withstand an adversary that corrupts a constant fraction of all physical qubits at every time step?
\end{question}

Our first result answers \Cref{q:constant-fraction} affirmatively, and does so with linear physical width. As in BGV, inputs are encoded, final recovery is ideal, and noiseless classical computation is uncharged.

\begin{theorem}[Constant-fraction adversarial fault tolerance]
\label[theorem]{thm:constant-overhead}
There are absolute constants $c>0$ and $C\ge1$ such that every unitary Clifford--Toffoli circuit on $L\ge1$ qubits with $t$ Toffoli gates admits an exact encoded simulation with
\[
  N\le CL,\qquad T_{\mathrm{phys}}\le C(L+t),
\]
against every integer budget $0\le p<cN$.
\end{theorem}

In addition, these simulations form a computable family whose encoding, decoding and bounded-degree interaction graph depend only on $L$, and all auxiliary states are prepared within the circuit from reset physical qubits.

The passage from an almost-linear fault budget to a constant fraction means that the guaranteed tolerable fraction no longer deteriorates with the width of the computer. The constant $c$ is also independent of its duration. We achieve this guarantee together with constant space overhead, at the cost of executing the non-Clifford operations sequentially. The proof is given in \Cref{sec:universal-processor}.

\subsection{How much redundancy is necessary?}\label{subsec:main-results}

Having established constant-fraction robustness, we can ask how close the space overhead can come to one. Under sufficiently weak stochastic noise, the low-overhead framework discussed above permits space overhead approaching one for computations of polynomial size, with an approximation guarantee for the classical output distribution~\cite[Theorem~1]{FGL18}. We ask for an adversarial analogue with exact simulation and unrestricted duration.

\begin{question}
\label[question]{q:redundancy}
Can universal quantum computation withstand a constant fraction of adversarial faults at every time step with arbitrarily small redundancy, that is, with only slightly more physical qubits than logical qubits?
\end{question}

Our second main result answers \Cref{q:redundancy} affirmatively. For every fixed $\eps>0$ and all sufficiently large $L$, it uses at most $(1+\eps)L$ physical qubits, counting all auxiliary qubits, and tolerates a fraction of faults that depends only polynomially on~$\eps$.

\begin{theorem}[Fault tolerance at prescribed redundancy]
\label[theorem]{thm:intro-redundancy}
There are absolute constants $c>0$ and $A\ge1$ such that, for every fixed $0<\eps\le1/2$ and all sufficiently large $L$, every unitary Clifford--Toffoli circuit on $L$ qubits with $t$ Toffoli gates admits an exact encoded simulation with
\[
  N\le(1+\eps)L,\qquad
  T_{\mathrm{phys}}\le A\eps^{-A}(L+t),
\]
against every integer budget $0\le p<c\eps^A N$.
\end{theorem}

For fixed $\eps$, these simulations again form a computable family, whose encoding and decoding depend only on $L$ and $\eps$.

\Cref{thm:intro-redundancy} is the unitary case of \Cref{thm:prescribed-redundancy}. For all sufficiently large $L$, the bounds of \Cref{thm:constant-overhead} are its case $\eps=1/2$. We nevertheless prove \Cref{thm:constant-overhead} first and directly. Its proof is shorter, holds for every $L\ge1$, and isolates the component on which the second theorem is built.

The full theorem also allows adaptive circuits with resets and measurements. It preserves the unnormalized output state of each logical history exactly. In the depth bound, $L+t$ is then replaced by the maximum of $L(1+b)+t$ over all histories, where $t$ counts Toffoli gates and $b$ counts nonempty reset and measurement stages separately. The constants $c,A$ are absolute and far from optimized. The proof gives a very large exponent $A$.

\Cref{tab:comparison} summarizes the two results alongside BGV. We reduce the width and increase the guaranteed fault fraction. BGV retain substantially more of the parallelism of the logical circuit.

\begin{table}[htbp]
\centering
\small
\renewcommand{\arraystretch}{1.22}
\begin{tabular*}{\linewidth}{@{\extracolsep{\fill}}llll@{}}
\toprule
Construction & Physical width $N$ & Physical depth & Fault fraction\\
\midrule
BGV~\cite{BGV26} & $\operatorname{poly}(L)$ & $TL^{o(1)}$ & $N^{-o(1)}$\\
\Cref{thm:constant-overhead} & $O(L)$ & $O(L+t)\le O(LT)$ & constant\\
\Cref{thm:intro-redundancy} & $\le(1+\eps)L$ & $\eps^{-O(1)}(L+t)\le\eps^{-O(1)}LT$ & $\eps^{O(1)}$\\
\bottomrule
\end{tabular*}
\caption{Guaranteed fault budgets as fractions of the physical width per layer, and physical depth, for a unitary logical circuit of width $L$, depth $T\ge1$ and $t\le LT/3$ Toffoli gates. The first row uses BGV's qudit and gate conventions. All rows assume encoded inputs, ideal final recovery, and uncharged noiseless classical computation. The last row is for fixed $0<\eps\le1/2$ and sufficiently large $L$.}
\label{tab:comparison}
\end{table}

\noindent BGV use subsystem products over growing alphabets and recursive alphabet reduction. We use binary quantum LDPC stabilizer codes. For fixed $\eps$, the checks measured during recovery have uniformly bounded weight and incidence. Moreover, the entire fault-tolerant computation can be implemented on a fixed bounded-degree interaction graph. The graph is chosen independently of the requested circuit and need not be geometrically local (\Cref{thm:prescribed-redundancy}). Our depth bounds do not depend on the number of Clifford gates, since these can be moved to the end of a unitary circuit by conjugating the intervening non-Clifford gates.

\subsection{The mathematical ideas}\label{subsec:mathematical-ideas}

The adversarial model imposes a structural constraint on the architecture. If indispensable quantum information is confined to a sublinear-size block, a global adversary with a linear fault budget can corrupt the entire block in a single layer~\cite{BGV26}. Every block carrying indispensable quantum information must therefore be extensive, even one whose only purpose is to supply a single logical control qubit. The first theorem requires a universal processor that operates directly on such blocks. Its proof uses the processor codes of \Cref{thm:processor-code-family}, and neither the memory codes nor the transfer between codes described next. For the second theorem we separate storage from processing, following the architectural idea of Gottesman~\cite{Got14}. Most of the space is occupied by high-rate memory blocks, and a smaller, but still extensive, processor is reused throughout the computation. This leads to three problems. \Cref{sec:overview} treats them in detail, in the order in which the proof uses them.

\paragraph{Processing.}
Good quantum LDPC codes with many transversal and addressable non-Clifford gates are now available, most recently those of Li, Li, Han, and Liu (LLHL)~\cite{LLHL26}, whose gates come from a cup product on cohomology. Such gates do not by themselves give universal computation. We also need to mix computational-basis states in the same logical coordinates. The Eastin--Knill theorem~\cite{EK09} rules out a universal transversal gate set on a single error-detecting code. Our basic primitive is a single protected control qubit that applies an arbitrary specified Hermitian logical Pauli to an encoded register in bounded depth, even when the Pauli acts on every logical qubit. The primitive rests on a statement of linear algebra (\Cref{thm:bilinear-control}). A bilinear map whose first argument has constant dimension and whose values span a space of linear dimension yields the control qubit together with an extensive register on which it controls every real logical Pauli. We obtain such a map from a cup product in the style of LLHL, by restricting one argument to the image of the group norm of a cover, that is, of the sum of its deck transformations. The main new work on the coding side is to show that this small space still sees an image of linear dimension (\Cref{lem:source-norm-rank}), and that a uniform superposition over it can be prepared in constant depth although the norm is a sum over a growing group (\Cref{prop:source-space-preparation}). A reusable encoded $Y$ eigenstate~\cite{DKLP02,Ali07} supplies the phase gate needed to control Paulis that carry a factor of $i$ (\Cref{thm:phase-references}).

\paragraph{Storage.}
A high code rate alone does not suffice, because the ancillas used for recovery also count toward the width. We construct binary quantum locally testable codes whose length $m$, logical dimension $k$, and number of listed checks $s$ satisfy $m+s\le(1+\eps)k$, with relative distance, soundness and recovery threshold at least $\eps^{O(1)}$ and locality at most $\eps^{-O(1)}$ (\Cref{thm:memory-code-family,cor:repeated-recovery}). They come from Reed--Solomon complexes on principal covers, with the expansion estimates of Gay and Granha Jeronimo~\cite{GJ26}. The key step is a quotient of complexes that eliminates redundant coordinates and has a cochain section, a right inverse compatible with the differentials, of bounded row and column weights, so that the metric properties needed for recovery are preserved.

\paragraph{Transfer.}
The memory and the processor are chosen for different properties and need not have a common code structure. We construct a robust destructive logical Bell measurement between two unrelated CSS codes, the second of which encodes at least twice as many logical qubits as the first has physical qubits. We choose a matched Clifford subcode of the second code. With this choice, the measurement itself takes just three layers on disjoint pairs and single qubits (\Cref{thm:robust-bell}). It permits teleportation of arbitrary reference-entangled data without decoding to unprotected qubits.

\paragraph{A common recovery invariant.}
All three components must tolerate faults during their own recovery and preparation steps. Following the single-shot paradigm of Bomb\'{\i}n~\cite{Bom15b} and Campbell~\cite{Cam19}, one round of noisy syndrome extraction followed by a minimum-weight correction returns the data to an error space of residual weight $O(p)$ relative to the intended logical state. The bound does not grow with the number of operations, and branchwise operator identities ensure that the argument applies to coherent and adaptive faults.

\subsection{Related work}\label{subsec:previous-work}

\paragraph{Adversarial fault tolerance.}
Bomb\'{\i}n's dimensional-jump construction~\cite{Bom16} and the single-shot universality theorem of Tan et al.~\cite{THL25} are important precursors to BGV~\cite{BGV26}. BGV combine subsystem products of Reed--Solomon codes, single-shot recovery based on classical tensor-code testability, code switching along the dimensions of a hypercubic architecture, and recursive composition that brings the alphabet down to constant size. We share BGV's conventions on encoded inputs and outputs and on classical computation and their use of exact correction of fault branches. BGV identify improving space overhead, time overhead, the tolerated fault budget and decoder efficiency as directions for further work (their Section~2.3). Our results reduce the space overhead and increase the guaranteed fault fraction.

Threshold theorems already allow coherent and correlated noise under suitable strength and locality assumptions~\cite{TB05,AGP06,AKP06}. Our support constraint instead allows arbitrary strength on the selected positions, with no decay of correlations within that set or across time, which is what necessitates extensive blocks. This bears on broader questions about the feasibility of quantum computing~\cite{Lev03} and, more specifically, on concerns about correlated noise~\cite{Kal11}. We do not address noise without a support bound.

\paragraph{Low-overhead quantum computation.}
Following Gottesman~\cite{Got14} and Fawzi, Grospellier, and Leverrier~\cite{FGL18}, Yamasaki and Koashi~\cite{YK24}, Tamiya, Koashi, and Yamasaki~\cite{TKY26}, and Nguyen and Pattison~\cite{NP25} substantially improve time overhead at constant space under local stochastic noise. Nguyen and Pattison use quantum locally testable codes (qLTCs), including parallel single-shot decoders for the almost-good codes of Dinur, Lin, and Vidick~\cite{DLV24}. Christandl, Fawzi, and Goswami~\cite{CFG25} extend constant space overhead to general circuit noise measured by the diamond norm at individual locations. Constant-overhead magic-state distillation~\cite{WHY25} and batched logical operations on CSS qLDPC blocks~\cite{XZB25} reduce the cost of specific resources. Space and lifetime bounds are known for independent channel noise~\cite{FMHS22}, and cumulative spacetime overhead has been studied under a different noise model~\cite{BHT26}. Unlike noisy quantum input/output~\cite{CFG26} and constant-overhead injection and ejection~\cite{GG26}, which allow residual noise on unencoded data, we assume encoded inputs and outputs.

Han and Liu (HL)~\cite[Eqs.~(58)--(59)]{HL26} achieve logarithmic time overhead at constant space under sufficiently weak locally stochastic noise and a lower bound on the circuit width. They batch transversal gates on blocks of length logarithmic in the circuit volume divided by the target error. Their model bounds the probability that a given set of locations is faulty, exponentially in its size, while ours lets the adversary concentrate all $p$ faults on one region in every layer. The two hypotheses are not formally nested. A whole HL data block can fit inside a single admissible fault budget, so their small-block parallel architecture does not directly yield a constant-fraction adversarial threshold. We instead keep the essential quantum registers in extensive blocks and address whole logical Pauli observables in bounded depth. In the regime of their theorem, HL obtain a much stronger depth bound for highly parallel computations, including the cost of classical control.

\paragraph{Codes and logical gates.}
Homological and balanced product codes~\cite{BH14,BE21}, the breakthrough of Panteleev and Kalachev~\cite{PK22} and related constructions of quantum Tanner codes and good quantum LDPC codes with linear-time decoding~\cite{LZ22,DHLV23} are the coding-theoretic basis of many low-overhead schemes, together with single-shot recovery~\cite{Bom15b,Cam19} and composable frameworks for fault tolerance~\cite{NP25,HNP25,BGV26}. For quantum Tanner codes, Gu et al.~\cite[Theorems~3.4--3.5]{GTCHHK24} bound the residual error under repeated rounds of adversarial data and syndrome errors. Our recovery argument uses Campbell's syndrome-filling principle~\cite{Cam19} with minimum-weight choices, and quantum local testability~\cite{AE15,CHNSZ24} provides the metric control that it requires. The cubical codes of Dinur, Lin, and Vidick~\cite{DLV24}, the sheaf codes of Panteleev and Kalachev~\cite{PK24,KP25} and the arithmetic complexes of Rungtanapirom, Stix, and Vdovina~\cite{RSV19} underlie the recent good qLTCs: the explicit construction of Gay and Granha Jeronimo (GJ)~\cite{GJ26} from Reed--Solomon local codes, the closely related construction of Bafna, Li, and Nguyen (BLN)~\cite{BLN26}, conditional on a variant of the product-expansion conjecture of Bafna and Vyas~\cite{BV26}, and the unconditional construction of Chen et al.~\cite{CHLT26}. Our memory uses the GJ expansion estimates and the same principal-cover construction as the processor, with different local parameters.

The Eastin--Knill theorem~\cite{EK09} rules out a universal transversal gate set on a code that detects arbitrary single-subsystem errors. Color codes~\cite{BMD07,Bom15a} and subsequent geometric and homological constructions~\cite{ZSP23,SPW24,Zhu25,BDET24,Lin24,GL25,GTZ26} develop non-Clifford logical operations from code geometry and multiplication structures. Algebraic constructions achieve good parameters with transversal non-Clifford gates~\cite{WHY25,GG25a,Ngu25}, and subsequent work achieves sublinear check weights~\cite{GG25b} and addressability~\cite{HVWZ25}. Li, Shao, Wei, Li, and Liu~\cite{LSW26} develop a calculus of cohomological invariants for sheaf codes, including explicit cup products, and Li, Li, and Liu~\cite{LLL26} develop transversal non-Clifford gates for almost-good qLDPC codes and qLTCs. LLHL~\cite[Theorem~1.1]{LLHL26} extend this approach to good codes with linearly many parallelizable and addressable multi-controlled-$Z$ gates, using the arithmetic framework of BLN and the interpolation theorem of GJ. We use the $\mathrm{CCZ}$ case worked out in their Section~3. Our processor builds on LLHL's cocycle calculus and cup-product gates, and does not assume arbitrary logical Clifford access from addressability alone.

Statements imported from~\cite{GJ26} and~\cite{LLHL26}, which are recent preprints, and from classical results on arithmetic quotients of trees are marked as adapted from their sources where they are stated. Section, statement and equation numbers in~\cite{GJ26} and~\cite{LLHL26} refer to the arXiv versions given in the references.

\paragraph{Interfaces and compilation.}
Teleportation~\cite{BBC93} and its use in fault-tolerant computation~\cite{GC99,Kni05}, code switching and gauge fixing~\cite{Bom16,THL25,LPX25,GCZ25}, and universal adapters for logical measurements across LDPC codes~\cite{SJOY26} allow different encodings to be combined. Our Bell interface consumes both measured blocks and requires neither a common chain complex nor a shared transversal gate. Its measurement design is found by finite search, and the classical decoding need not be efficient. Our compilation is related to Pauli-based computation~\cite{BSS16,Lit19} and Clifford normal forms~\cite{AG04,BM21}.

\paragraph{Quantum PCPs.}
Anshu, Breuckmann, and Nguyen~\cite{ABN24} propose a tensor-network circuit-to-Hamiltonian mapping in which adversarial fault tolerance could play a central role in establishing the quantum PCP conjecture~\cite{AAV13}, and BGV's theorem supplies progress towards the robustness requirement of that program. Related classical results use adversarial fault detection~\cite{ABG26} and private PCP encodings~\cite{BV26}. A constant tolerated fraction is appealing from the perspective of a constant soundness gap, but neither our threshold nor our space bound alone implies a quantum PCP theorem: the mapping still requires suitable control of low-energy states, and our sequential depth and uncharged classical correction would have to be addressed.

\paragraph{Concurrent work.}
Zhang and Liu~\cite[Corollary~1]{ZL26} show that keeping the use of
long-range links secret can extend the lifetime of a quantum memory
exponentially, even compared with disclosing each use one layer later.
This comparison concerns one logical qubit with fixed allowed infidelity
and a growing but sublinear number of installed links.

Their exact memory construction~\cite[Theorem~3]{ZL26} stores quantum
information at a constant positive rate for arbitrarily long times
despite a constant fraction of adversarial faults per layer. It uses
a square grid with a public matching of linearly many extra links and computes
corrections reversibly on the same noisy array. Our result supports
universal computation with arbitrarily small prescribed redundancy.
We use a bounded-degree graph without the grid constraint and assume
free noiseless classical computation.

\subsection{Organization}
\label{subsec:discussion}

\Cref{sec:overview} gives the proof overview. \Cref{sec:model,sec:stabilizer-codes,subsec:code-families} fix the circuit model, the stabilizer formalism and the two code-family theorems on which the simulation depends. \Cref{sec:recovery,sec:bell-transfer,sec:bilinear-control,sec:real-operations,sec:phase-references} develop recovery, the Bell interface and the processor operations. \Cref{sec:universal-processor} proves \Cref{thm:constant-overhead}, and \Cref{sec:prescribed-redundancy} proves \Cref{thm:prescribed-redundancy}. \Cref{sec:complexes,sec:memory-code-construction,sec:product-code-construction,sec:source-rank-construction} construct the codes and can be read independently of the simulation. \Cref{sec:llhl-input} restates the construction of~\cite{LLHL26} in our coordinates. A reader interested only in \Cref{thm:constant-overhead} can skip the transfer between codes (\Cref{thm:robust-bell,cor:bell-transfer}), \Cref{sec:prescribed-redundancy} and the memory codes.

\section{Technical Overview}
\label{sec:overview}

Suppose a single protected control can apply any specified Hermitian
Pauli $P$ to an encoded register in constant depth. Conjugating this
operation by Hadamards on the control gives
\[
 \ket0\ket\psi \longmapsto
 \ket0\,\frac{I+P}{2}\ket\psi+
 \ket1\,\frac{I-P}{2}\ket\psi .
\]
Thus one can compute the sign of a logical observable coherently,
apply a phase and uncompute the sign. The data can remain encoded
even when the observable acts on every logical qubit of the register.

There are two costs. Each control must itself survive the entire
fault budget, so the processor must fit alongside the memory while
both undergo recovery. Moving a block to the processor can take
linear depth, so one transfer must serve many successive gates.

\begin{figure}[!htb]
\centering
\begin{tikzpicture}[overview]
  \foreach \x/\j in {0/1,2.45/j,4.9/B}{
    \draw[memory] (\x,0.55) rectangle ++(1.6,1.0)
      node[midway] {$Q_{\j}$};
    \draw[memory,fill=memoryink!14] (\x,0) rectangle ++(1.6,0.55)
      node[midway] {$A_{\j}$};
  }
  \foreach \x in {2.025,4.475} \node at (\x,.8) {$\cdots$};
  \draw[memory,densely dashed] (7.45,0.55) rectangle ++(1.6,1.0)
      node[midway] {$Q_0$};
  \draw[memory,densely dashed,fill=memoryink!14]
      (7.45,0) rectangle ++(1.6,0.55) node[midway] {$A_0$};
  \foreach \x/\j in {10.95/1,12.45/2,13.95/3}
    \draw[processor] (\x,.72) rectangle ++(1.5,.83)
       node[midway] {Tape $\j$};
  \draw[processor,fill=processorink!13] (10.95,0) rectangle (15.45,.72)
    node[midway] {Controls and reference};
  \draw[<->,wire] (9.3,.8) -- (10.7,.8)
    node[midway,above,note] {transfer};
  \node[text=memoryink,font=\small\bfseries] at (3.25,1.92)
    {Persistent memory};
  \node[text=memoryink,font=\small\bfseries] at (8.25,1.92) {Spare};
  \node[text=processorink,font=\small\bfseries] at (13.2,1.92)
    {Shared processor};
  \draw[brace below] (0,-.13) -- (6.5,-.13)
    node[midway,below=6pt,note,align=center]
    {$B=\lceil L/k\rceil$ blocks, each storing $k$ logical qubits in\\
     $m$ data and $s$ check qubits, with $m+s\le(1+\eta)k$};
  \draw[brace below] (7.45,-.13) -- (9.05,-.13)
    node[midway,below=6pt,note,align=center] {one more\\ block};
  \draw[brace below] (10.95,-.13) -- (15.45,-.13)
    node[midway,below=6pt,note,align=center]
    {at most $C_{\rm P}m$ qubits,\\ where $m=\Theta(\varepsilon L)$};
  \draw[brace above] (0,2.28) -- (15.45,2.28)
    node[midway,above=6pt,note]
    {$N\le(1+\varepsilon)L$ physical qubits, with fault budget $p$
     at input and in every layer};
\end{tikzpicture}
\caption{The architecture. Memory blocks, each with a data register
$Q_i$ and check qubits $A_i$, are teleported onto the tapes of the
processor and returned through the spare block $Q_0$.}
\label{fig:architecture}
\end{figure}
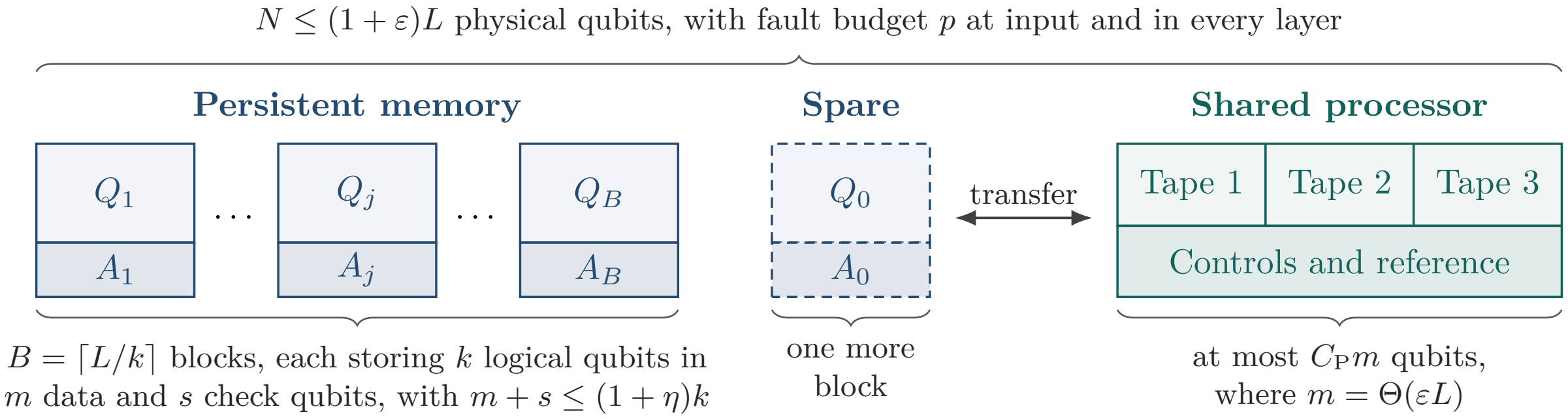

\Cref{fig:architecture} shows the resulting architecture. Almost all
qubits belong to a \emph{persistent memory} made of $B$ blocks of a
code of rate close to one. A much smaller \emph{processor} holds a few
large registers, the \emph{tapes}, on which one protected control
qubit can apply an arbitrary logical Pauli. The simulation repeats one
cycle: it teleports one or two memory blocks onto tapes, operates on
them there and teleports them back. Every block, including the idle
ones, is recovered after each step.

\subsection{Space Accounting}
\label{subsec:ov-space}

A block stores $k$ logical qubits in $m$ data qubits and uses $s$
additional qubits, one for each check. Fix a small $\eta=\Theta(\varepsilon)$. The first code family
(\Cref{thm:memory-code-family}) gives $m+s\le(1+\eta)k$.
We use $B\coloneqq\lceil L/k\rceil$ blocks, padding the last with
zeros, and reserve one spare block for transfers. Write $Q_i$ for
the data register and $A_i$ for the check
register of block $i$, with $i=0$ for the spare. The processor uses
at most $C_{\rm P}m$ qubits for an absolute constant $C_{\rm P}$.

Making $m$ smaller saves processor space but lets the adversary
corrupt a larger fraction of a block. The lengths available in the
code family grow by at most a constant factor from one to the next.
For all sufficiently large $L$ we can therefore choose
$m=\Theta(\eta L)$, with implied constants small enough that
\[
 N\le (B+1)(m+s)+C_{\rm P}m
    \le (1+\eta)L+(C_{\rm P}+4)m\le(1+\varepsilon)L.
\]
Here $Bk<L+k$ accounts for padding. Thus $B=O(1/\varepsilon)$,
and $m/N$ is bounded below by a constant times $\varepsilon$.
Converting a budget expressed as a fraction of $m$ to a fraction
of $N$ therefore costs one further power of $\varepsilon$
(\Cref{lem:prescribed-lengths}).

\subsection{Recovery and the Invariant}
\label{subsec:ov-recovery}

Fault tolerance rests on two facts. First, one round of recovery
brings the data within a fixed error radius of the intended encoded
state whenever the input satisfies the distance condition below. Second, this guarantee can be
stated as a single inclusion of operators, which every protected step
maintains and which holds for arbitrary coherent faults.

\paragraph{Why errors do not accumulate.}
All blocks holding data undergo recovery, including those waiting for
the processor. Consider a Pauli error $P$ with syndrome $\sigma$.
Faults in check extraction can change the report to $y=\sigma+z$.
We choose a nearest attainable syndrome $\widehat\sigma$ to $y$
and correct with a minimum-weight representative. The code guarantees
that every attainable syndrome $u$ has a representative of weight
$r(u)\le a|u|$. In particular,
\[
 r(\sigma+\widehat\sigma)
 \le a|\sigma+\widehat\sigma|
 \le a\bigl(|\sigma+y|+|y+\widehat\sigma|\bigr)\le 2a|z|.
\]
Let $R$ be this representative and $C$ the minimum-weight Pauli
of syndrome $\widehat\sigma$. Since $RP$ also has syndrome
$\widehat\sigma$, the discrepancy $R^\dagger C^\dagger P$ has
zero syndrome and weight at most
$2\operatorname{wt}(P)+4a|z|$. Below the code distance $d$, it
acts as a scalar on the code. Hence $C^\dagger P$ acts as $R$
up to phase. The weight of $P$ enters the condition for success
but drops out of the bound on the remaining error.

Faults during extraction also introduce data errors. If each check
meets at most $w$ qubits and each qubit meets at most $w$ checks,
the incidences can be scheduled in $O(w)$ matchings, and a single
fault then spreads to $O(w^2)$ positions. Counting the data errors,
the wrong report bits and the errors added by the correction
(\Cref{prop:css-syndrome-correction}), the residual weight after one
round is at most $\kappa p$, where $\kappa\coloneqq(2a+1)\cdot24w^3$
is the \emph{recovery constant} of the code
(\Cref{eq:recovery-constant}).

Write $\mcQ_r$ for the span obtained by applying errors of weight at
most $r$ to the code, and call $r$ a \emph{radius}. For
$2r_0+2\kappa p<d$, \Cref{cor:repeated-recovery} gives the transition
on the data register
\[
 \mcQ_{r_0} \ \xrightarrow{\ O(w)\text{ layers}\ }\
 \mcQ_{\lfloor\kappa p\rfloor}.
\]
The output radius does not depend on the input radius. When
$4\kappa p<d$, it is a valid input radius for the next round, so
recovery can be repeated indefinitely. Between rounds we can also
afford a bounded increase in the radius from a gate or a transfer by
reducing the budget by a constant factor.

\paragraph{The invariant.}
An adversary need not apply Pauli errors, nor errors on a definite set
of positions. A single Kraus operator of a fault channel may be a
superposition of operators with different supports, entangled with an
environment that persists across layers. We therefore state the
guarantee of every protected step as an inclusion of operators rather
than as a bound on probabilities. Fix an observed physical record of
one step and a Kraus operator $K$ of the corresponding branch,
including the environment. Let $J_0,J_1$ encode the input and output
data, and let $V_z$ be the ideal logical operator selected by the
decoded record $z$. For every incoming Pauli $P$ of weight at most the
input radius $r_0$, every logical vector $\psi$ and every joint
workspace and environment vector $u$, we require
\[
 K(PJ_0\psi\otimes u)
   =\sum_{\operatorname{wt}(R)\le r_1}RJ_1V_z\psi\otimes b_R .
\]
Here $R$ ranges over unsigned output Paulis and $r_1$ is the output
radius. The vectors $b_R$ on the new workspace and environment may
depend on $K,P,u$. For fixed $K,P,u$, all dependence on $\psi$ is
through $V_z\psi$. The probability of the record may itself depend
on $\psi$. We then say that the step is implemented
from radius $r_0$ to radius $r_1$ at budget $p$
(\Cref{def:operation-implementation}).

The invariant is linear in the fault, so it suffices to verify it
term by term after expanding the faults in Paulis. There it becomes a
statement about the propagation of Pauli errors through a circuit. It
also composes. The output of one step is a legitimate input for the
next, even when a measured block becomes workspace, provided a basis
of the intermediate workspace is inserted at the join
(\Cref{prop:instrument-composition}).

\paragraph{Exact outcome probabilities.}
Within the correctable radii, we group the physical records by
their logical outcome and apply the ideal decoder. The resulting maps
agree with the ideal instrument whenever the effects of each step are
orthogonal projections summing to the identity. This follows from trace preservation applied to
outer products of two inputs (\Cref{lem:instrument-normalization}).
For a reset we temporarily distinguish the discarded basis values and
sum over them after composition (\Cref{cor:decoded-assembly}).

\subsection{Moving between Encodings}
\label{subsec:ov-transfer}

We move $k$ qubits at once by teleportation. To load a memory block
$Q_j$, prepare an encoded Bell pair on two tapes, measure $Q_j$ and
the first tape in the logical Bell basis and apply a Pauli correction
to the second. To return the data, prepare the pair on the spare
block $Q_0$ and the vacated block $Q_j$, and measure $Q_0$ together
with the tape. In both directions the Bell measurement joins a memory
block and a tape, two codes whose checks are unrelated. We now explain
how to make it robust.

\paragraph{Matching the logical coordinates.}
The memory data register has $m$ physical qubits and encodes $k$
logical qubits. A tape has $n=O(m)$ physical qubits and encodes $K\ge2m$
logical qubits. Write $J_{\rm M}$ and $J_{\rm t}$ for the two
CSS encodings. We choose a logical Clifford $V$ on the
tape and use the \emph{matched encoding}
$J_{\rm t}V\iota_{k,K}$, where $\iota_{k,K}$ appends $K-k$ zeros.

Choose $n-K$ pivot positions on the tape for the two CSS check
matrices (see \Cref{fig:bell-design} below). Measure the pivots for $X$ checks in the $Z$ basis and those
for $Z$ checks in the $X$ basis. Contracting the encoding against
the all-zero outcome leaves a known real Clifford on the $K$ free
positions, up to a scalar (\Cref{lem:css-pivots}). We choose
$V$ to cancel this Clifford and to put a copy of $J_{\rm M}$ on $m$
of those positions. The others receive fixed single-qubit states.
Physical Bell measurements can now pair the memory with its copy.
We do not postselect the pivot outcomes. Each tape stabilizer
changes the raw record by a bit string, and the restrictions of these
shifts to the pivots run bijectively over all $2^{n-K}$ strings.
This accounts for every pivot outcome.

\paragraph{Keeping the records apart.}
An erroneous pivot bit can select a stabilizer that changes many
other bits. We therefore decode the entire raw record. We call the
measured pairs and single positions \emph{batches} and count one
coordinate per batch. The difference of two records for distinct
logical Bell outcomes is the shift induced by a memory Pauli of
weight at least the memory distance $d$, together with a tape
stabilizer $u$ (\Cref{subsec:bell-criterion}). These two shifts can
cancel on the pairs.

Assign two free tape positions to each memory position. Choose one
at random as its Bell partner and measure the other in a random
$X$ or $Z$ basis (\Cref{fig:bell-design}). Fix $u$ and let $j$ count
the assignments it
meets. For every memory Pauli of weight at least $d$, at least
$\max\{d-j,0\}$ pairs change. In each of the $j$ assignments, independently, a nonidentity
factor of $u$ lands on the singleton with probability at least
$1/2$. Given that event, at least one of $X,Z$ anticommutes with
the factor. Thus the singleton changes with probability at least $1/4$. A stabilizer with
many opportunities for cancellation thus leaves evidence on the
singletons.

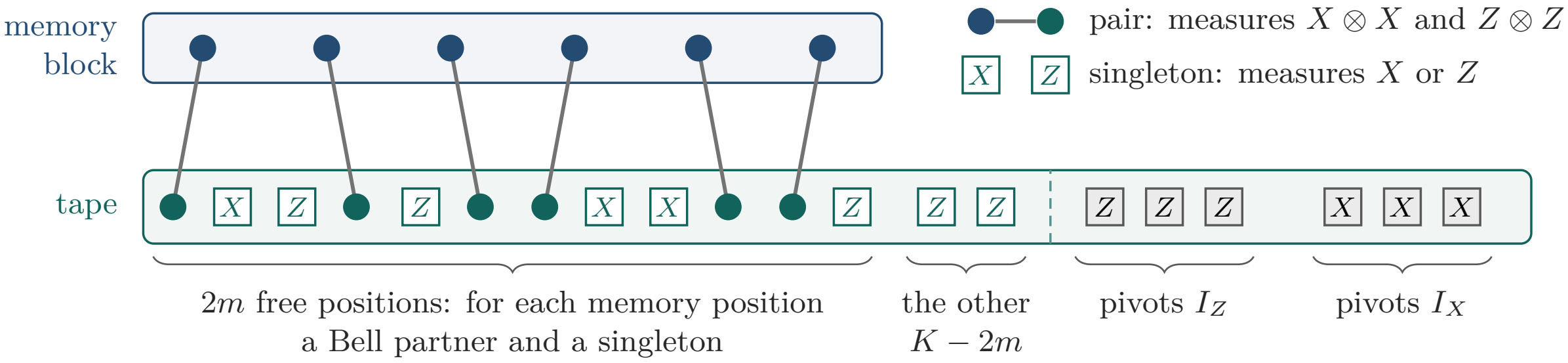
\begin{figure}[!htb]
\centering
\begin{tikzpicture}[overview,font=\footnotesize,
    mem/.style={circle,fill=memoryink,inner sep=0pt,minimum size=2.7mm},
    partner/.style={circle,fill=processorink,inner sep=0pt,
                    minimum size=2.7mm},
    single/.style={rectangle,draw=processorink,fill=white,
                   text=processorink,inner sep=0pt,minimum size=3.7mm,
                   font=\scriptsize},
    pivot/.style={rectangle,draw=black!65,fill=black!8,inner sep=0pt,
                  minimum size=3.7mm,font=\scriptsize}]
  \draw[memory,rounded corners=3pt] (0,1.25) rectangle (7.45,1.95);
  \draw[processor,rounded corners=3pt] (0,-.37) rectangle (14.0,.37);
  \draw[densely dashed,draw=processorink!70] (9.15,-.37) -- (9.15,.37);
  \node[anchor=east,text=memoryink,align=right] at (-.12,1.6)
    {memory\\block};
  \node[anchor=east,text=processorink] at (-.12,0) {tape};
  \foreach \idx/\side/\basis in {0/-1/X,1/1/Z,2/1/Z,3/-1/X,4/1/X,5/-1/Z}{
    \pgfmathsetmacro{\xm}{0.6+1.25*\idx}
    \pgfmathsetmacro{\xp}{\xm+0.3*\side}
    \pgfmathsetmacro{\xs}{\xm-0.3*\side}
    \draw[black!55,line width=1.1pt] (\xm,1.6) -- (\xp,0);
    \node[mem] at (\xm,1.6) {};
    \node[partner] at (\xp,0) {};
    \node[single] at (\xs,0) {$\basis$};
  }
  \foreach \x in {8.0,8.6} \node[single] at (\x,0) {$Z$};
  \foreach \x in {9.7,10.3,10.9} \node[pivot] at (\x,0) {$Z$};
  \foreach \x in {12.1,12.7,13.3} \node[pivot] at (\x,0) {$X$};
  \draw[brace below] (0.1,-.5) -- (7.35,-.5)
    node[midway,below=6pt,note,align=center]
    {$2m$ free positions: for each memory position\\
     a Bell partner and a singleton};
  \draw[brace below] (7.7,-.5) -- (8.9,-.5)
    node[midway,below=6pt,note,align=center] {the other\\ $K-2m$};
  \draw[brace below] (9.4,-.5) -- (11.2,-.5)
    node[midway,below=6pt,note] {pivots $I_Z$};
  \draw[brace below] (11.8,-.5) -- (13.6,-.5)
    node[midway,below=6pt,note] {pivots $I_X$};
  \node[mem] (la) at (8.45,1.87) {};
  \node[partner] (lb) at (9.15,1.87) {};
  \draw[black!55,line width=1.1pt] (la) -- (lb);
  \node[anchor=west,note] at (9.4,1.87)
    {pair: measures $X\otimes X$ and $Z\otimes Z$};
  \node[single] at (8.45,1.33) {$X$};
  \node[single] at (9.15,1.33) {$Z$};
  \node[anchor=west,note] at (9.4,1.33)
    {singleton: measures $X$ or $Z$};
\end{tikzpicture}
\caption{The measurement design of \Cref{thm:robust-bell}. Every
memory position is assigned two free tape positions, a Bell partner
chosen at random and a singleton measured in a random basis. The other
free positions are measured in $Z$ and the $n-K$ pivots in the bases
fixed by the checks. A \emph{batch} is a pair or a singleton.}
\label{fig:bell-design}
\end{figure}

For each $u$ let $D_u$ be the minimum number of changed batches over
all memory Paulis of weight at least $d$. There are $2^{n-K}$
stabilizers $u$, too many for a plain union bound. However, $u$ also
changes $|\lambda(u)|$ pivot bits, where $\lambda(u)$ is its pivot
shift, and by the pivot bijection only $\binom{n-K}{i}$ stabilizers
have $|\lambda(u)|=i$. Weighting each $u$ by an exponential in $D_u$
and using this count shows that a single measurement design achieves
$D_u>\Delta$ for every $u$ simultaneously, where
$\Delta=\Omega(d^2/n)$
(\Cref{lem:pivot-estimate,prop:bell-batch-construction}). The
randomness is only used to prove existence. We fix the design
before the circuit is specified.

\paragraph{Decoding with faults.}
A Pauli error changes the record only on batches it meets. The
measurement uses just two Clifford layers within the batches and one
layer of readout. For incoming residual weight $r$, nearest-set
decoding therefore suffices when $2(r+3p)<\Delta$.
A fixed raw record is then compatible with at most one ideal Bell
label, even after allowing all these faults. Expanding the readout
bra in the logical Bell basis shows why this suffices for quantum
data. Only the coefficient of the decoded label can be nonzero,
so every contributing Pauli term gives the same Bell bra up to a
scalar. This preserves entanglement with any untouched register. After the correction we
recover the receiver and all retained blocks. The first measured tape
can immediately help to load a second block, so three tapes suffice.

\subsection{The Processor}
\label{subsec:ov-processor}

Once the data are on a tape, the processor must act on many logical
positions at once. We seek control of an arbitrary Pauli on the tape
by a single logical qubit, at a cost independent of the Pauli weight.
We explain where the logical operations come from, then how to
protect them and how to supply the one missing phase.

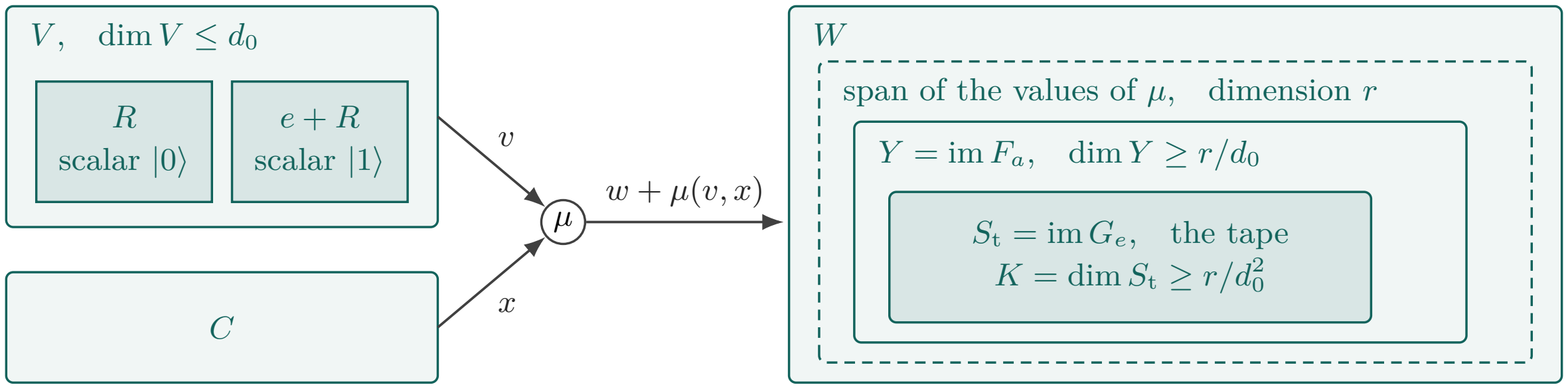
\begin{figure}[!htb]
\centering
\begin{tikzpicture}[overview,font=\footnotesize]
  \draw[processor,rounded corners=2pt] (0,1.55) rectangle (4.3,3.75);
  \node[text=processorink,anchor=north west] at (.1,3.72)
    {$V$,\quad $\dim V\le d_0$};
  \draw[processor,fill=processorink!16] (.3,1.8) rectangle (2.05,3.0)
    node[midway,align=center] {$R$\\[1pt] scalar $\ket0$};
  \draw[processor,fill=processorink!16] (2.25,1.8) rectangle (4.0,3.0)
    node[midway,align=center] {$e+R$\\[1pt] scalar $\ket1$};
  \draw[processor,rounded corners=2pt] (0,0) rectangle (4.3,1.1)
    node[midway] {$C$};
  \node[circle,draw=black!75,fill=white,inner sep=1.6pt] (mu)
    at (5.55,1.6) {$\mu$};
  \draw[->,wire] (4.3,2.65) -- (mu) node[pos=.45,above right=-1pt,note] {$v$};
  \draw[->,wire] (4.3,.55) -- (mu) node[pos=.45,below right=-1pt,note] {$x$};
  \draw[->,wire] (mu) -- (7.75,1.6)
    node[midway,above,note] {$w+\mu(v,x)$};
  \draw[processor,rounded corners=2pt] (7.8,0) rectangle (15.5,3.75);
  \node[text=processorink,anchor=north west] at (7.9,3.72) {$W$};
  \draw[processor,densely dashed,fill=none,rounded corners=2pt]
    (8.1,.2) rectangle (15.2,3.2);
  \node[text=processorink,anchor=north west] at (8.2,3.17)
    {span of the values of $\mu$,\quad dimension $r$};
  \draw[processor,rounded corners=2pt] (8.45,.4) rectangle (14.55,2.6);
  \node[text=processorink,anchor=north west] at (8.55,2.57)
    {$Y=\im F_a$,\quad $\dim Y\ge r/d_0$};
  \draw[processor,fill=processorink!16,rounded corners=2pt]
    (8.8,.6) rectangle (13.6,1.9)
    node[midway,align=center]
    {$S_{\rm t}=\im G_e$,\quad the tape\\[1pt]
     $K=\dim S_{\rm t}\ge r/d_0^2$};
\end{tikzpicture}
\caption{The scalar and the tape extracted from a bilinear map
$\mu:V\times C\to W$ with a source of bounded dimension and value rank
$r$ (\Cref{thm:bilinear-control}). The scalar is stored in the cosets
$R$ and $e+R$. The tape is the image $S_{\rm t}$ of an idempotent
acting on the image $Y$ of one slice.}
\label{fig:bilinear}
\end{figure}

\paragraph{From a bilinear map to a controlled Pauli.}
The processor codes give a bilinear map $\mu:V\times C\to W$ of
binary spaces. The dimension of $V$ is at most an absolute constant
$d_0$, while the dimension $r$ of the span of the values of $\mu$,
its \emph{value rank}, grows linearly with the block length. The
basic operation on basis labels $v\in V$, $x\in C$ and $w\in W$ is
\[
 B_\mu\ket{v,x,w}\coloneqq\ket{v,x,w+\mu(v,x)}.
\]
From $B_\mu$ and a few linear operations we extract two encoded
registers (\Cref{fig:bilinear}). The \emph{scalar} is a single qubit
stored in two cosets of a subspace of $V$. The \emph{tape} consists
of $K\ge r/d_0^2$ qubits stored in a subspace $S_{\rm t}$ of $W$. The
scalar controls every translation of the tape and every sign given by
a linear functional on it. The extraction has four steps.

\emph{Step 1: a large slice.}
For each $v\in V$ write $F_v\coloneqq\mu(v,\cdot)$. Some slice
$F_a$ has image $Y$ of dimension at least $r/d_0$, since the images of
the slices at any basis of $V$ span all the values of $\mu$.
If we could use the two labels $0,a$ as a qubit, the bilinear
operation would immediately give controlled translation by any
element of $Y$. The issue is to prepare and manipulate such a control
using only the available operations.

\emph{Step 2: evaluating the slices on $Y$.}
Put $N_a\coloneqq\ker F_a$ and keep those $v$ for which
$F_v(N_a)=0$ and $\im F_v\subseteq Y$. Then
$G_v(F_a x)\coloneqq F_v x$ defines an endomorphism of $Y$. It can
be evaluated coherently although the processor has no gate for a
right inverse of $F_a$. For an input label $y$, prepare a uniform
superposition over the preimages $F_a^{-1}(y)$, on which
$F_v x=G_vy$ is constant, add this value into a target, and erase the
preimage by Fourier readout (\Cref{lem:bilinear-linear-transfer}).

\emph{Step 3: commuting idempotents.}
Linear conditions on $v$ make the $G_v$ commute. The further condition
$G_v^2=G_v$ is then linear as well, since squaring is additive on
commuting matrices in characteristic two. In a common eigenbasis,
choose at most $d_0$ diagonal entries whose evaluations form a basis
of the dual of the resulting space of endomorphisms. The corresponding
dual-basis idempotents sum to the identity, since their sum has a one
in each selected entry. Some
$G_e$ therefore has rank at least $\dim Y/d_0$. Its image
$S_{\rm t}$ serves as the tape, of dimension $K\ge r/d_0^2$.

\emph{Step 4: the scalar.}
Restrict $v$ to $R+\F_2e$, where $R\coloneqq\{v:F_v=0\}$. The two
uniform coset states on $R$ and $e+R$ encode a \emph{scalar}, our
control qubit. For $v\in ze+R$ the map $G_v=zG_e$ acts as
multiplication by $z$ on $S_{\rm t}$. Preparing a uniform state on $R$
or $R+\F_2e$ takes at most $d_0$ conditions, each of which strictly
reduces the current dimension. This is where bounding the source
dimension, independently of the tape length, controls the depth.

\emph{The resulting operations.}
For $z\in\F_2$, $x,q\in S_{\rm t}$ and $\ell\in S_{\rm t}^\vee$ we
obtain
\[
 \ket{z,x}\mapsto\ket{z,x+zq},\qquad
 \ket{z,x}\mapsto(-1)^{z\ell(x)}\ket{z,x}.
\]
Choosing $\ell(q)=1$ couples the controls. Writing $z_1q$ into a tape
and applying the character controlled by $z_2$ produces
$(-1)^{z_1z_2}$, and a second tape gives $(-1)^{z_1z_2z_3}$. This is
scalar $\mathrm{CZ}$ and $\mathrm{CCZ}$. For a Hadamard, couple the
input scalar to a fresh $\ket+$ by $\mathrm{CZ}$, read the input in
the Fourier basis and apply $X^\beta$ to the new scalar for outcome
$\beta$. Hence Toffoli is available as well
(\Cref{thm:bilinear-control}).

\paragraph{Physical implementation.}
Three CSS codes have logical label spaces $H_1,H_2,H_3$. A trilinear
form $\tau$ on physical words induces a form $\overline\tau$ on
logical labels. We take $V\subseteq H_3$, $C\coloneqq H_2$ and
$W\coloneqq H_1^\vee$, the binary dual of $H_1$. For $v\in V$,
$x\in H_2$ and $y\in H_1$, we use
$\mu(v,x)(y)\coloneqq\overline\tau(y,x,v)$.
Each monomial of $\tau$ specifies a physical Toffoli with controls
in blocks three and two and target in the dual of block one.
For fixed physical control words, these Toffolis add a word to
the target. Pairing that word with any representative of $y$
gives $\overline\tau(y,x,v)$. Thus changing either control word
within its logical coset changes the added word only by a target
stabilizer. This implements $B_\mu$ on the entire coset superposition. Each position
occurs in boundedly many monomials, so a bounded number of layers
suffices.

Additions, preparations and readouts supply the other operations of
the bilinear protocols, and we recover the surviving code blocks
after each elementary step. This gives constant-depth protected real
operations, including $H$, controlled NOT and Toffoli on scalars, and
control of real Paulis on the tapes
(\Cref{thm:real-processor,lem:real-pauli-control}).

\paragraph{A reusable phase reference.}
For binary words $q,b$ on the target and $a\in\mathbb Z/4\mathbb Z$,
the Paulis $i^aX^q Z^b$ and $X^q Z^b$ induce the same channel in isolation. Once the Pauli is controlled, the factor $i^a$
is a relative phase between the two values of the control. We need
the scalar gate $S$ to supply it. We prepare a second scalar $\rho$ in the state
$\ket\theta\coloneqq(\ket0-i\ket1)/\sqrt2$. Since
$XZ\ket\theta=i\ket\theta$, applying $XZ$ to $\rho$ controlled by
the first scalar implements $S$ and returns $\rho$ unchanged.

A single physical $Y$ measurement cannot be trusted to set the sign of
the reference, so we spread that information over a tape of length
$n$ encoding $K$ qubits. After the pivot reduction of
\Cref{subsec:ov-transfer}, measure every free position in a basis
$X$, $Y$ or $Z$ chosen independently and uniformly, and let $\varphi$
be the binary word marking the uses of $Y$. At a free position the
three possible bits of $\varphi+\pi(u)$ sum to one in $\F_2$, where
$\pi(u)$ is the record shift of a tape stabilizer $u$. The same pivot
estimate therefore gives a choice with
$|\varphi+\pi(u)|=\Omega(K^2/n)$ for every $u$. The measured Paulis
correspond to commuting logical Paulis $p_i$ on the tape with
$\overline{p_i}=(-1)^{\varphi_i}p_i$. Starting from logical zeros, we
measure $p_i\otimes Y_\rho^{\varphi_i}$ for every free position $i$
using the protected real operations, and then read out the tape. The
two possible $Y_\rho$ eigenvalues give two translates of the
stabilizer shifts differing by $\varphi$, so the separation lets us
recover the sign and apply a conditional $Z$ to $\rho$. The $K$
protected measurements cost linear depth once, and each later use of
the reference takes constant depth (\Cref{thm:phase-references}). One
reference suffices for the simulation.

\subsection{Compiling the Circuit}
\label{subsec:ov-compile}

\paragraph{Computing with Pauli eigenvalues.}
For $h=1$ or $h=3$, take commuting Hermitian Paulis
$P_1,\ldots,P_h$ on the data tapes. For $e\in\F_2^h$ let $\Pi_e$
project onto the joint eigenspace with eigenvalues $(-1)^{e_j}$.
Hadamards and controlled Paulis coherently write $e$ on $h$ scalar
qubits. We apply a diagonal gate $D_h$ with entries $d_e$ and undo
the first operation.

Taking $D_1\coloneqq S^\dagger$ gives the Pauli rotation
$(I+iP_1)/\sqrt2$ up to phase. Taking $d_e\coloneqq(-1)^{e_1e_2e_3}$
gives the cubic phase $I-2\Pi_{(1,1,1)}$. Conjugating the cubic
phase for three single-qubit $Z$ operators by a Hadamard on the
third qubit gives Toffoli. Both types of phase take constant depth
even when their defining Paulis have support across the tapes.

\paragraph{Amortizing transfers.}
Loading a block requires a logical Clifford on the tapes and hence
can take linear depth. Paying for a transfer at every Toffoli would
lose the claimed depth bound. Instead, move all Clifford gates to
one end of a unitary computation, conjugating the Paulis of the
cubic phases as we go. On the padded register the remaining Clifford
requires $O(Bk)$ Pauli rotations (\Cref{lem:pauli-rotations}).

Split the resulting sequence of rotations and cubic phases into
consecutive \emph{groups} of at most $k/3$ operations. The Pauli
labels in one group span a space of dimension at most $k$, although
their union of supports can be the entire computer. We compress the
span into the first block. For each $j=2,\ldots,B$, a Clifford on
blocks $1,j$ compresses the projected span one basis label at a time.
If the next label has a nonzero component outside the positions
already used, we move that component to a fresh position of block $1$.
Thus $k$ positions suffice even for noncommuting labels. The resulting
Clifford clears block $j$ without disturbing any block previously cleared
(\Cref{lem:block-pauli-compression}).
We perform the group there and reverse the sequence. Each two-block
Clifford costs $O_\varepsilon(m)$ depth including transfers, and so
does the group itself. There are $O(B+t/k)$ groups, and each requires
fewer than $2B$ such steps. For $t$ Toffoli gates the depth is
therefore
$O_\varepsilon\bigl((B+t/k)Bm\bigr)=O_\varepsilon(L+t)$.

\paragraph{Resets, measurements and the interaction graph.}
Each nonempty reset or measurement stage costs $O_\varepsilon(L)$ by
processing its positions one block at a time, which gives depth
$O_\varepsilon(L(1+b)+t)$ for a history with $b$ such stages. All
losses in depth and fault tolerance are polynomial in
$1/\varepsilon$. Each memory block can be matched to any of the three
tapes, and the union of these matchings adds only $O(B)$ neighbors
per position. The interaction graph can therefore be fixed before we
know which blocks the circuit will use.

\subsection{The Codes}
\label{subsec:ov-codes}

The simulation uses two code families
(\Cref{thm:memory-code-family,thm:processor-code-family}). Both come
from cochain complexes. In the associated CSS code, the degree-two
space supplies the physical coordinates, degrees one and three supply
the checks, and degree-two cohomology labels a logical basis.

\paragraph{Memory.}
We use the six-direction complexes of \Cref{lem:memory-tower-description}
with the expansion bounds of Gay and Granha Jeronimo~\cite{GJ26}. Let
$u_i$ be the ratio of local dimension to local length in direction
$i$. After the redundant local coordinates are discarded and the
dimensions are normalized, the dimension in degree $j$ is the
coefficient of $z^j$ in $\prod_{i=1}^6\bigl(u_i+(1-u_i)z\bigr)$.
Choosing $u_1,u_2$ close to zero and the other four ratios close to
one puts almost all the dimension in degree two, so degrees one and
three contribute few checks compared with the number of data qubits.
The difficulty is that replacing a complex by one with the same
cohomology can change the weights of words arbitrarily. We therefore
discard coordinates by a quotient $\pi:C\to C'$ that has a cochain
section $\iota$ with $\pi\iota=I_{C'}$, both of bounded row and column
weights, so that distance and syndrome filling transfer with bounded
loss (\Cref{lem:metric-transfer}). The section is built from a
contraction of the discarded part, and its weights are bounded
independently of the size of the cover
(\Cref{prop:memory-directional-quotients}). This yields
$m+s\le(1+\eta)k$ while the relative distance, the reciprocal of the
syndrome filling constant and the reciprocals of the check weight and
incidence bounds remain at least polynomial in $\eta$.

\paragraph{Processor.}
We use a cup product on a principal cover $\widehat X_R\to Y$, where
$Y$ is a fixed finite quotient of a product of six trees and the deck
group is $G_R\coloneqq\operatorname{SL}_2(\F_R)$ for $R$ a power of
four. Evaluating the product of three degree-two cocycles on a top
cycle gives a trilinear form on cohomology, and bounded local
incidence gives the sparsity needed for the Toffoli circuit
(\Cref{thm:product-codes}). The source is the image of the group norm
$N_G\coloneqq\sum_{g\in G_R}\rho(g)$ on the degree-two cohomology of
the third code. A norm is constant on fibers, so the source has
bounded dimension. Two things remain.

First, contraction against the source must have large rank. We extend
the one-column construction of Li, Li, Han and Liu~\cite{LLHL26} to
\emph{frames}, ordered pairs of columns of determinant one, on which
$G_R$ acts simply transitively. The indicators $\delta_x$ of the
frames (\Cref{lem:source-frame-indicators}) have norm equal to the
constant function one, so with a norm in the third input their pairing
is $\sum_z\delta_x(z)\delta_y(z)=\mathbf1_{x=y}$, an identity matrix
of order $|G_R|$ (\Cref{lem:source-norm-rank}). The sums over
determinant-one frames that this requires are controlled, uniformly
in $R$, by a trace identity special to characteristic two
(\Cref{lem:source-determinant-trace}). Expansion is proved on the
principal cover itself (\Cref{lem:product-principal-expansion}).

Second, the source must be prepared in bounded depth although the
norm is a sum over a growing group. In terms of the actions $T,U,W$
of a generator of the diagonal torus, a fixed nonidentity upper
unipotent and the coordinate swap, the Bruhat decomposition gives
$N_G=S+SWS$ with $S\coloneqq P+PUP$ and
$P\coloneqq\sum_{i=0}^{R-2}T^i$
(\Cref{lem:source-norm-factorization}). Since $P$ is a projection
characterized by two linear conditions, a uniform state on the norm
image takes boundedly many calls
(\Cref{prop:source-space-preparation}).

\subsection{How the Proof Fits Together}
\label{subsec:roadmap}

\begin{figure}[!htb]
\centering
\begin{tikzpicture}[
    overview,font=\footnotesize,
    result/.style={align=flush center,minimum height=0.84cm,
                   inner sep=2.5pt,text width=7.2cm},
    shared/.style={result,minimum height=0.5cm,text width=15.9cm,
                   draw=black!60,fill=black!2},
    final/.style={line width=1.15pt},
    route/.style={->,draw=black!68,line width=.73pt}]
  \node[shared] (base) at (0,0)
    {\textbf{Cubical complexes, local codes and principal covers}\quad
     distance and syndrome filling (\S\S\ref{sec:complexes}--\ref{sec:product-code-construction})};
  \node[result,memory] (mc) at (-4.35,-0.95)
    {\textbf{Memory codes}\quad \Cref{thm:memory-code-family}\\
     $m+s\le(1+\eta)k$ by eliminating coordinates};
  \node[result,processor] (pc) at (4.35,-0.95)
    {\textbf{Processor codes}\quad \Cref{thm:processor-code-family}\\
     frame pairing: $\dim V=O(1)$, $r=\Omega(n)$};
  \node[result,memory] (mr) at (-4.35,-2.05)
    {\textbf{Recovery}\quad \Cref{thm:unitary-recovery}\\
     residual weight at most $\kappa p$ on all blocks};
  \node[result,processor] (real) at (4.35,-2.05)
    {\textbf{Real operations}\quad \S\S\ref{sec:bilinear-control}--\ref{sec:real-operations}\\
     scalar control and tape, $K\ge r/(\dim V)^2$};
  \node[result,memory] (bell) at (-4.35,-3.15)
    {\textbf{Transfer}\quad \Cref{thm:robust-bell}\\
     matched coordinates, separated Bell records};
  \node[result,processor] (phase) at (4.35,-3.15)
    {\textbf{Pauli control}\quad \Cref{thm:phase-references}\\
     phase reference, controlled Hermitian Paulis};
  \node[result,memory] (mp) at (-4.35,-4.25)
    {\textbf{Memory access}\quad \Cref{lem:memory-processor}\\
     load blocks onto tapes, operate, return};
  \node[result,processor,final] (univ) at (4.35,-4.25)
    {\textbf{Universal processor}\quad \Cref{thm:constant-overhead}\\
     rotations and cubic phases on the tapes (\S\ref{sec:universal-processor})};
  \node[shared,final] (sim) at (0,-5.2)
    {\textbf{Simulation at prescribed redundancy}\quad
     \Cref{thm:intro-redundancy,thm:prescribed-redundancy}\quad
     compressed Pauli labels (\S\ref{sec:prescribed-redundancy})};
  \draw[route] (base.south -| mc.north) -- (mc.north);
  \draw[route] (base.south -| pc.north) -- (pc.north);
  \draw[route] (mc) -- (mr);
  \draw[route] (pc) -- (real);
  \draw[route] (mr) -- (bell);
  \draw[route] (real) -- (phase);
  \draw[route] (bell) -- (mp);
  \draw[route] (phase) -- (univ);
  \draw[route] (univ.west) -- (mp.east);
  \draw[route,dashed] (mr.east) -- (real.west);
  \draw[route,dashed] (bell.east) -- (phase.west);
  \draw[route] (mp.south) -- (sim.north -| mp.south);
\end{tikzpicture}
\caption{Dependencies among the main statements. Dashed arrows mark
arguments used on both sides.}
\label{fig:roadmap}
\end{figure}
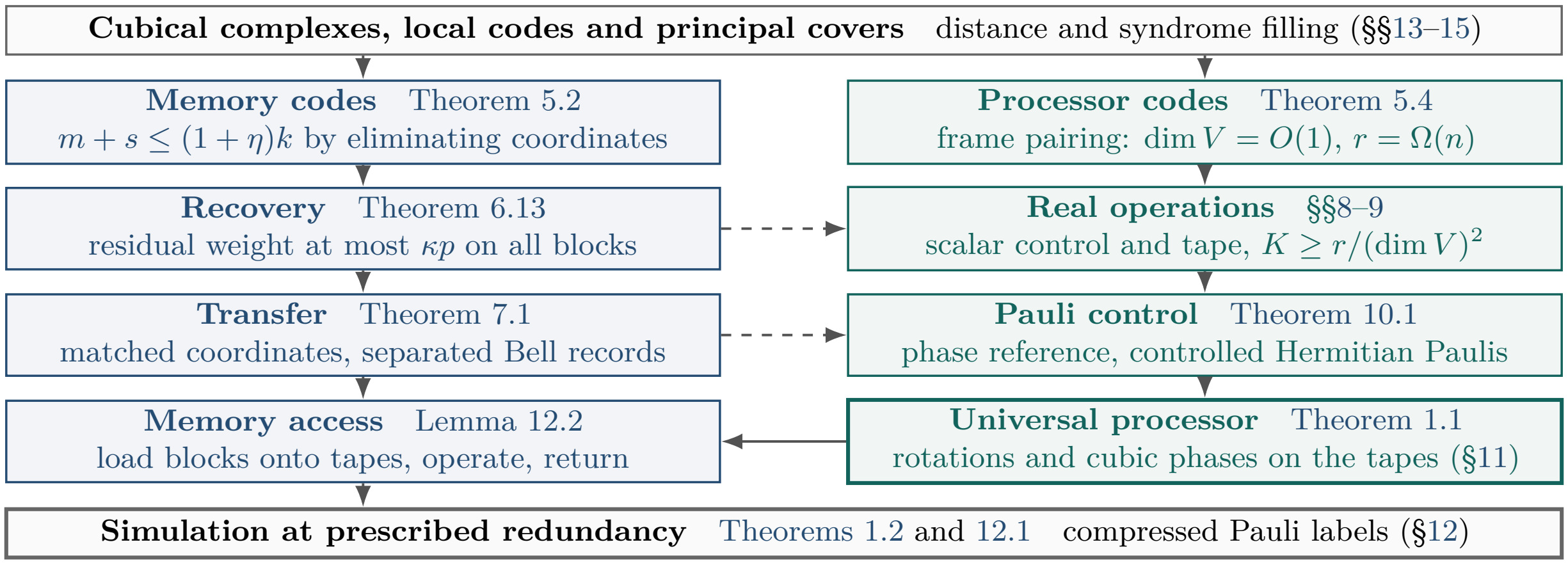

\Cref{fig:roadmap} shows how the statements depend on one another.
The simulation uses the code constructions only through the two
theorems of \Cref{subsec:code-families}. The right column, together
with the two shared arguments, already gives the universal processor
of \Cref{thm:constant-overhead}, without the memory codes and without
the transfer. The shared arguments are the recovery bound, which the
processor uses after each elementary step, and the pivot estimate of
\Cref{lem:pivot-estimate}, which separates both the Bell records and
the two possible signs of the phase reference.

\section{Preliminaries and Circuit Model}
\label{sec:model}

This section fixes the objects that appear in the statements of
\Cref{thm:constant-overhead,thm:prescribed-redundancy}. A circuit is a
tree of layers, each of which resets some positions, applies gates on
disjoint supports and measures some positions. An adversary with a
quantum memory acts at input and in every layer, after the gates and
before the measurements. The support bound applies to each term in a
Kraus operator's expansion. Exact simulation compares
a faulty physical circuit, placed between a fixed encoding and a fixed
decoding channel, with the target circuit. Nothing in this section
depends on the codes. A reader familiar with adaptive circuits and
instruments needs only
\Cref{def:error-space,def:adversary,def:exact-simulation} and the cost
$W(C)$ defined in \Cref{subsec:circuits}.

\subsection{Registers and Channels}
\label{def:registers-channels}

All Hilbert spaces are finite-dimensional over $\C$. A \emph{register}
$\Gamma$ is a finite totally ordered set of qubit positions, with space
$\mcH_\Gamma\coloneqq\bigotimes_{q\in\Gamma}\C^2$ and
\emph{computational basis} $\{\ket x_\Gamma\}_{x\in\F_2^\Gamma}$.
For integers $n\ge0$ write $[n]\coloneqq\{1,\ldots,n\}$ and
$\mcH_n\coloneqq\mcH_{[n]}$. We take complex conjugates in these bases.

Subregisters inherit the order, disjoint unions concatenate orders
and copies preserve order unless otherwise specified. Match tensor
factors by label and extend maps by the identity on unmentioned
registers. Write $I_Q$ and $\id_Q$ for the identities
on $\mcH_Q$ and $\End(\mcH_Q)$, respectively, and $\Tr_Q$ for the
partial trace over $Q$. Subscripts may also denote a Hilbert space,
a length or a single position.

For a subspace $\mcU\subseteq\mcH$ with orthogonal projector $\Pi_\mcU$,
identify $\End(\mcU)$ with $\Pi_\mcU\End(\mcH)\Pi_\mcU$.
Products of operator spaces denote spans of products.
For $V:\mcH\to\mcK$ and $X\in\End(\mcH)$ write
$\Ad_V(X)\coloneqq VXV^\dagger$. A completely positive map
$\Psi:\End(\mcH)\to\End(\mcK)$ with finite Kraus representation
$\Psi=\sum_j\Ad_{K_j}$ has \emph{effect} $E_\Psi\coloneqq\sum_jK_j^\dagger K_j$.
It is a \emph{channel} if $E_\Psi=I_\mcH$.

An \emph{instrument} is a finite family $\{\Psi_z\}_{z\in Z}$ of
completely positive maps summing to a channel. We call $\Psi_z$
the \emph{branch} at $z$ and, when $\Psi_z=\Ad_{V_z}$, call $V_z$
its \emph{branch operator}. Grouping by $f:Z\to Y$ with $Y$ finite gives branches
$\sum_{z:f(z)=y}\Psi_z$ for $y\in Y$. We identify a one-outcome
instrument with its channel.

For disjoint registers $Q,A$, \emph{preparation} of a unit vector
$\phi\in\mcH_A$ has branch operator $I_Q\otimes\ket\phi$ from
$\mcH_Q$ to $\mcH_{Q\sqcup A}$. A \emph{destructive readout} of $A$
in an orthonormal basis $\{\phi_z\}_{z\in Z}$ has branch operators
$I_Q\otimes\bra{\phi_z}$ in the reverse direction.
For $Q\subseteq\Gamma$ and $\psi\in\mcH_Q$ put
$\iota_{Q,\Gamma}\psi\coloneqq\psi_Q\otimes\ket{0_{\Gamma\setminus Q}}$.
Write $\iota_{k,n}\coloneqq\iota_{[k],[n]}$ for integers $0\le k\le n$.

\subsection{Circuits}
\label{subsec:circuits}

We use the gates $\mcG\coloneqq\{H,S,\mathrm{CX},\mathrm{CCX}\}$
defined for $a,b,c\in\F_2$ by
\[
 H\ket a\coloneqq2^{-1/2}\sum_{d\in\F_2}(-1)^{ad}\ket d,\quad
 S\ket a\coloneqq i^a\ket a,\quad
 \mathrm{CX}\ket{a,b}\coloneqq\ket{a,a+b},\quad
 \mathrm{CCX}\ket{a,b,c}\coloneqq\ket{a,b,c+ab}.
\]
A \emph{gate occurrence} $(G,\mathbf q)$ on $\Gamma$ specifies
$G\in\mcG$ of arity $r$ and an ordered tuple $\mathbf q=(q_1,\ldots,q_r)$
of distinct positions in $\Gamma$. Its \emph{support} is $\{q_1,\ldots,q_r\}$.
Write $G[\mathbf q]$ or $G_{q_1,\ldots,q_r}$ for the resulting
unitary on $\mcH_\Gamma$. For $\mathrm{CX}$ and $\mathrm{CCX}$
the last position is the target.

A \emph{layer} $\Lambda\coloneqq(R,\mathscr G,M)$ on $\Gamma$ resets
$R\subseteq\Gamma$, applies a set $\mathscr G$ of gate occurrences
with pairwise disjoint supports, then measures $M\subseteq\Gamma$
in the computational basis, retaining the measured positions.
The sets $R,M$ may overlap each other and the gate supports.
For $y\in\F_2^R$, $z\in\F_2^M$ and $X\in\End(\mcH_\Gamma)$, put
\[
 \begin{aligned}
 K_{R,y}&\coloneqq\ketbra{0_R}{y}\otimes I_{\Gamma\setminus R},
 &\mcR_R(X)&\coloneqq\ketbra{0_R}{0_R}\otimes\Tr_R(X)
                =\sum_{a\in\F_2^R}\Ad_{K_{R,a}}(X),\\
 U_\Lambda&\coloneqq\prod_{(G,\mathbf q)\in\mathscr G}G[\mathbf q],
 &P_{M,z}&\coloneqq\ketbra z z\otimes I_{\Gamma\setminus M}.
 \end{aligned}
\]
The \emph{layer instrument} has branches
$\mcL_{\Lambda,z}\coloneqq\Ad_{P_{M,z}}\circ\Ad_{U_\Lambda}\circ\mcR_R$.

\begin{definition}
\label[definition]{def:circuit}
A \emph{circuit} is a pair $C\coloneqq(\Gamma,T)$ of a register
and a finite rooted tree. Each internal vertex $v$ carries a layer
$\Lambda_v\coloneqq(R_v,\mathscr G_v,M_v)$ on $\Gamma$.
Its outgoing edges are labeled bijectively by $\F_2^{M_v}$.
\end{definition}

Write $V_{\mathrm{int}}(C)$ for the internal vertices. For
$v\in V_{\mathrm{int}}(C)$ and $z\in\F_2^{M_v}$ put
$U_v\coloneqq U_{\Lambda_v}$ and $\mcL_{v,z}\coloneqq\mcL_{\Lambda_v,z}$.
Only the measurement outcome $z$ selects an edge. The reset Kraus
index is summed within the branch.
A \emph{terminal history} $\xi\coloneqq((v_1,z_1),\ldots,(v_\ell,z_\ell))$
records the starting vertex and label of each edge on a root-to-leaf
path. Write $|\xi|\coloneqq\ell$ and $Z(C)$ for the set of all such
histories, including those with zero branch map. A \emph{history}
or \emph{prefix} is an initial segment of a terminal history.
For $\xi\in Z(C)$ the \emph{branch map} and \emph{circuit channel} are
\[
 \Phi_{C,\xi}\coloneqq\mcL_{v_\ell,z_\ell}\circ\cdots\circ\mcL_{v_1,z_1},
 \qquad
 \Phi_C\coloneqq\sum_{\xi\in Z(C)}\Phi_{C,\xi}.
\]
The branches form an instrument by induction from the leaves,
since each layer instrument sums to a channel.

The \emph{width} and \emph{depth} are
$N(C)\coloneqq|\Gamma|$ and $D(C)\coloneqq\max_{\xi\in Z(C)}|\xi|$.
For $\xi\in Z(C)$ as above define
the \emph{Toffoli count} $t_C(\xi)$, the \emph{stage count}
$b_C(\xi)$, and the \emph{cost} $W(C)$ by
\[
 \begin{gathered}
 t_C(\xi) \coloneqq\sum_{j=1}^\ell
|\{(G,\mathbf q)\in\mathscr G_{v_j}:G=\mathrm{CCX}\}|,\qquad
 b_C(\xi) \coloneqq\sum_{j=1}^\ell \bigl(\mathbf1_{R_{v_j}\ne\varnothing}
+\mathbf1_{M_{v_j}\ne\varnothing}\bigr),\\
 W(C)\coloneqq\max_{\xi\in Z(C)} \{N(C)(1+b_C(\xi))+t_C(\xi)\}.
 \end{gathered}
\]
A circuit $C$ \emph{uses interactions in} a simple graph $G$ on $\Gamma$
if every gate support is a clique in $G$. We call $G$ an \emph{interaction graph}.
If $R_v=M_v=\varnothing$ at every internal vertex, $C$ is \emph{unitary}
and for its unique terminal history $\xi$ we have
$U_C\coloneqq U_{v_\ell}\cdots U_{v_1}$, $\Phi_C=\Ad_{U_C}$, and
$W(C)=N(C)+t_C(\xi)$.

\subsection{Faults}
\label{subsec:faults}

For a register $\Gamma$, an operator on $\mcH_\Gamma$ is
\emph{supported on} $S\subseteq\Gamma$ if
it belongs to $\End(\mcH_S)\otimes\C I_{\Gamma\setminus S}$.
We allow each Kraus operator to be a coherent sum of terms, each
acting on at most $p$ positions and a common environment. The
positions may differ between terms.

\begin{definition}
\label[definition]{def:error-space}
For a register $\Gamma$ and integers $p,n\ge0$, define the
\emph{error space} by
\[
 \mcE_p(\Gamma)\coloneqq
 \operatorname{span}_{\C}
 \bigcup_{\substack{S\subseteq\Gamma\\|S|\le p}}
       \bigl(\End(\mcH_S)\otimes\C I_{\Gamma\setminus S}\bigr).
\]
Let $E$ be a Hilbert space.
A \emph{$p$-bounded fault channel with environment $E$} is a channel on
$\End(\mcH_\Gamma\otimes E)$ admitting Kraus operators in
$\mcE_p(\Gamma)\otimes\End(E)$. Here $E$ is an auxiliary tensor
factor retained across the layer maps. The bound is on each Kraus
operator in one representation. The supporting sets in the linear
span may vary between its summands.
\end{definition}

An adversary chooses one such fault at input and one in every layer of
every history. All of them act on a common environment, which serves as
the adversary's quantum memory.

\begin{definition}
\label[definition]{def:adversary}
Fix a circuit $C$ on $\Gamma$, an integer $p\ge0$, and a Hilbert
space $E$.
A \emph{budget-$p$ adversary on $C$ with
environment $E$} is a tuple
\[
 \mcA\coloneqq(\mcA_{\mathrm{in}},\{\mcA_v\}_{v\in V_{\mathrm{int}}(C)})
\]
of $p$-bounded fault channels on $\Gamma$ with environment $E$.
\end{definition}

Call $\mcA_{\rm in}$ the \emph{initial component} and
$\mcA_v$ the \emph{layer component} at $v$.

\begin{definition}
\label[definition]{def:open-execution}
Fix $C,p,E,\mcA$ as in \Cref{def:adversary}.
For $v\in V_{\mathrm{int}}(C)$ and $z\in\F_2^{M_v}$, define
\[
 \mcL^{\mcA}_{v,z}
   \coloneqq(\Ad_{P_{M_v,z}}\otimes\id_E)\circ\mcA_v\circ
      [ (\Ad_{U_v}\circ\mcR_{R_v})\otimes\id_E ].
\]
For $\xi=((v_1,z_1),\ldots,(v_\ell,z_\ell))\in Z(C)$, its \emph{open
branch map} and the \emph{open channel} are
\[
 \mcT^{\mcA}_{C,\xi}
   \coloneqq\mcL^{\mcA}_{v_\ell,z_\ell}\circ\cdots\circ
      \mcL^{\mcA}_{v_1,z_1},
 \qquad
 \mcT_C^{\mcA}\coloneqq\sum_{\xi\in Z(C)}\mcT^{\mcA}_{C,\xi},
\]
as maps on $\End(\mcH_\Gamma\otimes E)$.
The \emph{faulty circuit} has \emph{joint branch maps}
$\widehat\Phi^{\mcA}_{C,\xi}
  \coloneqq\mcT^{\mcA}_{C,\xi}\circ\mcA_{\mathrm{in}}$ and channel
\[
 \Phi_C^{\mcA}
   \coloneqq\Tr_E\circ\mcT_C^{\mcA}\circ\mcA_{\mathrm{in}}
   :\End(\mcH_\Gamma\otimes E)\to\End(\mcH_\Gamma).
\]
\end{definition}
The open branches form an instrument by the same induction,
since each $\mcA_v$ is a channel. The initial component acts once at input.

\subsection{Exact Simulation}
\label{subsec:exact-simulation}

Fix an integer $L\ge0$, a \emph{target circuit} $C$ on $[L]$, and
a \emph{physical circuit} $C'$ on $\Gamma'$ with a partition
$\Gamma'=Q\sqcup A$. A \emph{target history} is a history of $C$,
and a \emph{physical history} is a history of $C'$.
A \emph{code} on $Q$ is a nonzero subspace $\mcQ\subseteq\mcH_Q$.
Fix an \emph{encoding}, an isometry $J:\mcH_L\to\mcH_Q$ onto
$\mcQ$, and specify a \emph{decoder}, a channel
$\mathsf{Dec}_J:\End(\mcH_Q)\to\End(\mcH_L)$ with
$\mathsf{Dec}_J\circ\Ad_J=\id_L$. The decoder is part of the
data denoted by $(\mcQ,J)$. In \Cref{subsec:recovery-decoding}
we specify the choice used for all simulations in this paper.
We call $[L]$ the \emph{logical register}, $\Gamma'$ the
\emph{physical register}, $Q$ the \emph{code register} and
$A$ the \emph{auxiliary register}. The \emph{encoding} and \emph{decoding channels} are
\[
 \mathsf{Enc}_{J,A}\coloneqq\Ad_{\iota_{Q,\Gamma'}J}
  :\End(\mcH_L)\to\End(\mcH_{\Gamma'}),\qquad
 \mathsf{Dec}_{J,A}\coloneqq\mathsf{Dec}_J\circ\Tr_A
  :\End(\mcH_{\Gamma'})\to\End(\mcH_L).
\]

Exact simulation asks that encoding, running the faulty physical
circuit and decoding reproduce the channel of the target circuit, with
the adversary's environment traced out.

\begin{definition}
\label[definition]{def:exact-simulation}
For an integer $p\ge0$, $C'$ \emph{exactly simulates $C$ on
$(\mcQ,J)$ against budget $p$} if, for every Hilbert space $E$
and every budget-$p$ adversary $\mcA$ on $C'$ with environment $E$,
\begin{equation}
 \mathsf{Dec}_{J,A}\circ\Phi_{C'}^{\mcA}\circ
       (\mathsf{Enc}_{J,A}\otimes\id_E)
   =\Phi_C\circ\Tr_E
   :\End(\mcH_L\otimes E)\to\End(\mcH_L).
 \label{eq:exact-simulation}
\end{equation}
For a function $f:Z(C')\to Z(C)$, it does so \emph{with outcome
function $f$} if, for all such $E$ and $\mcA$ and every target history
$\xi\in Z(C)$, as maps from $\End(\mcH_L\otimes E)$ to $\End(\mcH_L)$,
\begin{equation}
 \mathsf{Dec}_{J,A}\circ\Tr_E\circ
 \left(\sum_{\eta:f(\eta)=\xi}\widehat\Phi^{\mcA}_{C',\eta}\right)
 \circ(\mathsf{Enc}_{J,A}\otimes\id_E)
   =\Phi_{C,\xi}\circ\Tr_E .
 \label{eq:history-simulation}
\end{equation}
\end{definition}

The code, its encoding, and the partition $Q\sqcup A$ are fixed
before $E$ and $\mcA$. Neither of these two channels is a layer of $C'$.
The equality remains valid after tensoring both sides with the
identity on any external reference.

\paragraph{Preserving the logical history.}
Equation~\eqref{eq:exact-simulation} concerns the sum of all outcomes,
and it follows from \Cref{eq:history-simulation} by summing over
$\xi$. For adaptive targets we prove the stronger statement, with a
fixed outcome function $f$. Taking traces in
\Cref{eq:history-simulation} recovers the probability of each target
history.
The equality of maps then preserves the joint output with a reference,
including when the input is entangled with the adversary. The map $f$
does not use any private information of the adversary.

\subsection{Finite Descriptions}
\label{subsec:finite-data}

Computability uses standard binary encodings of finite data.
Describe a circuit by its ordered register, tree, layers and edge
labels. Fixed finite data allowed to depend on a real parameter
are built into the algorithm. The parameter itself is not an input.

To lighten the statements we adopt one convention. In
\Cref{lem:css-pivots,prop:bell-batch-construction,lem:bilinear-scalar,prop:source-space-preparation,lem:protected-protocols,lem:phase-character-separation,lem:memory-processor,prop:block-unitary-word},
every object whose existence is asserted is computable from the
finite data fixed in the statement and in the standing assumptions
of its subsection. All other statements name the data from which an
object is computable wherever this is used.

\section{Stabilizer Codes}
\label{sec:stabilizer-codes}

This section describes the stabilizer code framework~\cite[Sections~2.3
and~3.2--3.4]{Got97} and states the CSS code interfaces needed for the
fault-tolerant construction.

\subsection{Pauli Operators and Stabilizer Codes}
\label{subsec:pauli-stabilizer}

For $a\in\F_2$ use the Paulis $X\ket a\coloneqq\ket{a+1}$,
$Z\ket a\coloneqq(-1)^a\ket a$ and $Y\coloneqq iXZ$.
Subscripts indicate positions. For a register $\Gamma$ and $x,z\in\F_2^\Gamma$ put
$X^x\coloneqq\bigotimes_{j\in\Gamma}X^{x_j}$ and
$Z^z\coloneqq\bigotimes_{j\in\Gamma}Z^{z_j}$.
Write $|x|$ for Hamming weight and $\delta_j$ for the coordinate
vector at $j\in\Gamma$. The \emph{Pauli group} and the
\emph{unsigned Paulis} on $\Gamma$ are
\[
 \msP_{\pm i}(\Gamma)
   \coloneqq\{i^a X^xZ^z:a\in\mathbb Z/4\mathbb Z,\ x,z\in\F_2^\Gamma\},
 \qquad
 \msP(\Gamma)\coloneqq\{I_1,X,Y,Z\}^{\otimes\Gamma}.
\]
Put $V_\Gamma\coloneqq\F_2^\Gamma\oplus\F_2^\Gamma$.
A \emph{Pauli} $P=i^aX^xZ^z$ has \emph{label} $v\coloneqq(x,z)\in V_\Gamma$,
support $\supp(P)\coloneqq\supp(x)\cup\supp(z)$ and weight
$\operatorname{wt}(P)\coloneqq\operatorname{wt}(v)\coloneqq|\supp(P)|$.
Write $\supp(v)\coloneqq\supp(P)$ and let $P_v$ denote the unique
unsigned representative of $v$. The Hermitian representatives
are $\pm P_v$. For $v'=(x',z')\in V_\Gamma$ write
$[v,v']\coloneqq\langle x,z'\rangle+\langle x',z\rangle$ and
$q(v)\coloneqq\langle x,z\rangle$,
using the binary dot product. Write $\perp_{\rm s}$ for orthogonality
under this symplectic form. For a Pauli $P'$ of label $v'$ we have
$PP'=(-1)^{[v,v']}P'P$ by $ZX=-XZ$. If $P$ is Hermitian then
$\overline P=(-1)^{q(v)}P$ by the parity of its $Y$ factors.

\begin{fact}
\label[fact]{lem:pauli-error-span}
For every register $\Gamma$, the unsigned Paulis form an orthogonal
basis of $\End(\mcH_\Gamma)$. For each integer $r\ge0$, those of
weight at most $r$ form a basis of $\mcE_r(\Gamma)$.
\end{fact}

\begin{definition}
\label[definition]{def:stabilizer-code}
A \emph{stabilizer group} on a register $\Gamma$ is an abelian
subgroup $\mcS\le\msP_{\pm i}(\Gamma)$ with $-I_\Gamma\notin\mcS$.
Its \emph{stabilizer code} is the common fixed space
$\mcQ\coloneqq\{\psi\in\mcH_\Gamma:P\psi=\psi\text{ for all }P\in\mcS\}$.
\end{definition}

For a stabilizer group $\mcS$ on $\Gamma$, put $n\coloneqq|\Gamma|$
and call its image $S\le V_\Gamma$ under the label map the
\emph{stabilizer label space}.
The elements of $\mcS$ are Hermitian, the label map is injective
on $\mcS$ and $S\subseteq S^{\perp_{\rm s}}$. For its code $\mcQ$,
\begin{equation}
 \Pi_{\mcQ}=\frac1{|\mcS|}\sum_{P\in\mcS}P,
 \qquad
 \dim_{\C}\mcQ=\Tr\Pi_{\mcQ}=2^{n-\dim_{\F_2}S}.
 \label{eq:stabilizer-projector}
\end{equation}
Write $k(\mcQ)\coloneqq n-\dim_{\F_2}S$.
A Pauli $P$ commutes with $\mcS$ precisely when its label lies in
$S^{\perp_{\rm s}}$. It acts by a scalar on $\mcQ$ precisely when
its label lies in $S$. Thus $\mcS$ consists of all Paulis
fixing $\mcQ$ pointwise, and the stabilizer of any \emph{stabilizer
subcode} $\mcQ'\subseteq\mcQ$ contains $\mcS$. Define the \emph{distance}
$d(\mcQ)\coloneqq\inf\{\operatorname{wt}(v):v\in S^{\perp_{\rm s}}\setminus S\}$.

\begin{definition}
\label[definition]{def:clifford-encoding}
Fix a stabilizer code $\mcQ$ on a register $\Gamma$ of size $n$.
For a register $\Gamma'$ of size $n$, a unitary $U:\mcH_\Gamma\to\mcH_{\Gamma'}$
is \emph{Clifford} if $U\msP_{\pm i}(\Gamma)U^\dagger=\msP_{\pm i}(\Gamma')$.
Its \emph{signed Pauli action} lists $UX_jU^\dagger,UZ_jU^\dagger$
for $j\in\Gamma$, including signs. This determines $U$ up to phase.

Identify a register $L$ of size $k(\mcQ)$ with the first $|L|$
positions of $\Gamma$ in order. An encoding $J:\mcH_L\to\mcH_\Gamma$
onto $\mcQ$ is a \emph{Clifford encoding} if $J=U\iota_{L,\Gamma}$
for a Clifford $U$ on $\mcH_\Gamma$, called a \emph{Clifford extension} of $J$.
For a Pauli $P$ on $L$, a \emph{physical
representative} under $J$ is a Pauli $\widetilde P$ on $\Gamma$
with $\widetilde P J=JP$.
\end{definition}
One representative is $U(P\otimes I_{n-|L|})U^\dagger$.
The conjugates by $U$ of the appended positions' $Z$ operators
generate the stabilizer. Paulis, position permutations and the gates
$H,S,\mathrm{CX}$ are Clifford. Tensor products of Clifford encodings
are Clifford encodings.

\subsection{CSS Codes and Their Encodings}
\label{subsec:css-codes}

For a finite set $T$, let $\C[T]$ have orthonormal basis
$\{\ket t:t\in T\}$. Put $\ket+\coloneqq H\ket0$ and, for a register $\Gamma$ and
$D\le\F_2^\Gamma$, $\ket D\coloneqq|D|^{-1/2}\sum_{d\in D}\ket d$.
Here $D^\perp$ uses the binary dot product.

\begin{definition}
\label[definition]{def:css-code}
For a register $\Gamma$ and binary subspaces
$B\subseteq A\subseteq\F_2^\Gamma$, the
\emph{CSS code} $\mcQ(A,B)$ is the image of the isometry given,
for each $a\in A$, by
\[
 J_{A,B}:\C[A/B]\to\mcH_\Gamma,\qquad
 J_{A,B}\ket{a+B}\coloneqq|B|^{-1/2}\sum_{b\in B}\ket{a+b}.
\]
Calderbank and Shor~\cite[Eq.~(10)]{CS96} credit this formula
($C_1=A$, $C_2=B$) to Steane~\cite{Steane96}.
For a register $L$ with $|L|=\dim A-\dim B$ and an isomorphism
$\lambda:\F_2^L\to A/B$, its \emph{CSS encoding} is defined by
$J_\lambda:\mcH_L\to\mcH_\Gamma$ with
$J_\lambda\ket u\coloneqq J_{A,B}\ket{\lambda(u)}$ for every
$u\in\F_2^L$. We call $A/B$ its \emph{logical quotient} and
$J_{A,B}$ its \emph{coset encoding}. Choosing an ordered basis of
$A/B$ specifies $\lambda$ via the ordered coordinate basis of $L$.
\end{definition}

The stabilizer of $\mcQ(A,B)$ is $\{X^bZ^z:b\in B,\ z\in A^\perp\}$.
Its label space $S=B\oplus A^\perp$ satisfies
$S^{\perp_{\rm s}}=A\oplus B^\perp$. Hence
\[
 k(\mcQ(A,B))=\dim A-\dim B,\qquad
 d(\mcQ(A,B))=
 \min\left\{
     \inf_{a\in A\setminus B}|a|,
     \inf_{z\in B^\perp\setminus A^\perp}|z|
     \right\}.
\]

For $J_\lambda$ put $n\coloneqq|\Gamma|$, $k\coloneqq|L|$ and
$\ell\coloneqq\dim B$. Identify $\Gamma,L$ with $[n],[k]$ in order.
Form an invertible binary matrix $M$ by completing the list of
lifts of $\lambda(\delta_1),\ldots,\lambda(\delta_k)$ followed by
a basis of $B$ to a basis of $\F_2^{[n]}$, written as columns.
Define $U_M$ by $U_M\ket x\coloneqq\ket{Mx}$ for $x\in\F_2^{[n]}$.
It is Clifford, acting on Pauli labels by $(x,z)\mapsto(Mx,(M^{-1})^\top z)$.
Applying $H$ on positions $k+1,\ldots,k+\ell$ before $U_M$ sums
uniformly over $B$, giving a real Clifford extension of $J_\lambda$
computable by binary elimination.

The pairing
$(A/B)\times(B^\perp/A^\perp)\to\F_2$ given by $(a+B,z+A^\perp)\mapsto\langle
a,z\rangle$
is well defined by orthogonality and nondegenerate by double
orthogonal complementation. The \emph{physical dual} of $\mcQ(A,B)$
is $\mcQ(B^\perp,A^\perp)$. Its \emph{dual encoding} uses the unique
isomorphism $\lambda^\vee:\F_2^L\to B^\perp/A^\perp$ satisfying
$\langle\lambda(u),\lambda^\vee(v)\rangle=\langle u,v\rangle$
for all $u,v\in\F_2^L$. Taking $C_1=B^\perp$, $C_2=A^\perp$
in \cite[Eqs.~(2), (5)--(7)]{CS96} and grouping by cosets of
$A^\perp$ gives, for every $a\in A$,
\begin{equation}
 H^{\otimes\Gamma}J_{A,B}\ket{a+B}
 =\frac1{\sqrt{|A/B|}}\sum_{z+A^\perp\in B^\perp/A^\perp}
    (-1)^{\langle a,z\rangle}J_{B^\perp,A^\perp}\ket{z+A^\perp}.
 \label{eq:css-fourier}
\end{equation}
In particular, $H^{\otimes\Gamma}J_\lambda=J_{\lambda^\vee}H^{\otimes L}$.

\begin{fact}
\label[fact]{lem:code-products-subcodes}
Let $\Gamma_1,\Gamma_2$ be disjoint registers, and let
$\mcQ_i\subseteq\mcH_{\Gamma_i}$ be a stabilizer code for
$i=1,2$.
Their tensor product is a stabilizer code with
$d(\mcQ_1\otimes\mcQ_2)=\min\{d(\mcQ_1),d(\mcQ_2)\}$.
If stabilizer groups $\mcS\subseteq\mcS'$ on a register $\Gamma$
have codes $\mcQ,\mcQ'$, then
$\mcQ'\subseteq\mcQ$ and $d(\mcQ')\ge d(\mcQ)$.
For a register $\Gamma$ and binary subspaces
$B\subseteq A\subseteq\F_2^\Gamma$, put $V\coloneqq A/B$ and let
$U\le P\le V$ be binary subspaces. For the quotient map
$\pi:A\to V$, put
$A'\coloneqq\pi^{-1}(P)$ and $B'\coloneqq\pi^{-1}(U)$.
Under $P/U\simeq A'/B'$, the CSS coset encoding of $\mcQ(A',B')$
is given for $p\in P$ by
\[
 \ket{p+U}\mapsto |U|^{-1/2}\sum_{u\in U}J_{A,B}\ket{p+u}.
\]
\end{fact}
The normalization follows from the partition of $\pi^{-1}(p+U)$
into $|U|$ cosets of $B$, each of size $|B|$.

\subsection{Checks and Syndromes}
\label{subsec:checks-syndromes}

Fix a register $\Gamma$ and a stabilizer group $\mcS$ on $\Gamma$.
A \emph{check presentation} $\mathscr S\coloneqq(P_1,\ldots,P_M)$
is an ordered generating list of $\mcS$. Write $|\mathscr S|\coloneqq M$.
Its \emph{check weight} $w(\mathscr S)$ and \emph{total incidence}
$\iota(\mathscr S)$ are the least nonnegative bounds on the
weight of each check and the number of checks containing any
one position in their support, respectively.
For each $i\in[M]$, let $v_i\in V_\Gamma$ be the label of $P_i$.
The \emph{syndrome map}
$\operatorname{syn}:V_\Gamma\to\F_2^M$ of $\mathscr S$ is defined for $v\in
V_\Gamma$ and $i\in[M]$ by $\operatorname{syn}(v)_i\coloneqq[v,v_i]$.
The \emph{attainable syndrome space} is
$\Sigma\coloneqq\im\operatorname{syn}$. Write $\operatorname{syn}(P)$
for the syndrome of the label of a Pauli $P$. For every
$s\in\Sigma$, put
\[
 r(s)\coloneqq\min\{\operatorname{wt}(P):P\in\msP(\Gamma),\
                                      \operatorname{syn}(P)=s\}.
\]
A number $a\ge0$ is a \emph{syndrome filling constant} if
$r(s)\le a|s|$ for every $s\in\Sigma$.

\begin{lemma}
\label[lemma]{lem:syndrome-sectors}
Fix a check presentation $\mathscr S\coloneqq(P_1,\ldots,P_M)$
of a stabilizer code $\mcQ$ on $\Gamma$ with stabilizer label
space $S$ and attainable syndrome space $\Sigma$. For $s\in\F_2^M$ put
\[
 \Pi_s\coloneqq\prod_{i=1}^M\frac{I_\Gamma+(-1)^{s_i}P_i}{2}.
\]
Then $\ker\operatorname{syn}=S^{\perp_{\rm s}}$,
$|\Sigma|=2^{\dim S}$, and $\Pi_s\ne0$ if and only if $s\in\Sigma$.
For $s\in\Sigma$ and any Pauli $P$ of syndrome $s$,
$\Pi_s=P\Pi_{\mcQ}P^\dagger$. The nonzero projectors are pairwise
orthogonal and sum to $I_\Gamma$.
\end{lemma}
\begin{proof}
The check labels span $S$, giving the kernel and rank of the
syndrome map. The $\Pi_s$ are pairwise orthogonal, and conjugation
by $P$ of syndrome $s$ sends $\Pi_0=\Pi_{\mcQ}$ to $\Pi_s$.
These attainable sectors exhaust $\mcH_\Gamma$ since
$|\Sigma|\dim\mcQ=2^{|\Gamma|}$ by \Cref{eq:stabilizer-projector}.
\end{proof}

For a register $\Gamma$ and integers $M_X,M_Z\ge0$, a
\emph{CSS check presentation} is given by matrices
$H_X\in\F_2^{[M_X]\times\Gamma}$ and
$H_Z\in\F_2^{[M_Z]\times\Gamma}$ with $H_XH_Z^\top=0$.
Write $h_{X,i},h_{Z,j}$ for the rows of $H_X,H_Z$ with
$i\in[M_X]$, $j\in[M_Z]$, respectively. The checks are
$X^{h_{X,i}}$ followed by $Z^{h_{Z,j}}$, in row order within each list.
They generate the stabilizer of $\mcQ(A,B)$ for
$B\coloneqq\im H_X^\top\subseteq A\coloneqq\ker H_Z$,
since $\im H_Z^\top=A^\perp$. For all $x,z\in\F_2^\Gamma$,
$\operatorname{syn}(X^xZ^z)=(H_Xz,H_Zx)$, $\Sigma=\im H_X\times\im H_Z$, and
$M\coloneqq M_X+M_Z$.
Check weight and total incidence are the least nonnegative bounds
on row and column weights of the stacked matrix, respectively.
If $a$ is a syndrome filling constant, every $s_X\in\im H_X$
has a preimage $z$ under $H_X$ with $|z|\le a|s_X|$.
Indeed, take the $Z$ label of a minimum-weight Pauli of syndrome
$(s_X,0)$. Exchanging $H_X,H_Z$ preserves the filling bound
since it exchanges the two label components and syndrome blocks.

For codes on disjoint registers, the \emph{product presentation}
concatenates their check lists, ordering $X$ checks before $Z$
checks in the CSS case. Check counts add, while weight and
incidence take their respective maxima. Up to this reordering the
syndrome map is a direct sum. Pauli weights add, so minimizing
independently on each register preserves any common filling bound.

\subsection{Recovery and Decoding}
\label{subsec:recovery-decoding}

\begin{definition}
\label[definition]{def:ideal-decoding}
Fix a stabilizer code $\mcQ\subseteq\mcH_\Gamma$ and an encoding
$J:\mcH_L\to\mcH_\Gamma$ onto $\mcQ$. Let $\mcS$ be the
stabilizer group of $\mcQ$. Fix a check presentation
$\mathscr S$ of $\mcS$, with stabilizer label space
$S$, attainable syndrome space $\Sigma$, and projectors $\Pi_s$
as in \Cref{lem:syndrome-sectors}. For each $s\in\Sigma$, choose a
minimum-weight $C_s\in\msP(\Gamma)$ of syndrome $s$, breaking
ties lexicographically with $I<X<Y<Z$ in the fixed order of
$\Gamma$. In particular, $C_0=I_\Gamma$.
The \emph{canonical recovery}, \emph{encoding}, and
\emph{decoding} channels are defined, for $X\in\End(\mcH_\Gamma)$, by
\[
 \mathsf{Rec}_{\mcQ}(X)
     \coloneqq\sum_{s\in\Sigma}C_s^\dagger\Pi_sX\Pi_sC_s,
 \qquad
 \mathsf{Enc}_J\coloneqq\Ad_J,
 \qquad
 \mathsf{Dec}_J\coloneqq\Ad_{J^\dagger}\circ\mathsf{Rec}_{\mcQ}.
\]
Their domains are $\End(\mcH_\Gamma)$, $\End(\mcH_L)$, and
$\End(\mcH_\Gamma)$, respectively. Recovery has image in
$\End(\mcQ)$, and decoding has codomain $\End(\mcH_L)$.
\end{definition}
By \Cref{lem:syndrome-sectors}, $C_s^\dagger\Pi_s$ maps into
$\mcQ$ for each $s\in\Sigma$. Since $\sum_s\Pi_s=I_\Gamma$ and
$J^\dagger$ is isometric on $\mcQ$, recovery and decoding preserve
trace. Only the zero syndrome occurs on $\mcQ$, so
\begin{equation}
 \mathsf{Dec}_J\circ\mathsf{Enc}_J=\id_L.
 \label{eq:recovery-decoding}
\end{equation}
The decoder is independent of the check list. The syndrome
classes of labels are the cosets of $S^{\perp_{\rm s}}$, which
determine both $C_s$ and $\Pi_s=C_s\Pi_{\mcQ}C_s^\dagger$.

\begin{definition}
\label[definition]{def:error-neighborhood}
For a code $\mcQ$ on $\Gamma$ and an integer $r\ge0$, the
\emph{radius-$r$ error neighborhood} $\mcQ_r\coloneqq\mcE_r(\Gamma)\mcQ$
is the span of $A\psi$ for $A\in\mcE_r(\Gamma)$ and $\psi\in\mcQ$.
\end{definition}

\begin{lemma}
\label[lemma]{lem:ideal-correction}
Let $\mcQ\subseteq\mcH_\Gamma$ be a stabilizer code, let
$J:\mcH_L\to\mcH_\Gamma$ be a Clifford encoding onto $\mcQ$,
and let $r\ge0$ be an integer with $2r<d(\mcQ)$.
Fix a check presentation of its stabilizer group, with label
space $S$, syndrome space $\Sigma$, projectors $\Pi_s$, and
minimum-weight representatives $C_s$ as in
\Cref{def:ideal-decoding}. Put
$D_s\coloneqq J^\dagger C_s^\dagger\Pi_s$ for $s\in\Sigma$.
For each $s\in\Sigma$ and
$A\in\mcE_r(\Gamma)$ there is a scalar $c_{s,A}\in\C$ such that $D_sAJ=c_{s,A}I_L$.
\end{lemma}
\begin{proof}
By \Cref{lem:pauli-error-span} and linearity it suffices to take
$A=P\in\msP(\Gamma)$ of weight at most $r$. Put
$t\coloneqq\operatorname{syn}(P)$. By \Cref{lem:syndrome-sectors},
$\Pi_sPJ=\mathbf1_{s=t}PJ$. The Pauli $C_t^\dagger P$ has
syndrome zero and weight at most $r(t)+\operatorname{wt}(P)
\le2r<d(\mcQ)$. Its label thus belongs to $S$, so it acts by
a scalar on $\mcQ$. Applying $J^\dagger$ gives the claim.
\end{proof}

\begin{lemma}
\label[lemma]{lem:correctable-initial-error}
Let $\mcQ\subseteq\mcH_\Gamma$ be a stabilizer code with Clifford
encoding $J:\mcH_L\to\mcH_\Gamma$. Fix a Hilbert space $E$ and
an integer $r\ge0$ with $2r<d(\mcQ)$. For every $r$-bounded fault
channel $\mcB$ on $\Gamma$ with environment $E$, put
$\mcN\coloneqq\mcB\circ(\mathsf{Enc}_J\otimes\id_E)$. Then
$\mcN(\End(\mcH_L\otimes E))\subseteq\End(\mcQ_r\otimes E)$ and
$\mathsf{Dec}_J\circ\Tr_E\circ\mcN=\Tr_E$.
\end{lemma}
\begin{proof}
Take a Kraus representation of $\mcB$ with operators
$K_\lambda=\sum_i A_i\otimes B_{\lambda,i}$, where $\{A_i\}_i$
is a basis of $\mcE_r(\Gamma)$ and $B_{\lambda,i}\in\End(E)$.
Each $K_\lambda(J\otimes I_E)$ maps into $\mcQ_r\otimes E$.
Fix a check presentation and use $D_s,c_{s,A_i}$ of
\Cref{lem:ideal-correction}. For every attainable syndrome $s$
and Kraus index $\lambda$, the corresponding Kraus operator of
$(\mathsf{Dec}_J\otimes\id_E)\circ\mcN$ satisfies
\[
 (D_s\otimes I_E)K_\lambda(J\otimes I_E)=I_L\otimes L_{s,\lambda},
 \qquad L_{s,\lambda}\coloneqq\sum_i c_{s,A_i}B_{\lambda,i}.
\]
Trace preservation gives $\sum_{s,\lambda}L_{s,\lambda}^\dagger L_{s,\lambda}=I_E$.
Thus the composite is the identity on $L$ tensored with a channel on $E$,
so tracing out $E$ gives the claim.
\end{proof}

\begin{definition}
\label[definition]{def:residual-output}
Fix an exact simulation of $C$ by $C'$ as in \Cref{def:exact-simulation}, with
target register $[L]$, physical register $\Gamma'=Q\sqcup A$,
stabilizer code $\mcQ\subseteq\mcH_Q$, Clifford encoding $J$,
canonical decoder $\mathsf{Dec}_J$, and budget $p$.
For an environment $E$, a budget-$p$ adversary $\mcA$ on $C'$, and
$\eta\in Z(C')$, put
\[
 \mcN_\eta^{\mcA}
   \coloneqq\mcT_{C',\eta}^{\mcA}\circ\mcA_{\rm in}\circ
        (\mathsf{Enc}_{J,A}\otimes\id_E),
 \qquad
 \mcN^{\mcA}\coloneqq\sum_{\eta\in Z(C')}\mcN_\eta^{\mcA}.
\]
For an integer $r\ge0$ with $2r<d(\mcQ)$, the simulation has
\emph{residual weight at most $r$} if, for every such $E$ and
$\mcA$ and every physical history $\eta\in Z(C')$,
$\mcN_\eta^{\mcA}\bigl(\End(\mcH_{[L]}\otimes E)\bigr)
\subseteq\End(\mcQ_r\otimes\mcH_A\otimes E)$. The same inclusion then
holds for $\mcN^{\mcA}$.
\end{definition}

\section{The Two Code Families}
\label{subsec:code-families}

The simulation uses the code constructions of
\Cref{sec:complexes,sec:memory-code-construction,sec:product-code-construction,sec:source-rank-construction}
only through the two theorems of this section.
\Cref{thm:memory-code-family} supplies the memory, a family of CSS codes
whose length plus number of checks is at most $(1+\eta)$ times their
dimension, with distance, check weight and filling constant controlled
polynomially in $\eta$. \Cref{thm:processor-code-family} supplies the
processor, a family of triples of good CSS codes with a sparse trilinear
form on their logical spaces and a subspace of bounded dimension of the
third logical space against which this form still has linear rank. We
first fix notation for the parameters of a CSS code with a check
presentation.

\begin{definition}
\label[definition]{def:code-parameters}
For integers $n\ge1$, $0\le k\le n$, and $M\ge0$, and real numbers
$d>0$ and $w,a\ge0$, let $\mathfrak C(n,k,d;M,w,a)$ denote the
class of pairs $(\mcQ,\mathscr S)$ consisting of a binary CSS code
on $n$ positions and a CSS check presentation of its stabilizer
such that $\log_2\dim_{\C}\mcQ=k$, $d(\mcQ)\ge d$, $|\mathscr S|=M$,
$\max\{w(\mathscr S),\iota(\mathscr S)\}\le w$, and $r(s)\le a|s|$
for every attainable syndrome $s\in\Sigma$.
\end{definition}

\begin{theorem}
\label{thm:memory-code-family}
There are absolute real constants $0<c_0\le1$ and $C_0\ge1$ such
that, for every real $0<\eta\le1/2$, there exist real numbers
$0<\delta_\eta\le1$, $a_\eta\ge1$, an integer $w_\eta\ge1$, and a
sequence $\{(\mcQ_\nu,\mathscr S_\nu)\}_{\nu\ge1}$ of binary CSS codes
$\mcQ_\nu=\mcQ(A_\nu,B_\nu)$, with
$B_\nu\subseteq A_\nu\subseteq\F_2^{[n_\nu]}$, and CSS check
presentations, with the following properties. Write $k_\nu$ for the
number of logical qubits of $\mcQ_\nu$ and $M_\nu$ for the number of
checks of $\mathscr S_\nu$. These are positive integers and
$k_\nu\le n_\nu$.
\begin{enumerate}
 \item \emph{Parameters.} For every integer $\nu\ge1$,
       $(\mcQ_\nu,\mathscr S_\nu) \in\mathfrak C(n_\nu,k_\nu,\delta_\eta n_\nu;
       M_\nu,w_\eta,a_\eta)$.
 \item \emph{Small redundancy.} For every integer $\nu\ge1$,
       $n_\nu+M_\nu\le(1+\eta)k_\nu$.
 \item \emph{Lengths.} The lengths satisfy $n_\nu\to\infty$ as
       $\nu\to\infty$ and, for every integer $\nu\ge1$,
       $n_{\nu+1}\le 84 n_\nu$.
 \item \emph{Polynomial dependence on $\eta$.} The parameters satisfy
       $\delta_\eta\ge c_0\eta^{C_0}$ and $\max\{a_\eta,w_\eta\}\le
       c_0^{-1}\eta^{-C_0}$.
 \item \emph{Computability.} For each fixed $\eta$, after fixing finite
       data depending on $\eta$, a Turing machine given $\nu$ outputs
       the check matrices of $\mathscr S_\nu$ and an ordered basis of
       the logical quotient of $\mcQ_\nu$, and hence a specified CSS
       encoding $J_\nu:\mcH_{[k_\nu]}\to\mcH_{[n_\nu]}$.
\end{enumerate}\end{theorem}

We prove \Cref{thm:memory-code-family} in \Cref{subsec:memory-family-proof}.

\paragraph{Local testability.}
To see the soundness bound, fix a code from \Cref{thm:memory-code-family}
and omit the index $\nu$. As in~\cite[Proposition~10.3]{GJ26}, decompose
the space into syndrome sectors. By \Cref{lem:pauli-error-span,lem:syndrome-sectors},
$\mcQ_j=\bigoplus_{s\in\Sigma:\,r(s)\le j}\im\Pi_s$, since a Pauli of
syndrome $s$ maps the code onto $\im\Pi_s$. Thus the quantum Hamming
distance operator is $D_{\mcQ}=\sum_{s\in\Sigma}r(s)\Pi_s$.
For the listed checks $P_1,\ldots,P_M$, the rejection operator of
a uniformly chosen check satisfies
\[
 \frac1M\sum_{i=1}^M\frac{I-P_i}{2}
 =\frac1M\sum_{s\in\Sigma}|s|\Pi_s
 \succeq\frac{D_{\mcQ}}{a_\eta M}
 \succeq\frac{1}{a_\eta}\frac{D_{\mcQ}}{n},
\]
where $M\le\eta n$ follows from $n+M\le(1+\eta)k$ and $k\le n$.
The soundness is therefore at least $1/a_\eta\ge c_0\eta^{C_0}$.

For a finite-dimensional binary vector space $H$, write
$H^\vee\coloneqq\Hom_{\F_2}(H,\F_2)$ for its \emph{dual space}. For a register $\Gamma$ and a
permutation $\pi:\Gamma\to\Gamma$, define
$\rho_\pi:\F_2^\Gamma\to\F_2^\Gamma$ for
$x\in\F_2^\Gamma$ and $i\in\Gamma$ by $(\rho_\pi x)_i\coloneqq x_{\pi^{-1}(i)}$.
For binary subspaces $B\subseteq A\subseteq\F_2^\Gamma$, a
\emph{coordinate automorphism} of $(A,B)$ is a permutation $\pi$
such that $\rho_\pi(A)=A$ and $\rho_\pi(B)=B$. Its induced map
$\overline\rho_\pi\in\End_{\F_2}(A/B)$ is
$\overline\rho_\pi(x+B)\coloneqq\rho_\pi x+B$ for $x\in A$.

The processor theorem is stated in terms of the following data.

\begin{definition}[Processor data]
\label[definition]{def:processor-data}
\emph{Processor data} consist of the following three items.
\begin{enumerate}
 \item \emph{Three codes.} Nonempty pairwise disjoint registers
       $\Gamma_a$, $a\in[3]$, binary subspaces
       $B_a\subseteq A_a\subseteq\F_2^{\Gamma_a}$, and a specified CSS
       check presentation $\mathscr S_a$ of
       $\mcQ_a\coloneqq\mcQ(A_a,B_a)$. Put
       \[
        H_a\coloneqq A_a/B_a,\quad
        k_a\coloneqq\dim_{\F_2}H_a,\quad
        M_a\coloneqq|\mathscr S_a|,\quad
        n_a\coloneqq|\Gamma_a|,\quad
        n\coloneqq\max_{a\in[3]}n_a .
       \]
       We call $n$ the \emph{length} of the data.
 \item \emph{A trilinear form.} A set
       $\mathcal T\subseteq\Gamma_1\times\Gamma_2\times\Gamma_3$ of
       triples. For $x_a\in\F_2^{\Gamma_a}$, $a\in[3]$, put
       \[
        \tau(x_1,x_2,x_3)
          \coloneqq\sum_{(i_1,i_2,i_3)\in\mathcal T}
                 (x_1)_{i_1}(x_2)_{i_2}(x_3)_{i_3}.
       \]
       We require that the restriction of $\tau$ to
       $A_1\times A_2\times A_3$ descend to a trilinear form
       $\overline\tau:H_1\times H_2\times H_3\to\F_2$, that is,
       $\overline\tau(x_1+B_1,x_2+B_2,x_3+B_3)=\tau(x_1,x_2,x_3)$
       for every $x_a\in A_a$ with $a\in[3]$.
 \item \emph{Three coordinate automorphisms.} Coordinate automorphisms
       $t,u,w$ of $(A_3,B_3)$ and an odd positive integer $h$ such that
       $t^{h},u^2,w^2$ are the identity permutation.
\end{enumerate}
Write $T\coloneqq\overline\rho_{t}$, $U\coloneqq\overline\rho_{u}$, and
$W\coloneqq\overline\rho_{w}$ for the induced linear maps on $H_3$, and
define
\[
 P\coloneqq\sum_{i=0}^{h-1}T^i,\qquad
 S\coloneqq P+PUP,\qquad
 \mathsf N\coloneqq S+SWS,\qquad
 V\coloneqq\operatorname{im}\mathsf N\le H_3 .
\]
We call $\mathsf N$ the \emph{source operator} and $V$ the \emph{source
space} of the data. The \emph{bilinear map} of the data is
$\mu:V\times H_2\to H_1^\vee$, defined for $v\in V$, $x\in H_2$, and
$y\in H_1$ by $\mu(v,x)(y)\coloneqq\overline\tau(y,x,v)$. Its
\emph{value rank} is
$\dim_{\F_2}\operatorname{span}_{\F_2}\{\mu(v,x):v\in V,\ x\in H_2\}$.
\end{definition}

In our construction $\overline\tau$ is a cup product, the automorphisms
$t,u,w$ generate the action of the deck group
$\operatorname{SL}_2(\F_R)$ of a cover, and $\mathsf N$ is the norm of
this group (\Cref{lem:source-norm-factorization}), which is why the
source space is small. None of this structure is needed to use the
data. The simulation uses only the properties listed in the next
theorem.

\begin{theorem}
\label{thm:processor-code-family}
There are absolute real constants $0<c,\delta,\alpha\le1$ and
$C\ge1$, an integer $d_0\ge1$ and a sequence of processor data in the
sense of \Cref{def:processor-data}, indexed by integers $\nu\ge1$ and
written with an additional subscript $\nu$ on every object of that
definition, with the following properties.
\begin{enumerate}
 \item \emph{Lengths.} The lengths satisfy $n_\nu\to\infty$ and
       $n_{\nu+1}\le84n_\nu$. For every $\nu\ge1$ and $a\in[3]$,
       $n_{a,\nu}\ge c n_\nu$ and $M_{a,\nu}\le Cn_\nu$.
 \item \emph{Good codes with good duals.} For every $\nu\ge1$ and
       $a\in[3]$, $k_{a,\nu}\ge\alpha n_\nu$ and both
       $(\mcQ_{a,\nu},\mathscr S_{a,\nu})$ and its physical dual
       with exchanged checks belong to
       $\mathfrak C(n_{a,\nu},k_{a,\nu},\delta n_\nu;M_{a,\nu},C,C)$.
 \item \emph{Sparsity.} For every $\nu\ge1$, each position of each
       register occurs in at most $C$ triples of $\mathcal T_\nu$.
 \item \emph{Small source, large image.} For every $\nu\ge1$, the
       source space satisfies $1\le\dim_{\F_2}V_\nu\le d_0$, and the
       value rank of $\mu_\nu:V_\nu\times H_{2,\nu}\to H_{1,\nu}^\vee$
       is at least $\alpha n_\nu$.
 \item \emph{Computability.} A single Turing machine given $\nu$
       outputs all three registers and check presentations, an ordered
       basis of each $H_{a,\nu}$, the set $\mathcal T_\nu$, the
       permutations $t_\nu,u_\nu,w_\nu$, and the integer $h_\nu$. The
       chosen bases specify CSS encodings
       $J_{a,\nu}:\mcH_{[k_{a,\nu}]}\to\mcH_{\Gamma_{a,\nu}}$.
\end{enumerate}\end{theorem}

We prove \Cref{thm:processor-code-family} in
\Cref{subsec:processor-family-proof}.

\section{Recovery and Composition}
\label{sec:recovery}

We separate two questions. First, when the reported syndrome is
noisy, how much error remains on the data after correction?
Second, when many fault patterns contribute coherently to one
record, why do the decoded outcomes still have the right
probabilities? We develop the composition argument first
(\Cref{subsec:branch-operators,subsec:decoded-instruments}), since it is
needed to use the recovery bound throughout the computation. The
recovery bound is \Cref{thm:unitary-recovery}, and its special case for
a memory at rest is \Cref{cor:repeated-recovery}.

For registers $L,Q$, a Clifford encoding
$J:\mcH_L\to\mcH_Q$ of a stabilizer code and a Hilbert space $F$,
define
\[
 \mathsf D_{J,F}\coloneqq\mathsf{Dec}_J\circ\Tr_F:
 \End(\mcH_Q\otimes F)\to\End(\mcH_L).
\]
The \emph{concatenation} $C_2\circ C_1$ of circuits on the
same register attaches a copy of $C_2$ at each leaf of $C_1$.
Thus $D(C_2\circ C_1)=D(C_1)+D(C_2)$ and
$\Phi_{C_2\circ C_1}=\Phi_{C_2}\circ\Phi_{C_1}$.
For an integer $t\ge1$ write $C^{(t)}$ for $t$ concatenated copies of $C$.

For a real number $a\ge0$ and an integer $w\ge1$ put
\begin{equation}
 \kappa(a,w)\coloneqq(2a+1)\cdot24w^3 .
 \label{eq:recovery-constant}
\end{equation}
We call $\kappa(a,w)$ the \emph{recovery constant} of a check
presentation with syndrome filling constant at most $a$ and check
weight and total incidence at most $w$. One round of recovery at budget
$p$ leaves an error of weight at most $\kappa(a,w)p$, and every radius
that we maintain between operations has the form
$\lfloor\kappa(a,w)p\rfloor$ for the relevant $a,w$. The recovery is
single-shot in the sense of~\cite{Bom15b,Cam19}. The syndrome is
extracted once, with faults, and the extraction is not repeated.

\subsection{Branch Operators}
\label{subsec:branch-operators}

For a register $Q$ and integer $r\ge0$, put
$\msP_{\le r}(Q)\coloneqq\{P\in\msP(Q):\operatorname{wt}(P)\le r\}$.
Write $\mcQ_{i,r}$ for the radius-$r$ error neighborhood of $\mcQ_i$.

Fix a circuit $C=(\Gamma,T)$. At input $i=0$ and output $i=1$
specify a \emph{data register} $Q_i\subseteq\Gamma$ and put
$A_i\coloneqq\Gamma\setminus Q_i$, the \emph{workspace register}.
For any prefix $\eta=((v_j,z_j))_{j=1}^d$ of a terminal history of $C$, a
\emph{refined record} $\omega\coloneqq(\eta,a_1,\ldots,a_d)$
also specifies the reset Kraus indices $a_j\in\F_2^{R_{v_j}}$.
Only the $z_j$ label edges of $T$.
A \emph{Pauli pattern} $\mathbf f\coloneqq(F_1,\ldots,F_d)\in\msP(\Gamma)^d$
has \emph{total weight} and \emph{maximum layer weight}
\[
 |\mathbf f|\coloneqq\sum_{j=1}^{d}\operatorname{wt}(F_j),\qquad
 \|\mathbf f\|_{\max}\coloneqq
       \max\bigl(\{0\}\cup\{\operatorname{wt}(F_j):j\in[d]\}\bigr).
\]
With $K_{R,a}$ from \Cref{subsec:circuits} and words
$u\in\F_2^{A_0}$, $v\in\F_2^{A_1}$, define the
\emph{refined branch operator} on $\Gamma$ and its
\emph{workspace coefficient} from $\mcH_{Q_0}$ to $\mcH_{Q_1}$ by
\[
 K_{\omega,\mathbf f} \coloneqq(P_{M_{v_d},z_d}F_d U_{v_d}K_{R_{v_d},a_d})
  \cdots(P_{M_{v_1},z_1}F_1 U_{v_1}K_{R_{v_1},a_1}),\quad
 B_{\omega,\mathbf f,u,v} \coloneqq(I_{Q_1}\otimes\bra v)K_{\omega,\mathbf f}
  (I_{Q_0}\otimes\ket u).
\]

The next definition is the invariant on which the whole simulation
rests. It concerns one Pauli pattern of faults and one incoming Pauli
error at a time, and asks that every resulting branch operator equal
the ideal logical map, encoded at the output, up to an operator of
bounded weight. \Cref{lem:instrument-normalization} converts this
pointwise condition into a statement about arbitrary coherent
adversaries. The phrase `from radius $r_0$ to radius $r_1$' refers to
the allowed weight of the incoming error and the guaranteed weight of
the outgoing one.

\begin{definition}
\label[definition]{def:operation-implementation}
Fix $C,Q_i,A_i$ as above, logical registers $L_i$ and isometries
$J_i:\mcH_{L_i}\to\mcH_{Q_i}$ for $i\in\{0,1\}$. Let $Z$ be a
nonempty finite set, $\chi:Z(C)\to Z$ a function and
$V_z:\mcH_{L_0}\to\mcH_{L_1}$ a linear map for each $z\in Z$.
Fix integers $p,r_0,r_1\ge0$.
The pair $(C,\chi)$ \emph{implements} $\{V_z\}_{z\in Z}$
\emph{under $J_0,J_1$ from radius $r_0$ to radius $r_1$ at budget $p$}
if the following holds. For every history $\eta\in Z(C)$, every
refined record $\omega$ over $\eta$, every pattern $\mathbf f$ with
$\|\mathbf f\|_{\max}\le p$, all $u\in\F_2^{A_0}$, $v\in\F_2^{A_1}$
and every $P\in\msP_{\le r_0}(Q_0)$,
\begin{equation}
 B_{\omega,\mathbf f,u,v}PJ_0
       \in\mcE_{r_1}(Q_1)J_1V_{\chi(\eta)}.
 \label{eq:pauli-coefficient-condition}
\end{equation}
We call $\chi$ the \emph{outcome function}.
When $r_0=r_1=r$ we say \emph{at radius $r$}. For a single map
we take $Z$ to be a singleton. For an instrument given by
$\{\Ad_{V_z}\}_{z\in Z}$, implementation refers to these specified
branch operators. An \emph{endpoint} consists of the data and
logical registers and their isometry, together with the radius.
\end{definition}

The initial fault is treated separately. Intermediate endpoints
require no decoder.

Implementations compose along trees of adaptive choices. Informally,
if after every physical record we attach an implementation of the
logical operations prescribed at the logical vertex reached so far,
then the assembled circuit implements the products of the logical maps
along the paths of the logical tree. The following definition fixes
the data.

\begin{definition}[Logical tree and assembly]
\label[definition]{def:assembly}
Fix an integer $p\ge0$ and a register $\Gamma$. A \emph{logical tree}
is a finite rooted tree $\mathscr L$ with root $\varnothing$ and the
following data.
\begin{enumerate}
 \item Every vertex $h$ carries an endpoint $(Q_h,L_h,J_h,r_h)$,
       consisting of a data register $Q_h\subseteq\Gamma$ with workspace
       $A_h\coloneqq\Gamma\setminus Q_h$, a logical register $L_h$, an
       isometry $J_h:\mcH_{L_h}\to\mcH_{Q_h}$ and an integer radius
       $r_h\ge0$. All children of a vertex carry the same endpoint.
 \item The edges leaving an internal vertex $h$ are labeled
       bijectively by a finite set $Z_h$. The edge with label $z$
       leads to the child $hz$ and carries a linear map
       $V_{h,z}:\mcH_{L_h}\to\mcH_{L_{hz}}$.
\end{enumerate}
For a vertex $h$ write $V_h:\mcH_{L_\varnothing}\to\mcH_{L_h}$ for the
ordered product of the edge maps on the path from $\varnothing$ to $h$,
with $V_\varnothing\coloneqq I$.

An \emph{assembly} over $\mathscr L$ at budget $p$ is a circuit $C$ on
$\Gamma$ built recursively as follows, together with the set
$\mathscr H_h$ of \emph{physical prefixes reaching} each vertex $h$.
The empty history reaches $\varnothing$. For every internal vertex $h$
and every $\eta\in\mathscr H_h$ we are given a circuit $C_{h,\eta}$ on
$\Gamma$ and a function $\chi_{h,\eta}:Z(C_{h,\eta})\to Z_h$ such that
$(C_{h,\eta},\chi_{h,\eta})$ implements $\{V_{h,z}\}_{z\in Z_h}$ at budget $p$,
under $J_h$ and the common isometry of the children of $h$, from radius
$r_h$ to the common radius of the children. A copy of $C_{h,\eta}$ is
attached after $\eta$, and for every $\theta\in Z(C_{h,\eta})$ the
concatenated history $\eta\theta$ reaches the child
$h\chi_{h,\eta}(\theta)$. Nothing is attached after a prefix reaching a
leaf. The terminal histories of $C$ are thus the prefixes reaching
leaves, and the \emph{outcome function} $\chi$ of the assembly sends
each terminal history to the leaf that it reaches.
\end{definition}

A circuit $C_{h,\eta}$ of depth zero has only the empty history. In that
case $\eta$ itself also reaches the child selected by $\chi_{h,\eta}$.

\begin{proposition}
\label[proposition]{prop:instrument-composition}
Let $C$ be an assembly over a logical tree $\mathscr L$ at budget $p$,
with outcome function $\chi$.
\begin{enumerate}
 \item For every vertex $h$, every prefix $\eta\in\mathscr H_h$, every
       refined record $\omega$ over $\eta$, every Pauli pattern
       $\mathbf f$ on $\eta$ with $\|\mathbf f\|_{\max}\le p$, all words
       $u\in\F_2^{A_\varnothing}$, $v\in\F_2^{A_h}$ and every
       $P\in\msP_{\le r_\varnothing}(Q_\varnothing)$,
       \[
        B_{\omega,\mathbf f,u,v}PJ_\varnothing
              \in\mcE_{r_h}(Q_h)J_hV_h ,
       \]
       where the workspace coefficient is formed with the data
       registers $Q_\varnothing$ at input and $Q_h$ at output.
 \item If all leaves of $\mathscr L$ carry the same endpoint
       $(Q_{\rm out},L_{\rm out},J_{\rm out},r_{\rm out})$, then
       $(C,\chi)$ implements the family $\{V_\ell\}_\ell$ indexed by
       the leaves $\ell$ of $\mathscr L$, under
       $J_\varnothing,J_{\rm out}$ from radius $r_\varnothing$ to
       radius $r_{\rm out}$ at budget $p$.
\end{enumerate}
\end{proposition}
\begin{proof}
Traverse the tree from the root, reading the physical records of
successive pieces. A depth-zero piece selects its fixed outcome
without consuming a record. This determines the logical path of each
terminal history and the local histories up to each specified vertex
reached by a prefix. Consider two consecutive pieces with endpoints
indexed by $i=0,1,2$. Fix the records and a pattern of maximum layer
weight at most $p$. Let $V,W$ be the selected logical maps and
$B_1,B_2,B$ the workspace coefficients of the two pieces and their
concatenation. For $u\in\F_2^{A_0}$, $v\in\F_2^{A_2}$ and
$P\in\msP_{\le r_0}(Q_0)$, expand by \Cref{lem:pauli-error-span}
and insert the computational basis of $A_1$ at the join.
For $x\in\F_2^{A_1}$ and $R$ ranging over $\msP_{\le r_1}(Q_1)$
there are scalars $c_{x,R}$ with
\[
 B_1(u,x)PJ_0=\sum_R c_{x,R}RJ_1V,\qquad
 B(u,v)PJ_0=\sum_{x,R} c_{x,R} B_2(x,v)RJ_1V \in\mcE_{r_2}(Q_2)J_2WV .
\]
Induction along each path proves the first assertion. The second is
its special case for prefixes reaching leaves.
\end{proof}

\begin{lemma}
\label[lemma]{lem:implementation-refinement}
Let $(C,\chi)$ implement $\{V_z\}_{z\in Z}$ as in
\Cref{def:operation-implementation}. Fix isometries
$\iota_i:\mcH_{L'_i}\to\mcH_{L_i}$ for $i\in\{0,1\}$,
a function $d:Z\to Y$ to a finite set and maps
$U_y:\mcH_{L'_0}\to\mcH_{L'_1}$ for $y\in Y$. Suppose that
for every $z\in Z$ there exists $c_z\in\C$ with $V_z\iota_0=c_z\iota_1U_{d(z)}$.
Then $(C,d\circ\chi)$ implements $\{U_y\}_{y\in Y}$ under
$J_0\iota_0,J_1\iota_1$ at the same radii and budget.
\end{lemma}
\begin{proof}
Multiply \Cref{eq:pauli-coefficient-condition} on the right
by $\iota_0$ and use the assumed identity at $z=\chi(\eta)$.
\end{proof}

\begin{remark}[Returning a fixed output factor to the workspace]
\label[remark]{rem:output-to-workspace}
A fixed output factor can also return to the workspace.
Suppose $Q_1=Q'\sqcup R$ and $J_1\psi=J'\psi\otimes\phi_R$
for an isometry $J'$ and a unit vector $\phi_R$.
For $x\in\F_2^R$, contracting a Pauli term
$(P'\otimes P_R)J_1V_{\chi(\eta)}$ by $I_{Q'}\otimes\bra x_R$
gives $\langle x|P_R|\phi_R\rangle P'J'V_{\chi(\eta)}$.
Since $\operatorname{wt}(P')\le\operatorname{wt}(P'\otimes P_R)$,
\Cref{lem:pauli-error-span} gives implementation under $J_0,J'$.
\end{remark}

\begin{lemma}
\label[lemma]{lem:round-padding}
Assume \Cref{eq:pauli-coefficient-condition} with the data of
\Cref{def:operation-implementation}. For any register $A$ disjoint
from $\Gamma$, extend every layer to $\Gamma\sqcup A$ by identity
on $A$. Then \Cref{eq:pauli-coefficient-condition} holds on the
enlarged register with the same $Q_i,J_i,r_i,p,\chi,V_z$, using
workspace $A_i\sqcup A$ at endpoint $i$.
\end{lemma}
\begin{proof}
For a pattern on the enlarged register write
$F_j=F_j^{(0)}\otimes F_j^{(A)}$ on $\Gamma,A$ at each layer $j$.
Restricting to $\Gamma$ cannot increase maximum layer weight, and
for extra workspace words $u_A,v_A\in\F_2^A$ the coefficient
is multiplied by $\bra{v_A}F_d^{(A)}\cdots F_1^{(A)}\ket{u_A}$,
where $d$ is the history length.
\end{proof}

\subsection{Decoded Instruments}
\label{subsec:decoded-instruments}

Fix a circuit $C=(\Gamma,T)$, an integer $p\ge0$, a Hilbert space $E$
and a budget-$p$ adversary $\mcA$ on $C$ with environment $E$.
At each internal vertex $v$, choose a Kraus representation of
$\mcA_v$ witnessing the budget. By \Cref{lem:pauli-error-span},
for a finite index set $\mathcal I_v$ and $A_{v,\lambda,F}\in\End(E)$,
\[
 \mcA_v=\sum_{\lambda\in\mathcal I_v}\Ad_{K_{v,\lambda}},\qquad
 K_{v,\lambda}
   =\sum_{F\in\msP_{\le p}(\Gamma)} F\otimes A_{v,\lambda,F}.
\]
For $\eta=((v_j,z_j))_{j=1}^d\in Z(C)$ let
$\mathsf M_\eta\coloneqq\prod_{j=1}^d(\F_2^{R_{v_j}}\times\mathcal I_{v_j})$.
For $\mu=((a_j,\lambda_j))_{j=1}^d\in\mathsf M_\eta$ and
$\mathbf f=(F_j)_{j=1}^d\in\msP_{\le p}(\Gamma)^d$, put
$\omega\coloneqq(\eta,a_1,\ldots,a_d)$ and
$A_{\eta,\mu,\mathbf f}\coloneqq A_{v_d,\lambda_d,F_d}\cdots A_{v_1,\lambda_1,F_1}$.
Expanding the ordered layer products in \Cref{def:open-execution}
gives
\begin{equation}
 \mcT_{C,\eta}^{\mcA}
     =\sum_{\mu\in\mathsf M_\eta}\Ad_{K^{\mcA}_{\eta,\mu}},
 \qquad
 K^{\mcA}_{\eta,\mu}
     \coloneqq\sum_{\mathbf f\in\msP_{\le p}(\Gamma)^d}
           K_{\omega,\mathbf f}\otimes A_{\eta,\mu,\mathbf f}.
 \label{eq:open-pauli-expansion}
\end{equation}
The patterns are summed inside each Kraus operator.

\begin{lemma}
\label[lemma]{lem:instrument-normalization}
Fix an implementation as in \Cref{def:operation-implementation}.
For $i\in\{0,1\}$ suppose $J_i$ is a Clifford encoding of a
stabilizer code $\mcQ_i$ with $2r_i<d(\mcQ_i)$. For $z\in Z$ put
$E_z\coloneqq V_z^\dagger V_z$. Suppose that for all $z,w\in Z$,
\[
 E_z E_w=\mathbf1_{z=w} E_z,\qquad \sum_{b\in Z} E_b=I_{L_0}.
\]
Fix a Hilbert space $E$ and a budget-$p$ adversary $\mcA$ on $C$
with environment $E$. For $i\in\{0,1\}$ put
$F_i\coloneqq\mcH_{A_i}\otimes E$, $\mcK_i\coloneqq\mcQ_{i,r_i}\otimes F_i$, and
$\mathsf D_i\coloneqq\mathsf D_{J_i,F_i}$.
For every $\eta\in Z(C)$ and $z\in Z$, the following hold on
$\End(\mcK_0)$.
\begin{equation}
 \mcT_{C,\eta}^{\mcA}(\End(\mcK_0))\subseteq\End(\mcK_1),\qquad
 \mathsf D_1\circ\sum_{\theta:\chi(\theta)=z}\mcT_{C,\theta}^{\mcA}
  =\Ad_{V_z}\circ\mathsf D_0.
 \label{eq:operation-decoded}
\end{equation}
\end{lemma}
\begin{proof}
For $P\in\msP_{\le r_0}(Q_0)$ and $u\in F_0$, define
$T_{P,u}:\mcH_{L_0}\to\mcK_0$ by
$T_{P,u}\psi\coloneqq PJ_0\psi\otimes u$ for $\psi\in\mcH_{L_0}$.
For $\eta\in Z(C)$ and $\mu\in\mathsf M_\eta$, expand $u$ and
the output in the computational bases of $A_0$ and $A_1$.
By \Cref{eq:open-pauli-expansion,eq:pauli-coefficient-condition,lem:pauli-error-span}
there are vectors $b_R\in F_1$, independent of $\psi$, with
\begin{equation}
 K^{\mcA}_{\eta,\mu}T_{P,u}\psi
   =\sum_{R\in\msP_{\le r_1}(Q_1)}
      RJ_1 V_{\chi(\eta)}\psi\otimes b_R .
 \label{eq:lifted-pauli-kraus}
\end{equation}
The images of the $T_{P,u}$ span $\mcK_0$ by
\Cref{def:error-neighborhood}. This proves branch support.

Fix two such maps $T_{P,u},T_{Q,v}$. For $X\in\End(\mcH_{L_0})$
put $Y_X\coloneqq T_{P,u}XT_{Q,v}^\dagger$.
By \Cref{lem:ideal-correction} there is a scalar $\lambda$ with
$\mathsf D_0(Y_X)=\lambda X$ for all $X$. Similarly, for each
$z\in Z$ there is a scalar $\lambda_z$ independent of $X$ with
\[
 \mathsf D_1\left(\sum_{\eta:\chi(\eta)=z}\mcT_{C,\eta}^{\mcA}(Y_X)\right)
   =\lambda_z V_z X V_z^\dagger .
\]
In fact if $b_R,b'_S$ are the vectors of
\Cref{eq:lifted-pauli-kraus} for the two maps at the same $\eta,\mu$,
the contribution to $\lambda_z$ at $R,S$ and output syndrome $s$ is
$(b'_S)^\dagger b_R\, c_{s,R}\overline{c_{s,S}}$.
Taking traces and summing over $z$, trace preservation of the
decoders and of the sum of the open maps gives
\[
 \Tr\left(X\sum_z\lambda_z V_z^\dagger V_z\right)
     =\Tr(Y_X)=\lambda\Tr(X).
\]
Since this holds for all $X$, multiplication of the resulting
operator identity by each nonzero $V_z^\dagger V_z$ gives
$\lambda_z=\lambda$. If the effect vanishes, $V_z=0$ and the
claimed identity holds as well. These $Y_X$ span $\End(\mcK_0)$
because the images of the $T_{P,u}$ span $\mcK_0$.
\end{proof}

\begin{corollary}
\label[corollary]{cor:decoded-assembly}
Consider an assembly over a logical tree as in \Cref{def:assembly}, with the
hypotheses of \Cref{lem:instrument-normalization} at each step.
Fix a budget-$p$ adversary on the assembled circuit with
environment $E$. At a logical vertex $h$ write $\mcK_h,\mathsf D_h$
for the corresponding space and decoder, and $V_h$ for the ordered
product of logical branch operators from the root $\varnothing$ to
$h$. Write $\mathscr H_h$ for the physical prefixes reaching $h$,
and $\mcT_\eta$ for the open map up to prefix $\eta$.
For every vertex $h$, each $\eta\in\mathscr H_h$ satisfies
$\mcT_\eta(\End(\mcK_\varnothing))\subseteq\End(\mcK_h)$.
At every $h$ the grouped map satisfies, on $\End(\mcK_\varnothing)$,
\[
 \mathsf D_h\circ\sum_{\theta\in\mathscr H_h}\mcT_\theta
    =\Ad_{V_h}\circ\mathsf D_\varnothing.
\]
\end{corollary}
\begin{proof}
The two products at the root are identities. Suppose the assertions
hold at $h$. For each $\eta\in\mathscr H_h$ use the layer channels
of the adversary in $C_{h,\eta}$, with the local initial
channel set to the identity. For a child $hz$, let $\mcL_{\eta,z}$
be the sum of the open maps of this copy over histories with
outcome $z$, and $W_z$ the logical map on the edge. Each extension
of $\eta$ has support in $\mcK_{hz}$ by \Cref{eq:operation-decoded}
and the induction hypothesis. On $\End(\mcK_\varnothing)$,
\[
 \mathsf D_{hz}\circ\sum_{\theta\in\mathscr H_{hz}}\mcT_\theta
  =\sum_{\eta\in\mathscr H_h} \mathsf D_{hz}\circ\mcL_{\eta,z}\circ\mcT_\eta
  =\Ad_{W_z}\circ\mathsf D_h\circ \sum_{\eta\in\mathscr H_h}\mcT_\eta =\Ad_{W_z
  V_h}\circ\mathsf D_\varnothing .
\]
Here \Cref{eq:operation-decoded} applies separately at each physical
prefix, irrespective of the effects of complete paths.
\end{proof}

\subsection{Correction from a Reported Syndrome}
\label{subsec:reported-syndrome-recovery}

Let $\mathscr S\coloneqq(P_1,\ldots,P_M)$ be a check presentation on a
register $Q$, with attainable syndrome space $\Sigma$.
For $y\in\F_2^M$, let $\widehat\sigma(y)$ minimize
$|y-\sigma|$ over $\sigma\in\Sigma$, with ties resolved
lexicographically using $0<1$.
The \emph{correction from report $y$} is
$C(y)\coloneqq C_{\widehat\sigma(y)}^\dagger$ using the canonical
representatives of \Cref{subsec:recovery-decoding}.

The following is Campbell's single-shot correction argument
\cite[Definition~6 and Lemmas~1--2]{Cam19} with a linear filling bound
and all parity constraints on the attainable syndromes.

\begin{lemma}
\label[lemma]{lem:reported-syndrome-correction}
Fix registers $Q,L$, a stabilizer code $\mcQ\subseteq\mcH_Q$,
and a presentation $\mathscr S\coloneqq(P_1,\ldots,P_M)$ of its stabilizer.
Use $\operatorname{syn}$, $\Sigma$, $r$ and $C(y)$ for this
presentation. Let
$J:\mcH_L\to\mcH_Q$ be a Clifford encoding of $\mcQ$.
Let $d>0$ and $a\ge0$ satisfy $d(\mcQ)\ge d$ and
$r(\sigma)\le a|\sigma|$ for all $\sigma\in\Sigma$.
Fix $P\in\msP_{\pm i}(Q)$ and $z\in\F_2^M$, and put
$y\coloneqq\operatorname{syn}(P)+z$. If $2\operatorname{wt}(P)+4a|z|<d$,
then there are $R\in\msP(Q)$ and
$\zeta\in\{1,i,-1,-i\}$ such that
$C(y)PJ=\zeta RJ$ and $\operatorname{wt}(R)\le2a|z|$.
\end{lemma}
\begin{proof}
Put $\sigma\coloneqq\operatorname{syn}(P)$,
$\sigma_*\coloneqq\widehat\sigma(y)$, $e\coloneqq\sigma+\sigma_*$
and $R\coloneqq C_e$. By minimality of $|y-\sigma_*|$,
\[
 \operatorname{wt}(R)=r(e)\le a|e|
 \le a(|y-\sigma|+|y-\sigma_*|)\le2a|z|.
\]
Since $\operatorname{syn}(RP)=\sigma_*$, we have
$\operatorname{wt}(C_{\sigma_*})\le\operatorname{wt}(RP)$.
Thus $D\coloneqq R^\dagger C_{\sigma_*}^\dagger P$ has zero
syndrome and
\[
 \operatorname{wt}(D)\le2(\operatorname{wt}(P)+\operatorname{wt}(R))
             \le2\operatorname{wt}(P)+4a|z|<d.
\]
Its label lies in the stabilizer label space by the distance
bound, giving $C(y)PJ=RDJ=\zeta RJ$ for some $\zeta\in\{1,i,-1,-i\}$.
\end{proof}

\subsection{CSS Syndrome Extraction}
\label{subsec:syndrome-extraction}

Fix registers $L,Q$, a CSS code $\mcQ\subseteq\mcH_Q$, and an
encoding $J:\mcH_L\to\mcH_Q$ onto $\mcQ$. Let
$\mathscr S\coloneqq(g_1,\ldots,g_M)$ be a CSS check presentation of $\mcQ$, with
$M\coloneqq M_X+M_Z$ for integers $M_X,M_Z\ge0$, and put
$I_X\coloneqq[M_X]$ and $I_Z\coloneqq\{M_X+j:j\in[M_Z]\}$.
Call $g_i=X^{h_{X,i}}$ for $i\in I_X$ an \emph{$X$ check} and
$g_i=Z^{h_{Z,i-M_X}}$ for $i\in I_Z$ a \emph{$Z$ check}, using
the rows of the two check matrices. Fix an integer $w\ge1$ with
$w(\mathscr S),\iota(\mathscr S)\le w$, and put
$h\coloneqq24w^3$. Choose a register $A$ of size $M$ disjoint from
$Q$ and a bijection $i\mapsto a_i$ from $[M]$ onto $A$. Use
the increasing bijection unless another is specified. The data
register is $Q$, and $a_i$ is the \emph{ancilla} for check $i$. Put $\Gamma\coloneqq Q\sqcup A$ and
$A_b\coloneqq\{a_i:i\in I_b\}$ for $b\in\{X,Z\}$. Identify $\F_2^A$ with $\F_2^M$ by the indices $i\in[M]$.
Workspace coefficients in this subsection use $Q_0=Q_1=Q$.
The \emph{check-incidence graph} has vertex set $\Gamma$ and
edge set $\{\{q,a_i\}:i\in[M],\ q\in\supp(g_i)\}$.

\begin{lemma}
\label[lemma]{lem:css-syndrome-extraction}
There is a circuit $C_{\rm ext}=(\Gamma,T_{\rm ext})$ of depth
at most $4w+2$ measuring $A$ in its last layer, with no earlier
measurements. Its interaction graph is the check-incidence graph,
which has maximum degree at most $w$.

Let $P_0\in\msP(Q)$, let $\eta$ be a terminal history with
measured word $y\in\F_2^M$, let $\omega$ be a refined record
over $\eta$, and let $\mathbf f$ be a Pauli pattern on $\eta$.
Put $f\coloneqq|\mathbf f|$. For all $u,v\in\F_2^A$, either
$B_{\omega,\mathbf f,u,v}P_0J=0$, or there are
$P\in\msP(Q)$, $z\in\F_2^M$, and $\zeta\in\C$ such that
\begin{equation}
 B_{\omega,\mathbf f,u,v}P_0J=\zeta PJ,
 \qquad y=\operatorname{syn}(P)+z,\qquad |\zeta|=1,
 \label{eq:extraction-branch}
\end{equation}
and
\[
 \operatorname{wt}(P)\le\operatorname{wt}(P_0)+wf,
 \qquad |z|\le(1+2w^2)f\le3w^2f.
\]
\end{lemma}
\begin{proof}
For $i\in[M]$ put $N(i)\coloneqq\supp(g_i)$.
For $b\in\{X,Z\}$, partition the edges incident to $A_b$
into $2w-1$ matchings, possibly empty. In lexicographic order
of $(i,q)$, place $\{a_i,q\}$ in the first matching
whose edges share no endpoint with it. At most $2w-2$ other edges share an endpoint
since check weight and total incidence are at most $w$.

Reset $A$, then apply $H$ on $A_X$. Next apply the following
\emph{couplings}, first type $Z$ and then type $X$, one layer
per matching in order. On $\{a_i,q\}$ use $\mathrm{CX}[(q,a_i)]$
for $i\in I_Z$ and $\mathrm{CX}[(a_i,q)]$ for $i\in I_X$.
Apply $H$ again on $A_X$, then measure $A$. The depth is
$D\coloneqq2(2w-1)+4=4w+2$ and the edges are exactly the
check-incidence edges.

Let $U_j$ be the unitary part of layer $j\in[D]$, with
$U_1=U_D=I_\Gamma$, and put $W\coloneqq U_D\cdots U_1$.
Within each type the couplings commute since no control is a
target. For $y\in\F_2^M$, contracting $a_i$ between
$\ket0$ and $\bra{y_i}$ gives $(I_Q+(-1)^{y_i}g_i)/2$.
Indeed a $Z$ check writes the parity of the bits on $N(i)$,
and an $X$ check contributes
$\frac12\sum_{t\in\F_2}(-1)^{y_it}g_i^t$ by the two Hadamards.
The types use disjoint ancillas and the checks commute, so
\begin{equation}
 (I_Q\otimes\bra y)W(I_Q\otimes\ket{0_A})
  =\prod_{i\in[M]}\frac{I_Q+(-1)^{y_i}g_i}{2}=\Pi_y,\quad
 W(P_0J\otimes\ket{0_A}) =P_0J\otimes\ket{\operatorname{syn}(P_0)}.
 \label{eq:extraction-ideal}
\end{equation}

For $j\in[D]$, put $W_j\coloneqq U_D\cdots U_{j+1}$, with
$W_D\coloneqq I_\Gamma$. If $\mathbf f=(F_1,\ldots,F_D)$, define
\[
 F^\to\coloneqq(W_DF_DW_D^\dagger)\cdots(W_1F_1W_1^\dagger)
       =\zeta_0(F_Q\otimes F_A),
\]
where $F_Q\in\msP(Q)$, $F_A\in\msP(A)$, and $|\zeta_0|=1$.
All suffixes are Clifford, and $F^\to W=F_DU_D\cdots F_1U_1$.
For the reset index $\tau\in\F_2^A$ in $\omega$ we obtain
$K_{\omega,\mathbf f}=P_{A,y}F^\to W K_{A,\tau}$.

Fix $j\in[D]$. For $b\in\{X,Z\}$ let
$\mathsf M_b\in\F_2^{I_b\times Q}$ indicate the type-$b$
couplings remaining after layer $j$. Every row and column has
weight at most $w$. In $W_j$, the first Hadamards remain only
for $j=1$ and the last only for $j<D-1$. Both preserve support.
Write $(x_Q,x_X,x_Z,z_Q,z_X,z_Z)$ for a Pauli label on
$Q,A_X,A_Z$ just before the remaining couplings, identifying
ancillas by check indices. By \Cref{subsec:pauli-stabilizer},
after these couplings the label is
\[
 \begin{aligned}
 x'_Q&=x_Q+\mathsf M_X^\top x_X,
 &x'_X&=x_X,
 &x'_Z&=x_Z+\mathsf M_Zx_Q,\\
 z'_Q&=z_Q+\mathsf M_Z^\top z_Z,
 &z'_X&=z_X+\mathsf M_Xz_Q+\mathsf M_X\mathsf M_Z^\top z_Z,
 &z'_Z&=z_Z.
 \end{aligned}
\]
A one-position Pauli on $Q$ therefore reaches at most one data
position and $w$ ancillas, by total incidence. One on $A_X$
reaches at most $w$ data positions and its own ancilla.
One on $A_Z$ reaches at most $w$ data positions, its own ancilla
and at most $w^2$ further ancillas via
$\mathsf M_X\mathsf M_Z^\top$. Factoring each $F_j$ over its
support and summing these bounds gives
$\operatorname{wt}(F_Q)\le wf$ and $\operatorname{wt}(F_A)\le(1+w^2)f$.

Let $b\in\F_2^M$ be the $X$ label of $F_A$,
$s\coloneqq\operatorname{syn}(P_0)$ and $P\in\msP(Q)$
proportional to $F_QP_0$. The reset, \Cref{eq:extraction-ideal}
and the final measurement give, for some phase $\zeta$,
\[
 B_{\omega,\mathbf f,u,v}P_0J
   =\zeta\mathbf1_{\tau=u}\mathbf1_{v=y}
          \mathbf1_{y=s+b}PJ .
\]
Only checks meeting $\supp(F_Q)$ can have nonzero syndrome.
Thus for a nonzero coefficient, $z\coloneqq b+\operatorname{syn}(F_Q)$
satisfies $y=\operatorname{syn}(P)+z$ and
\[
 \operatorname{wt}(P)\le\operatorname{wt}(P_0)+wf,\qquad
 |z|\le\operatorname{wt}(F_A)+w\operatorname{wt}(F_Q)
      \le(1+2w^2)f\le3w^2f .
\]
\end{proof}

\begin{proposition}
\label[proposition]{prop:css-syndrome-correction}
For each $y\in\F_2^M$ one can append six layers of gates from
$\{H,S\}$ on $Q$ after outcome $y$ of $C_{\rm ext}$, implementing
a unitary proportional to $C(y)\otimes I_A$. The resulting
circuit $C_{\rm rec}=(\Gamma,T_{\rm rec})$ has depth at most
$4w+8$ and uses the same interaction graph. Let $p\ge0$ be an integer,
let $P_0\in\msP(Q)$, and let $\eta$ be a terminal history whose
extraction outcome is $y\in\F_2^M$. For every refined record
$\omega$ over $\eta$, every Pauli pattern $\mathbf f$ with
$\|\mathbf f\|_{\max}\le p$, and all $u,v\in\F_2^A$ such that
$B_{\omega,\mathbf f,u,v}P_0J\ne0$, there is a factorization
\begin{equation}
 B_{\omega,\mathbf f,u,v}P_0J
       =\zeta R_1C(y)PJ,\qquad |\zeta|=1,
 \label{eq:extraction-corrected-branch}
\end{equation}
where $P,R_1\in\msP(Q)$ and $\zeta\in\C$ satisfy
$\operatorname{wt}(P)\le\operatorname{wt}(P_0)+hp$,
$|y-\operatorname{syn}(P)|\le hp$, and $\operatorname{wt}(R_1)\le hp$.
\end{proposition}
\begin{proof}
Write $C(y)$ up to phase as $X^xZ^z$ for $x,z\in\F_2^Q$.
Apply $S^2$ on $\supp(z)$, then $HS^2H$ on $\supp(x)$,
in six layers since $S^2=Z$ and $HZH=X$.
Moving the six pattern factors through the remaining one-position
Clifford gates gives, up to phase, $R_1\otimes F'_A$ with $R_1\in\msP(Q)$,
$F'_A\in\msP(A)$ and
$\operatorname{wt}(R_1)\le6p$. The measured register was projected
onto $\ket y$, so the workspace contraction contributes
$\bra v F'_A\ket y$, zero or a phase. Thus
\Cref{eq:extraction-branch} gives
\Cref{eq:extraction-corrected-branch} on every nonzero branch.

The extraction faults have total weight $f\le(4w+2)p\le6wp$.
Hence $\operatorname{wt}(P)-\operatorname{wt}(P_0)\le6w^2p$ and
$|y-\operatorname{syn}(P)|\le18w^3p$. All three bounds are
at most $hp$, and no edges are added.
\end{proof}

\subsection{Unitary Operations}
\label{subsec:unitary-recovery}

\begin{lemma}
\label[lemma]{lem:unitary-error-spread}
Let $Q$ be a register, let $D\ge0$ and $b\in\{1,2,3\}$ be
integers, and let $C_U$ be a unitary circuit on $Q$ of depth $D$
whose gates have arity at most $b$. For $j\in[D]$ write
$U_j$ for its $j$th layer operator and put $U\coloneqq U_{C_U}=U_D\cdots U_1$. For
$P_0\in\msP(Q)$ and $\mathbf f=(F_1,\ldots,F_D)\in\msP(Q)^D$, put
\[
 U^{\mathbf f}\coloneqq F_DU_D\cdots F_1U_1,\qquad
 f\coloneqq\sum_{j=1}^D\operatorname{wt}(F_j),\qquad g\coloneqq b^D.
\]
There are coefficients $a_R\in\C$ such that
\[
 U^{\mathbf f}P_0
   =\sum_{R\in\msP_{\le g(\operatorname{wt}(P_0)+f)}(Q)}a_RRU.
\]
For $D=0$, one has $U^{\mathbf f}=U=I_Q$, $f=0$, and $g=1$.
\end{lemma}
\begin{proof}
Put $A_0\coloneqq P_0$ and $A_j\coloneqq F_jU_jA_{j-1}U_j^\dagger$
for $j\in[D]$. A layer of disjoint gates of arity at most $b$
enlarges a support of size $t$ to at most $bt$ positions, since
only gates meeting it contribute. Thus $U^{\mathbf f}P_0=A_DU$
and $A_D$ has a support of size at most
\[
 b^D\operatorname{wt}(P_0)+\sum_{j=1}^D b^{D-j}\operatorname{wt}(F_j)
       \le g(\operatorname{wt}(P_0)+f).
\]
Apply \Cref{lem:pauli-error-span}.
\end{proof}

\begin{theorem}[Recovery after a unitary circuit]
\label{thm:unitary-recovery}
Fix registers $Q,L_{\rm in},L_{\rm out}$ with $|Q|=n$, and let
$J_{\mathrm{in}}:\mcH_{L_{\mathrm{in}}}\to\mcH_Q$ and
$J_{\mathrm{out}}:\mcH_{L_{\mathrm{out}}}\to\mcH_Q$ be
Clifford encodings of stabilizer codes. Let
$V:\mcH_{L_{\mathrm{in}}}\to\mcH_{L_{\mathrm{out}}}$ be an
isometry. Let $D\ge0$ be an integer and let $C_U$ be a unitary
circuit on $Q$ of depth $D$, with gate arity at most
$b\in\{1,2,3\}$. Put $U\coloneqq U_{C_U}$ and suppose
$UJ_{\mathrm{in}}=J_{\mathrm{out}}V$.
Fix an interaction graph for $C_U$ and a CSS check presentation
of the output code with $M$ checks, check weight and total
incidence at most an integer $w\ge1$, and syndrome filling
constant at most a real $a\ge0$. Put
$g\coloneqq b^D$, $h\coloneqq24w^3$, and $\kappa\coloneqq\kappa(a,w)=(2a+1)h$.
Take a register $A$ of $M$ check ancillas disjoint from $Q$
and put $\Gamma\coloneqq Q\sqcup A$. Extend $C_U$ to $\Gamma$
by the identity on $A$ and append the recovery of
\Cref{prop:css-syndrome-correction}. The resulting circuit $C$
has width $n+M$ and depth at most $D+4w+8$. Its
graph is the union of the given graph for $C_U$ and the
check-incidence graph, increasing maximum degree by at most $w$.

For integers $s,p\ge0$ put $r\coloneqq\lfloor\kappa p\rfloor$ and assume
$2s<d(\im J_{\rm in})$ and $2gs+(2gD+2\kappa)p<d(\im J_{\rm out})$.
Use $Q_0=Q_1=Q$ for the workspace coefficients. For every terminal
history $\eta\in Z(C)$, refined record $\omega$ over $\eta$,
pattern $\mathbf f$ on $\eta$ with $\|\mathbf f\|_{\max}\le p$,
words $u,v\in\F_2^A$ and
$P_0\in\msP_{\le s}(Q)$,
\begin{equation}
 B_{\omega,\mathbf f,u,v}P_0J_{\rm in}
           \in\mcE_r(Q)J_{\rm out}V.
 \label{eq:unitary-recovery-coefficient}
\end{equation}
\end{theorem}
\begin{proof}
By \Cref{lem:unitary-error-spread}, the unitary circuit on $Q$
implements $V$ under $J_{\rm in},J_{\rm out}$ from radius $s$
to $g(s+Dp)$ at budget $p$, since $UJ_{\rm in}=J_{\rm out}V$ and
the pattern has total weight at most $Dp$.
By \Cref{lem:round-padding,prop:instrument-composition} it suffices
to show that the recovery implements the identity from this
radius to $r$ under $J_{\rm out}$ at both endpoints.
By \Cref{prop:css-syndrome-correction}, for the
recorded syndrome $y$, every nonzero contribution
is proportional to $R_1C(y)PJ_{\rm out}$, where
$\operatorname{wt}(P)\le g(s+Dp)+hp$, $|y-\operatorname{syn}(P)|\le hp$, and
$\operatorname{wt}(R_1)\le hp$.
Consequently
\[
 2\operatorname{wt}(P)+4a|y-\operatorname{syn}(P)|
 \le 2gs+(2gD+2\kappa)p<d(\im J_{\rm out}).
\]
Choose a finite $d$ strictly above the middle bound and at most
$d(\im J_{\rm out})$. By \Cref{lem:reported-syndrome-correction},
$C(y)PJ_{\rm out}$ is proportional to $P'J_{\rm out}$ for
$P'\in\msP(Q)$ with
$\operatorname{wt}(P')\le2ahp$. The integer weight of $R_1P'$
is at most $\lfloor(2a+1)hp\rfloor=r$, proving
\Cref{eq:unitary-recovery-coefficient}.
\end{proof}

\subsection{Repeated Recovery}
\label{subsec:css-memory}

The case $D=0$ of \Cref{thm:unitary-recovery} is a memory at rest. Its
output radius does not depend on its input radius, so recovery can be
repeated indefinitely.

\begin{corollary}[Repeated recovery]
\label[corollary]{cor:repeated-recovery}
In \Cref{thm:unitary-recovery} take $D=0$, $J_{\rm in}=J_{\rm out}=J$
for a Clifford encoding $J:\mcH_L\to\mcH_Q$ of a CSS code $\mcQ$, and
$V=I_L$. Write $C_{\rm rec}$ for the resulting circuit on
$\Gamma=Q\sqcup A$, of depth at most $4w+8$ on the check-incidence
graph, and let $d>0$ be a lower bound for $d(\mcQ)$. The circuit and
graph depend only on the ordered registers $Q,A$, the check
presentation and $w$. Let $s,p\ge0$ be integers with
$2s+2\kappa p<d$ and put $r\coloneqq\lfloor\kappa p\rfloor$. Then
$C_{\rm rec}$ implements $I_L$ under $J,J$ from radius $s$ to radius
$r$ at budget $p$. If also $4\kappa p<d$, so does
$C_{\rm rec}^{(t)}$ for every integer $t\ge1$, with depth at most
$t(4w+8)$ on the same graph.

Consequently, let $C$ be any of these circuits, $E$ a
finite-dimensional Hilbert space and $\mcA$ a budget-$p$ adversary on
$C$ with environment $E$, and put $F\coloneqq\mcH_A\otimes E$. For
every $\eta\in Z(C)$,
\[
 \mcT_{C,\eta}^{\mcA}\bigl(\End(\mcQ_s\otimes F)\bigr)
       \subseteq\End(\mcQ_r\otimes F),
 \qquad\text{and}\qquad
 \mathsf D_{J,F}\circ\mcT_{C}^{\mcA}=\mathsf D_{J,F}
 \quad\text{on }\End(\mcQ_s\otimes F).
\]
\end{corollary}
\begin{proof}
By \Cref{thm:unitary-recovery} with $g=1$, whose hypotheses follow from
$2s+2\kappa p<d$, one round implements $I_L$ from radius $s$ to $r$.
Under $4\kappa p<d$ it also implements $I_L$ at radius $r$, since
$2r+2\kappa p\le4\kappa p$. Hence \Cref{prop:instrument-composition}
gives the same initial and final radii for $t$ rounds, with depth at
most $t(4w+8)$ on the same graph. Since $2s,2r<d$, the one-outcome
case of \Cref{lem:instrument-normalization} gives the two displayed
assertions in both cases.
\end{proof}

\section{Bell Measurements and Transfer}
\label{sec:bell-transfer}

This section constructs the interface between the memory and the
processor. In \Cref{thm:robust-bell} we start with two unrelated CSS
codes. If the second has at least twice as many logical qubits as the
first has physical qubits, we can choose a Clifford subcode of the
second matched to the first. On these encodings a depth-three circuit
realizes a destructive logical Bell measurement whose raw records for
different Bell outcomes are far apart. The circuit consists of two layers of
Clifford gates on disjoint pairs and single positions followed by one
layer of measurements. \Cref{cor:bell-transfer} turns this measurement
into teleportation of encoded data between the two codes. The lemmas
on pivots (\Cref{lem:css-pivots,lem:pivot-estimate}) and on destructive
readout (\Cref{lem:corrected-batch-branches}) are used again for the
phase reference in \Cref{sec:phase-references}. The rest of the section
is needed only for the memory architecture of
\Cref{sec:prescribed-redundancy}.

Fix an integer $k\ge1$ and disjoint ordered registers $A,B$ of
size $k$. Identify their coordinates with $[k]$ in order. For
$\beta\in V_{[k]}$, let $P_\beta\in\msP([k])$ be the unsigned
Pauli of label $\beta$. Define the \emph{Bell vectors} in
$\mcH_A\otimes\mcH_B$ by
\[
 \ket{\Phi_0}\coloneqq2^{-k/2}\sum_{x\in\F_2^{[k]}}\ket x_A\otimes\ket x_B,
 \qquad
 \ket{\Phi_\beta}\coloneqq(P_\beta\otimes I_B)\ket{\Phi_0}.
\]
These form an orthonormal basis since for $\alpha,\beta\in V_{[k]}$
we have $\langle\Phi_\alpha|\Phi_\beta\rangle
=2^{-k}\Tr(P_\alpha^\dagger P_\beta)=\mathbf1_{\alpha=\beta}$.
The \emph{destructive Bell instrument} is readout in this basis,
with branch operator $\bra{\Phi_\beta}$ at $\beta$.

Call a partition $\mathcal B$ of a register $\Gamma$ a
\emph{batch partition} and each part a \emph{batch}. The \emph{batch distance} is Hamming
distance with one coordinate per batch. For $y,z\in\F_2^\Gamma$ and
nonempty $\mathcal U,\mathcal V\subseteq\F_2^\Gamma$, put
\[
 d_{\mathcal B}(y,z)\coloneqq|\{Q\in\mathcal B:y|_Q\ne z|_Q\}|,\qquad
 d_{\mathcal B}(\mathcal U,\mathcal V)
   \coloneqq\min_{y\in\mathcal U,\,z\in\mathcal V}d_{\mathcal B}(y,z).
\]

Call a layer with no reset or measurement and a Clifford unitary
on its register a \emph{Clifford layer}.

\begin{theorem}
\label{thm:robust-bell}
Let $Q_A,Q_B$ be disjoint registers of sizes $m,n$ with CSS codes
$\mcQ_A,\mcQ_B$, respectively. Put $k\coloneqq k(\mcQ_A)$,
$K\coloneqq k(\mcQ_B)$ and $d\coloneqq d(\mcQ_A)$.
Let $A,\widetilde B$ be disjoint ordered copies of $[k],[K]$
with CSS encodings
\[
 J_A:\mcH_A\to\mcH_{Q_A},\qquad
 J_B:\mcH_{\widetilde B}\to\mcH_{Q_B}
\]
onto these codes. Suppose $k\ge1$ and $K\ge2m$.
Put $\Gamma\coloneqq Q_A\sqcup Q_B$ and
$\Delta\coloneqq d^2/(64n)$. Let $B$ be the first $k$ positions
of $\widetilde B$. Write $\iota_{k,K}:\mcH_B\to\mcH_{\widetilde B}$
for the isometry appending zeros on $\widetilde B\setminus B$.

There are a Clifford unitary $V$ on $\mcH_{\widetilde B}$,
a batch partition $\mathcal B$ of $\Gamma$ into pairs and singletons,
and a circuit $C_{\rm Bell}$ on $\Gamma$ with the following properties.
\begin{enumerate}
\item \emph{Matched encoding.}
The isometry
\[
 J_{B'}\coloneqq J_B V\iota_{k,K}:\mcH_B\to\mcH_{Q_B}
\]
is a Clifford encoding onto a stabilizer subcode $\mcQ_{B'}$ of
$\mcQ_B$ with $d(\mcQ_{B'})\ge d(\mcQ_B)$.
\item \emph{Circuit.}
The circuit consists of two Clifford layers with gates confined to
individual batches and one layer with identity unitary measuring
$\Gamma$. It has no resets and uses an interaction graph of
maximum degree one. Put $T\coloneqq D(C_{\rm Bell})=3$, let $W$
be the product of the unitaries in execution order, and put
$J_{\rm m}\coloneqq J_A\otimes J_{B'}$.
\item \emph{Separation of records.}
For each $\beta\in V_{[k]}$ the set
\[
 \mathcal Y_\beta\coloneqq
   \{y\in\F_2^\Gamma:\bra y WJ_{\rm m}\ket{\Phi_\beta}\ne0\}
\]
is nonempty. For distinct $\alpha,\beta\in V_{[k]}$ one has
\begin{equation}
 d_{\mathcal B}(\mathcal Y_\alpha,\mathcal Y_\beta)>\Delta .
 \label{eq:bell-record-distance}
\end{equation}
\item \emph{Decoding.}
For each $y\in\F_2^\Gamma$ let $\operatorname{dec}(y)$ be the
lexicographically first minimizer of
$\beta\mapsto d_{\mathcal B}(\{y\},\mathcal Y_\beta)$, ordering
$(x,z)\in V_{[k]}$ by the coordinates of $x$ then $z$, with $0<1$.
For each such $y$ and each Pauli $P$ on $\Gamma$ meeting fewer
than $\Delta/2$ batches, there exists $b_{y,P}\in\C$ such that
\begin{equation}
 \bra y WPJ_{\rm m}=b_{y,P}\bra{\Phi_{\operatorname{dec}(y)}}.
 \label{eq:bell-pauli-branch}
\end{equation}
\item \emph{Instrument.}
For $y\in\F_2^\Gamma$ write $\eta_y$ for the terminal history
with record $y$. For every $\beta\in V_{[k]}$, on
$\End(\mcH_A\otimes\mcH_B)$,
\[
 \sum_{y:\operatorname{dec}(y)=\beta}
     \Tr_{\mcH_\Gamma}\circ\Phi_{C_{\rm Bell},\eta_y}\circ\Ad_{J_{\rm m}}
    =\Ad_{\bra{\Phi_\beta}} .
\]
\end{enumerate}
The partition, circuit, decoder and signed Pauli action of $V$
are computable from the CSS encodings.
\end{theorem}

The proof of \Cref{thm:robust-bell} is given in
\Cref{subsec:bell-criterion}. The condition $K\ge 2m$ lets us
reserve two possible partners for each physical memory qubit.

\subsection{Measurements on Pairs and Singletons}
\label{subsec:bell-batches}

The measurements used for transfer and phase reference preparation
apply a bounded-depth Clifford circuit within pairs and singletons,
then read out every position.

\begin{definition}
\label[definition]{def:batch-measurement}
Let $\mathcal B$ partition a register $Q$ into ordered pairs and
singletons. A \emph{batch measurement} first applies the tensor
product $W$ of the following unitaries, one per batch, then
measures $Q$ in the computational basis. On a singleton choose
one of the Paulis $X,Y,Z$, with respective unitaries
$H,HS^\dagger,I_1$. On a pair $(i,j)$ use
$H_i\mathrm{CX}[(i,j)]$. For each position $i\in Q$, define
the \emph{measured Pauli} $M_i\coloneqq W^\dagger Z_iW$ with
label $m_i\in V_Q$. The \emph{record shift} is the linear map
$\pi:V_Q\to\F_2^Q$ given, for $v\in V_Q$ and $i\in Q$, by
$\pi(v)_i\coloneqq[v,m_i]$.
\end{definition}

On a singleton $M_i$ is the selected Pauli. On a pair $(i,j)$
the conjugation identities of \Cref{subsec:pauli-stabilizer} give
$M_i=X_iX_j$ and $M_j=Z_iZ_j$.
For a Pauli $P$ with label $v$ let $\operatorname{supp}_{\rm b}(P)$
be the set of batches meeting $\supp(P)$. For a word $y\in\F_2^Q$
put $|y|_{\rm b}\coloneqq d_{\mathcal B}(y,0)$.

\begin{lemma}
\label[lemma]{lem:batch-clifford}
For a batch measurement on $Q$, a Pauli $P$ on $Q$ with label
$v$, and $y\in\F_2^Q$, there is a phase $\zeta_{P,y}$ such that
\begin{equation}
 \bra y WP=\zeta_{P,y}\bra{y+\pi(v)}W,\qquad
 |\pi(v)|_{\rm b}\le|\operatorname{supp}_{\rm b}(P)|.
 \label{eq:batch-projectors}
\end{equation}
On a pair $(i,j)$ the bra for the record $(z,x)$ is, up to phase,
$\bra{\Phi_{(x,z)}}$ on $i,j$. The measurement uses at most five
layers, or at most three if no singleton uses $Y$.
\end{lemma}
\begin{proof}
The Pauli $WPW^\dagger$ has $X$ label $\pi(v)$ by commutation
with the $Z_i$, and is supported within the batches meeting
$\supp(P)$. This gives \Cref{eq:batch-projectors}.
On $i,j$, $\ket{\Phi_0}$ is fixed by $X_iX_j,Z_iZ_j$, and
$P_{(x,z)}$ on $i$ shifts the two bits by $(z,x)$.
Use $S^\dagger=S^3$ and run all batches in parallel, inserting
identities as necessary before the measurement layer.
\end{proof}

\begin{lemma}
\label[lemma]{lem:css-pivots}
Let $J:\mcH_L\to\mcH_Q$ be a CSS encoding for
$B_0\le A_0\le\F_2^Q$. Put $n\coloneqq |Q|$, $K\coloneqq|L|$
and $S_0\coloneqq B_0\oplus A_0^\perp$, the stabilizer label space.
There are disjoint \emph{pivot sets} $I_Z,I_X\subseteq Q$ such
that restriction gives isomorphisms
$B_0\to\F_2^{I_Z}$ and $A_0^\perp\to\F_2^{I_X}$.
Put $I\coloneqq I_Z\sqcup I_X$ and $F\coloneqq Q\setminus I$,
the set of \emph{free positions}. Then $|F|=K$.
For a batch measurement with singleton $Z$ on $I_Z$ and singleton
$X$ on $I_X$, the shift on the pivots is an isomorphism
$\lambda:S_0\to\F_2^I$ given by $\lambda(b,z)\coloneqq(b|_{I_Z},z|_{I_X})$.
There is a real Clifford unitary $U:\mcH_L\to\mcH_F$ induced by a
binary linear isomorphism such that
\begin{equation}
 (\bra{0_{I_Z}}\otimes\bra+^{\otimes I_X}\otimes I_F)J
       =2^{-|I|/2}U .
 \label{eq:pivot-contraction}
\end{equation}
\end{lemma}
\begin{proof}
Choose $I_Z$ indexing a coordinate basis of $B_0^\vee$.
No nonzero word of $A_0^\perp$ is supported there since $B_0$
projects onto $\F_2^{I_Z}$. Thus we can choose $I_X$ indexing
a coordinate basis of $(A_0^\perp)^\vee$ outside $I_Z$.
This gives $|I|=n-K$ and the stated shift by commutation.

For $x\in\F_2^L$ the coset labeled by $x$ has a unique word $a_x$
vanishing on $I_Z$ by bijectivity of restriction on $B_0$. This choice is linear. If $a_x|_F=0$, then
$a_x\in A_0$ is supported on $I_X$, so $a_x=0$ since $A_0^\perp$
projects onto $\F_2^{I_X}$. Thus $x\mapsto a_x|_F$ is an isomorphism
by dimension, computable by elimination.
Put $U\ket x\coloneqq\ket{a_x|_F}$, a real Clifford by
\Cref{subsec:css-codes}. The contraction on $I_Z$ selects $a_x$
with coefficient $|B_0|^{-1/2}=2^{-|I_Z|/2}$ and that on $I_X$
contributes $2^{-|I_X|/2}$.
\end{proof}

In any batch measurement on a register containing $Q$ that uses
these pivot singletons, extend labels on $Q$ by zero. For record $y$ put $u\coloneqq\lambda^{-1}(y|_I)$. Since the
stabilizer of label $u$ fixes $\im J$, \Cref{eq:batch-projectors}
preserves the contraction on this image up to phase when replacing
$y$ by
\begin{equation}
 y'\coloneqq y+\pi(u),\qquad y'|_I=0.
 \label{eq:pivot-reduction}
\end{equation}
\subsection{Separation of Records}
\label{subsec:bell-separation}

\begin{lemma}
\label[lemma]{lem:pivot-estimate}
Fix integers $1\le q\le n$ and $0\le h\le n$, a finite set $S_0$
and a bijection $\lambda:S_0\to\F_2^{[h]}$.
Let $\Omega$ be a finite nonempty set with uniform probability.
For each $u\in S_0$ fix an integer $j(u)\ge0$ and a function
$D_u:\Omega\to\mathbb R$.
Suppose for each fixed $u$ the functions
$B_{u,i}:\Omega\to\{0,1\}$ for $i\in[j(u)]$ are independent,
each equal to one with probability at least $1/4$, and satisfy
\[
 D_u\ge|\lambda(u)|+\max\{q-j(u),0\}
                +\sum_{i=1}^{j(u)} B_{u,i}.
\]
Then there is a choice with $D_u>q^2/(64n)$ for all $u\in S_0$.
\end{lemma}
\begin{proof}
Put $\theta\coloneqq q/(16n)$ and $f\coloneqq(3+\theta)/4$, so
$0<\theta\le1/16$ and $\theta\le f<1$. For $u\in S_0$ and $i\in[j(u)]$,
$\EE[\theta^{B_{u,i}}]\le f$. Since
$\theta^{\max\{q-j(u),0\}}f^{j(u)}\le f^q$, independence for fixed $u$
and the bijection give
\[
 \EE\left[\sum_{u\in S_0}\theta^{D_u}\right]
 \le f^q\sum_{u\in S_0}\theta^{|\lambda(u)|}
 =f^q(1+\theta)^h\le f^q(1+\theta)^n .
\]
Using the natural logarithm and $\log(1+x)\le x$ for $x>-1$,
\[
 \log\bigl(f^q(1+\theta)^n\bigr)
 \le-q(1-\theta)/4+n\theta\le-11q/64
 <-q/8<\frac{q^2}{64n}\log \theta.
\]
The last step uses $\theta\log \theta\ge-1/e>-1/2$. Choose a point at
which the sum is at most its mean. Then every summand is less
than $\theta^{q^2/(64n)}$.
\end{proof}

In \Cref{thm:robust-bell} let $S_A,S_B$ be the stabilizer label
spaces and use $I_Z,I_X,I,F,\lambda,U$ of \Cref{lem:css-pivots}
for $J_B$. Write $(a,u)$ for the joint label on $Q_A\sqcup Q_B$.

\begin{proposition}
\label[proposition]{prop:bell-batch-construction}
There is a batch measurement on $\Gamma$ using
the specified pivots and pairing each position of $Q_A$ with
one position of $F$, with $Q_A$ first. All other positions
are singletons measured in $X$ or $Z$. For every $a\in V_{Q_A}$
of weight at least $d$ and every $u\in S_B$, its record shift
satisfies
\begin{equation}
 |\pi(a,u)|_{\rm b}>\Delta .
 \label{eq:bell-character-separation}
\end{equation}
\end{proposition}
\begin{proof}
Since $K\ge2m$, assign two distinct free positions to each
position of $Q_A$ without reuse. Independently for each
assignment, choose one position uniformly to pair with the
position of $Q_A$ and measure the other in an independently
uniform choice of $X,Z$. Use $Z$ on the remaining $K-2m$ positions.

Fix $u\in S_B$. In each of the $j(u)$ assignments meeting
$\supp(u)$ the singleton has nonzero label with probability at
least $1/2$, then shifts with probability at least $1/2$ since
one of $X,Z$ anticommutes. These shift indicators are independent.
For $\operatorname{wt}(a)\ge d$, at least $\max\{d-j(u),0\}$
pairs have nonzero first label and zero second label, hence shift.
Counting also the $|\lambda(u)|$ pivot shifts shows that
\[
 D_u\coloneqq\min_{a\in V_{Q_A}:\operatorname{wt}(a)\ge d}
                          |\pi(a,u)|_{\rm b}
\]
satisfies \Cref{lem:pivot-estimate} with $q=d$, $h=n-K$,
since $1\le d\le m$ for $k\ge1$. Find the distance and a choice
with $64nD_u>d^2$ for all $u$ by enumeration.
\end{proof}

\subsection{Matching the Two Logical Registers}
\label{subsec:bell-criterion}

\begin{proof}[Proof of \Cref{thm:robust-bell}]
Use \Cref{prop:bell-batch-construction} and
\Cref{lem:batch-clifford}. The only edges are the disjoint pairs.
Order the paired free positions $F_1$ by their partners in $Q_A$
and put $F_2\coloneqq F\setminus F_1$. Identify $\widetilde B$
in order with $F_1\sqcup F_2$. On $F_1$ choose a Clifford extension
$C_1$ of the copy $J_A^{(1)}:\mcH_B\to\mcH_{F_1}$ of $J_A$ by
\Cref{subsec:css-codes}. On $F_2$ apply Hadamards on the $X$
singletons, giving a Clifford $C_2$. Put
$\ket\omega\coloneqq C_2\ket{0_{F_2}}$. For $\psi\in\mcH_B$,
\[
 V\coloneqq U^\dagger(C_1\otimes C_2),\qquad
 V\iota_{k,K}\psi=U^\dagger(J_A^{(1)}\psi\otimes\ket\omega).
\]
Prepending $V$ on the logical inputs of a Clifford extension
of $J_B$ and fixing its last $K-k$ logical inputs to zero gives
$J_{B'}$. The stabilizer subcode distance bound follows by
\Cref{lem:code-products-subcodes}.

For $a\in V_{Q_A}$ let $P_a$ denote its unsigned Pauli on $Q_A$.
For $\beta\in V_{[k]}$ take a physical representative $D_\beta$
of $P_\beta$ under $J_A$ and write $a_\beta$ for its label.
We claim that
\begin{equation}
 \mathcal Y_\beta
   =\{\pi(a_\beta+s,u):s\in S_A,\ u\in S_B\}.
 \label{eq:bell-annihilator}
\end{equation}
At zero pivot bits, \Cref{eq:pivot-contraction} replaces $J_{B'}$
by $2^{-|I|/2}J_A^{(1)}\otimes\ket\omega$, so the record on $F_2$
must vanish. The remaining records are exactly $\pi(a,0)$ for
$a\in V_{Q_A}$, with bra $\bra{\Phi_a}$ on $Q_A,F_1$ up to phase
by \Cref{lem:batch-clifford}. Since $J_A$ is real and
$D_\beta J_A=J_A P_\beta$,
\[
 \begin{aligned}
 \bra{\Phi_a}(J_A\otimes J_A^{(1)})\ket{\Phi_\beta}
 &=2^{-(m+k)/2}
       \sum_{x\in\F_2^{Q_A}}\sum_{y\in\F_2^{[k]}}
       \bra x P_a^\dagger J_A P_\beta\ket y\bra x J_A\ket y\\
 &=2^{-(m+k)/2}\Tr(P_\beta J_A^\dagger P_a^\dagger J_A)
 =2^{-(m+k)/2}\Tr(P_a^\dagger D_\beta\Pi_{\mcQ_A}).
 \end{aligned}
\]
In \Cref{eq:stabilizer-projector} exactly one term contributes to
this trace if $a+a_\beta\in S_A$, and none otherwise.
The shifts $\pi(0,u)$ for $u\in S_B$ preserve nonvanishing and
reach every pivot record by \Cref{eq:pivot-reduction}, proving
\Cref{eq:bell-annihilator}.

For $\alpha\ne\beta$ the label $a_\alpha+a_\beta$ lies in
$S_A^{\perp_{\rm s}}\setminus S_A$, since the product of the
representatives preserves the code and acts as the nonscalar logical
Pauli $P_\alpha P_\beta$. Thus each difference of records from
the two sets is $\pi(a,u)$ with $a\in S_A^{\perp_{\rm s}}\setminus S_A$
and $u\in S_B$. In particular $\operatorname{wt}(a)\ge d$,
and \Cref{eq:bell-character-separation} proves
\Cref{eq:bell-record-distance}.

At each record $y$ at most one coefficient in the Bell basis
is nonzero, and then the decoder selects its index. Hence
\begin{equation}
 \bra y WJ_{\rm m}
    =c_y\bra{\Phi_{\operatorname{dec}(y)}},\qquad
 c_y\coloneqq\bra y WJ_{\rm m}\ket{\Phi_{\operatorname{dec}(y)}}.
 \label{eq:ideal-bell-bra}
\end{equation}
Since $WJ_{\rm m}$ is isometric, for every $\beta\in V_{[k]}$,
\[
 \sum_{y:\operatorname{dec}(y)=\beta}|c_y|^2
    =\sum_{y\in\F_2^\Gamma}|\bra y WJ_{\rm m}\ket{\Phi_\beta}|^2=1.
\]
Tracing out $\ket y$ and grouping by the decoder therefore gives
the claimed instrument. For $P$ of label $v$ meeting fewer than
$\Delta/2$ batches put $y'\coloneqq y+\pi(v)$.
By \Cref{eq:batch-projectors}, $d_{\mathcal B}(y,y')<\Delta/2$,
so separation forces $\operatorname{dec}(y)=\operatorname{dec}(y')$
whenever $c_{y'}\ne0$. Thus \Cref{eq:ideal-bell-bra} yields
\Cref{eq:bell-pauli-branch} with $b_{y,P}\coloneqq\zeta_{P,y}c_{y'}$.
All data are computable by \Cref{eq:bell-annihilator} and the
Clifford constructions above.
\end{proof}

\subsection{Destructive Readout and Correction}
\label{subsec:bell-coherent-faults}

\begin{lemma}
\label[lemma]{lem:corrected-batch-branches}
Let $Q_0,Q_{\rm m},Q_{\rm s}$ be subsets of a register $\Gamma$
with $Q_{\rm m},Q_{\rm s}$ disjoint. For $i\in\{0,\mathrm m,\mathrm s\}$
let $J_i:\mcH_{L_i}\to\mcH_{Q_i}$ be isometries, with
$L_{\rm m},L_{\rm s}$ disjoint. Fix integers $p,r_0,r\ge0$.
Let $Z$ be a nonempty finite set. Suppose a circuit $C$ on $\Gamma$
with outcome function $\chi:Z(C)\to Z$ implements the family $\{V_\tau:\mcH_{L_0}\to\mcH_{L_{\rm m}\sqcup L_{\rm s}}\}_{\tau\in Z}$
under $J_0,J_{\rm m}\otimes J_{\rm s}$ from radius $r_0$ to
radius $r$ at budget $p$.

Append a batch measurement on $Q_{\rm m}$ of depth $T$ with
unitary $W$ before its final measurement. Use only Clifford
layers with gates contained in batches before this last layer,
which has identity unitary. There are no resets in the appended
layers. For each $\tau\in Z$ and record
$y\in\F_2^{Q_{\rm m}}$, append six layers of one-position
Clifford gates on $Q_{\rm s}$ with product $C_{\tau,y}$,
using $\tau$ given by $\chi$ and allowing identity layers.
All other positions are idle in these appended layers.
Let $U:\mcH_{L_0}\to\mcH_{L_{\rm s}}$ be a linear map.
Suppose for every such $\tau,y$ and every Pauli $P$ on
$Q_{\rm m}$ meeting at most $r+Tp$ batches,
\begin{equation}
 (\bra y WPJ_{\rm m}\otimes C_{\tau,y}J_{\rm s})V_\tau
               \in\C J_{\rm s}U .
 \label{eq:corrected-batch-contraction}
\end{equation}
Then the concatenated circuit, with all histories assigned to
one outcome, implements $U$ under $J_0,J_{\rm s}$ from radius
$r_0$ to radius $r+(T+6)p$ at budget $p$.
\end{lemma}
\begin{proof}
Fix a refined record over a terminal history, a pattern $\mathbf f$
with $\|\mathbf f\|_{\max}\le p$, workspace words and $P_0\in\msP_{\le r_0}(Q_0)$.
Insert the workspace basis as in \Cref{prop:instrument-composition}.
By \Cref{eq:pauli-coefficient-condition,lem:pauli-error-span},
the prefix coefficient on $P_0J_0$ is a linear combination of
$(P'J_{\rm m}\otimes R'J_{\rm s})V_\tau$ with Paulis on
$Q_{\rm m},Q_{\rm s}$ of total weight at most $r$.
The intermediate workspace stays idle, contributing only scalars.

Write $P_j,R_j$ for the two data factors of the pattern at
appended layer $j\in[T+6]$, on $Q_{\rm m},Q_{\rm s}$ in that order.
Let $W_j$ be the product of the first $j$ measurement unitaries
for $j\in[T]$, with $W_T=W$. Moving each measured-register fault
back through its prefix gives the Pauli
\[
 P\coloneqq(W_T^\dagger P_TW_T)\cdots(W_1^\dagger P_1W_1)P',
 \qquad
 |\operatorname{supp}_{\rm b}(P)|
 \le\operatorname{wt}(P')+\sum_{j=1}^T\operatorname{wt}(P_j)
 \le r+Tp .
\]
Each conjugation preserves batch support. The product before
projection is $WP$. The output workspace bra contracts
$P_{T+6}\cdots P_{T+1}\ket y$ to a scalar.
On $Q_{\rm s}$ commute $R'$ and the $R_j$ forward through the
remaining one-position Clifford gates. This gives $RC_{\tau,y}$
for a Pauli $R$ with
$\operatorname{wt}(R)\le\operatorname{wt}(R')+\sum_{j=1}^{T+6}
\operatorname{wt}(R_j)\le r+(T+6)p$.
Thus \Cref{eq:corrected-batch-contraction} puts each term in the
required space,
\begin{equation}
 R(\bra y WPJ_{\rm m}\otimes C_{\tau,y}J_{\rm s})V_\tau
       \in\mcE_{r+(T+6)p}(Q_{\rm s})J_{\rm s}U .
 \label{eq:corrected-batch-kraus}
\end{equation}
\end{proof}

\subsection{Transfer}
\label{subsec:bell-transfer}

\begin{corollary}
\label[corollary]{cor:bell-transfer}
Take the registers, encodings, measurement and $\Delta$ of
\Cref{thm:robust-bell}. Let $R,L$ be further logical registers
with $|R|=k$, disjoint from one another and from $A,B$.
Let $J_R:\mcH_R\to\mcH_{Q_R}$ be a Clifford encoding and
$J_L:\mcH_L\to\mcH_{Q_L}$ an isometry on disjoint registers
$Q_R,Q_L$ also disjoint from $Q_{\rm m}\coloneqq Q_A\sqcup Q_B$.
Put $Q_{\rm s}\coloneqq Q_R\sqcup Q_L$ and
$J_{\rm s}\coloneqq J_R\otimes J_L$.
For $\psi\in\mcH_k$ define the two isometries from
$\mcH_A$ and $\mcH_B$, respectively, to $\mcH_{A\sqcup B\sqcup R}$
by the following formulas using order identifications.
\[
 V_{\to}\psi\coloneqq\psi_A\otimes\ket{\Phi_0}_{BR},
 \qquad
 V_{\leftarrow}\psi\coloneqq
       2^{-k/2}\sum_{x\in\F_2^{[k]}}\ket x_A\otimes\psi_B\otimes\ket x_R .
\]
Choose $D_0\in\{A,B\}$ and take
$V_{\rm pre}\coloneqq V_\to\otimes I_L$ or
$V_{\rm pre}\coloneqq V_\leftarrow\otimes I_L$, respectively.
Let $T_{\rm tr}:\mcH_{D_0\sqcup L}\to\mcH_{R\sqcup L}$
identify $D_0$ with $R$ in order and fix $L$.

Fix integers $p,r\ge0$. Suppose a circuit implements $V_{\rm pre}$ under
$J_0,J_{\rm m}\otimes J_{\rm s}$ at radius $r$ and budget $p$,
with physical register, input data and input isometry $J_0$ as
in \Cref{lem:corrected-batch-branches} and $L_0=D_0\sqcup L$.
Suppose also that
\begin{equation}
 2(r+3p)<\Delta .
 \label{eq:bell-fault-condition}
\end{equation}
Appending the Bell measurement on $Q_{\rm m}$ and six layers of
one-position gates on $Q_R$ implements $T_{\rm tr}$ under
$J_0,J_{\rm s}$ from radius $r$ to radius $r+9p$ at budget $p$.
The layers are computable from the decoder and the signed Pauli
action of a Clifford extension of $J_R$, independently of $r,p$.
\end{corollary}
\begin{proof}
For $\beta\in V_{[k]}$ and $\psi\in\mcH_k$, expanding the two
Bell sums gives
\begin{equation}
 \begin{aligned}
 (\bra{\Phi_\beta}_{AB}\otimes I_R)V_\to\psi
    &=2^{-k}\sum_{x\in\F_2^{[k]}}\ket x_R\bra x P_\beta^\dagger\psi
      =2^{-k}P_\beta\psi_R,\\
 (\bra{\Phi_\beta}_{AB}\otimes I_R)V_{\leftarrow}\psi
    &=2^{-k}P_\beta^\top\psi_R
      =2^{-k}(-1)^{q(\beta)}P_\beta\psi_R.
 \end{aligned}
 \label{eq:bell-transfer-contraction}
\end{equation}
Here $P_\beta^\top=\overline{P_\beta}=(-1)^{q(\beta)}P_\beta$
by \Cref{subsec:pauli-stabilizer}. For record $y$ take
$\beta\coloneqq\operatorname{dec}(y)$ and synthesize a physical
representative of $P_\beta$ under $J_R$ up to phase in the six
layers of \Cref{prop:css-syndrome-correction}, retaining $Q_L$.
For every Pauli meeting at most $r+3p$ measured batches,
\Cref{eq:bell-fault-condition} permits \Cref{eq:bell-pauli-branch}.
Since $P_\beta^2=I_R$, both contractions in
\Cref{eq:bell-transfer-contraction} then give
\Cref{eq:corrected-batch-contraction} for $U=T_{\rm tr}$.
Apply \Cref{lem:corrected-batch-branches} with $T=3$.
\end{proof}

\section{Operations Induced by Bilinear Maps}
\label{sec:bilinear-control}

The goal is to extract a control qubit and a large data register
from the same bilinear map. A high-rank slice supplies many possible
translations. The difficulty is to control these translations and
the corresponding characters in compatible coordinates. We solve this
problem using commuting idempotents in characteristic two.
\Cref{sec:real-operations} implements the resulting instruments on
encoded registers.

All binary spaces below are finite-dimensional. For such a space $X$, use
$\C[X]$ and $X^\vee$ as in
\Cref{subsec:css-codes,thm:processor-code-family} and write
$\id_X$ for the identity on $X$. For $U\le X$
regard $\C[U]$ as the corresponding coordinate subspace.
For $\xi\in X^\vee$ define the \emph{Fourier vector} of $\xi$
and the \emph{uniform vector} of $U$ by
\[
 \ket{\widehat\xi}_X\coloneqq|X|^{-1/2}\sum_{x\in X}(-1)^{\xi(x)}\ket x,
 \qquad
 \ket{+_U}_X\coloneqq|U|^{-1/2}\sum_{u\in U}\ket u.
\]
Fix ordered bases, using coordinate bases for $\F_2^L$ on registers
$L$. In coordinates the Fourier vectors are the columns of
$H^{\otimes\dim X}$ by \Cref{subsec:circuits}, with the dual identified
by the dot product. They form the \emph{Fourier basis}.
Use preparations and destructive \emph{computational} and
\emph{Fourier readouts} as in \Cref{def:registers-channels}.

For $a,x\in X$ and $\xi\in X^\vee$, define the \emph{translation}
and \emph{character} on $\C[X]$ by
$\tau_a^X\ket x\coloneqq\ket{x+a}$ and
$\chi_\xi^X\ket x\coloneqq(-1)^{\xi(x)}\ket x$.
For linear $F:X\to Y$ and bilinear $\mu:V\times C\to W$ define the
\emph{shears} on the indicated factors. For
$x\in X$, $y\in Y$, $v\in V$, $c\in C$, $w\in W$ put
$A_F\ket{x,y}\coloneqq\ket{x,y+F(x)}$ and
$B_\mu\ket{v,c,w}\coloneqq\ket{v,c,w+\mu(v,c)}$.
Both are involutive permutations of the computational basis.

A \emph{slot} $j$ has a specified \emph{type} with binary space $X_j$.
Identify its \emph{ambient copy} $\C[X_j]_j$ with $\mcH_{R_j}$ by
coordinates, where $R_j\coloneqq\{j\}\times[\dim X_j]$.
For a finite ordered set $B$ of slots put
\[
 R_B\coloneqq\bigsqcup_{j\in B}R_j,\qquad
 \mathcal K_B\coloneqq\bigotimes_{j\in B}\C[X_j]_j=\mcH_{R_B}.
\]
Each tensor factor uses a distinct slot. For $\mu$ take types
$V,C,W$, distinguished even if the spaces coincide. The
\emph{primitive instruments} are $B_\mu$ on these types in order,
and on each type $X$ the \emph{addition} $A_{\id_X}$ (source first),
translations, characters, preparation of $\ket0_X$ or the full
uniform vector $\ket{+_X}_X$, and both readouts. Here a unitary
or preparation $U$ specifies the single branch $\Ad_U$.

A protocol is an adaptive sequence of calls to the primitives. It is
organized as a tree whose branching records the outcomes of readouts,
and it is the fault-free, code-free counterpart of a circuit.

\begin{definition}
\label[definition]{def:bilinear-protocol}
A \emph{protocol} is a finite rooted tree with an ordered set
$B_v$ of occupied slots at each vertex $v$. Its \emph{protocol
register} there is $R_{B_v}$. Each internal vertex makes one
\emph{call} to a primitive on specified ordered slots, with one
edge per outcome $z$, including zero branches. A preparation
occupies an unused slot, a readout frees its slot and the other
primitives preserve occupancy. All children $w$ have the same
resulting ordered set $B_w$. Write
$M_{v,z}:\mathcal K_{B_v}\to\mathcal K_{B_w}$ for the primitive's
branch operator tensored with the identity on unmentioned slots.

Let $B_{\rm in}$ index the root slots and require common leaf
slots $B_{\rm out}$. For a \emph{terminal history}
$\eta\coloneqq((v_j,z_j))_{j=1}^\ell$ from root to leaf put
\[
 K_\eta\coloneqq M_{v_\ell,z_\ell}\cdots M_{v_1,z_1}:
     \mathcal K_{B_{\rm in}}\to\mathcal K_{B_{\rm out}} .
\]
The \emph{call count} is the maximum path length, including
corrections, and the \emph{copy count} is $\max_v|B_v|$.
\end{definition}

Applying $\sum_z M_{v,z}^\dagger M_{v,z}=I_{\mathcal K_{B_v}}$
from leaves toward the root gives
$\sum_\eta K_\eta^\dagger K_\eta=I_{\mathcal K_{B_{\rm in}}}$.
We use \Cref{def:bilinear-protocol} also for other primitives
with specified types and one branch operator per outcome.
On zero branches take unspecified corrections to be identities
and unspecified readout labels to be zero.

A refinement is a protocol each of whose branches acts as a multiple
of one branch operator of a prescribed instrument, between prescribed
encodings.

\begin{definition}
\label[definition]{def:bilinear-refinement}
Let $\{\Ad_{L_z}\}_{z\in Z}$ be an instrument with specified
operators $L_z:\mcH_{\rm in}\to\mcH_{\rm out}$. Fix a protocol with
terminal history set $\mathscr Z$ and isometries
$J_{\rm in}:\mcH_{\rm in}\to\mathcal K_{B_{\rm in}}$ and
$J_{\rm out}:\mcH_{\rm out}\to\mathcal K_{B_{\rm out}}$.
A \emph{refinement} under these encodings is the protocol together
with an \emph{outcome function} $d:\mathscr Z\to Z$ satisfying, for every
$\eta\in\mathscr Z$,
\begin{equation}
 K_\eta J_{\rm in}\in\C J_{\rm out}L_{d(\eta)}.
 \label{eq:bilinear-refinement}
\end{equation}
For a single isometry the outcome set is a singleton.
\end{definition}

A protocol \emph{realizes} an operation if it refines it, using
identity encodings unless specified. For the instruments in
\Cref{thm:bilinear-control}, the effects $L_z^\dagger L_z$ are
orthogonal projections summing to the identity. In this case
refinement gives the claimed instrument after grouping. Indeed,
for each $\eta\in\mathscr Z$ choose $c_\eta\in\C$ with
$K_\eta J_{\rm in}=c_\eta J_{\rm out}L_{d(\eta)}$. Completeness gives
\[
 I_{\mcH_{\rm in}}=\sum_{z\in Z}\left(\sum_{\eta:d(\eta)=z}|c_\eta|^2\right)L_z^\dagger L_z .
\]
Multiplication by any nonzero effect shows that its coefficient
is one. A zero effect gives the zero map.

Refinements substitute for calls with later choices based on decoded outcomes. Indeed, for
successive branches $K_\eta J_0=cJ_1L_z$ and
$N_\theta J_1=c'J_2L'_{z,w}$ with endpoint encodings $J_i$
and scalars $c,c'$, one has
$N_\theta K_\eta J_0=c'cJ_2L'_{z,w}L_z$.
The identity persists under tensoring with identities and
restriction to subspaces satisfying \Cref{eq:bilinear-refinement}.

\begin{theorem}[A scalar and a tape from a bilinear map]
\label{thm:bilinear-control}
Fix binary spaces $V,C,W$, a bilinear map $\mu:V\times C\to W$
and an integer $d_0\ge1$. Put
$d\coloneqq\dim V$ and $r\coloneqq\dim\operatorname{span}_{\F_2}\{\mu(v,c):v\in
V,\ c\in C\}$.
Suppose $1\le d\le d_0$ and $r>0$. There are a subspace $R\le V$,
an element $e\in V\setminus R$, a subspace $S\le W$ of
dimension $K\ge r/d^2$ and an isomorphism
$\lambda:\F_2^{[K]}\to S$ with the following properties.
For $z\in\F_2$ and $x\in\F_2^{[K]}$ define the \emph{scalar encoding}
and \emph{tape encoding} by
\[
 I_{\rm s}:\mcH_1\to\C[V],\quad
 I_{\rm s}\ket z\coloneqq |R|^{-1/2}\sum_{u\in R}\ket{ze+u},\qquad
 I_{\rm t}:\mcH_K\to\C[W],\quad
 I_{\rm t}\ket x\coloneqq\ket{\lambda(x)}.
\]
Let $A$ be a finite ordered set of labels. For each $j\in A$
choose a logical type $\sigma_j\in\{\mathrm s,\mathrm t\}$. Fix pairwise
disjoint logical registers $\{L_j\}_{j\in A}$ with
$|L_j|=1$ for $\sigma_j=\mathrm s$ (\emph{scalar register}) and $|L_j|=K$ for
$\sigma_j=\mathrm t$ (\emph{tape register}).
The type is part of the specification even when $K=1$.
Put $X_{\rm s}\coloneqq V$ and $X_{\rm t}\coloneqq W$. Assign
to $j$ a distinct slot of type $X_{\sigma_j}$, also labeled $j$. Let
$I^{(j)}:\mcH_{L_j}\to\C[X_{\sigma_j}]_j$ be the copy of
$I_{\sigma_j}$ in the order of $L_j$. Write
\[
 L_A\coloneqq\bigsqcup_{j\in A}L_j,\qquad
 I[A]\coloneqq\bigotimes_{j\in A}I^{(j)}:
       \mcH_{L_A}\to\bigotimes_{j\in A}\C[X_{\sigma_j}]_j.
\]

Each of the following instruments has a refinement by the
primitives for $\mu$, using at most $L(d_0)\coloneqq256(d_0+1)$
calls. Write $A'$ for the output index set. The endpoint
encodings are $I[A],I[A']$. All unmentioned registers are
retained by the identity.
\begin{enumerate}
 \item Prepare a new register $L_j$ of either type in
       $\ket{0_{L_j}}$, or a new scalar register in $\ket+$.
       Specify a new label $j$, its position in the order, the
       disjoint $L_j$ and its unused slot as above.
       Put $A'\coloneqq A\cup\{j\}$.
 \item Perform computational or Fourier readout of a scalar
       register $L_j$ for $j\in A$, with outcome in $\F_2$
       using its coordinate pairing. Put $A'\coloneqq A\setminus\{j\}$.
 \item Apply a translation or character on any one register,
       or apply $H,\mathrm{CX},\mathrm{CCX}$ to an ordered tuple
       of distinct scalar registers of the indicated arity.
       Put $A'\coloneqq A$.
 \item On a scalar and a tape in that order, apply one of
       $T_q,D_\ell$, defined for $q\in\F_2^{[K]}$,
       $\ell\in(\F_2^{[K]})^\vee$, $z\in\F_2$, $x\in\F_2^{[K]}$ by
       $T_q\ket{z,x}\coloneqq\ket{z,x+zq}$ and
       $D_\ell\ket{z,x}\coloneqq(-1)^{z\ell(x)}\ket{z,x}$.
       Put $A'\coloneqq A$.
\end{enumerate}
At most $|A|+L(d_0)$ copies are occupied at any time. The
scalar and tape encodings depend only on the spaces with their
specified bases and on $\mu$.
They and the refinements are computable from the table of $\mu$
on basis pairs and the specified registers and operation.
\end{theorem}

The proof is given in \Cref{subsec:bilinear-tape}.

\subsection{Uniform Vectors and Linear Maps}
\label{subsec:bilinear-linear-preparations}

For direct sums use one slot per summand, counting preparations,
readouts and corrections separately. The computational and Fourier
bases factor over these slots.

\begin{lemma}
\label[lemma]{lem:bilinear-linear-preparations}
Let $X,Y$ be binary spaces.
\begin{enumerate}
 \item Fix a subspace $U\le X$, a subspace $D\le Y$ and a
       linear map $f:U\to Y/D$. Suppose for a function $g:U\to Y$
       with $g(u)+D=f(u)$ for all $u\in U$, one can realize
       $\ket{u,y}\mapsto\ket{u,y+g(u)}$ on $\C[U]\otimes\C[Y]$.
       From $\ket{+_U}_X\otimes\ket{+_D}_Y$ this operation,
       computational readout of $Y$ and translation of $X$
       realize preparation of $\ket{+_{\ker f}}_X$.
 \item Let $L\le X\oplus Y$ and let $Y_0$ be its projection onto
       $Y$. From $\ket{+_L}_{X\oplus Y}$, Fourier readout of $X$
       and a character on $Y$ realize preparation of
       $\ket{+_{Y_0}}_Y$.
\end{enumerate}
\end{lemma}
\begin{proof}
For the first assertion, applying the indicated addition and
reading out $m\in Y$ gives, before correction,
\[
 (|U||D|)^{-1/2}\sum_{u\in U:f(u)=m+D}\ket u .
\]
A nonempty fiber is $u_m+\ker f$ for any solution $u_m$, so
translation by $u_m$ gives a multiple of the claimed vector.
For the second assertion put $N\coloneqq\{x:(x,0)\in L\}$ and
choose $x_y$ with $(x_y,y)\in L$ for each $y\in Y_0$.
At $\xi\in X^\vee$ the branch is
\[
 \frac1{\sqrt{|X||L|}}\sum_{y\in Y_0}(-1)^{\xi(x_y)}
       \sum_{n\in N}(-1)^{\xi(n)}\ket y .
\]
It vanishes unless $\xi|_N=0$. In that case $y\mapsto\xi(x_y)$
is linear because $x_y+x_{y'}+x_{y+y'}\in N$ for all $y,y'\in Y_0$.
Extend this functional to $Y$ and apply its character.
\end{proof}

For a linear map $F:X\to Y$, the shear $A_F$ on
$\ket{+_X}_X\otimes\ket0_Y$ gives the uniform vector on its
graph. Thus we may prepare the uniform vector of $\ker F$ or
$\im F$ by the respective parts of the lemma.

\subsection{Endomorphisms of an Image}
\label{subsec:bilinear-scalar}

Use the hypotheses of \Cref{thm:bilinear-control}. For $v\in V$,
$c\in C$ define the \emph{slice}
$F_v:C\to W$ by $F_v(c)\coloneqq\mu(v,c)$.
For fixed $v$, the shear $A_{F_v}$ uses four calls. Prepare a
$V$ slot at zero, translate it by $v$, apply $B_\mu$ and read
out the $V$ slot computationally. Its only nonzero branch has
outcome $v$. The same construction fixes the second argument
instead. Choose $a\in V$ maximizing $\rank F_a$ and put
$N\coloneqq\ker F_a$, $Y\coloneqq\im F_a$, and $k\coloneqq\dim Y$.
For any basis $\{v_i\}_{i\in[d]}$ of $V$ the image span of
$\mu$ is $\sum_i\im F_{v_i}$. Thus $r\le dk$ and $k>0$.
Define
\[
 P\coloneqq\{v\in V:F_v(N)=\{0\},\ F_v(C)\subseteq Y\},\qquad
 R\coloneqq\{v\in V:F_v=0\}.
\]
Both are subspaces, $R\le P$ and $a\in P$. For $v\in P$ define
$G_v\in\End_{\F_2}(Y)$ for every $c\in C$ by $G_v(F_a(c))\coloneqq F_v(c)$.
The two conditions defining $P$ make this well defined and
$Y$-valued. The assignment $v\mapsto G_v$ is linear with
kernel $R$, and $G_a=\id_Y$.

\begin{lemma}
\label[lemma]{lem:bilinear-linear-transfer}
On three slots of types $V,W,W$, with input and output restricted
to $\C[P]\otimes\C[Y]\otimes\C[W]$, the map defined for $v\in P$,
$x\in Y$ and $z\in W$ by $\ket{v,x,z}\mapsto\ket{v,x,z+G_vx}$
has a refinement using at most $15$ calls.
\end{lemma}
\begin{proof}
Take a linear map $s:Y\to C$ with $F_a(s(x))=x$ for every $x\in Y$.
Prepare a $C$ slot in $\ket{+_C}_C$, add its image by $A_{F_a}$
to the first $W$ slot, and read out that $W$ slot computationally.
For $m\in Y$ the resulting vector on $C$ after translation by
$s(m)$ is
\[
 |C|^{-1/2}\sum_{c:F_a(c)=m+x}\ket{c+s(m)}
    =|C|^{-1/2}\sum_{n\in N}\ket{s(x)+n}.
\]
For $m\notin Y$ the branch vanishes. Use $B_\mu$ with the original
$V$ slot, this $C$ slot and the second $W$ slot. For every
$n\in N$ the target receives $F_v(s(x)+n)=G_vx$.
Prepare zero in the vacated $W$ slot and use $A_{F_a}$ from
$C$ to it. This restores $x$. Fourier readout of $C$ at
$\xi\in C^\vee$ now contributes the factor
\[
 \frac{(-1)^{\xi(s(x))}}{|C|}\sum_{n\in N}(-1)^{\xi(n)} .
\]
Correct on the first $W$ slot by a character extending $\xi s$
from $Y$ to $W$. The resulting factor is independent of
$v,x,z$, proving the assertion by linearity. The two slice
shears, the bilinear shear, two preparations, two readouts
and two corrections cost $8+1+2+2+2=15$ calls.
\end{proof}

\begin{lemma}
\label[lemma]{lem:bilinear-scalar}
There exists $e\in P$ such that
$G_e^2=G_e$, $\rank G_e\ge k/d$ and each of the uniform vectors
on $R$ and $R+\F_2e$ can be prepared on a prescribed $V$ slot
in at most $1+128d$ calls.
\end{lemma}
\begin{proof}
Starting from $\ket{+_V}_V$, impose linear conditions successively
by \Cref{lem:bilinear-linear-preparations}(1). Skip conditions
holding on the current subspace. Each other condition decreases
its dimension.

First obtain $P$ by imposing $F_v(c)=0$ for $c$ in a basis of
$N$, and $F_v(c)+Y=0$ in $W/Y$ for $c$ in a basis of $C$.
For each condition use the slice with fixed second argument $c$
and target prepared in $\ket0_W$ or $\ket{+_Y}_W$, respectively.
The latter takes at most eight calls by the image preparation for
$F_a$. Including a target readout and a translation on $V$,
each condition costs at most $8+4+2=14$ calls.

Next take
\[
 P_1\coloneqq\{v\in P:G_v G_u=G_u G_v\text{ for all }u\in P\},\qquad
 P_2\coloneqq\{v\in P_1:G_v^2=G_v\}.
\]
Both contain $R$ and $a$. To obtain $P_1$ impose
$(G_v G_u+G_u G_v)x=0$ for $u$ in a basis of $P$ and $x$
in a basis of $Y$. These conditions are linear in $v$ and suffice
by linearity in $u,x$. On $P_1$ the endomorphisms commute, so
$G_{v+v'}^2=G_v^2+G_{v'}^2$ for $v,v'\in P_1$.
Thus $(G_v^2+G_v)x=0$ gives linear conditions for $P_2$ as
$x$ ranges over the same basis.

For fixed $x\in Y$
use three $W$ slots with labels $x,0,0$, retaining the $V$ slot
with label $v$. To add a product $G_iG_jx$ into the last slot
with current label $y$, use \Cref{lem:bilinear-linear-transfer}
three times. For $i,j$ each equal to $v$ or a fixed $u\in P$,
the successive $W$ labels are
\[
 (x,0,y)\mapsto(x,G_jx,y)\mapsto(x,G_jx,y+G_iG_jx)
          \mapsto(x,0,y+G_iG_jx).
\]
A fixed $u$ costs at most three additional calls per use, preparing
zero on a separate $V$ slot, translating and reading out that slot.
Adding a single $G_vx$ uses the first and last $W$ slots directly.
For a sum of two products this takes at most $6\cdot18$ calls.
Including three zero preparations, translation by $x$, three
computational readouts and a correction on $V$ costs at most
$6\cdot18+8\le128$ calls. The first two $W$ slots have deterministic
readouts $x,0$ on nonzero branches. The last realizes the
linear condition with target subspace $\{0\}$.

Put $\mathscr D\coloneqq\{G_v:v\in P_2\}$ and $s\coloneqq\dim\mathscr D$.
This is a space of commuting idempotents containing $\id_Y$,
so $1\le s\le d$. Simultaneously diagonalize a basis by splitting
each common eigenspace into kernel and image of the next idempotent.
The diagonal map is injective. Order the resulting basis
$\{x_j\}_{j\in[k]}$ of $Y$ so that the first $s$ diagonal entries
give an isomorphism $\mathscr D\to\F_2^s$.
Choose $e_i\in P_2$ for $i\in[s]$ whose $G_{e_i}$ correspond to
the coordinate vectors.
Then
\[
 \sum_{i=1}^s G_{e_i}=\id_Y,\qquad
 k\le\sum_{i=1}^s\rank G_{e_i}.
\]
Indeed both sides of the identity have ones on the first $s$
diagonal entries, and rank is subadditive.
Choose $i\in[s]$ with $\rank G_{e_i}\ge k/s$
and put $e\coloneqq e_i$. In particular $e\notin R$.
On $P_2$, imposing $G_v x_j=0$ for $j\in[s]\setminus\{i\}$
leaves $R+\F_2 e$, since the kernel of $v\mapsto G_v$ is $R$.
Including $j=i$ leaves $R$. These conditions use the same
single-term construction. For either preparation there are at most
$d$ strict dimension decreases, proving the bound including the
initial full uniform preparation. All tests and choices can be
made by enumeration and binary linear algebra, with ties resolved by the given
coordinate orders.
\end{proof}

\subsection{Operations on Scalars and Tapes}
\label{subsec:bilinear-tape}

\begin{proof}[Proof of \Cref{thm:bilinear-control}]
Choose $e$ by \Cref{lem:bilinear-scalar}.
Since $F_e=G_e F_a$, put $S\coloneqq\im F_e=G_e(Y)$ and
$K\coloneqq\dim S\ge k/d\ge r/d^2$. Identify tape labels with
$S$ by $\lambda$ from an ordered basis of $S$, making all
choices lexicographically in the fixed coordinates.

The two scalar preparations are the uniform vectors on $R$
and $R+\F_2e$, since the two cosets in the latter are disjoint.
Computational readout of $V$ at $v\in ze+R$ gives
$\bra v I_{\rm s}=|R|^{-1/2}\bra z$ for $z\in\F_2$, and the
remaining branches vanish. For $\xi\in V^\vee$ and $z\in\F_2$,
\[
 \bra{\widehat\xi}_V I_{\rm s}\ket z
  =\frac{(-1)^{z\xi(e)}}{\sqrt{|V||R|}}
       \sum_{u\in R}(-1)^{\xi(u)}
  =\mathbf1_{\xi|_R=0}\sqrt{\frac{2|R|}{|V|}}\,
       \bra{\widehat{\xi(e)}}\ket z.
\]
Decode the Fourier outcome by $\xi(e)$. Translation by $e$
and a character trivial on $R$ with functional taking value
one on $e$ give $X,Z$ respectively. Addition between two $V$
slots gives scalar $\mathrm{CX}$, since for every $z,z'\in\F_2$
the map $(u,u')\mapsto(u,u+u')$ permutes $R^2$ in the expansion of
$I_{\rm s}\ket z\otimes I_{\rm s}\ket{z'}$.
A tape zero is $\ket0_W$. Tape translations use vectors in
$S$, and tape characters extend their functionals from $S$ to $W$.

For $z\in\F_2$ and $v\in ze+R$ we have $F_v=zF_e$ and $G_v=zG_e$.
In particular $G_vx=zx$ for $x\in S$ by idempotence.
Identify $q\in S$ with $\lambda^{-1}(q)$ and $\ell\in S^\vee$
with $\ell\lambda$ in the tape coordinates.
For $q\in S$ use the slice with fixed second argument
$c_q\in C$ such that $F_e(c_q)=q$. It realizes $T_q$ in four
calls. Write $B$ for the operation of
\Cref{lem:bilinear-linear-transfer} on a scalar, a tape,
and a separate $W$ target, with the first two slots encoded.
For $z\in\F_2$, $x\in S$, $y\in W$ its logical action is
$B\ket{z,x,y}=\ket{z,x,y+zx}$.
Extend $\ell\in S^\vee$ to $\zeta\in W^\vee$.
With $\chi_\zeta^W$ on the last slot,
\[
 B\chi_\zeta^W B\ket{z,x,0}=(-1)^{z\ell(x)}\ket{z,x,0}.
\]
Preparing and reading out the target therefore gives $D_\ell$
in at most $2\cdot15+3=33$ calls.

Fix $q\in S$ and $\ell\in S^\vee$ with $\ell(q)=1$.
Use two or three scalar slots with respective labels
$(z_1,z_2)\in\F_2^2$ or $(z_1,z_2,z_3)\in\F_2^3$. In both cases apply $T_q$ from the first
scalar to a tape prepared at zero. For two scalars use
$D_\ell$ from the second scalar to this tape. For three,
prepare a second tape at zero and apply $B$ with control the
second scalar and with these tapes in order. Apply $D_\ell$
from the third scalar to the second tape. The respective phases
are
$(-1)^{z_2\ell(z_1q)}=(-1)^{z_1z_2}$ and
$(-1)^{z_3\ell(z_1z_2q)}=(-1)^{z_1z_2z_3}$.
In the second case repeat $B$, then in both cases repeat
$T_q$. The final computational readouts of the one or two
auxiliary tape slots give zero on nonzero branches. This realizes
the \emph{controlled $Z$} gate $\mathrm{CZ}$ and the
\emph{controlled-controlled $Z$} gate $\mathrm{CCZ}$, defined
as the diagonal unitaries with the two respective phases.
The counts are at most $2+8+33=43$ and $4+8+30+33=75$,
respectively.

To realize $H$ on a scalar $i$, prepare a scalar $j$ in $\ket+$,
apply $\mathrm{CZ}$ and perform Fourier readout of $i$. For $z,\beta\in\F_2$,
the branch at $\beta$ corrected on $j$ satisfies
\[
 X_j^\beta(\bra{\widehat\beta}_i\otimes I_j)
   \mathrm{CZ}(\ket z_i\otimes\ket+_j)
  =\frac12\sum_{u\in\F_2}(-1)^{zu+z\beta}\ket{u+\beta}_j
  =2^{-1/2}H\ket z_j.
\]
Restore the result to the vacated $V$ slot of $i$. For every
$v\in V$, starting with a zero label there, the two additions
from $j$ to $i$ and then from $i$ to $j$ act as
$(0,v)\mapsto(v,v)\mapsto(v,0)$. Computationally read out the
last slot. This costs four calls including the zero preparation.
Thus $H$ takes at most $1+128d+43+2+4=128d+50$ calls.
Conjugating $\mathrm{CCZ}$ by $H$ on its third scalar gives
$\mathrm{CCX}$ since $HZH=X$, with call count at most $2(128d+50)+75\le256(d_0+1)$.
This bounds every operation. The branch identities compose by
\Cref{eq:bilinear-refinement}. Only preparations increase
the number of copies and each adds one. Every construction and
outcome rule uses finite enumeration or binary linear algebra.
\end{proof}

\section{Implementation of Real Operations}
\label{sec:real-operations}

This section implements the abstract protocols of
\Cref{sec:bilinear-control} on the processor codes of
\Cref{thm:processor-code-family}, against faults. Each primitive of
\Cref{thm:bilinear-control} becomes a circuit of bounded depth on code
blocks. The bilinear shear is a circuit of physical Toffoli gates, one
for each triple of the trilinear form. Additions and coordinate actions
are layers of $\mathrm{CX}$ gates, and preparations and readouts are
done blockwise. After every primitive we run one round of recovery on
all active blocks, so that the invariant of
\Cref{def:operation-implementation} holds with a radius that does not
depend on the length of the protocol. The outcome is
\Cref{thm:real-processor}, a fixed allocation of code blocks on which
every operation of \Cref{thm:bilinear-control} on a bounded number of
scalars and tapes has a protected implementation of constant depth.
These operations are real. The remaining phase gate is supplied in
\Cref{sec:phase-references}.

An instrument with one specified branch operator per outcome is
\emph{real} if each is real in the computational bases.
We use \Cref{def:operation-implementation} throughout.

\begin{theorem}
\label{thm:real-processor}
Fix $b\coloneqq12$ and the data of
\Cref{thm:processor-code-family}. There are real constants
$\kappa_{\rm t},\delta_*,c_b,R_b>0$, integers
$C_b,D_b\ge1$ and $\Delta_b\ge0$, and an integer $\nu_0\ge1$
with the following property.
For every integer $\nu\ge\nu_0$, put $n\coloneqq n_\nu$.
There are an integer $K_\nu\ge\kappa_{\rm t} n$, registers
$Q_{\rm s},Q_{\rm t}$, CSS encodings
$J_{\rm s}:\mcH_1\to\mcH_{Q_{\rm s}}$ and
$J_{\rm t}:\mcH_{K_\nu}\to\mcH_{Q_{\rm t}}$,
and a physical register $\Gamma_\nu$ of size $N_\nu$ such that
\[
 d(\im J_{\rm s}),d(\im J_{\rm t})\ge\delta_*n,\qquad
 n\le N_\nu\le C_b n.
\]
Index the specified copies by the ordered set
$\mathcal J_b\coloneqq\{\mathrm s,\mathrm t\}\times[b+1]$
in lexicographic order with $\mathrm s$ preceding $\mathrm t$.
For $j\in\mathcal J_b$ write $\sigma_j$ for its first coordinate.
Call $j$ a \emph{scalar index} if $\sigma_j=\mathrm s$ and a
\emph{tape index} if $\sigma_j=\mathrm t$.
For each such $j$ there is a logical
register $L_j$ of type $\sigma_j$ as in \Cref{thm:bilinear-control}
with $K\coloneqq K_\nu$, a physical copy $Q_j\subseteq\Gamma_\nu$ of
$Q_{\sigma_j}$, and a labeled copy
$J^{(j)}:\mcH_{L_j}\to\mcH_{Q_j}$ of $J_{\sigma_j}$.
The $L_j$ are pairwise disjoint, as are the $Q_j$.
For $A\subseteq\mathcal J_b$ in the induced order, put
\[
 L_A\coloneqq\bigsqcup_{j\in A}L_j,\qquad
 Q_A\coloneqq\bigsqcup_{j\in A}Q_j,\qquad
 J[A]\coloneqq\bigotimes_{j\in A}J^{(j)}:
       \mcH_{L_A}\to\mcH_{Q_A}.
\]

We call $(\Gamma_\nu,\{(L_j,Q_j,J^{(j)})\}_{j\in\mathcal J_b})$
the \emph{allocation}. At an endpoint indexed by $A$, the
copies labeled by $A$ are \emph{active}. There is a graph $G_\nu$
on $\Gamma_\nu$ of maximum degree at most
$\Delta_b$ with the following property. Fix $A\subseteq\mathcal J_b$
with $|A|\le b$ and an instrument
$\mathcal I$ of \Cref{thm:bilinear-control} on $L_A$.
A preparation uses a specified $j\in\mathcal J_b\setminus A$ and
has $A'\coloneqq A\cup\{j\}$. A readout of $L_j$ has
$A'\coloneqq A\setminus\{j\}$. Otherwise put $A'\coloneqq A$.
Require $|A'|\le b$ as well.
The ideal branch operators act by the identity on all unmentioned
logical positions. The physical positions of a register removed by
readout belong to the output workspace.

There is a circuit $C_{\mathcal I}$ on $\Gamma_\nu$ of depth at
most $D_b$ using interactions in $G_\nu$, and a function
$d_{\mathcal I}:Z(C_{\mathcal I})\to Z_{\mathcal I}$, where
$Z_{\mathcal I}$ is the outcome set of $\mathcal I$.
For every integer $0\le p<c_b n$, the same pair
$(C_{\mathcal I},d_{\mathcal I})$ implements $\mathcal I$
under $J[A],J[A']$ at radius $r\coloneqq\lfloor R_b p\rfloor$.
These budgets satisfy $2r<\delta_*n$.
Every auxiliary preparation belongs to the circuit.

In a finite adaptive composition with matching endpoints, the same
budget and radius apply throughout, with depth at most $D_b$
per instrument.
All choices of encodings, allocation and graph are independent of
the requested instruments. They and the circuits and outcome
functions are computable from $\nu$ and the specified instruments.
\end{theorem}

The number $b=12$ is a convenient bound on the number of scalar and
tape registers that are active at the same time.
\Cref{lem:real-pauli-control} allows ten data registers together with
one control, and \Cref{thm:phase-references} allows six data registers
together with the reference, one temporary tape and one temporary
scalar. The simulator itself keeps three tapes, three control scalars
and the reference. Subscripts $b$ or $12$ on constants, as in
$c_b,R_b,D_b,q_b,B_b$ and $c_{12},R_{12},D_{12},q_{12},B_{12}$, refer
to this choice. The
proof of \Cref{thm:real-processor} is given in
\Cref{subsec:real-implementation}.

\subsection{Unitary Circuits on Code Registers}
\label{subsec:ambient-unitaries}

\begin{lemma}
\label[lemma]{lem:ambient-linear-operations}
Let $Q$ be a register, $B\le A\le\F_2^Q$,
$M\coloneqq A/B$ and $J\coloneqq J_{A,B}$.
Let $\pi$ be a coordinate automorphism of $(A,B)$.
For each $f\in M^\vee$ choose $z_f\in B^\perp$ such that
$f(x+B)=\langle z_f,x\rangle$ for all $x\in A$ by the pairing
of \Cref{subsec:css-codes}. For $a\in A$ and $f\in M^\vee$ one has
$X^aJ=J\tau_{a+B}^M$ and $Z^{z_f}J=J\chi_f^M$.
For a disjoint copy $Q'\coloneqq\{q':q\in Q\}$ put
\[
 U_\pi\coloneqq\prod_{q\in Q}\mathrm{CX}[(q,\pi(q)')].
\]
Then with $J\otimes J$ on $Q,Q'$ in that order,
$U_\pi(J\otimes J)=(J\otimes J)A_{\overline\rho_\pi}$.
The respective physical depths for translation, character and
shear are at most four, two and one. The shear uses a matching.
\end{lemma}
\begin{proof}
For $x\in A$, translation by $a$ sends $x+B$ to $x+a+B$ and
$\langle z_f,\cdot\rangle$ is constant on $x+B$ with value $f(x+B)$.
For $x,y\in A$ and fixed $b\in B$, the second word in
$U_\pi\ket{x+b,y+c}$ ranges bijectively over
$y+\rho_\pi x+B$ as $c$ ranges over $B$, since $\rho_\pi B=B$.
Summing over $b,c$ gives the shear identity. Use $Z=S^2$,
$X=HS^2H$ and the matching $q\mapsto\pi(q)'$.
\end{proof}

\begin{lemma}
\label[lemma]{lem:trilinear-template}
For $a\in[3]$, let $Q_a$ be pairwise disjoint registers,
let $B_a\le A_a\le\F_2^{Q_a}$, and put
$H_a\coloneqq A_a/B_a$ and $J_a\coloneqq J_{A_a,B_a}$.
Let $w\ge1$ be an integer and let
$\mathcal T\subseteq Q_1\times Q_2\times Q_3$ satisfy,
for every $a\in[3]$ and $q\in Q_a$,
\[
 |\{(i_1,i_2,i_3)\in\mathcal T:i_a=q\}|\le w.
\]
For $x_a\in\F_2^{Q_a}$, $a\in[3]$, define
\[
 \tau(x_1,x_2,x_3)
   \coloneqq \sum_{(i_1,i_2,i_3)\in\mathcal T}
             (x_1)_{i_1}(x_2)_{i_2}(x_3)_{i_3}.
\]
Suppose that the restriction to $A_1\times A_2\times A_3$
induces a map $\overline\tau:H_1\times H_2\times H_3\to\F_2$,
meaning that $\tau(x_1,x_2,x_3)=\overline\tau(x_1+B_1,x_2+B_2,x_3+B_3)$
for every $x_a\in A_a$, $a\in[3]$.
For $v\in H_3$, $x\in H_2$, and $y\in H_1$, define
$\widetilde\mu:H_3\times H_2\to H_1^\vee$ by $\widetilde\mu(v,x)(y)\coloneqq
\overline\tau(y,x,v)$.
Define $J_1^\vee:\C[H_1^\vee]\to\mcH_{Q_1}$ by
$J_1^\vee\ket f\coloneqq J_{B_1^\perp,A_1^\perp}\ket{z_f+A_1^\perp}$
for $f\in H_1^\vee$ with representatives as in
\Cref{lem:ambient-linear-operations}. There is a unitary circuit
on $Q_1\sqcup Q_2\sqcup Q_3$ of depth at most $3w-2$ with an
interaction graph of maximum degree at most $2w$. With tensor
factors ordered as $(Q_3,Q_2,Q_1)$, its unitary $\mathsf B_\tau$ satisfies
$\mathsf B_\tau(J_3\otimes J_2\otimes J_1^\vee) =(J_3\otimes J_2\otimes
J_1^\vee)B_{\widetilde\mu}$.
\end{lemma}
\begin{proof}
Define $F:A_2\times A_3\to\F_2^{Q_1}$ by setting, for
$x_2\in A_2$, $x_3\in A_3$ and $i\in Q_1$,
\[
 F(x_2,x_3)_i\coloneqq\sum_{(j,k):(i,j,k)\in\mathcal T}
                 (x_2)_j(x_3)_k .
\]
For all $x_1\in A_1$,
\[
 \langle x_1,F(x_2,x_3)\rangle
 =\tau(x_1,x_2,x_3)
 =\widetilde\mu(x_3+B_3,x_2+B_2)(x_1+B_1).
\]
Hence $F(x_2,x_3)\in B_1^\perp$ and its class modulo $A_1^\perp$
depends only on the control cosets. Put
\[
 \mathsf B_\tau\coloneqq
     \prod_{(i,j,k)\in\mathcal T}\mathrm{CCX}[(k,j,i)] .
\]
The gates commute since no target is a control. For fixed
$x_3,x_2$ they translate the target coset by $F(x_2,x_3)$.
Summing over the control cosets gives the claim.
Each triple meets at most $3(w-1)$ others, so greedy coloring
gives at most $3w-2$ layers. Each position has at most $2w$
neighbors.
\end{proof}

\subsection{Source-Space Preparation}
\label{subsec:source-space-preparations}

\begin{proposition}
\label[proposition]{prop:source-space-preparation}
Let $M$ be a binary space, $T,U,W$ linear automorphisms of $M$,
and $h\ge1$ an odd integer such that $T^h=\id_M$. Put
\[
 P\coloneqq\sum_{i=0}^{h-1}T^i,\qquad
 S\coloneqq P+PUP,\qquad \mathsf N\coloneqq S+SWS,\qquad V\coloneqq\im\mathsf N.
\]
Use the zero and full uniform preparations, both readouts,
translations, characters and addition on $M$ from
\Cref{sec:bilinear-control}, together with
$A_T,A_U,A_W$. Under the inclusion $\C[V]\hookrightarrow\C[M]$
on each occupied copy one can realize the zero and full uniform
preparations, both readouts, all translations and characters and
addition on $V$ by a protocol using at most $58$ calls.
\end{proposition}
\begin{proof}
Let $D\coloneqq\id_M+T$. We have $DP=PD=\id_M+T^h=0$, and
$Pv=v$ for $v\in\ker D$ since $h$ is odd. Thus $\im P=\ker D$
and $\ker P=\im D$ by rank-nullity. For $x,y\in M$,
\[
 y=Px\quad\Longleftrightarrow\quad
 Dy=0\ \text{ and }\ x+y\in\im D .
\]
Consider the subspace of $M^7$ defined on the ordered slots
$(u,v,t,z,a,b,c)$ by
\[
 Du=Dv=Dt=Dz=0,\qquad
 u+Uu+v=Da,\qquad
 u+Wv+t=Db,\qquad
 t+Ut+z=Dc.
\]
By the equivalence above, $u$ ranges over $Px$ for $x\in M$
and $a,b,c$ exist exactly when
\[
 v=P(u+Uu)=Sx,\qquad
 t=P(u+Wv)=P(x+WSx),\qquad
 z=P(t+Ut)=S(x+WSx)=\mathsf Nx.
\]
Thus the projection onto $z$ is $V$.

Prepare seven full uniform inputs and seven zero targets.
Compute the equations as residuals on the targets by additions
and shears $A_T,A_U,A_W$, using $4\cdot2+3\cdot5=23$ calls.
By \Cref{lem:bilinear-linear-preparations} impose zero residuals
with seven computational readouts and seven translations,
then retain $z$ with six Fourier readouts and one character.
This prepares $\ket{+_V}_M$ in $14+23+14+7=58$ calls.

Zero preparation, addition and translations in $V$ preserve the
inclusion. Extend functionals to $M$ for characters. Computational
readout preserves labels in $V$, and for $\xi\in M^\vee$ the
Fourier bra restricts to $\sqrt{|V|/|M|}\bra{\widehat{\xi|_V}}_V$.
These operations each need one call.
\end{proof}

\subsection{Preparations and Destructive Readout}
\label{subsec:ambient-preparations}

\begin{lemma}
\label[lemma]{lem:css-uniform-preparation}
Let $Q,D,A_{\mathrm c}$ be pairwise disjoint registers, let
$B\le A\le\F_2^Q$, and let $\mathscr S$ be a CSS
check presentation of $\mcQ(A,B)$ with $M$ checks. Suppose
$|A_{\mathrm c}|=M$. Fix a real number $a\ge0$ and an integer
$w\ge1$. Suppose the syndrome filling constant of $\mathscr S$
is at most $a$ and its check weight and total incidence are at
most $w$. Put
$\Gamma\coloneqq D\sqcup Q\sqcup A_{\mathrm c}$, $\kappa\coloneqq\kappa(a,w)$,
$\psi_0\coloneqq \ket B$, and $\psi_+\coloneqq \ket A$.
For each $\epsilon\in\{0,+\}$ define the isometry
$V_\epsilon:\mcH_D\to\mcH_{D\sqcup Q}$ by
$V_\epsilon\phi\coloneqq \phi\otimes\psi_\epsilon$ for $\phi\in\mcH_D$.
For each $\epsilon\in\{0,+\}$ there is a circuit $C_\epsilon$
on $\Gamma$ of depth at most $4w+5$ using only the check-incidence
graph on $Q\sqcup A_{\mathrm c}$. For every pair of integers
$s,p\ge0$ it implements $V_\epsilon$ under $I_D,I_{D\sqcup Q}$
from radius $s$ to radius $s+\lfloor\kappa p\rfloor$ at budget $p$.
It is computable from the registers, $w$ and $\mathscr S$.
\end{lemma}
\begin{proof}
For $C_0$ use \Cref{lem:css-syndrome-extraction} on
$Q\sqcup A_{\mathrm c}$, adding $Q$ to the initial reset and
retaining $D$ throughout. Write $H_X,H_Z$ for the check matrices
with $M_X,M_Z$ rows, respectively. For the reported $X$ checks
$y\in\F_2^{M_X}$ choose a nearest $\widehat s(y)\in\im H_X$ and
$z_y\in\F_2^Q$ with $H_X z_y=\widehat s(y)$, breaking ties
lexicographically. Apply $Z^{z_y}$ on $Q$ in two $S$ layers.

For ideal report $(s_X,s_Z)\in\F_2^{M_X}\oplus\F_2^{M_Z}$,
\Cref{eq:extraction-ideal,lem:syndrome-sectors} give zero unless $s_Z=0$ and $s_X\in\im H_X$, since
the $Z$ checks fix $\ket{0_Q}$. For $z\in\F_2^Q$ with $H_Xz=s_X$,
the coset basis gives
\[
 \Pi_{(s_X,0)}\ket{0_Q}
   = Z^z\Pi_{\mcQ(A,B)}\ket{0_Q}=|B|^{-1/2}Z^z\ket B .
\]

Fix a refined record over a terminal history, a pattern $\mathbf f$
with $\|\mathbf f\|_{\max}\le p$, workspace words $u\in\F_2^{Q\sqcup A_{\mathrm c}}$
and $v\in\F_2^{A_{\mathrm c}}$, and $P_0\in\msP_{\le s}(D)$.
The reset contributes zero unless its index equals $u$.
Let $f$ be the sum of fault weights through extraction, so
$f\le(4w+2)p\le6wp$. The unitary suffixes in
\Cref{lem:css-syndrome-extraction} are unchanged and faults on
$D$ stay there. Hence the propagated Pauli before measurement
factors as $F_{DQ}\otimes F_{\rm c}$ on $(D\sqcup Q)\sqcup A_{\mathrm c}$
with
$\operatorname{wt}(F_{DQ})\le wf$ and $\operatorname{wt}(F_{\rm c})\le(1+w^2)f$.
In a nonzero branch $y$ differs from the ideal $s_X$ by the
$X$ label of $F_{\rm c}$ on the corresponding check positions.
Thus $|s_X+\widehat s(y)|\le2|s_X+y|\le2\operatorname{wt}(F_{\rm c})$
by minimality of $|y+\widehat s(y)|$. The filling bound in \Cref{subsec:checks-syndromes}
gives $z'\in\F_2^Q$ with
$H_Xz'=s_X+\widehat s(y)$ and $|z'|\le2a\operatorname{wt}(F_{\rm c})$.
Then $z+z_y+z'\in B^\perp$ and $Z^{z+z_y}\ket B=Z^{z'}\ket B$.
Commuting the correction past $F_{DQ}$ up to sign and propagating
the last two faults through one-position Clifford gates gives,
after contraction with $\bra v$, a coefficient in
$\C R_1 F_{DQ}(P_0\otimes Z^{z'}) V_0$ for a Pauli $R_1$ on
$D\sqcup Q$ of weight at most $2p$.

For $C_+$ use $C_0$ with the exchanged check matrices on the
dual code, keeping the position of each check, then apply
$H^{\otimes Q}$. The filling and incidence bounds are unchanged,
and $H^{\otimes Q}\ket{A^\perp}=\ket A$ by
\Cref{eq:css-fourier}. This final layer preserves support under
conjugation and adds at most $p$ to the error weight.
For either preparation the total is at most
\[
 s+wf+2a(1+w^2)f+3p
 \le s+(6w^2+24aw^3+3)p\le s+\kappa p.
\]
The depth is at most $4w+5$ and finite search suffices.
\end{proof}

\begin{lemma}
\label[lemma]{lem:css-readout}
Fix a CSS encoding $J\coloneqq J_\lambda:\mcH_L\to\mcH_Q$ for $B\le A\le\F_2^Q$.
Let $(A_0,B_0,\lambda_0)\coloneqq(A,B,\lambda)$ and
$(A_1,B_1)\coloneqq(B^\perp,A^\perp)$.
Let $\lambda_1:\F_2^L\to A_1/B_1$ be dual to $\lambda$ under the
pairing of \Cref{subsec:css-codes}, so
$\langle\lambda(x),\lambda_1(z)\rangle=\langle x,z\rangle$ for all
$x,z\in\F_2^L$. For each $\epsilon\in\{0,1\}$ put
$J_\epsilon\coloneqq J_{\lambda_\epsilon}$,
$O_\epsilon\coloneqq(H^{\otimes Q})^\epsilon$ and
$\ket{\phi_z^\epsilon}\coloneqq(H^{\otimes L})^\epsilon\ket z$ for
$z\in\F_2^L$. For $y\in\F_2^Q$, choose a nearest
$a_\epsilon(y)\in A_\epsilon$ with lexicographic ties and put
$\delta_\epsilon(y)\coloneqq\lambda_\epsilon^{-1}(a_\epsilon(y)+B_\epsilon)$.
If a Pauli $P$ on $Q$ satisfies $2\operatorname{wt}(P)<d(\im J)$, then
\begin{equation}
 \bra y P O_\epsilon J
       \in\C\bra{\phi_{\delta_\epsilon(y)}^\epsilon}.
 \label{eq:css-readout-bra}
\end{equation}
\end{lemma}
\begin{proof}
By \Cref{eq:css-fourier},
$O_\epsilon J=J_\epsilon(H^{\otimes L})^\epsilon$ and the
two codes have the same distance. Write $P=\zeta X^xZ^v$ with $x,v\in\F_2^Q$ and $|\zeta|=1$.
For every $u\in\F_2^L$ the coset encoding gives
\[
 \bra yPJ_\epsilon\ket u
  =\frac{\zeta(-1)^{\langle v,y+x\rangle}}{\sqrt{|B_\epsilon|}}
       \mathbf1_{y+x\in\lambda_\epsilon(u)}.
\]
A nonzero entry requires $y+x\in A_\epsilon$. Then
$(y+x)+a_\epsilon(y)\in A_\epsilon$ has weight at most
$2|x|<d(\im J_\epsilon)$, so belongs to $B_\epsilon$ by CSS distance.
Thus only $u=\delta_\epsilon(y)$ can contribute. Composing with
$(H^{\otimes L})^\epsilon$ proves the claim.
\end{proof}

\subsection{Composition with Recovery}
\label{subsec:protected-protocols}

The next lemma is the workhorse of this section. It says that an
abstract tree of block operations, namely unitaries that map code
spaces to code spaces, preparations of logical zero or plus states and
logical readouts, satisfies the invariant when each operation is
followed by recovery, with a radius and a budget that do not depend on
the size of the tree. We first describe the trees.

\begin{definition}[Block allocation]
\label[definition]{def:block-allocation}
Fix integers $b,w,n\ge1$ and real numbers $a,C_{\rm sz}\ge1$ and
$\delta>0$. A \emph{block allocation} with these parameters consists
of pairwise disjoint registers $Q_i,A_i$, for $i\in[b]$, with
$|Q_i|,|A_i|\le C_{\rm sz}n$, the register
\[
 \Gamma\coloneqq \bigsqcup_{i=1}^b(Q_i\sqcup A_i),
\]
and, for each $i$, a finite collection of CSS encodings on $Q_i$ with
specified check presentations of at most $|A_i|$ checks. Every such
code is required to have distance at least $\delta n$, filling constant
at most $a$, and check weight and total incidence at most $w$. Its
check rows are assigned to distinct positions of $A_i$.
\end{definition}

\begin{definition}[Ambient protocol]
\label[definition]{def:ambient-protocol}
Fix a block allocation as in \Cref{def:block-allocation} and an integer
$D_0\ge6$. An \emph{ambient protocol} is a finite rooted tree
$\mathscr T$ with root $v_0$ and the following data.
Use vertex labels distinct from block indices and from
$\mathrm{in},\mathrm{out}$.

\smallskip\noindent\emph{Active blocks.}
At each vertex $v$, let
$I_v\subseteq[b]$ index the \emph{active blocks}, those on
whose product we specify a code. For each $i\in I_v$ choose one of the specified
encodings $\overline J_{v,i}:\mcH_{L_{v,i}}\to\mcH_{Q_i}$.
Use disjoint logical registers $L_{v,i}$ and put
\[
 L_v\coloneqq\bigsqcup_{i\in I_v}L_{v,i},\qquad
 Q_v\coloneqq\bigsqcup_{i\in I_v}Q_i,\qquad
 \overline J_v\coloneqq\bigotimes_{i\in I_v}\overline J_{v,i}:
          \mcH_{L_v}\to\mcH_{Q_v}.
\]
Call $\im\overline J_v$ the \emph{ambient code} at $v$. The
workspace is $\Gamma\setminus Q_v$.

\smallskip\noindent\emph{Operations.}
At a nonterminal vertex $v$, write $v^+$ for a child. All children
have the same active set, registers and encodings. The logical
instrument at $v$ is one of the following, with unchanged encodings
and identity action on every unmentioned block.
\begin{enumerate}
 \item an isometry $V_v:\mcH_{L_v}\to\mcH_{L_{v^+}}$,
       with $I_{v^+}=I_v$, together with a
       specified unitary circuit $C_v$ of depth at most $D_0$
       and gate arity at most three. Its unitary
       $U_v\coloneqq U_{C_v}$ satisfies
       \[
        U_v\overline J_v=\overline J_{v^+}V_v.
       \]
       All gates of $C_v$ act on $Q_v$.
 \item preparation of $\ket{0_{L_{v^+,i}}}$ or
       $\ket+^{\otimes L_{v^+,i}}$ for $i\notin I_v$, with
       $I_{v^+}=I_v\cup\{i\}$ and the specified output encoding
       on $Q_i$,
 \item computational or Fourier readout of $L_{v,i}$ for $i\in I_v$,
       with $I_{v^+}=I_v\setminus\{i\}$.
\end{enumerate}
The children $v^+(z)$ of $v$ are indexed by the outcomes $z$,
with $v^+$ denoting the selected child when $z$ is understood.
Write $V_{v,z}:\mcH_{L_v}\to\mcH_{L_{v^+}}$ for the branch
operators. Cases 1 and 2 have sole outcome $*$ and
$V_{v,*}\coloneqq V_v$.
For a preparation with specified vector $\ket\phi$, put
$V_v\psi\coloneqq\psi\otimes\ket\phi$ for $\psi\in\mcH_{L_v}$.
For a readout, put $M\coloneqq L_{v,i}$, set $\epsilon\coloneqq0$
for computational readout and $\epsilon\coloneqq1$ for Fourier readout, and
define, for $z\in\F_2^M$,
$\ket{\phi_z^\epsilon}\coloneqq(H^{\otimes M})^\epsilon\ket z$ and
$V_{v,z}\coloneqq\bra{\phi_z^\epsilon}_M\otimes I_{L_{v^+}}$.

\smallskip\noindent\emph{Leaves.}
All leaves have the same active register $Q_{\mathrm{out}}$,
logical register $L_{\mathrm{out}}$, and encoding
$\overline J_{\mathrm{out}}$. Put
$Q_{\mathrm{in}}\coloneqq Q_{v_0}$, $L_{\mathrm{in}}\coloneqq L_{v_0}$, and
$\overline J_{\mathrm{in}}\coloneqq \overline J_{v_0}$.
Let $\Theta$ be the leaf set and let
$K_\theta:\mcH_{L_{\mathrm{in}}}\to\mcH_{L_{\mathrm{out}}}$
be the composition of the branch operators on the path to
$\theta\in\Theta$ in traversal order. The \emph{length} of the
protocol is the largest number of operations on a path.
\end{definition}

\begin{lemma}
\label[lemma]{lem:protected-protocols}
Fix a block allocation with parameters $b,w,n,a,C_{\rm sz},\delta$, an
integer $D_0\ge6$, and an ambient protocol of length at most an
integer $q\ge1$. Put
$R\coloneqq\kappa(a,w)$,
$g\coloneqq 3^{D_0}$,
$\sigma\coloneqq \max\{2gR+2gD_0+2R,\ 6R,\ 4R+2\}$, $c\coloneqq
\delta/(1+\sigma)$, and $D_*\coloneqq \max\{D_0,4w+5\}+4w+8$.

For $i\in\{\mathrm{in},\mathrm{out}\}$, fix an isometry
$J_i:\mcH_{L_i'}\to\mcH_{Q_i}$ with image in the ambient code. Put
$j_i\coloneqq \overline J_i^\dagger J_i:
  \mcH_{L_i'}\to\mcH_{L_i}$.
Let $Z$ be a nonempty finite set and specify linear maps
$B_z:\mcH_{L_{\rm in}'}\to\mcH_{L_{\rm out}'}$ for $z\in Z$.
Suppose there are a function
$d_{\rm tree}:\Theta\to Z$ and scalars $c_\theta\in\C$ for
$\theta\in\Theta$ satisfying, for every $\theta\in\Theta$,
\begin{equation}
 K_\theta j_{\mathrm{in}}
       =c_\theta j_{\mathrm{out}}B_{d_{\rm tree}(\theta)}.
 \label{eq:ambient-protocol-refinement}
\end{equation}
There are a circuit $C$ on $\Gamma$ and a function
$\widehat d:Z(C)\to Z$ such that for every integer $0\le p<cn$,
$(C,\widehat d)$ implements $\{B_z\}_{z\in Z}$ at budget $p$
and radius $r\coloneqq \lfloor Rp\rfloor$ under
$J_{\mathrm{in}},J_{\mathrm{out}}$ in the sense of
\Cref{def:operation-implementation}. The width and depth are at
most $2bC_{\rm sz}n$ and $qD_*$, respectively.
Every gate of arity at least two uses either an edge or a
three-vertex complete subgraph
already used by a specified $C_v$ or by a check-incidence graph.

The same $c,R$ apply at every completed operation in a finite
adaptive assembly of these circuits on $\Gamma$ with matching
registers and encodings at each join. The depth is bounded by
$D_*$ times the largest total number of tree operations on a path.
\end{lemma}
\begin{proof}
Use the product presentation at each $v$, grouping checks by
type with their assigned ancillas. The bounds $\delta n,w,a$
persist by \Cref{lem:code-products-subcodes,subsec:checks-syndromes}
and concatenation of fillings.

Fix an integer $0\le p<cn$ and set $r\coloneqq\lfloor Rp\rfloor$.
The choice of $\sigma$ gives
$2gr+(2gD_0+2R)p<\delta n$, $4r+2Rp<\delta n$, and $2(r+p)+2Rp<\delta n$.
Hence $2r<\delta n$. Use \Cref{lem:round-padding} to extend
circuits to $\Gamma$. By \Cref{thm:unitary-recovery} at unitary
depth zero, recovery on the active output with the assigned check
positions implements the ambient identity from any integer radius
$s\ge0$ with $2s+2Rp<\delta n$ to $r$.

At each internal vertex $v$ proceed as follows.
\begin{enumerate}
 \item Apply $C_v$ and recover on $Q_{v^+}$. With spread at most
       $g=3^{D_0}$ the first bound gives both hypotheses of
       \Cref{thm:unitary-recovery} at radius $r$.
 \item Use \Cref{lem:css-uniform-preparation} with $D=Q_v$,
       $Q=Q_i$ and the assigned ancillas. For the added CSS pair
       $B\le A$, the logical zero and uniform vectors encode as
       $\ket B,\ket A$, so $V_\epsilon\overline J_v=\overline J_{v^+}V_v$.
       Right multiplication by $\overline J_v$ gives implementation
       from $r$ to $2r$ since $\kappa(a,w)=R$. Recover by the second bound.
 \item Apply $O_\epsilon$ of \Cref{lem:css-readout} to $Q_i$
       and measure $Q_i$ in the same layer, decoding $y$ as
       $z\coloneqq\delta_\epsilon(y)$. Factor the incoming Pauli
       and layer fault on $Q_v$ into measured and retained parts
       $P_i,P_{\rm ret}$ and $F_i,F_{\rm ret}$, respectively.
       The Paulis $F_iO_\epsilon P_iO_\epsilon^\dagger$ and
       $F_{\rm ret}P_{\rm ret}$ have weight at most $r+p<\delta n/2$.
       By \Cref{eq:css-readout-bra},
       $\bra y F_iO_\epsilon P_i\overline J_{v,i}\in\C\bra{\phi_z^\epsilon}$.
       Contracting the workspace, now including $\ket y$ on $Q_i$,
       gives a coefficient in
       $\C F_{\rm ret}P_{\rm ret}\overline J_{v^+}V_{v,z}$.
       Recover from $r+p$ to $r$ by the third bound.
\end{enumerate}
Ignoring recovery reports, \Cref{prop:instrument-composition}
gives $\{K_\theta\}_{\theta\in\Theta}$ at radius $r$ with the
leaf as outcome. Apply \Cref{lem:implementation-refinement}
with \Cref{eq:ambient-protocol-refinement} and $d_{\rm tree}$.
The same composition applies at matching assembly interfaces.
Each operation costs at most $D_*$ layers, adding only check-incidence
edges. The width is $|\Gamma|\le2bC_{\rm sz}n$. All classical
choices use linear algebra or finite search.
\end{proof}

\subsection{Implementation of the Bilinear Protocols}
\label{subsec:real-implementation}

\begin{proof}[Proof of \Cref{thm:real-processor}]
\emph{Parameters and notation.}
Take $b=12$ and the constants
$\delta,\alpha,C,d_0$ of \Cref{thm:processor-code-family} and put
$a\coloneqq C$, $w\coloneqq \lceil C\rceil$, $\delta_*\coloneqq \delta$, and
$\kappa_{\rm t}\coloneqq \alpha/d_0^2$.
Fix an integer $\nu\ge1$ and suppress $\nu$ in
$n_\nu,A_{j,\nu},B_{j,\nu},H_{j,\nu}$
for $j\in[3]$. Use the specified ordered bases
of the $H_j$ and the dual basis for $H_1^\vee$. Write
$J_j\coloneqq J_{A_j,B_j}:\C[H_j]\to\mcH_{\Gamma_{j,\nu}}$
for the coset encodings, and use $J_1^\vee$ for the dual
encoding in \Cref{lem:trilinear-template}.

\emph{The scalar and tape encodings.}
Put $V\coloneqq V_\nu\le H_3$ with the basis of nonzero rows
of a spanning matrix in reduced row echelon form, and let
$\iota_V:\C[V]\hookrightarrow\C[H_3]$ be inclusion.
Since $1\le\dim V\le d_0$, \Cref{thm:bilinear-control} applied
to $\mu\coloneqq\mu_\nu:V\times H_2\to H_1^\vee$ gives
\[
 K_\nu\coloneqq K\ge
  \frac{\dim\operatorname{span}_{\F_2}\mu(V,H_2)}{d_0^2}
  \ge\kappa_{\rm t} n.
\]
Use $Q_{\rm s}\coloneqq\Gamma_{3,\nu}$,
$Q_{\rm t}\coloneqq\Gamma_{1,\nu}$ and put
$J_{\rm s}\coloneqq J_3\iota_V I_{\rm s}$ and $J_{\rm t}\coloneqq J_1^\vee
I_{\rm t}$.
On $H_3$ write $R_{\rm s}$ for the subspace $R$ in
\Cref{thm:bilinear-control}. Use $R_{\rm s}\le R_{\rm s}+\F_2e$
with quotient labeled by $z\mapsto ze+R_{\rm s}$ for $z\in\F_2$.
On $H_1^\vee$ use $\{0\}\le S$ with the labels given by $\lambda$
in that theorem, identifying $H_1^\vee$ with $B_1^\perp/A_1^\perp$
by the pairing in \Cref{subsec:css-codes}.
By \Cref{lem:code-products-subcodes} the composites are CSS
encodings, with stabilizers containing those of their ambient
codes. Thus both distances are at least $\delta n$.

\emph{Ambient types.}
Use $J_3,J_2,J_1^\vee$ as the three \emph{ambient types}.
Expand preparations, readouts, translations, characters and additions on $V$
by \Cref{prop:source-space-preparation}, since $T_\nu^{h_\nu}=\id_{H_3}$
with $h_\nu$ odd and $V=\im\mathsf N_\nu$. On the other types these calls
already act on the full spaces. The shear $B_{\widetilde\mu}$ on
$H_3,H_2,H_1^\vee$ restricts to $B_\mu$ when the first slot lies
in $\C[V]$.

\emph{Ambient operations.}
Preparations and readouts are cases 2 and 3 of
\Cref{def:ambient-protocol}. For case 1,
\Cref{lem:ambient-linear-operations} supplies characters,
translations, additions and the three shears on $H_3$ for
$t_\nu,u_\nu,w_\nu$. The descent and incidence bounds of
\Cref{thm:processor-code-family} allow \Cref{lem:trilinear-template}
for $B_{\widetilde\mu}$. Thus the arity is at most three and
$D_0\coloneqq\max\{6,3w-2\}$ suffices.

\emph{Number of copies.}
Each path has at most $L(d_0)$ calls before expansion and each
call expands to at most $58$ operations. Reserve $q_b+b+1$
copies of each ambient type, where
$q_b\coloneqq58L(d_0)$ and $B_b\coloneqq3(q_b+b+1)$.
Assign the first $b+1$ copies of $J_3,J_1^\vee$ to the specified
scalar and tape slots, respectively. Whenever a specified slot is vacated and then prepared again,
use its assigned copy. For each other preparation along a path
use the next unused auxiliary copy of its type and keep that
assignment until readout. There are at most $q_b$ preparations
on a path, and every leaf retains precisely the specified output
slots.

\emph{Allocation and refinement.}
For each block $i\in[B_b]$ use a logical register of size equal
to the quotient dimension, a physical code register $Q^{[i]}$ and a
register $A_i^{\rm chk}$ of one ancilla per check, all disjoint.
Keep each check's position under duality to preserve incidence.
Since $|Q^{[i]}|\le n$ and $|A_i^{\rm chk}|\le wn$, and some block
has size $n$, we have
\[
 \Gamma_\nu\coloneqq\bigsqcup_{i=1}^{B_b}(Q^{[i]}\sqcup A_i^{\rm chk}),
 \qquad N_\nu\coloneqq|\Gamma_\nu|,\qquad
 n\le N_\nu\le B_b(w+1)n.
\]
All ambient presentations have filling
constant at most $a$, check weight and incidence at most $w$,
and distance at least $\delta n$.
For each active set $A$ let $\overline J[A]$ be the product of
the ambient encodings on its assigned copies. Put
$j[A]\coloneqq\overline J[A]^\dagger J[A]$. It is the product
of $\iota_V I_{\rm s}$ on scalars and $I_{\rm t}$ on tapes.
Fix a requested instrument with branch operators $V_z$ and
input and output sets $A,A'$. Each history $\theta$ of the
expanded protocol determines a history $\eta$ of the original
protocol by the outcome functions of its successive refinements.
Let $K_\theta,M_\eta$ be their respective operators, and let
$E_A,E_{A'}$ be the products of the inclusions $\iota_V$ on
scalar copies and identities on tape copies. For the original
outcome function $d$, substitution in \Cref{eq:bilinear-refinement}
gives
\[
 K_\theta j[A]=K_\theta E_A I[A]
       \in\C E_{A'}M_\eta I[A]\subseteq\C j[A']V_{d(\eta)}.
\]

\emph{Protection against faults.}
Apply \Cref{lem:protected-protocols} with $B_b$ blocks,
$C_{\rm sz}=w$, the bounds $a,w,\delta,D_0$ above and
$q=q_b$. With $R,\sigma,D_*$ from the lemma, take
$R_b\coloneqq R$, $c_b\coloneqq\delta/(1+\sigma)$, and $D_b\coloneqq q_bD_*$.
For every integer $0\le p<c_b n$, the lemma gives
\Cref{eq:pauli-coefficient-condition} under
$J[A],J[A']$ at radius $r=\lfloor R_b p\rfloor$, with $2r<\delta n$.

\emph{Interaction graph.}
Include in $G_\nu$ the check-incidence edges, the coordinate
matchings for copies of the same type, the matchings for
$t_\nu,u_\nu,w_\nu$ between copies of $J_3$ in both orders,
and all three edges of every triple of $\mathcal T_\nu$ on each
selection of one copy of each type. A position has at most $w$
check neighbors and at most seven neighbors per other copy from
the matchings, counting the coordinate matching and both orders
for each permutation. Each choice of two other copies gives at
most $w$ triples through the position. Thus take
$C_b\coloneqq B_b(w+1)$ and $\Delta_b\coloneqq w+7B_b+2wB_b^2$.
This graph is independent of the instrument. All constructions
are computable from the given data and $\nu_0\coloneqq1$ suffices.
\end{proof}

\begin{corollary}
\label[corollary]{cor:real-entry}
For $b=12$ and an integer $\nu\ge\nu_0$ use the allocation,
ambient presentations and graph constructed in the proof of
\Cref{thm:real-processor}. Let $a\ge1$ be a common filling bound
for those presentations and $w\ge1$ an integer bounding their
check weights and incidences. Put
$R\coloneqq\kappa(a,w)$, the recovery constant of \Cref{eq:recovery-constant}.
Let $A\subseteq\mathcal J_b$ index the active scalar and tape
registers. Put $Q\coloneqq Q_A$, $J\coloneqq J[A]:\mcH_{L_A}\to\mcH_Q$
and $\mcQ\coloneqq\im J$.
There is a circuit of depth at most $4w+8$ on the same allocation
with the following property.
For integers $s,p\ge0$, put $r\coloneqq \lfloor Rp\rfloor$ and suppose
$2s+2Rp<\delta_*n_\nu$.
The circuit implements $I_{L_A}$ from
radius $s$ to radius $r$ under $J,J$, at budget $p$.
It uses only the ambient check-incidence graph.
\end{corollary}
\begin{proof}
Apply \Cref{thm:unitary-recovery,lem:round-padding} to the
ambient product $\overline J[A]$ at unitary depth zero, using
$2s+2Rp<\delta_*n_\nu$. Restrict both endpoints by
$\overline J[A]^\dagger J$ via \Cref{lem:implementation-refinement}.
\end{proof}

\subsection{Real Pauli Operators}
\label{subsec:real-pauli-control}

Fix a logical register $L$, a position $c\notin L$ and a
Hermitian Pauli $P$ on $L$. Put $L^+\coloneqq\{c\}\sqcup L$.
For $z\in\F_2$ define the \emph{spectral projections} of $P$ by
\[
 \Pi_{P,z}\coloneqq\frac{I_L+(-1)^zP}{2}\in\End(\mcH_L).
\]
The \emph{measurement of $P$} is
$\{\Ad_{\Pi_{P,z}}\}_{z\in\F_2}$ on $\End(\mcH_L)$.
Define the \emph{controlled Pauli} $C_P$ and its conjugate
$A_P$ on $\mcH_{L^+}$ and $E_P:\mcH_L\to\mcH_{L^+}$ by setting,
for $\psi\in\mcH_L$,
$C_P\coloneqq\ketbra00_c\otimes I_L+\ketbra11_c\otimes P$, $A_P\coloneqq
H_cC_PH_c$, and $E_P\psi\coloneqq A_P(\ket0_c\otimes\psi)$.

\begin{lemma}
\label[lemma]{lem:real-pauli-control}
Use the allocation of \Cref{thm:real-processor} at an integer
$\nu\ge\nu_0$. Choose $A\subseteq\mathcal J_{12}$ with
$|A|\le10$ and a scalar index $u\in\mathcal J_{12}\setminus A$
with $L_u=\{c\}$. Set $L\coloneqq L_A$, $A^+\coloneqq A\cup\{u\}$.
For each Hermitian Pauli $P=i^aX^v Z^w$ on $L$, where $0\le a\le3$
is an integer and $v,w\in\F_2^L$, write $v_j,w_j$ for the
restrictions to $L_j$ for $j\in A$, and put
$\ell_j(x)\coloneqq\langle w_j,x\rangle$
for $x\in\F_2^{L_j}$. With common control $c$ we have
\[
 C_P=(S_c^a\otimes I_L)\prod_{j\in A}T_{v_j}D_{\ell_j},\qquad
 A_P=I_c\otimes\Pi_{P,0}+X_c\otimes\Pi_{P,1}.
\]
Here $T_{v_j},D_{\ell_j}$ act on $\{c\}\sqcup L_j$ by the
formulas of \Cref{thm:bilinear-control}, using the order of
$L_j$ to identify its label space with $\F_2^{[K_\nu]}$ for
a tape and with $\F_2$ for a scalar.
If $P$ is real, the following implementations on $\Gamma_\nu$
work for every integer $0\le p<c_{12}n_\nu$ at radius
$\lfloor R_{12}p\rfloor$, with width at most
$C_{12}n_\nu$, depth at most $46D_{12}$ and interaction
degree at most $\Delta_{12}$.
\[
 \renewcommand{\arraystretch}{1.18}
 \begin{array}{c|c|c|l}
 \text{instrument}&\text{input encoding}&\text{output encoding}
       &\text{use of }L_u\\ \hline
 \Ad_{C_P}&J[A^+]&J[A^+]&\text{existing control}\\
 \Ad_{E_P}&J[A]&J[A^+]&\text{new output}\\
 \{\Ad_{\Pi_{P,z}}\}_{z\in\F_2}&J[A]&J[A]&\text{prepared and read out}
 \end{array}
\]
For any $B\subseteq\mathcal J_{12}\setminus A^+$ with
$|B|+|A^+|\le 12$, the same bounds hold with each branch
operator tensored with $I_{L_B}$ and $A,A^+$ in the encoding
columns replaced by $A\cup B,A^+\cup B$, respectively.
\end{lemma}
\begin{proof}
The product for $C_P$ has blocks $I_L,i^aX^vZ^w$ on control
values $0,1$. Conjugating by $H_c$ gives the stated $A_P$ since
$H_c\ketbra ss_c H_c=(I_c+(-1)^sX_c)/2$ for $s\in\F_2$.
For $\psi\in\mcH_L$ and $z\in\F_2$,
\[
 E_P\psi=\sum_{u'\in\F_2}\ket{u'}_c\otimes\Pi_{P,u'}\psi,\qquad
 (\bra z_c\otimes I_L)E_P=\Pi_{P,z}.
\]
When $P$ is real, $a$ is even, so $S_c^a$ is $I$ or $Z$.
A tape target uses at most two operations. For a scalar target
$j$ with $L_j=\{q\}$,
$T_{v_j}=\mathrm{CX}_{c,q}^{v_q}$ and
$D_{\ell_j}=H_q\mathrm{CX}_{c,q}^{w_q}H_q$,
since $HXH=Z$. This costs at most four calls per target, plus at
most five calls for the sign, zero preparation, two Hadamards and
computational readout. Hence $4|A|+5\le46$ calls suffice.
Compose the preparations, gates and readouts by
\Cref{thm:real-processor,prop:instrument-composition}.
These calls use only $A^+$ at their endpoints, so the same
composition with $I_{L_B}$ applies within the allocation.
\end{proof}

\section{Phase References}
\label{sec:phase-references}

The operations of \Cref{thm:real-processor} are real, so they cannot
produce the phase $i$. This section adds one encoded copy of the state
$\ket\theta=(\ket0-i\ket1)/\sqrt2$, an eigenvector of $Y$ with
eigenvalue $-1$, on a scalar register. Applied to this copy under the
control of any scalar, the real operation $XZ$ acts as the phase gate
$S$ on the control and leaves the copy unchanged. For this use of a
reusable $Y$ eigenstate, see Dennis et al.~\cite[Eqs.~(110)--(112)]{DKLP02}
and Aliferis~\cite[Section~5.3.4.1]{Ali07}. The difficulty is the preparation, since the sign of the $Y$
eigenvalue cannot be read from a single qubit under adversarial faults.
We encode this sign redundantly in the record of a destructive
measurement of an entire tape, and use the pivot estimate of
\Cref{lem:pivot-estimate} to separate the two possible sets of records.
\Cref{thm:phase-references} summarizes the outcome, namely protected
implementations of bounded depth of the gate $S$, of arbitrary
controlled Hermitian Paulis and of arbitrary Hermitian Pauli
measurements.

For $y\in\F_2$ define the one-position \emph{$Y$-basis} and $\ket\theta$ by
$\ket{\upsilon_y}\coloneqq2^{-1/2}(\ket0+i(-1)^y\ket1)$ and
$\ket\theta\coloneqq\ket{\upsilon_1}$.
Then $Y\ket{\upsilon_y}=(-1)^y\ket{\upsilon_y}$ and
$Z\ket{\upsilon_y}=\ket{\upsilon_{1+y}}$.
An encoded copy of $\ket\theta$ is called a \emph{phase reference}.

Fix disjoint logical registers $L,\{\rho\}$ and Clifford encodings
$J_D:\mcH_L\to\mcH_{Q_D}$ and
$J_\rho:\mcH_{\{\rho\}}\to\mcH_{Q_\rho}$ on disjoint physical registers.
For $\psi\in\mcH_L$, put
\[
 V_\theta : \mcH_L\to\mcH_{L\sqcup\{\rho\}},\quad
 V_\theta\psi \coloneqq\psi\otimes\ket\theta_\rho,\qquad
 J_D^\theta : \mcH_L\to\mcH_{Q_D\sqcup Q_\rho},\quad
 J_D^\theta \coloneqq (J_D\otimes J_\rho)V_\theta.
\]
Take a Clifford extension $U_\rho$ of $J_\rho$ with
input position $\rho$ and zero positions $B_\rho$. Since
$\ket\theta=S^\dagger H\ket0$, precomposing the product
extension with $S^\dagger H$ on $\rho$ gives a Clifford
extension of $J_D^\theta$. Put
\[
 R_\rho\coloneqq U_\rho(-Y_\rho\otimes I_{B_\rho})U_\rho^\dagger .
\]
Before conjugation, $-Y_\rho$ commutes with the $Z$ stabilizers
on $B_\rho$ and fixes precisely the line $\C\ket\theta_\rho$
on $\rho$. Thus adjoining $I_{Q_D}\otimes R_\rho$ to the product
stabilizer gives $\im J_D^\theta$ with at least the product distance
by \Cref{lem:code-products-subcodes}.

\begin{theorem}
\label{thm:phase-references}
Fix the data of \Cref{thm:processor-code-family}.
There are real numbers $c,C,R>0$ and integers $D,\Delta,\nu_0\ge1$
with the following property. For every integer $\nu\ge\nu_0$, put
$n\coloneqq n_\nu$, $K\coloneqq K_\nu$ and take the allocation
$\Gamma\coloneqq\Gamma_\nu$ of \Cref{thm:real-processor} with
$b=12$. Then $n\le|\Gamma|\le Cn$ and one graph on $\Gamma$ of
maximum degree at most $\Delta$ supports all the following circuits.

Fix $\mathcal D\subseteq\mathcal J_{12}$ with $|\mathcal D|\le6$
and a scalar index $j_\rho\in\mathcal J_{12}\setminus\mathcal D$.
Write $L_{j_\rho}=\{\rho\}$, $Q_\rho\coloneqq Q_{j_\rho}$ and
$J_\rho\coloneqq J^{(j_\rho)}$. Use data registers and encoding
\[
 L\coloneqq\bigsqcup_{j\in\mathcal D}L_j,\qquad
 Q_D\coloneqq\bigsqcup_{j\in\mathcal D}Q_j,\qquad
 J_D\coloneqq J[\mathcal D]:\mcH_L\to\mcH_{Q_D}.
\]
There is a circuit of depth at most $Cn$ implementing $V_\theta$
under $J_D,J_D\otimes J_\rho$. It also implements $I_L$ under
$J_D,J_D^\theta$.

With $J_D^\theta$ at both endpoints, the following operations have
implementations of depth at most $D$.
\begin{enumerate}
 \item $S_g$ for any $g\in L$ in a scalar register.
 \item For any $g\in L$ in a scalar register and any Hermitian
       Pauli $P$ on $L\setminus\{g\}$, the controlled Pauli $C_P$
       with control $g$.
 \item $\{\Pi_{P,z}\}_{z\in\F_2}$ for any Hermitian Pauli $P$ on $L$.
\end{enumerate}
Unmentioned data positions carry the identity. Each implementation
in the sense of \Cref{def:operation-implementation} works for
every integer $0\le p<cn$ at budget $p$ and radius
$r\coloneqq\lfloor Rp\rfloor$. For these budgets $2r$ is less
than both endpoint distances. All auxiliary preparations are
included. The encodings and graph are computable from $\nu$.
The circuits and outcome functions are computable given also
the requested registers and operation, independently of $p$.
\end{theorem}

\subsection{Separation of the Two Eigenvalues}
\label{subsec:phase-separation}

\begin{lemma}
\label[lemma]{lem:phase-character-separation}
Fix a CSS encoding $J_A:\mcH_A\to\mcH_{Q_A}$ with
$K\coloneqq|A|\ge1$, $m\coloneqq|Q_A|$ and stabilizer label
space $S_A$. Take pivot sets $I_Z,I_X$, their union $I$ and
the free positions $F$ of \Cref{lem:css-pivots}.
There is a batch measurement on $Q_A$ with singleton
batches, using $Z$ on $I_Z$, $X$ on $I_X$ and a choice of
$X,Y,Z$ at each $i\in F$. Write $M_i$ for the measured Pauli
at $i\in Q_A$, $\pi:V_{Q_A}\to\F_2^{Q_A}$ for the record shift
and $\varphi\in\F_2^{Q_A}$ for the word with
$\varphi_i\coloneqq\mathbf1_{M_i=Y_i}$. Then
\begin{equation}
 \min_{u\in S_A}|\varphi+\pi(u)|>\Delta_\theta,\qquad
 \Delta_\theta\coloneqq\frac{K^2}{64m}.
 \label{eq:phase-character-separation}
\end{equation}
\end{lemma}
\begin{proof}
Choose the measured Paulis on $F$ independently and uniformly.
For fixed $u\in S_A$ the restriction of $\varphi+\pi(u)$ to $I$ equals
$\lambda(u)$ in \Cref{lem:css-pivots}. If $u$ has label $(x,z)$
at $i\in F$, the three choices $X,Y,Z$ give the respective
bits $z,1+x+z,x$.
Their sum is one in $\F_2$, so each free bit is one with
probability at least $1/3$. Apply \Cref{lem:pivot-estimate}
with $n=m$, $q=K$, $h=m-K$, $j(u)=K$ and $D_u=|\varphi+\pi(u)|$,
then enumerate to find a choice satisfying \Cref{eq:phase-character-separation}.
\end{proof}

\subsection{Preparation on One Scalar}
\label{subsec:phase-factory}

Use \Cref{lem:phase-character-separation}. Write $W$ for the
unitary before measurement on $Q_A$, $W_F$ for its factor on $F$ and
$U:\mcH_A\to\mcH_F$ for the real Clifford of \Cref{lem:css-pivots}.
Fix a scalar $\{\rho\}$ disjoint from $A$. For $i\in F$ define
on $A$ and $A\sqcup\{\rho\}$, respectively,
\[
 p_i\coloneqq U^\dagger W_F^\dagger Z_i W_F U,\qquad
 P_i\coloneqq p_i\otimes Y_\rho^{\varphi_i}.
\]
The $p_i$ are commuting Hermitian Paulis with
$\overline{p_i}=(-1)^{\varphi_i}p_i$ since $W_F^\dagger Z_i W_F$
is the measured Pauli and $U$ is real. Thus the $P_i$ are
commuting real Hermitian Paulis.

Prepare zeros on $A,\{\rho\}$ and measure the $P_i$ in order.
For a string $\tau\in\F_2^F$ of these outcomes, put
\[
 \ket{\Omega_\tau}\coloneqq
  \left(\prod_{i\in F}\Pi_{P_i,\tau_i}\right)
      (\ket{0_A}\otimes\ket0_\rho).
\]
Completeness gives $\sum_\tau\|\Omega_\tau\|^2=1$.
Extend $\tau$ by zero on $I$ to a word $\widetilde\tau$ on $Q_A$.
For $y\in\F_2$ define the \emph{record set}
$\mathcal Y_{\tau,y}\coloneqq\widetilde\tau+y\varphi+\pi(S_A)$.
For each $z\in\F_2^{Q_A}$ let $\operatorname{dec}_\tau(z)$ be the
bit $y$ minimizing $\min_{z'\in\mathcal Y_{\tau,y}}|z+z'|$,
choosing zero in a tie. The distance between the two sets exceeds
$\Delta_\theta$ by \Cref{eq:phase-character-separation}.

\begin{lemma}
\label[lemma]{lem:phase-factory-branches}
For every $\tau\in\F_2^F$, $z\in\F_2^{Q_A}$ and Pauli $P$ on $Q_A$
with $\operatorname{wt}(P)<\Delta_\theta/2$, there is a scalar
$a_{\tau,z,P}\in\C$ with
\begin{equation}
 Z_\rho^{1+\operatorname{dec}_\tau(z)}
    (\bra z WPJ_A\otimes I_{\{\rho\}})\ket{\Omega_\tau}
       =a_{\tau,z,P}\ket\theta_\rho .
 \label{eq:phase-displaced-branch}
\end{equation}
For $P=I_{Q_A}$ these scalars satisfy
$\sum_{\tau,z}|a_{\tau,z,I_{Q_A}}|^2=1$.
\end{lemma}
\begin{proof}
First take $P=I_{Q_A}$. For $y\in\F_2$ consider
$b_y\coloneqq(\bra z WJ_A\otimes\bra{\upsilon_y}_\rho)\ket{\Omega_\tau}$.
Put $u\coloneqq\lambda^{-1}(z|_I)$ and $z'\coloneqq z+\pi(u)$.
For some phase $\zeta$, \Cref{eq:pivot-reduction,eq:pivot-contraction}
give
$b_y=\zeta\,2^{-|I|/2} (\bra{z'|_F} W_F
U\otimes\bra{\upsilon_y}_\rho)\ket{\Omega_\tau}$.
For $i\in F$ we have $W_F U p_i=Z_iW_F U$. Evaluating $P_i$
on the ket and on the reduced bra gives
\[
 (-1)^{\tau_i}b_y=(-1)^{z'_i+y\varphi_i}b_y.
\]
If $b_y\ne0$, then $z'=\widetilde\tau+y\varphi$ since $z'|_I=\varphi|_I=0$,
so $z\in\mathcal Y_{\tau,y}$. At most one of $b_0,b_1$ is nonzero,
and $Z_\rho^{1+y}\ket{\upsilon_y}=\ket\theta$.
This proves the identity at $I_{Q_A}$ with
$\sum_{\tau,z}|a_{\tau,z,I_{Q_A}}|^2=\sum_\tau\|\Omega_\tau\|^2=1$
by isometry of $WJ_A$ and unitarity of the corrections.

For $P$ of label $v$, \Cref{eq:batch-projectors} shifts $z$ to
$z+\pi(v)$ up to phase. Since $|\pi(v)|<\Delta_\theta/2$,
membership of the shifted record in $\mathcal Y_{\tau,y}$
implies $\operatorname{dec}_\tau(z)=y$, as required.
\end{proof}

\begin{lemma}
\label[lemma]{lem:phase-before-recovery}
Use $J_D,J_\rho,V_\theta,J_D^\theta$ from the start of
\Cref{sec:phase-references} and $A,Q_A,J_A,K,m$ and
$\{P_i\}_{i\in F}$ from \Cref{subsec:phase-factory}.
Suppose $A$ is disjoint from $L\sqcup\{\rho\}$ and $Q_A$ is
disjoint from $Q_D\sqcup Q_\rho$. Take a physical register $\Gamma$
containing $Q_D\sqcup Q_\rho\sqcup Q_A$. Fix integers $r,p\ge0$
such that
\[
 2(r+5p)<\Delta_\theta=\frac{K^2}{64m}.
\]
Suppose the preparations of $\ket{0_A},\ket0_\rho$ followed
by the $K$ measurements of the real Hermitian Paulis $P_i$ on
$A\sqcup\{\rho\}$ have implementations on $\Gamma$ at radius
$r$ and budget $p$, with the product encodings on the registers
present and with the identity on $L$ retained throughout.
Appending eleven layers of one-position operations implements
$V_\theta$ under $J_D,J_D\otimes J_\rho$ from radius $r$ to
radius $r+11p$ at budget $p$. The same circuit implements $I_L$
under $J_D,J_D^\theta$ at those radii and budget. The appended
layers are computable from the CSS encoding $J_A$ and a Clifford
extension of $J_\rho$, independently of $p,r$.
\end{lemma}
\begin{proof}
Put $Q_{\rm s}\coloneqq Q_D\sqcup Q_\rho$ and
$J_{\rm s}\coloneqq J_D\otimes J_\rho$.
By \Cref{prop:instrument-composition} the prefix implements, under $J_D,J_A\otimes J_{\rm s}$,
the maps $V_\tau:\mcH_L\to\mcH_{A\sqcup L\sqcup\{\rho\}}$
defined for $\tau\in\F_2^F$ and $\psi\in\mcH_L$ by
$V_\tau\psi\coloneqq\ket{\Omega_\tau}_{A,\rho}\otimes\psi_L$
with tensor factors ordered by label. Append the batch measurement
on $Q_A$, padded to depth five. For record $z$ set
$y\coloneqq\operatorname{dec}_\tau(z)$ and use six one-position
layers on $Q_\rho$ for a physical representative of $Z_\rho^{1+y}$
as in \Cref{prop:css-syndrome-correction}. Their product $C_{\tau,z}$
on $Q_{\rm s}$ satisfies
\[
 C_{\tau,z}J_{\rm s}
   =\gamma_{\tau,z}J_{\rm s}(I_L\otimes Z_\rho^{1+y})
\]
for a phase $\gamma_{\tau,z}$. For each Pauli $P$ on $Q_A$
meeting at most $r+5p$ singleton batches, the assumed inequality
and \Cref{eq:phase-displaced-branch} give
$(\bra z WPJ_A\otimes C_{\tau,z}J_{\rm s})V_\tau =\gamma_{\tau,z}a_{\tau,z,P}
J_{\rm s} V_\theta$.
By \Cref{lem:corrected-batch-branches} the whole circuit implements
$V_\theta$ with output radius $r+11p$. Since
$J_{\rm s}V_\theta=J_D^\theta$, \Cref{lem:implementation-refinement}
with inclusions $I_L,V_\theta$ gives the second assertion.
\end{proof}

\subsection{Implementation and Fault Bounds}
\label{subsec:phase-implementation}

\begin{proof}[Proof of \Cref{thm:phase-references}]
Use the constants $c_{12},D_{12},C_{12},\Delta_{12},\kappa_{\rm t},\delta_*,
\nu_0$ of \Cref{thm:real-processor}.
For the common ambient filling bound $a$ and check bound $w$
of \Cref{subsec:real-implementation}, set
\[
 R\coloneqq R_{12}=\kappa(a,w),\qquad
 c\coloneqq\min\left\{c_{12},\frac{\kappa_{\rm t}^2}{128(R+5)},
                             \frac{\delta_*}{4R+22}\right\}.
\]
For any permitted $\nu,\mathcal D,j_\rho$ choose an unused tape
index $j_A\in\mathcal J_{12}\setminus(\mathcal D\cup\{j_\rho\})$.
Put $A\coloneqq L_{j_A}$, $Q_A\coloneqq Q_{j_A}$,
$J_A\coloneqq J^{(j_A)}$ and $m\coloneqq|Q_A|$.
By \Cref{subsec:real-implementation},
$n\ge m\ge K\ge\kappa_{\rm t} n$, so
$\Delta_\theta=K^2/(64m)\ge\kappa_{\rm t}^2 n/64$.
For every integer $0\le p<cn$ put
$r\coloneqq\lfloor Rp\rfloor$ and $u\coloneqq r+11p$. Then
\begin{equation}
 2(r+5p)\le2(R+5)p<\kappa_{\rm t}^2 n/64\le\Delta_\theta,\qquad
 2u+2Rp\le(4R+22)p<\delta_* n.
 \label{eq:phase-fault-bounds}
\end{equation}
The distance bound $\delta_* n$ holds before and after fixing
the reference by \Cref{thm:real-processor,lem:code-products-subcodes}.

By \Cref{thm:real-processor,lem:real-pauli-control} the two
preparations and $K$ measurements of \Cref{lem:phase-before-recovery}
are available at radius $r$ using at most eight registers plus one
measurement scalar. By \Cref{eq:phase-fault-bounds} append the
eleven layers to reach radius $u$, then recover on $Q_D\sqcup Q_\rho$
under $J_D\otimes J_\rho$ by \Cref{cor:real-entry}. Composition
gives $V_\theta$ at radius $r$, hence $I_L$ under $J_D,J_D^\theta$
by output restriction.

For a real operation of \Cref{thm:real-processor} on data and at
most one additional scalar distinct from $\rho$, let
$B:\mcH_{L_0}\to\mcH_{L_1}$ be a branch operator. For
$i\in\{0,1\}$ write $V_{\theta,i}\psi\coloneqq\psi\otimes\ket\theta_\rho$
for $\psi\in\mcH_{L_i}$. Keeping $\rho$ active gives
$(B\otimes I_{\{\rho\}})V_{\theta,0}=V_{\theta,1}B$, so
\Cref{lem:implementation-refinement} gives $B$ with fixed reference.

We use the phase-gate construction with a reusable $Y$ eigenstate
as in Aliferis~\cite[Section~5.3.4.1, Fig.~5.13]{Ali07}. Our choice
of eigenvalue fixes the order of the two controlled gates.
For a data or additional scalar $g$ put
$\mathrm{CZ}_{g,\rho}\coloneqq H_\rho\mathrm{CX}_{g,\rho}H_\rho$.
Since $XZ\ket\theta=i\ket\theta$, for $x\in\F_2$,
\[
 \mathrm{CX}_{g,\rho}\mathrm{CZ}_{g,\rho}
    (\ket x_g\otimes\ket\theta_\rho)
  =\ket x_g\otimes X^xZ^x\ket\theta_\rho
  =i^x\ket x_g\otimes\ket\theta_\rho.
\]
Thus endpoint restriction implements $S_g$ in four real operations.
Take $g$ in a data scalar or a fresh scalar distinct from $\rho$.
Put $M\coloneqq L\setminus\{g\}$. For a Hermitian Pauli
$P=i^h X^v Z^{v'}$ on $M$, with integer $0\le h\le3$ and
$v,v'\in\F_2^M$, the factorization of \Cref{lem:real-pauli-control}
gives $C_P$ with control $g$ in
at most $4\cdot6$ real operations for the targets and $4h$ for
$S_g^h$. For measurement take $g$ fresh, prepare $\ket0_g$, apply $H_g C_P H_g$
and read out $g$, adding four operations. The branch at $z\in\F_2$
is $(\bra z_g\otimes I_L)E_P=\Pi_{P,z}$. Thus
\Cref{prop:instrument-composition} gives radius $r$ and depth at
most $D\coloneqq40D_{12}$ in all three cases.

The preparation depth is at most
$(2+46K)D_{12}+11+4w+8 \le \bigl(48D_{12}+11+4w+8\bigr)n$,
using the bound of \Cref{lem:real-pauli-control} for each real
Pauli measurement. Take $C\coloneqq\max\{C_{12},48D_{12}+11+4w+8\}$
and $\Delta\coloneqq\max\{1,\Delta_{12}\}$. All new layers act
on single positions and the recovery edges are already present.
All classical choices are computable by the constructions above.
\end{proof}

\section{A Universal Processor at Constant Space Overhead}
\label{sec:universal-processor}

We now have every operation needed for universal computation on
processor tapes. \Cref{thm:real-processor} provides preparations, readouts
and the real gates $H,\mathrm{CX},\mathrm{CCX}$ on scalars, together with
controlled translations and characters on tapes, and
\Cref{thm:phase-references} adds the phase gate, controlled Hermitian
Paulis and Pauli measurements. This section compiles Clifford--Toffoli
circuits into these operations and proves \Cref{thm:constant-overhead}.

The compilation is organized around two unitaries, the Pauli rotation and
the cubic phase of \Cref{eq:cubic-pauli-phase}. Every Clifford unitary is
a short product of Pauli rotations (\Cref{lem:pauli-rotations}), a Toffoli
gate is a cubic phase conjugated by a Hadamard, and conjugation by a
Clifford preserves both forms. Both unitaries are implemented in a bounded
number of processor operations by writing Pauli eigenvalues on control
scalars (\Cref{prop:unitary-compiler}). Nothing in this section uses the
memory codes or the transfer of \Cref{sec:bell-transfer}. The same
compiled operations are reused in \Cref{sec:prescribed-redundancy}.

\subsection{Pauli Rotations and Cubic Phases}
\label{subsec:rotations-cubic}

Fix a register $\Omega$. For a Hermitian Pauli $P$ on $\Omega$
and pairwise commuting Hermitian Paulis $P_1,P_2,P_3$ on $\Omega$, define
\begin{equation}
 \mathsf R(P)\coloneqq\frac{I_\Omega+iP}{\sqrt 2},
 \qquad
 \mathsf U(P_1,P_2,P_3)
     \coloneqq I_\Omega-2\prod_{j=1}^3\frac{I_\Omega-P_j}{2}.
 \label{eq:cubic-pauli-phase}
\end{equation}
We call these a \emph{Pauli rotation} and a \emph{cubic phase},
respectively. Both are unitary since $P^2=I_\Omega$ and the
product in $\mathsf U$ is an orthogonal projection.

For the corresponding expansion of a Clifford conjugate of Toffoli
as a cubic phase, see Mukhopadhyay~\cite[Section~3.1, Eqs.~(2) and~(4)]{Muk24}.
Here we move the accumulated Clifford to the end of the computation.

For a Clifford $F$ on $\mcH_\Omega$ define
$\sigma_F:V_\Omega\to V_\Omega$ by
$FP_vF^\dagger\in\{\pm P_{\sigma_F(v)}\}$ for $v\in V_\Omega$,
where $P_v$ is the unsigned Pauli of label $v$. Conjugation
preserves products and commutation signs, so $\sigma_F$ is a
symplectic automorphism, with $\sigma_{FG}=\sigma_F\sigma_G$ for
Cliffords $F,G$.

For $v\in V_\Omega$ define the \emph{transvection} $T_v$ by
$T_vx\coloneqq x+[x,v]v$ for $x\in V_\Omega$.
For Hermitian Paulis $P,P'$ on $\Omega$,
the conjugate $\mathsf R(P)P'\mathsf R(P)^\dagger$ is $P'$ if $PP'=P'P$ and
$iPP'$ if $PP'=-P'P$.
Thus $\mathsf R(P)$ is Clifford, and $\sigma_{\mathsf R(P_v)}=T_v$.

Koenig and Smolin~\cite[Lemma~2 and Figs.~2--3]{KS14} factor every
symplectic automorphism of $\F_2^{2q}$ into at most $4q$ transvections.
We recall the argument and lift the factors to Pauli rotations.

\begin{lemma}
\label[lemma]{lem:pauli-rotations}
Fix a register $\Omega$ of size $q$ and a Clifford unitary $F$
on $\mcH_\Omega$. Up to phase, $F$ is an ordered product of at most $4q+2$
Pauli rotations. The factors are computable from its signed Pauli
action.
\end{lemma}
\begin{proof}
First we factor any symplectic automorphism $S$ on a binary
symplectic space of dimension $2q$ into at most $4q$ transvections.
Fix distinct nonzero $u,v$. If $[u,v]=1$, then $T_{u+v}u=v$.
Otherwise choose $w$ with $[u,w]=[v,w]=1$, possible by
nondegeneracy since distinct nonzero binary vectors are independent.
Then $T_{v+w}T_{u+w}u=v$.

For $q>0$ fix $e,f$ with $[e,f]=1$ and a product $A$ of at
most two transvections with $ASe=e$. Put $b\coloneqq ASf$,
$\epsilon\coloneqq1+[b,f]$ and $D\coloneqq T_{b+\epsilon e+f}T_e^\epsilon$.
Since $[e,b]=1$, we have $De=e$ and $T_e^\epsilon b=b+\epsilon e$.
Now $[b+\epsilon e,f]=1$, so $Db=f$ and $DAS$ fixes $e,f$.
Induct on their symplectic orthogonal complement of dimension
$2(q-1)$, whose transvections fix $e,f$. Since each transvection
is involutive, undoing $DA$ adds at most four factors, giving
$4(q-1)+4=4q$.

For a Clifford $F$ on $\Omega$, lift these factors of $\sigma_F$
to rotations $\mathsf R(P_v)$ in the same order and let $U$ be their
product. Then $Q\coloneqq FU^\dagger$ has trivial label action.
Write $QX_iQ^\dagger=(-1)^{a_i}X_i$ and
$QZ_iQ^\dagger=(-1)^{b_i}Z_i$ for $i\in\Omega$, with
$a,b\in\F_2^\Omega$. The Pauli $P_{(b,a)}$ has the same action.
Hence $P_{(b,a)}^\dagger Q$ commutes with the entire Pauli basis
and is scalar. Since $\mathsf R(P_{(b,a)})^2=iP_{(b,a)}$,
two more rotations suffice. The construction uses binary linear
algebra and the conjugation formula above.
\end{proof}

\subsection{Execution on Processor Tapes}
\label{subsec:unitary-compiler}

Fix the processor family of \Cref{thm:processor-code-family}.
Use \Cref{thm:phase-references} at any index
$\nu\ge\nu_0$ allowed there. Put $K\coloneqq K_\nu$.
In the allocation $\Gamma_\nu$ of \Cref{thm:real-processor} with
$b=12$, for $i\in[3]$ use the indices of $\mathcal J_{12}$ given by
$t_i\coloneqq(\mathrm t,i)$, $s_i\coloneqq(\mathrm s,i)$, and
$j_\rho\coloneqq(\mathrm s,4)$.
The tapes $L_{t_i}$ have size $K$, the controls $L_{s_i}=\{a_i\}$
are scalars, and $L_{j_\rho}=\{\rho\}$ is the reference.
Write $Q_\rho\coloneqq Q_{j_\rho}$, $J_\rho\coloneqq J^{(j_\rho)}$.
For $\mathcal D\subseteq\{t_i,s_i:i\in[3]\}$ put
\[
 D\coloneqq\bigsqcup_{j\in\mathcal D}L_j,\qquad
 Q_D\coloneqq\bigsqcup_{j\in\mathcal D}Q_j,\qquad
 J_D\coloneqq J[\mathcal D]:\mcH_D\to\mcH_{Q_D}.
\]
Use the endpoint encoding $J_D^\theta:\mcH_D\to\mcH_{Q_D\sqcup Q_\rho}$
of \Cref{sec:phase-references}, with $\rho$ fixed in $\ket\theta$.
A \emph{call} is an operation of \Cref{thm:real-processor} retaining
the reference or one of the three operations after preparation
in \Cref{thm:phase-references}, with identity on unmentioned data.
Use the endpoint encodings of the respective active sets. By
\Cref{subsec:phase-implementation} the common radius is
$\lfloor R_{12}p\rfloor$ for integer budgets $p\ge0$ below both
thresholds.

\begin{proposition}
\label[proposition]{prop:unitary-compiler}
Fix $\mathcal D\subseteq\{t_1,t_2,t_3\}$. Under $J_D^\theta$
at both endpoints, a Pauli rotation on $D$ uses at most $11$
calls and a cubic phase on $D$ at most $27$ calls. A Clifford on
any $q$ specified positions of $D$, $0\le q\le|D|$, extended by
the identity elsewhere, uses at most $11(4q+2)$ calls. All controls
are inactive at both endpoints.
\end{proposition}
\begin{proof}
For $h\in\{1,3\}$ let $P_1,\ldots,P_h$ be commuting Hermitian
Paulis on $D$ and $A$ the ordered union of the first $h$ controls.
For $j\in[h]$, $u\in\F_2$ and $e\in\F_2^h$ put
\[
 \Pi_{j,u}\coloneqq (I_D+(-1)^u P_j)/2,\qquad
 \Pi_e\coloneqq\prod_{j=1}^h\Pi_{j,e_j},\qquad
 \mathsf A\coloneqq\prod_{j=1}^h H_{a_j}C_{P_j}H_{a_j}.
\]
Here $C_{P_j}$ uses control $a_j$ and fixes the other controls.
Write $X_A^u\coloneqq\bigotimes_{j=1}^h X^{u_j}$ for $u\in\F_2^h$.
By the formula for $A_P$ in
\Cref{lem:real-pauli-control} and commutativity of the projectors,
for $e,f\in\F_2^h$,
\[
 \mathsf A=\sum_{u\in\F_2^h}X_A^u\otimes\Pi_u,\qquad
 \Pi_e\Pi_f=\mathbf1_{e=f}\Pi_e,\qquad \sum_{u\in\F_2^h}\Pi_u=I_D.
\]
For scalars $\{d_e\}_{e\in\F_2^h}$ in $\C$, put
$D_h\coloneqq\sum_{e\in\F_2^h} d_e\ketbra e e$ on $A$. For every
$\psi\in\mcH_D$ this gives
\[
 \mathsf A^\dagger(D_h\otimes I_D)\mathsf A(\ket{0_A}\otimes\psi)
   =\ket{0_A}\otimes\sum_e d_e\Pi_e\psi .
\]
Use $D_1\coloneqq S_{a_1}^\dagger=S_{a_1}^3$ or
$D_3\coloneqq H_{a_3}\mathrm{CCX}[(a_1,a_2,a_3)]H_{a_3}$.
Since $HXH=Z$, $D_3$ multiplies $\ket e_A$ by
$(-1)^{e_1e_2e_3}$. The respective data operators are
\[
 \Pi_{1,0}-i\Pi_{1,1}=e^{-i\pi/4}\mathsf R(P_1),\qquad
 I_D-2\Pi_{(1,1,1)}=\mathsf U(P_1,P_2,P_3).
\]
The $h$ zero preparations on $A$, $6h$ calls for $\mathsf A$ and
$\mathsf A^\dagger$, three calls for $D_h$ and $h$ computational
readouts on $A$ give $8h+3$ calls with at most $3+h\le6$ active
data registers. Each $C_{P_j}$ is one call by
\Cref{thm:phase-references}, and each $H_{a_j}$ by
\Cref{thm:real-processor}. Only the zero readout contributes, so
grouping all records implements the desired operator by
\Cref{prop:instrument-composition,lem:implementation-refinement}.
For a Clifford use \Cref{lem:pauli-rotations}, extending its
Paulis by the identity.
\end{proof}

\subsection{Proof of the Constant-Fraction Theorem}
\label{subsec:one-tape}

We can now prove the constant-fraction result using a single data tape.
The input is encoded on one tape of the processor, and neither memory
blocks nor transfers are involved. \Cref{sec:prescribed-redundancy} then
reduces the space overhead by sharing the processor among many memory
blocks.

\begin{proof}[Proof of \Cref{thm:constant-overhead}]
Choose the first $\nu\ge\nu_0$ allowed by \Cref{thm:phase-references}
with $K_\nu\ge L$ and abbreviate $n=n_\nu$, $K=K_\nu$.
Since $\kappa_{\rm t} n_\nu\le K_\nu\le n_\nu$ and
$n_{\nu+1}\le84n_\nu$, this index exists and
\[
 L\le n\le\max\{n_{\nu_0},84/\kappa_{\rm t}\}L .
\]
Indeed, for $\nu>\nu_0$ we have $\kappa_{\rm t} n_{\nu-1}\le K_{\nu-1}<L$.
Use the allocation and graph of \Cref{thm:phase-references}, with
$N\le Cn$ positions. The input encoding is
$J=J_{\rm t}\iota_{L,K}$ on the first tape, with all other
positions auxiliary. This CSS subcode has at least the ambient
distance by \Cref{lem:code-products-subcodes}.

Prepare the phase reference with this tape retained. Write each
Toffoli as a cubic phase between two Hadamards on its target.
Commuting the Clifford factors to the end conjugates each cubic
phase by a Clifford, preserving its form. Explicitly, for a Clifford
$F$ and a cubic phase $U$, use $UF=F(F^\dagger UF)$.
This leaves $t$ cubic phases in order followed by a single Clifford
on the first $L$ logical positions. By \Cref{prop:unitary-compiler}
these take at most $27t+11(4L+2)$ calls, each of bounded depth.
Including the $O(n)$ layers for the reference gives depth $O(L+t)$.

Let $c_{\rm P}$ be the smaller of the two positive budget coefficients
in \Cref{thm:real-processor,thm:phase-references}. For every integer
$0\le p<(c_{\rm P}/C)N$ the common radius $r=\lfloor R_{12}p\rfloor$
is at least $p$ and less than half the distance.
By \Cref{prop:instrument-composition,lem:implementation-refinement}
we may compose at this radius, return the fixed reference to the
workspace (\Cref{rem:output-to-workspace}), and restrict both tape
endpoints by $\iota_{L,K}$.
The net logical unitary acts trivially on the padding. Grouping the records gives
an implementation of the target unitary under $J,J$, up to an
irrelevant phase. For the initial fault, regard the auxiliary
positions as part of the environment. Restricting a physical Pauli
to the tape cannot increase its weight. Thus
\Cref{lem:correctable-initial-error} puts the input in the allowed
error space with the correct decoded state, and
\Cref{lem:instrument-normalization} gives exact simulation.
The length search and all circuit choices are computable. The
allocation, graph, encoding and decoding depend only on $L$.
\end{proof}

\section{Simulation at Prescribed Redundancy}
\label{sec:prescribed-redundancy}

This section proves the main theorem. The processor of
\Cref{sec:universal-processor} is now shared among $B=O(1/\varepsilon)$
blocks of a high-rate memory code. A block is teleported to the processor
tapes, operated on and teleported back, while all other blocks are kept
alive by recovery. The statement below is the full version of
\Cref{thm:intro-redundancy}. It covers adaptive circuits and records the
residual error and the interaction graph. Recall the cost $W(C)$ of
\Cref{subsec:circuits}, which equals $L+t$ for a unitary circuit on $L$
qubits with $t$ Toffoli gates.

\begin{theorem}
\label{thm:prescribed-redundancy}
There are absolute real constants $c>0$ and $A\ge1$ with the
following property. For every real number $0<\varepsilon\le1/2$
there are a real number $R_\varepsilon\ge1$ and integers
$L_0(\varepsilon)\ge1$ and $\Delta_\varepsilon\ge0$ for which
the following assertions hold. The constants satisfy
\[
 \max\{R_\varepsilon,\Delta_\varepsilon\}\le A\varepsilon^{-A}.
\]

Fix an integer $L\ge L_0(\varepsilon)$. There exist a register
$\Gamma'$ with a partition $\Gamma'=Q\sqcup A_{\rm aux}$,
a CSS code $\mcQ\subseteq\mcH_Q$ of dimension $2^L$, a CSS encoding
$J:\mcH_L\to\mcH_Q$ onto $\mcQ$, and a graph $G$ on $\Gamma'$
of maximum degree at most $\Delta_\varepsilon$. Put
$N\coloneqq|\Gamma'|$ and use the decoder of \Cref{def:ideal-decoding}.
These choices satisfy
\[
 L\le N\le(1+\varepsilon)L.
\]
For every circuit $C$ on $[L]$ there exist a circuit $C'$ on
$\Gamma'$ using interactions in $G$ and a function
$f:Z(C')\to Z(C)$ satisfying the assertions below, with
$D(C')\le A\varepsilon^{-A}W(C)$.

Fix an integer $p$ with $0\le p<c\varepsilon^A N$, and put
$r\coloneqq \lfloor R_\varepsilon p\rfloor$ and $d\coloneqq d(\mcQ)$.
Then $2p<d$ and $2r<d$. The same circuit $C'$ exactly simulates
$C$ on $(\mcQ,J)$ against budget $p$ with outcome function $f$, in the
sense of \Cref{def:exact-simulation} with auxiliary register
$A_{\rm aux}$, and with
residual weight at most $r$ in the sense of
\Cref{def:residual-output}. For adversaries all of whose layer
components are $0$-bounded, the inclusion of
\Cref{def:residual-output} holds with $r=0$, while the initial
component retains budget $p$.

The register, partition, code, encoding, and graph depend only on
$(L,\varepsilon)$. The circuit $C'$ and outcome function $f$ are
independent of $p,E,\mcA$. For fixed $\varepsilon$, with finite
data depending only on $\varepsilon$, the register, partition, code,
encoding, and graph are computable from $L$, and $C'$ and $f$ are
computable from $L$ and the description of $C$.
\end{theorem}

We use \Cref{thm:memory-code-family,thm:processor-code-family} as stated.
For the logical operations of \Cref{sec:universal-processor}, we adapt
\Cref{sec:real-operations,sec:phase-references} to recover the processor
and memory jointly.
\Cref{subsec:memory-processor} accounts for the memory, the transfers and
the temporary registers. \Cref{subsec:block-compilation} groups the
operations of a circuit so as to amortize the transfers,
\Cref{subsec:prescribed-lengths} chooses the block lengths, and
\Cref{subsec:prescribed-assembly} treats adaptive histories and completes
the proof.

\subsection{Memory Registers and a Processor}
\label{subsec:memory-processor}

The next lemma collects everything that the simulation needs from the
hardware. It provides one allocation of memory blocks, a spare block
and a processor on a fixed graph, together with protected
implementations of five kinds of operations on it, all at a common
budget and a common radius. Items (1) and (5) enter and leave the
working encoding $J_*$, which carries the phase reference. Items
(2)--(4) act on one or two memory blocks by transferring them to the
processor tapes and back.

\begin{lemma}
\label[lemma]{lem:memory-processor}
There are absolute integers $A_{\rm tr},C_{\rm P}\ge1$ with the
following property. Fix rational numbers $0<\delta\le1$ and $a\ge1$,
an integer $w\ge1$, and put
$H_0\coloneqq 1+\delta^{-1}+a+w$ and $H_{\rm tr}\coloneqq
A_{\rm tr}H_0^{A_{\rm tr}}$.
Let $m,k,s$ be integers satisfying
\[
 m\ge H_{\rm tr},\qquad m/2\le k\le m,\qquad 0\le s\le m.
\]
Fix a pair
$(\mcQ_{\rm M},\mathscr S_{\rm M})
 \in\mathfrak C(m,k,\delta m;s,w,a)$ and a CSS encoding
$J_{\rm M}:\mcH_k\to\mcH_m$ of $\mcQ_{\rm M}$.

\smallskip\noindent\emph{Allocation.}
Let $B\ge1$ be an integer. There are a physical register $\Gamma$,
disjoint data registers $Q_1,\ldots,Q_B\subseteq\Gamma$, with
$|Q_j|=m$, and a graph $G$ on $\Gamma$ of maximum degree at
most $H_{\rm tr}(B+1)$ such that $|\Gamma|\le(B+1)(m+s)+C_{\rm P}m$.

\smallskip\noindent\emph{Working encoding.}
Take disjoint ordered copies $\{\Omega_j\}_{j\in[B]}$ of $[k]$. For $j\in[B]$ let
$J_{\rm M}^{(j)}:\mcH_{\Omega_j}\to\mcH_{Q_j}$ be the corresponding copy of $J_{\rm M}$. Put
\[
 \Omega\coloneqq\bigsqcup_{j=1}^B\Omega_j,\qquad
 J_{\rm M}^{[B]}\coloneqq\bigotimes_{j=1}^B J_{\rm M}^{(j)}:
 \mcH_\Omega\to\mcH_{\bigsqcup_{j=1}^B Q_j}.
\]
There is a register $Q_\rho\subseteq\Gamma\setminus\bigsqcup_{j=1}^BQ_j$
with a CSS encoding $J_\rho:\mcH_{\{\rho\}}\to\mcH_{Q_\rho}$
of a scalar $\{\rho\}$ disjoint from $\Omega$.
Define $J_*:\mcH_\Omega\to
\mcH_{(\bigsqcup_{j=1}^BQ_j)\sqcup Q_\rho}$ by setting, for $\psi\in\mcH_\Omega$,
\[
 J_*\psi\coloneqq J_{\rm M}^{[B]}\psi\otimes J_\rho\ket\theta,
\]
where $\ket\theta$ is the state in \Cref{sec:phase-references}.

\smallskip\noindent\emph{Budget and radius.}
There are constants $c,R>0$, depending only on
$\delta,a,w$ and the fixed processor family, such that
\[
 c\ge H_{\rm tr}^{-1},\qquad 1\le R\le H_{\rm tr}.
\]

\smallskip\noindent\emph{Operations.}
For every integer $0\le p<cm$, put $r\coloneqq \lfloor Rp\rfloor$.
The following circuits use the same graph and satisfy the
implementation condition of \Cref{def:operation-implementation}.
For each requested operation, a single circuit and outcome
function work simultaneously for all these budgets. A Clifford
is specified up to phase by its signed Pauli action.
\begin{enumerate}
 \item There is a circuit of depth at most $H_{\rm tr}m$
       implementing $I_\Omega$ from radius $p$ to radius $r$
       under $J_{\rm M}^{[B]},J_*$.
 \item Every specified Clifford unitary on one or two of the
       factors $\mcH_{\Omega_j}$, extended by the identity on
       the other factors, has a circuit of depth at most
       $H_{\rm tr}m$ at radius $r$ under $J_*,J_*$.
 \item Every product of at most $k$ Pauli rotations and cubic phases
       on one $\Omega_j$, in any specified order and extended by the
       identity elsewhere, has a circuit of depth at most $H_{\rm tr}m$
       at radius $r$ under $J_*,J_*$.
 \item For each $j\in[B]$ and $A\subseteq\Omega_j$ the computational
       measurement on $A$ and the \emph{refined reset} on $A$ have
       circuits of depth at most $H_{\rm tr}m$ at radius $r$ under
       $J_*,J_*$. Their respective branch operators on $\Omega$ are
       $P_{A,z}$ and $K_{A,z}=X_A^zP_{A,z}$ for $z\in\F_2^A$.
       Here $X_A^z$ applies $X^{z_i}$ on $i\in A$ and the identity
       elsewhere. The refined reset records $z$ and sums to the
       reset channel when the record is discarded.
 \item The depth-zero circuit implements $I_\Omega$ at radius
       $r$ under $J_*,J_{\rm M}^{[B]}$, with $Q_\rho$ included
       in the output workspace.
\end{enumerate}
Every budget in this statement satisfies
\[
 2p,2r<\delta m\le d(\im J_{\rm M}^{[B]}),\qquad
 2r<d(\im J_*).
\]
No state is assumed on the input workspace of any circuit.
The graph, encodings, and allocation are fixed before the indicated operators
and subsets are specified.
\end{lemma}

\begin{proof}
The proof has three parts. Steps~1--4 choose the processor, allocate
the registers and show that all blocks can be recovered jointly, so
that every processor operation keeps the memory alive. Steps~5--7
treat the transfer interface, the entry into the working encoding and
the transfers between memory blocks and tapes. Steps~8--10 implement
items (2)--(5), bound the constant $A_{\rm tr}$ and fix the
interaction graph.
Constants with subscript $12$, such as $q_{12}$ and $B_{12}$, are
those of \Cref{thm:real-processor} for $b=12$, as fixed after that
theorem.

\smallskip\noindent\textbf{Step 1 (choice of the processor).}
Use \Cref{subsec:unitary-compiler} and fix a rational
$0<\kappa_{\rm t}\le1$ with $K_\nu\ge\kappa_{\rm t} n_\nu$ and integers
$C_{\rm pr},\Delta_{\rm pr}\ge1$ bounding processor width by $C_{\rm pr}n_\nu$ and degree
by $\Delta_{\rm pr}$ for $\nu\ge\nu_0$. For the processor presentations in
\Cref{subsec:real-implementation}, choose integers $a_{\rm P},w_{\rm P}$
at least the respective filling and check bounds there, and a rational
$0<\delta_{\rm P}\le1$ no larger than their distance coefficient.
The ambient unitaries have arity at most three and depth at most
$D_0\coloneqq\max\{3w_{\rm P}-2,6\}$.

Assume $m>K_{\nu_0}/2$ and choose the least $\nu\ge\nu_0$ such that
$K_\nu\ge2m$. Such an index exists since $K_\nu\ge\kappa_{\rm t} n_\nu$
and $n_\nu\to\infty$. Then $\nu>\nu_0$. Minimality and
the length bound in
\Cref{thm:processor-code-family} give
\[
 \kappa_{\rm t} n_{\nu-1}\le K_{\nu-1}<2m,
 \qquad n_\nu\le84n_{\nu-1}<\frac{168m}{\kappa_{\rm t}}.
\]
Put $K\coloneqq K_\nu$, $n_{\rm P}\coloneqq n_\nu$, $C_{\rm T}\coloneqq 168/\kappa_{\rm t}$, and
$C_{\rm P}\coloneqq \lceil C_{\rm pr}C_{\rm T}\rceil$.
The processor occupies at most $C_{\rm P}m$ positions.
Its tape encoding $J_{\rm t}:\mcH_K\to\mcH_{Q_{\rm t}}$ has
$K\le|Q_{\rm t}|\le n_{\rm P}$.

\smallskip\noindent\textbf{Step 2 (the allocation).}
In addition to the processor, allocate disjoint pairs $Q_i,A_i$
of sizes $m,s$ for $0\le i\le B$, all disjoint from $\Gamma_\nu$.
Copy the memory encoding to each $Q_i$ and assign its $s$ check
rows to the $s$ positions of $A_i$ in order. Use a further ordered
copy $\Omega_0$ of $[k]$ disjoint from $\Omega$ for $Q_0$.
All memory logical registers are disjoint from the processor
logical registers. Put
\[
 \Gamma\coloneqq\Gamma_\nu\sqcup\bigsqcup_{i=0}^B(Q_i\sqcup A_i),
 \qquad |\Gamma|\le (B+1)(m+s)+C_{\rm P}m.
\]

\smallskip\noindent\textbf{Step 3 (joint recovery of memory and processor).}
Use the parameters
$a_* \coloneqq \max\{a,a_{\rm P},1\}$, $w_* \coloneqq \max\{w,w_{\rm P},1\}$,
$\delta_* \coloneqq \min\{\delta,\delta_{\rm P},1\}$,
$R\coloneqq\kappa(a_*,w_*)$, $g\coloneqq 3^{D_0}$,
$\sigma_* \coloneqq \max\{2gR+2gD_0+2R,\ 6R,\ 4R+2\}$, $c_* \coloneqq \delta_*
/(1+\sigma_*)$, and $D_* \coloneqq \max\{D_0,4w_*+5\}+4w_*+8$.
The active memory and ambient processor factors have product
distance at least $\delta_*m$, filling constant at most $a_*$
and check weight and incidence at most $w_*$ by
\Cref{lem:code-products-subcodes,subsec:checks-syndromes}.
Restricting to stabilizer subcodes, including fixing $\rho$ by
the encoded $-Y_\rho$, preserves this distance bound.

We apply \Cref{lem:protected-protocols} to the full register $\Gamma$,
with $n=m$, $b=B+1+B_{12}$, size bound $C_{\rm sz}=\max\{1,w_{\rm P}C_{\rm T}\}$
and parameters $a_*,w_*,\delta_*,D_0$. Indeed the processor has
$B_{12}$ blocks, each with at most $n_{\rm P}$ data and $w_{\rm P}n_{\rm P}$
check positions, and $s\le m$. During a real processor operation,
adjoin each retained memory block to every active set in its
ambient protocol. If $L$ is the union of their logical registers,
tensor \Cref{eq:ambient-protocol-refinement} with $I_L$.
For a memory operation use logical zero or uniform preparation
on one block, or coordinatewise addition between two blocks by
\Cref{lem:ambient-linear-operations}. For the retained factors
with encoding $J_{\rm ret}$ in the ambient CSS code of
$\overline J_{\rm ret}$, put
$j_{\rm ret}\coloneqq\overline J_{\rm ret}^\dagger J_{\rm ret}:
\mcH_{L_{\rm ret}}\to\mcH_{\overline L_{\rm ret}}$.
Each memory isometry $M:\mcH_{L_0}\to\mcH_{L_1}$ satisfies
$(M\otimes I_{\overline L_{\rm ret}})(I_{L_0}\otimes j_{\rm ret})
=(I_{L_1}\otimes j_{\rm ret})(M\otimes I_{L_{\rm ret}})$.
This is \Cref{eq:ambient-protocol-refinement} with coefficient one.
Use the assigned check positions to recover all active outputs
after each ambient operation. For every integer $0\le p<c_*m$
the radius is $\lfloor Rp\rfloor$ and the depth per ambient
operation is at most $D_*$, independently of $B$.

\smallskip\noindent\textbf{Step 4 (processor calls with the memory retained).}
Each real operation uses at most $q_{12}$ ambient operations by
\Cref{subsec:real-implementation}. We use only the logical refinements
of the processor protocols from now on, implementing each ambient
step on $\Gamma$ with the joint recovery just described. Thus
each real operation, including one on the processor alone, uses
radius $\lfloor Rp\rfloor$ and threshold $c_*m$.
By \Cref{subsec:phase-implementation,lem:real-pauli-control}
each call uses at most $40$ real operations and each real Pauli
measurement for reference preparation at most $46$. Hence
$C_{\rm call}\coloneqq46q_{12}$ gives a common depth bound
$C_{\rm call}D_*$ with memory retained.

\smallskip\noindent\textbf{Step 5 (the transfer interface and the budget).}
Apply \Cref{thm:robust-bell} to the CSS encodings $J_{\rm M}$
and $J_{\rm t}$, with $k\ge1$ and $K\ge2m$. Write $V$ for the
resulting Clifford on $[K]$. Put
$\iota\coloneqq V\iota_{k,K}$. A \emph{matched tape} has encoding
$J_{\rm B}\coloneqq J_{\rm t}\iota$.
Use labeled copies of these data for every memory and tape pair.
Write $m_\theta$ for the physical length of the tape used for
reference preparation. By \Cref{thm:robust-bell,lem:phase-before-recovery}
the two separation parameters satisfy
\[
 \Delta_{\rm B}\coloneqq\frac{d(\mcQ_{\rm M})^2}{64|Q_{\rm t}|}
        \ge\frac{\delta^2 m}{64C_{\rm T}},\qquad
 \Delta_\theta\coloneqq\frac{K^2}{64m_\theta}
        \ge\frac{\kappa_{\rm t}^2 n_{\rm P}}{64}\ge\frac{\kappa_{\rm t}^2m}{64}.
\]
Indeed $m_\theta\le n_{\rm P}$ and $K\ge\kappa_{\rm t} n_{\rm P}$.
Put
\[
 \chi_*\coloneqq\frac1{64}\min\{\kappa_{\rm t}^2,\delta^2/C_{\rm T}\},
 \qquad
 c\coloneqq\min\left\{c_*,\frac{\chi_*}{2(R+5)},
                    \frac{\delta_*}{4R+22}\right\}.
\]
Fix an integer $0\le p<cm$. Put $r\coloneqq\lfloor Rp\rfloor$
and $u_*\coloneqq r+11p$. Since $R\ge1$,
\begin{equation}
 2(r+5p)<\chi_*m,\qquad
 2p+2Rp\le2u_*+2Rp<\delta_*m .
 \label{eq:common-transfer-bound}
\end{equation}
For every integer $0\le s'\le u_*$, recovery on the ambient
product implements the identity from $s'$ to $r$ in depth at
most $4w_*+8$. Apply
\Cref{thm:unitary-recovery,lem:round-padding,lem:implementation-refinement}
with unitary depth zero, workspace padding to $\Gamma$ and
identical endpoint inclusions.

\smallskip\noindent\textbf{Step 6 (entry, item (1)).}
For item (1) recover on $J_{\rm M}^{[B]}$ from $p$ to $r$.
With memory retained, perform the two zero preparations and
$K$ real Pauli measurements of \Cref{lem:phase-before-recovery}.
Since $2(r+5p)<\Delta_\theta$, its eleven additional layers give
the identity under $J_{\rm M}^{[B]},J_*$ from $r$ to $u_*$.
Recover on all survivors as above. The total depth is at most
$2(4w_*+8)+(2q_{12}+K C_{\rm call})D_*+11$.

\smallskip\noindent\textbf{Step 7 (transfers).}
For transfers with $j\in[B]$, use fresh disjoint logical
registers $U_i$ of size $k$ for $J_{\rm B}$ on $Q_{t_i}$,
$i\in[3]$. Retain a matched tape by identity on $L_{t_i}$
and endpoint restriction by $\iota$ via
\Cref{lem:implementation-refinement}.

For a \emph{forward transfer} from $Q_j$ choose distinct
$\ell,h\in[3]$ with $t_\ell,t_h$ inactive. Prepare both tapes
in logical zero. Apply $H$ on the first $k$ positions of $L_{t_\ell}$,
then $\mathrm{CX}$ from each to its counterpart in $L_{t_h}$,
then $V$ on both tapes. This prepares
$(\iota\otimes\iota)\ket{\Phi_0}$ for the Bell pair on
$U_\ell\sqcup U_h$, giving output encoding $J_{\rm B}\otimes J_{\rm B}$
by refinement. By \Cref{prop:unitary-compiler} this uses two
preparations and at most $11(8K+2)$ further calls.

For a \emph{return} from $Q_{t_\ell}$, $\ell\in[3]$, to an inactive $Q_j$,
prepare the Bell pair on $\Omega_0\sqcup\Omega_j$ in depth at
most $3D_*$. Writing $x_{Q_i}$ for position $x\in[m]$ of $Q_i$,
\Cref{lem:ambient-linear-operations} gives
\[
 \left(\prod_{x=1}^{m}\mathrm{CX}[(x_{Q_0},x_{Q_j})]\right)
  \bigl(J_{\rm M}\ket{+}^{\otimes k}\otimes
        J_{\rm M}\ket{0_{[k]}}\bigr)
     =(J_{\rm M}\otimes J_{\rm M})\ket{\Phi_0}.
\]

In both directions retain all other active factors, including
the fixed reference and at most one other matched tape. Let $L$
be the union of their logical registers, excluding $\rho$, and
$J_L$ the tensor product of their encodings including the factor
$1\mapsto J_\rho\ket\theta$ on $Q_\rho$. Apply \Cref{cor:bell-transfer}
with measured registers $M_1,M_2$ in order, receiver $M_3$ and
preparation $V_{\rm pre}$ as follows.
\[
 \begin{array}{c|ccc|c}
   & M_1 & M_2 & M_3 & V_{\rm pre}\\ \hline
   \text{forward} &\Omega_j&U_\ell&U_h&V_{\to}\otimes I_L\\
   \text{return}  &\Omega_0&U_\ell&\Omega_j&V_{\leftarrow}\otimes I_L .
 \end{array}
\]
The first two encodings are $J_{\rm M},J_{\rm B}$. The receiver
has encoding $J_{\rm B}$ in the first case and $J_{\rm M}$ in
the second. Each preparation implements the indicated isometry
at radius $r$. Since $2(r+3p)<\Delta_{\rm B}$, the measurement
and six correction layers implement the ordered identification
with $M_3$ tensored with $I_L$, reaching radius $r+9p\le u_*$.
The measured registers enter the workspace. Recover the receiver
and retained factors to restore radius $r$.

Transfer the one or two selected memory factors to tapes, reusing
the first measured tape for the second Bell preparation. This
uses at most three tapes and three scalar controls besides $\rho$.

\smallskip\noindent\textbf{Step 8 (items (2)--(5)).}
Let $d\in\{1,2\}$ be the number of selected blocks, ordered by
their indices. Write $D$ for the union of their receiving logical
tapes of size $K$, and $D_{\rm sel}$ for the union of the first $k$ positions
on each such tape. Identify the $dk$ selected logical positions
in order with $D_{\rm sel}$, matching each block to its receiving tape.
For $M\in\End(\mcH_{D_{\rm sel}})$ define an operator on $D$ by
\[
 \widehat M\coloneqq V^{\otimes d}
      (M\otimes I_{D\setminus D_{\rm sel}})(V^\dagger)^{\otimes d},\qquad
 \widehat M\iota^{\otimes d}=\iota^{\otimes d} M .
\]
Since $V$ is Clifford, this unital algebra map preserves Paulis
and Cliffords. For item (2), apply $\widehat M$ by
\Cref{prop:unitary-compiler} with $q=dK$. For item (3), each rotation
or cubic phase lifts to the same function of the lifted Paulis by
\Cref{eq:cubic-pauli-phase}. This uses at most $27k$ calls.

For item (4), take $d=1$ and use the operators on the selected
block alone in the lift. Each $Z_i$ with $i\in A$ lifts to a
Hermitian Pauli. Measure the commuting lifts in order by
\Cref{thm:phase-references}, obtaining $z\in\F_2^A$. For the
refined reset then apply the lift of $X_A^z$. On $D$ one has
\[
 \prod_{i\in A}\frac{I_D+(-1)^{z_i}\widehat Z_i}{2}
       =\widehat{P_{A,z}},\qquad
 \widehat{X_A^z}\,\widehat{P_{A,z}}=\widehat{K_{A,z}}.
\]
Write $\widehat{X_A^z}=\gamma X^v Z^{v'}$ on $D$ for some
$|\gamma|=1$, $v,v'\in\F_2^D$. The character $Z^{v'}$ followed by the
translation $X^v$ gives the required branch up to phase, so at
most $k+2$ calls suffice.

Restrict endpoints by $\iota^{\otimes d}$ on the selected tapes
and identity elsewhere by \Cref{lem:implementation-refinement}.
Return the factors in turn, reusing $Q_0$ after measurement
and retaining any outcome $z$ of item (4).
\Cref{prop:instrument-composition} gives the required operations
under $J_*,J_*$. For item (5), return $J_\rho\ket\theta$ to the
workspace in the depth-zero circuit by \Cref{rem:output-to-workspace}.

\smallskip\noindent\textbf{Step 9 (the constant $A_{\rm tr}$).}
It remains to choose $A_{\rm tr}$. In the following bounds $C\ge1$
denotes an absolute constant which may be increased from line to
line. Since $D_0,g$ are absolute, the definitions give
$a_*,w_*\le CH_0$, $\delta_*^{-1}\le CH_0$, $R\le CH_0^4$, $D_*\le CH_0$, and
$\chi_*^{-1}\le CH_0^2$.
In particular $\sigma_*\le CH_0^4$ and $c_*^{-1}\le CH_0^5$.
Since $2(R+5)/\chi_*\le CH_0^6$ and
$(4R+22)/\delta_*\le CH_0^5$, we have $c^{-1}\le CH_0^6$.
In addition to $9+4w_*+8$ layers for measurement,
correction and recovery, a forward transfer uses at most
$[2q_{12}+11(8K+2)C_{\rm call}]D_*$ layers and a return at most
$3D_*$. Each of items (2)--(4) uses at most two transfers of each
kind and at most $\max\{11(8K+2),27k,k+2\}$ other calls.
As $k\le m$ and $K\le n_{\rm P}\le C_{\rm T}m$, all depths
including item (1) are bounded by $CH_0m$.

\smallskip\noindent\textbf{Step 10 (the interaction graph).}
For the graph $G$, include the processor graph, every memory
check-incidence edge, the coordinate matchings from $Q_0$ to
each $Q_j$, $j\in[B]$, and the Bell measurement matchings for
all pairs $Q_i,Q_{t_\ell}$ with $0\le i\le B$, $\ell\in[3]$.
A memory position belongs to at most three such matchings and
a tape position to at most $B+1$. Hence the degree is at most
$\Delta_{\rm pr}+w+B+\max\{3,B+1\}\le C(B+1)H_0$.
This graph is fixed independently of the requested operations.
Taking $A_{\rm tr}$ an integer at least $\max\{6,C,K_{\nu_0}/2+1\}$
with $C$ covering all coefficients gives the claimed bounds.
The distance conditions follow from \Cref{eq:common-transfer-bound}.
All choices use the finite constructions above.
\end{proof}

\subsection{Compilation into Block Operations}
\label{subsec:block-compilation}

Fix integers $B\ge1$ and $k\ge3$ and disjoint registers
$\Omega_1,\ldots,\Omega_B$ of size $k$, and put
$\Omega\coloneqq \bigsqcup_{j=1}^B\Omega_j$.
For $A\subseteq\Omega$ identify $V_A$ with the subspace of
$V_\Omega$ supported on $A$ and write $\pi_A:V_\Omega\to V_\Omega$
for coordinate restriction to $A$ followed by this inclusion.

\begin{lemma}
\label[lemma]{lem:block-pauli-compression}
For any $W\le V_\Omega$ of dimension at most $k$, there exists
a product $C$ of at most $B-1$ Clifford unitaries, each on
$\Omega_1\sqcup\Omega_j$ for some $2\le j\le B$ and extended
by the identity elsewhere, such that
$\sigma_C(W)\subseteq V_{\Omega_1}$. The signed Pauli actions of the
factors are computable from a basis of $W$.
\end{lemma}
\begin{proof}
For $2\le j\le B$ take a basis $w_1,\ldots,w_d$, $d\le k$,
of a subspace of $V_{\Omega_1\sqcup\Omega_j}$. For $0\le i<d$
suppose a Clifford $F$ sends the first $i$ labels into the first
$i$ positions $A_i$ of $\Omega_1$, starting with the identity.
On $U\coloneqq(\Omega_1\sqcup\Omega_j)\setminus A_i$, send
$\pi_U\sigma_F(w_{i+1})$, if nonzero, to the $X$ label at position
$i+1$ of $\Omega_1$ by lifting at most two transvections as in
\Cref{lem:pauli-rotations}. This leaves the first $i$ images fixed,
so iteration puts the whole subspace in $V_{\Omega_1}$.

Start with $W_1\coloneqq W$. For $j=2,\ldots,B$ apply the
two-block construction to $\pi_{\Omega_1\sqcup\Omega_j}W_{j-1}$,
of dimension at most $k$. Extend its Clifford $C_j$ by the
identity and put $W_j\coloneqq\sigma_{C_j}(W_{j-1})$. Then
$\pi_{\Omega_j}W_j=0$ and every earlier zero projection on
blocks $2,\ldots,j-1$ remains zero. Thus $C\coloneqq C_B\cdots C_2$
works.
\end{proof}

A \emph{word} on $\Omega$ is a finite sequence of gate occurrences
from $\mcG$ on $\Omega$, with the first on the right in the product.

\begin{proposition}
\label[proposition]{prop:block-unitary-word}
The unitary of a word on $\Omega$ with
$t$ occurrences of $\mathrm{CCX}$ is, up to a scalar of modulus
one, a product of at most $29B+6t/k$ factors of the form
$C^\dagger M C$. Each $C$ is a product as in
\Cref{lem:block-pauli-compression}. Each $M$ is an ordered
product of at most $\lfloor k/3\rfloor$ Pauli rotations or cubic
phases supported on $\Omega_1$.
\end{proposition}
\begin{proof}
For distinct $i,j,h\in\Omega$ use
$\mathrm{CCX}[(i,j,h)]=H_h\mathsf U(Z_i,Z_j,Z_h)H_h$.
Write the unitary of the word as $F_tD_tF_{t-1}\cdots D_1F_0$, where $D_j$
is the $j$th cubic phase in temporal order for $j\in[t]$, and
$F_j$ is the product of the Clifford gates following exactly $j$
cubic phases for $0\le j\le t$. For $1\le j\le t+1$ put
$A_j\coloneqq F_{j-1}\cdots F_0$. Then
\[
 F_tD_tF_{t-1}\cdots D_1F_0
   =A_{t+1}(A_t^\dagger D_tA_t)\cdots(A_1^\dagger D_1A_1).
\]
Each conjugate is a cubic phase since Clifford conjugation
preserves commuting triples of Hermitian Paulis.
\Cref{lem:pauli-rotations} for $A_{t+1}$ gives an ordered list
of at most $4Bk+2+t$ terms.

Split the list into consecutive groups of length
$s_0\coloneqq\lfloor k/3\rfloor$, allowing a shorter last group.
Since $s_0\ge k/6$, the number of groups is at most
\[
 1+(4Bk+2+t)/s_0\le1+24B+12/k+6t/k\le29B+6t/k.
\]
For each group with ordered product $G$, let $W$ be the span of
the labels of its defining Paulis. Since $\dim W\le3s_0\le k$,
choose $C$ by \Cref{lem:block-pauli-compression}. By
\Cref{eq:cubic-pauli-phase}, $M\coloneqq CGC^\dagger$ has the
same form with the signed Paulis conjugated into $\Omega_1$.
Their signs are computable by \Cref{subsec:pauli-stabilizer,lem:pauli-rotations}.
\end{proof}

\subsection{Choice of Block Lengths}
\label{subsec:prescribed-lengths}

\begin{lemma}
\label[lemma]{lem:prescribed-lengths}
Fix the absolute integers $C_{\rm P},A_{\rm tr}\ge1$ of
\Cref{lem:memory-processor} and put $C_{\rm w}\coloneqq C_{\rm P}+4$.
There are absolute constants $0<c_1\le1$, $A_1\ge1$ such that
for every real $0<\varepsilon\le1/2$, there are rational numbers
$\eta,\delta,\tau>0$, integers $a,w,B_{\max},L_0\ge1$,
and a real number $\mathcal H\ge1$ with the following properties.
One has
\[
 \varepsilon/16<\eta\le\varepsilon/8,\qquad
 0<\delta\le1,\qquad
 \tau\coloneqq \frac{\eta}{168C_{\rm w}},\qquad
 \mathcal H\coloneqq A_{\rm tr}(1+\delta^{-1}+a+w)^{A_{\rm tr}}.
\]
For every integer $L\ge L_0$, one can choose integers
$m,k,s,B\ge1$ and a specified CSS code and check presentation
$(\mcQ_{\rm M},\mathscr S_{\rm M})$ such that
\[
 \begin{gathered}
 (\mcQ_{\rm M},\mathscr S_{\rm M}) \in\mathfrak C(m,k,\delta m;s,w,a),\quad
 m+s\le(1+\eta)k,\quad
 \tau L\le m\le 84\tau L=\frac{\eta L}{2C_{\rm w}},\quad
 m\ge\mathcal H,\\
 k\ge3,\quad
 B\coloneqq \lceil L/k\rceil\le B_{\max},\quad
 L\le Bk<L+k,\quad
 (B+1)(m+s)+C_{\rm P}m\le(1+\varepsilon)L.
 \end{gathered}
\]
These choices also satisfy
$\tau\ge c_1\varepsilon^{A_1}$ and $\max\{\mathcal H,B_{\max}\} \le
c_1^{-1}\varepsilon^{-A_1}$.
For fixed $\varepsilon$, after fixing finite data depending on
$\varepsilon$, the code, presentation, encoding, and integers
$m,k,s,B$ are computable from $L$.
\end{lemma}
\begin{proof}
Choose a dyadic rational $\eta$ with
$\varepsilon/16<\eta\le\varepsilon/8$ and fix the family of
\Cref{thm:memory-code-family} for this $\eta$.
Write its parameters as $\delta_\eta,a_\eta,w_\eta$
and its lengths, dimensions, and check counts as
$n_\nu,k_\nu,M_\nu$, respectively.
Choose a rational $\delta$ and integers $a,w$ with
\[
 \delta_\eta/2\le\delta\le\delta_\eta,\qquad
 a\coloneqq \lceil a_\eta\rceil,\quad w\coloneqq w_\eta.
\]
Define $\tau,\mathcal H$ as in the statement, and put
\[
 B_{\max}\coloneqq \left\lceil\frac{1+\eta}{\tau}\right\rceil+1,
 \qquad
 L_0\coloneqq \left\lceil
       \frac{\max\{n_1,\mathcal H,3(1+\eta)\}}{\tau}
       \right\rceil.
\]
For $L\ge L_0$, let $\nu$ be the least positive integer with
$n_\nu\ge\tau L$. Such an index exists because
$n_\nu\to\infty$. Set
$m\coloneqq n_\nu$, $k\coloneqq k_\nu$, $s\coloneqq M_\nu$, and $B\coloneqq
\lceil L/k\rceil$.
Since $n_1\le\tau L$ and $n_{\nu}\le84n_{\nu-1}$ for $\nu>1$,
minimality gives $\tau L\le m\le84\tau L$. By the rate bound,
\[
 \frac{m}{1+\eta}\le k\le m,\qquad
 k\ge\frac{\tau L}{1+\eta}\ge3,\qquad
 B\le\frac{L}{k}+1\le\frac{1+\eta}{\tau}+1\le B_{\max}.
\]
Also $m\ge\tau L\ge\mathcal H$ and
$L\le Bk<L+k$.
Since $\eta\le1/16$ and $C_{\rm w}=C_{\rm P}+4$,
\[
 \begin{aligned}
 (B+1)(m+s)+C_{\rm P}m
 &\le(1+\eta)(B+1+C_{\rm P})k
 <(1+\eta)L+(1+\eta)(C_{\rm P}+2)k\\
 &\le(1+\eta)L+
       \frac{(1+\eta)(C_{\rm P}+2)\eta}{2C_{\rm w}}L
  \le(1+2\eta)L\le(1+\varepsilon)L.
 \end{aligned}
\]

Let $c_0,C_0$ be the absolute constants in
\Cref{thm:memory-code-family} and set $M_0\coloneqq2c_0^{-1}$.
By the bounds there and $\lceil x\rceil\le2x$ for $x\ge1$,
$\max\{\delta^{-1},a,w\}\le M_0\eta^{-C_0}$.
Substitution, using $1+\eta\le2$, gives
$\tau=\eta/(168C_{\rm w})$, $\mathcal H\le
A_{\rm tr}(4M_0)^{A_{\rm tr}}\eta^{-C_0A_{\rm tr}}$, and $B_{\max}\le
336C_{\rm w}\eta^{-1}+2$.
Take $A_1\coloneqq C_0A_{\rm tr}$ and
$c_1\coloneqq16^{-A_1}/\max\{336C_{\rm w}+2, A_{\rm tr}(4M_0)^{A_{\rm tr}}\}$.
Since $\eta>\varepsilon/16$ and $\eta\le1$, these constants work.
The numbers $\eta,\delta,a,w,\tau$ have finite rational
descriptions. The family algorithm and the first-index search
therefore compute the stated data for every $L\ge L_0$.
\end{proof}

\subsection{Adaptive Assembly and Proof of the Main Theorem}
\label{subsec:prescribed-assembly}

\begin{proof}[Proof of \Cref{thm:prescribed-redundancy}]
\emph{Registers, encoding and width.}
Fix a real number $0<\varepsilon\le1/2$. Take the parameters
of \Cref{lem:prescribed-lengths} for this $\varepsilon$.
For any integer $L\ge L_0$ use the memory code and integers $m,k,s,B$
of that lemma. Its rate bound gives
\[
 m/2\le m/(1+\eta)\le k\le m,\qquad
 0\le s\le(1+\eta)k-m\le\eta m\le m.
\]
Let $\Omega_1,\ldots,\Omega_B$ be disjoint
logical registers of size $k$, and identify their ordered union
$\Omega$ with $[Bk]$, so the target occupies its first $L$ positions.
Use the allocation in \Cref{lem:memory-processor}, with physical
register $\Gamma'$, graph $G$ and memory data registers $Q_1,\ldots,Q_B$.
Put $Q\coloneqq\bigsqcup_{j=1}^B Q_j$,
$A_{\rm aux}\coloneqq\Gamma'\setminus Q$, and $N\coloneqq|\Gamma'|$.
Order $\Gamma'$ as $Q\sqcup A_{\rm aux}$, transporting the graph
and circuits by position labels.
Write $J_{\rm mem}\coloneqq J_{\rm M}^{[B]}:\mcH_{Bk}\to\mcH_Q$
for the product of the specified memory encodings. Then
\[
 L\le Bk\le N\le(B+1)(m+s)+C_{\rm P}m
                      \le(1+\varepsilon)L.
\]
Put $P_{\rm pad}\coloneqq[Bk]\setminus[L]$. For $\psi\in\mcH_L$, define
\[
 \iota_L\coloneqq\iota_{L,Bk}:\mcH_L\to\mcH_{Bk},\quad
 \iota_L\psi=\psi\otimes\ket{0_{P_{\rm pad}}},\qquad
 J\coloneqq J_{\rm mem}\iota_L:\mcH_L\to\mcH_Q,\quad
 \mcQ\coloneqq\im J .
\]
The product CSS pair and its quotient labeling $\lambda$ are
direct sums of the memory pairs and labelings. Apply
\Cref{lem:code-products-subcodes} with $U=\{0\}$ and
$P=\lambda(\{x\in\F_2^{[Bk]}:x|_{P_{\rm pad}}=0\})$.
This gives the CSS encoding $J$ with $\dim\mcQ=2^L$ and
$d(\mcQ)\ge\delta m$.

\emph{Radius, budget and degree.}
Use $R_\varepsilon\coloneqq R$ and $c_{\rm loc}\coloneqq c$ of
\Cref{lem:memory-processor} and put
$\Delta_\varepsilon\coloneqq\lceil\mathcal H(B_{\max}+1)\rceil$.
These depend only on $\varepsilon$, with $1\le R\le\mathcal H$,
$c_{\rm loc}\ge\mathcal H^{-1}$ and degree at most $\Delta_\varepsilon$.

\emph{Entry and exit.}
Fix an integer $0\le p<c_{\rm loc}m$ and put $r\coloneqq\lfloor Rp\rfloor$.
Call items (1) and (5) of \Cref{lem:memory-processor} the
\emph{entry} and \emph{exit}. Between them use radius $r$ and
encoding $J_{\rm act}\coloneqq J_*$ on $Q\sqcup Q_\rho$ with
workspace $A_{\rm aux}\setminus Q_\rho$. Before entry and after
exit use $J_{\rm mem}$ on $Q$ with workspace $A_{\rm aux}$.

\emph{Unitary words.}
First consider a word on $[L]$ with $t$ occurrences of
$\mathrm{CCX}$, and extend it by the identity to $[Bk]$.
By \Cref{prop:block-unitary-word} this word uses at most
$29B+6t/k$ conjugated products. Each requires at most $2(B-1)$
two-block Cliffords and one product on a single block.
Compose the circuits of items (2) and (3) of
\Cref{lem:memory-processor} by \Cref{prop:instrument-composition}.
Since $m/k\le2$ and $m\le L$, the depth $D_{\rm u}$ satisfies
\[
 D_{\rm u} \le (29B+6t/k)(2B-1)\mathcal H m \le\mathcal H(58B^2m+24Bt) \le
  60\mathcal H(B_{\max}+1)^2(L+t).
\]

\emph{Measurements and resets.}
For a computational measurement or reset on a nonempty subset
$A\subseteq[L]$, put $A_j\coloneqq A\cap\Omega_j$ for $j\in[B]$. Extend the
branch operators by $I_{Bk-L}$ on the last $Bk-L$ positions.
For $z,u\in\F_2^A$, the extended operators factor as
\[
 P_{A,z}=\prod_{j=1}^B P_{A_j,z|_{A_j}},\qquad
 K_{A,u}=\prod_{j=1}^B K_{A_j,u|_{A_j}}.
\]
Concatenating the nonempty block records by position gives a
bijection onto $\F_2^A$. Thus item (4) implements these instruments
in depth $D_{\rm a}$ satisfying
\[
 D_{\rm a}\le B\mathcal H m
      \le\mathcal H(1+\eta)Bk
      <\mathcal H(1+\eta)(L+k)\le3\mathcal H L.
\]

\emph{Restriction to the first $L$ positions.}
For each word operator, measurement branch or refined reset branch
$U$ on $[L]$, we have $(U\otimes I_{P_{\rm pad}})\iota_L=\iota_L U$.
Apply \Cref{lem:implementation-refinement} with both inclusions
$\iota_L$, absorbing any scalar phase into the coefficient.
Restrict a word only after composing its factors, which may use
$P_{\rm pad}$. The same restriction for entry and exit gives $J$
and $J_{\rm act}\iota_L$ in the respective orders.

\emph{The refined target tree.}
Fix a target circuit $C$ on $[L]$. At each internal vertex $v$ use
three \emph{stages}, the instruments on $[L]$ given by these families
of branch operators
\[
 \{K_{R_v,a}\}_{a\in\F_2^{R_v}},\qquad U_v,\qquad
 \{P_{M_v,z}\}_{z\in\F_2^{M_v}}.
\]
Omit an empty reset or measurement. The \emph{refined tree}
retains the logical reset record $a$, with only the measurement
outcome $z$ selecting the next target vertex. This $a$ is a
decoded outcome of item (4), distinct from the Kraus indices
summed over in any physical reset. Order the disjoint gate
occurrences within $U_v$ by their tuples of positions.
Compile each maximal consecutive stretch of unitary stages as
one word, fixed by the preceding history.
For a terminal history $\xi=((v_j,z_j))_{j=1}^{\ell}\in Z(C)$ put
$\mathcal R_\xi\coloneqq\prod_{j=1}^{\ell}\F_2^{R_{v_j}}$.
For $\mathbf a=(a_j)_{j=1}^\ell\in\mathcal R_\xi$, the refined branch
operator and its grouped map satisfy
\[
 V_{\xi,\mathbf a} \coloneqq
  P_{M_{v_\ell},z_\ell}U_{v_\ell}K_{R_{v_\ell},a_\ell} \cdots
  P_{M_{v_1},z_1}U_{v_1}K_{R_{v_1},a_1},\qquad
 \Phi_{C,\xi} =\sum_{\mathbf a\in\mathcal R_\xi}\Ad_{V_{\xi,\mathbf a}},
\]
by \Cref{subsec:circuits}.

\emph{Assembly and depth.}
Prepend entry, substitute the implementations on $\Gamma'$
according to decoded outcomes, and attach exit at every leaf.
Keeping physical histories separate gives $C'$ and, by composing
the outcome functions and inserting unique records on omitted sets,
\[
 \widetilde d: Z(C')\to
       \bigsqcup_{\xi\in Z(C)}\{\xi\}\times\mathcal R_\xi.
\]
Put $f\coloneqq\operatorname{pr}_1\circ\widetilde d$ and
$a_{\rm sim}\coloneqq60\mathcal H(B_{\max}+1)^2$.
Along a history $\omega\in Z(C')$ with $f(\omega)=\xi$ there are
$b_C(\xi)$ nonunitary stages and at most $1+b_C(\xi)$ unitary
stretches. Their total $\mathrm{CCX}$ count is $t_C(\xi)$.
Including entry and exit and using $m\le L$, we obtain
\[
 |\omega|\le 2\mathcal H m+ a_{\rm sim}\big[L(1+2b_C(\xi))+t_C(\xi)\big] \le
  (2\mathcal H+2a_{\rm sim})W(C) \le128\mathcal H(B_{\max}+1)^2W(C).
\]

\emph{The constants $c$ and $A$.}
Take $c_1,A_1$ from \Cref{lem:prescribed-lengths} and put
$A\coloneqq\max\{3A_1,512c_1^{-3}\}$ and $c\coloneqq2c_1^2/3$.
These constants are absolute. Since $B_{\max}+1\le2B_{\max}$ and
$\tau/\mathcal H\ge c_1^2\varepsilon^{2A_1}$, that lemma gives
$128\mathcal H(B_{\max}+1)^2\le A\varepsilon^{-A}$ and
$c\varepsilon^A\le2\tau/(3\mathcal H)$.
The same depth coefficient bounds the residual factor and the degree,
since
\[
 \max\{R_\varepsilon,\Delta_\varepsilon\}
 \le \mathcal H(B_{\max}+1)+1
 \le 128\mathcal H(B_{\max}+1)^2 .
\]
Since $N\le(1+\varepsilon)L\le3L/2$,
\[
 c\varepsilon^A N
     \le\frac{\tau L}{\mathcal H}
     \le c_{\rm loc}m.
\]
Hence every integer $0\le p<c\varepsilon^A N$ satisfies the
local budget bound and $2p,2r<\delta m\le d(\mcQ)$.

\emph{Exact simulation.}
Fix such a $p$, a Hilbert space $E$ and a budget-$p$ adversary
$\mcA$ on $C'$ with environment $E$. Put
$F_0\coloneqq\mcH_{A_{\rm aux}}\otimes E$ and define the isometry
$U_0:E\to F_0$ by $U_0e\coloneqq\ket{0_{A_{\rm aux}}}\otimes e$ for $e\in E$.
The initial map is
\[
 \mcB\coloneqq\mcA_{\rm in}\circ
  (\mathsf{Enc}_{J,A_{\rm aux}}\otimes\id_E)
  =\mcA_{\rm in}\circ(\Ad_J\otimes\id_{F_0})
                   \circ(\id_L\otimes\Ad_{U_0}).
\]
The budget gives a Kraus representation of $\mcA_{\rm in}$ with operators in
$\mcE_p(\Gamma')\otimes\End(E) \subseteq\mcE_p(Q)\otimes\End(F_0)$,
since restriction of a Pauli to $Q$ cannot increase its weight.
Thus the initial fault has budget $p$ on $Q$ with environment $F_0$. Apply
\Cref{lem:correctable-initial-error} and precompose with
$\id_L\otimes\Ad_{U_0}$. Since
$\Tr_{F_0}\circ(\id_L\otimes\Ad_{U_0})=\Tr_E$, this gives
$\mcB\bigl(\End(\mcH_L\otimes E)\bigr) \subseteq\End(\mcQ_p\otimes F_0)$ and
$\mathsf D_{J,F_0}\circ\mcB=\Tr_E$.
At entry, exit and each unitary stretch the sole effect is
$I_L$. For $A\subseteq[L]$ and $z\in\F_2^A$,
$K_{A,z}^\dagger K_{A,z}=P_{A,z}^\dagger P_{A,z}=P_{A,z}$,
giving orthogonal projections summing to $I_L$ over $z$.
The Clifford encoding $J_{\rm act}\iota_L$ adjoins the encoded
$Z$ stabilizers on $P_{\rm pad}$, so its distance is at least
$d(\im J_*)>2r$.
Consequently \Cref{cor:decoded-assembly} applies to entry, the
refined logical tree and exit, with incoming radius $p$ and
radius $r$ thereafter. Precomposing its identities with $\mcB$
gives, for each physical terminal history $\omega$ and each refined
target history $(\xi,\mathbf a)$,
\[
 \mcN_\omega^{\mcA}\bigl(\End(\mcH_L\otimes E)\bigr)
  \subseteq\End(\mcQ_r\otimes F_0),\qquad
 \mathsf D_{J,F_0}\circ \sum_{\omega:\widetilde d(\omega)=(\xi,\mathbf a)}\mcN_\omega^{\mcA}
  =\Ad_{V_{\xi,\mathbf a}}\circ\Tr_E .
\]
Sum the second identity over $\mathbf a\in\mathcal R_\xi$. Since
$\mathsf D_{J,F_0}=\mathsf{Dec}_J\circ\Tr_{F_0}$, this is
\Cref{eq:history-simulation} for $\xi$, and summing over $\xi$ gives
\Cref{eq:exact-simulation}. The first inclusion is the residual
bound of \Cref{def:residual-output}.

\emph{Fault-free layers.}
If all layer components are $0$-bounded, the initial component
remains in $\mcB$. In the open executions use layer budget zero.
The entry recovery on $\im J_{\rm mem}$ has unitary depth zero,
so $2p<\delta m$ allows incoming radius $p$ and output radius
zero by \Cref{thm:unitary-recovery}. Restrict by $\iota_L$ as
above. All subsequent circuits, including reference preparation,
apply unchanged at radius zero, giving the support bound for each
physical terminal history.

\emph{Computability.}
With finite data for $\varepsilon$, \Cref{lem:prescribed-lengths,lem:memory-processor}
compute the allocation, encoding and graph from $L$. The block
factorizations and substitutions in the finite target tree then
compute $C'$ and $f$ independently of $p,E,\mcA$.
\end{proof}

\section{Complexes and CSS Codes}
\label{sec:complexes}

It remains to construct the two code families used in
\Cref{thm:prescribed-redundancy}. Both come from degree-two cohomology. The memory
uses a smaller presentation of the complex to save check qubits.
The processor keeps the original presentation so that coordinate
permutations and a sparse trilinear form act on its logical labels.
We record the common passage from complexes to binary CSS codes.

Rings, algebras and their homomorphisms are unital. View all
finite fields of characteristic two inside $\overline{\F}_2$.

Fix an integer $e\ge1$ and put $K\coloneqq\F_{2^e}$. A \emph{based
$K$-space} $V$ has a finite ordered basis indexed by $I$. Identify
$V$ and $V^*$ with $K^I$ in the given and dual bases, so the
dual $T^*$ of a linear map $T$ has matrix $T^\top$.
Write $|x|$ for Hamming weight
and $x\cdot y$ for the coordinate dot product on $K^I$.

\begin{definition}
\label[definition]{def:based-cochain-complex}
A \emph{based cochain complex} $C$ over $K$ has based spaces
$C^j\coloneqq K^{I_j}$ and differentials $d_C^j:C^j\to C^{j+1}$
with $d_C^{j+1}d_C^j=0$ for integers $j$, and only finitely
many nonzero terms. Put $C\coloneqq\bigoplus_j C^j$ and
$d_C\coloneqq\bigoplus_jd_C^j$ in degree order.
Write $H^j(C)\coloneqq\ker d_C^j/\im d_C^{j-1}$.
The \emph{coordinate distances} are
\[
 d^j(C)\coloneqq\inf_{x\in\ker d_C^j\setminus\im d_C^{j-1}}|x|,
 \qquad
 d_j(C)\coloneqq\inf_{y\in\ker(d_C^{j-1})^*\setminus\im(d_C^j)^*}|y|.
\]
\end{definition}

For a based space $V$, a subspace $U\le V$, and $x\in V$, put
$\operatorname{dist}(x,U)\coloneqq\min_{u\in U}|x-u|$.

For a linear map $T:V\to W$ of based spaces, its \emph{spread}
$\operatorname{spr}(T)$ is the least nonnegative bound on the
row and column weights of its matrix. A \emph{filling constant}
is a real number $a\ge0$ such that for every $x\in V$,
\[
 \operatorname{dist}(x,\ker T)=\min_{z:Tz=Tx}|z|\le a|Tx|.
\]
Write $\operatorname{fill}(T)$ for the least such $a$.

\subsection{Restriction of Scalars}
\label{subsec:complex-coordinates}

Fix an ordered $\F_2$-basis $\beta\coloneqq(\beta_1,\ldots,\beta_e)$
of $K$. For a finite ordered set $I$, order $I\times[e]$
lexicographically. Define the $\F_2$-linear isomorphism
$\phi_I:K^I\to\F_2^{I\times[e]}$ by requiring, for each
$x\in K^I$ and $i\in I$,
\[
 x_i=\sum_{a=1}^e\phi_I(x)_{i,a}\beta_a.
\]
For a based cochain complex $C$ over $K$, its \emph{binary
restriction} $C_{\rm bin}$ has, in each integer degree $j$,
space $C_{\rm bin}^j\coloneqq\F_2^{I_j\times[e]}$ and differential
$d_{C,\rm bin}^j\coloneqq \phi_{I_{j+1}}d_C^j\phi_{I_j}^{-1}$.
By counting supports, spread is subadditive, submultiplicative
and invariant under transposition, and $|Tx|\le\operatorname{spr}(T)|x|$
for every matrix $T$ and vector $x$ of compatible sizes.

\begin{lemma}
\label[lemma]{lem:restriction-scalars}
Fix finite ordered sets $I,J$ and a matrix $T\in K^{J\times I}$.
Its binary restriction $T_{\rm bin}\coloneqq\phi_J T\phi_I^{-1}$
satisfies $\operatorname{spr}(T_{\rm bin})\le e\operatorname{spr}(T)$.
\end{lemma}
\begin{proof}
Each entry of $T$ is replaced by its $e$-by-$e$ multiplication
matrix in $\beta$, with zero entries giving zero blocks.
\end{proof}

\subsection{Split Cochain Maps}
\label{subsec:complex-retractions}

For complexes $C,D$ over $K$, a \emph{cochain map} $F:C\to D$ is a
degree-zero linear map satisfying $d_DF=Fd_C$. Write
$F^j:C^j\to D^j$ for its component in degree $j$.

\begin{lemma}
\label[lemma]{lem:metric-transfer}
Fix a finite field $K$ of characteristic two, based cochain
complexes $C,D$ over $K$, cochain maps
$\pi:C\to D$, $\iota:D\to C$, and a real number $R\ge1$.
Suppose $\pi\iota=I_D$ and
$\operatorname{spr}(\pi),\operatorname{spr}(\iota)\le R$.
For every integer $j$,
\[
 d^j(D)\ge d^j(C)/R,\quad
 d_j(D)\ge d_j(C)/R,\quad
 \operatorname{fill}(d_D^j) \le R^2\operatorname{fill}(d_C^j),\quad
 \operatorname{fill}((d_D^j)^*) \le R^2\operatorname{fill}((d_C^j)^*).
\]
\end{lemma}
\begin{proof}
Fix an integer $j$. Since $\pi\iota=I_D$, $\iota$ induces an
injection on cohomology. Thus for each
$x\in\ker d_D^j\setminus\im d_D^{j-1}$ we have
$d^j(C)\le|\iota^jx|\le R|x|$.
For $z\in\im d_D^j$ take a minimum-weight preimage $x\in C^j$
of $\iota^{j+1}z\in\im d_C^j$. Then
\[
 d_D^j\pi^jx=\pi^{j+1}d_C^jx =\pi^{j+1}\iota^{j+1}z=z,\qquad
 |\pi^jx|\le R|x| \le R\operatorname{fill}(d_C^j)|\iota^{j+1}z| \le
  R^2\operatorname{fill}(d_C^j)|z|.
\]

The \emph{dual complex} has $(C^\vee)^{-j}\coloneqq(C^j)^*$
and $d_{C^\vee}^{-j-1}\coloneqq(d_C^j)^*$ for each integer $j$.
The dual maps satisfy $\iota^*\pi^*=I_{D^\vee}$ and the spreads
are unchanged. Applying the distance bound in
degree $-j$ and the filling bound in degree $-j-1$ gives the
two dual inequalities.
\end{proof}

\subsection{CSS Parameters}
\label{subsec:complex-binary-proof}

\begin{theorem}
\label{thm:complex-css-parameters}
Fix a based cochain complex $C$ over $\F_2$ and an integer $j$
with $n\coloneqq|I_j|\ge1$. On the register $I_j$ set
\[
 H_X\coloneqq(d_C^{j-1})^\top,\enspace
 H_Z\coloneqq d_C^j,\enspace
 A\coloneqq\ker H_Z,\enspace
 B\coloneqq\im H_X^\top,\enspace
 M\coloneqq|I_{j-1}|+|I_{j+1}|,\enspace
 k\coloneqq\dim_{\F_2}H^j(C).
\]
Number the rows in the given orders on $I_{j-1},I_{j+1}$.
Suppose real numbers $d_0>0$ and $a,w\ge0$ satisfy
$d^j(C),d_j(C)\ge d_0$, $\operatorname{spr}(H_X),\operatorname{spr}(H_Z)\le w$,
and $\operatorname{fill}(H_X),\operatorname{fill}(H_Z)\le a$.
Then $H_X,H_Z$ give a CSS check presentation $\mathscr S$ with
$B\subseteq A$, $k\ge n-M$, and
$(\mcQ(A,B),\mathscr S)\in\mathfrak C(n,k,d_0;M,2w,a)$.
The same assertion holds with the matrices exchanged and
$(A,B)$ replaced by $(B^\perp,A^\perp)$.
\end{theorem}
\begin{proof}
Since $H_Z H_X^\top=d_C^jd_C^{j-1}=0$, the quotient
$A/B=H^j(C)$ has dimension $k=n-\rank H_X-\rank H_Z\ge n-M$.
By \Cref{subsec:css-codes}, the CSS distance is
$\min\{d^j(C),d_j(C)\}$, using $B^\perp=\ker H_X$ and
$A^\perp=\im H_Z^\top$. Each check has weight at most $w$
and each position occurs in at most $w+w$ checks. For
$(s_X,s_Z)\in\im H_X\times\im H_Z$ choose $z,x\in\F_2^{I_j}$
with
$H_X z=s_X$, $|z|\le a|s_X|$, $H_Z x=s_Z$, and $|x|\le a|s_Z|$.
The unsigned Pauli of label $(x,z)$ has syndrome $(s_X,s_Z)$
by \Cref{subsec:checks-syndromes} and weight at most
$|x|+|z|\le a|(s_X,s_Z)|$.
Exchanging the two matrices exchanges the two distances,
the syndrome components and the roles of $x,z$, which proves
the last assertion.
\end{proof}

\section{CSS Codes with Small Redundancy}
\label{sec:memory-code-construction}

We prove \Cref{thm:memory-code-family} on the face complexes of
\Cref{sec:product-code-construction}. The quotient of
\Cref{subsec:memory-directional-quotients} concentrates dimension
in degree two.

\subsection{Face Complexes and Stalks}
\label{subsec:memory-tensor-data}

Fix an integer $e\ge1$ and put $K\coloneqq\F_{2^e}$ and
$t\coloneqq6$. Call the indices $i\in[t]$ \emph{directions}.
For each $i\in[t]$ fix integers $n_i\ge2$ and $0<m_i<n_i$.
We call $n_i$ the \emph{degree in direction $i$}.
Order $\{0,1,*\}$ by $0<*$ and $1<*$, with $0$ and $1$
incomparable, and order $\{0,1,*\}^t$ coordinatewise.

A typed face complex abstracts the combinatorics of a finite quotient
of a product of six trees. Its faces are cubes. In each direction a
face is either free, with label $*$, or carries one of two parities,
and the faces above a given face form a product.

\begin{definition}
\label[definition]{def:typed-face-complex}
Let $X$ be a finite nonempty poset whose elements are called
\emph{faces}, and let $\varphi:X\to\{0,1,*\}^t$ assign each face $f$
its \emph{type} $\varphi(f)$ with \emph{labels} $\varphi_i(f)$.
Write $X_{\le f},X_{\ge f}$ for the lower faces and cofaces of
$f$, respectively, both including $f$.
The pair $(X,\varphi)$ is a \emph{typed face complex} if it
satisfies the following three conditions.

The \emph{lower-cube condition} requires, for every $g\in X$,
that $\varphi$ restrict to an order isomorphism from $X_{\le g}$
onto $\{\alpha\in\{0,1,*\}^t:\alpha\le\varphi(g)\}$.
We call $X_{\le g}$ the \emph{lower cube} of $g$.
The \emph{intersection condition} requires that for every
$f,g\in X$ with $X_{\le f}\cap X_{\le g}\ne\varnothing$
there be $h\in X$ with $X_{\le f}\cap X_{\le g}=X_{\le h}$.

For each $f\in X$ put
\[
 \operatorname{dir}(f)\coloneqq\{i\in[t]:\varphi_i(f)=*\},\qquad
 \operatorname{codir}(f)\coloneqq[t]\setminus\operatorname{dir}(f),\qquad
 \dim f\coloneqq|\operatorname{dir}(f)|,
\]
and $X(j)\coloneqq\{f\in X:\dim f=j\}$ for all $j\in\mathbb Z$.
For $f\in X$ and $i\in\codir(f)$ call $\varphi_i(f)$ the \emph{parity} in
direction $i$. Faces of dimension $0,1,t$ are \emph{vertices},
\emph{edges} and \emph{top faces}, respectively.
An \emph{immediate incidence} $f\le g$ has $\dim g=\dim f+1$.
Call $f$ a \emph{facet} of $g$ and $g$ an \emph{immediate coface}
of $f$, or an \emph{$i$-coface} for the unique added direction
$i$. At a vertex this is an \emph{$i$-edge}.

The \emph{upward-star condition} requires that for each $f\in X$
there be sets $\Omega_{f,i}$ of size $n_i$ for
$i\in\operatorname{codir}(f)$ and an order isomorphism, called
a \emph{chart} above $f$,
\[
 \left\{(T,\omega):
       T\subseteq\operatorname{codir}(f),\quad
       \omega\in\prod_{i\in T}\Omega_{f,i}\right\}
       \to X_{\ge f}.
\]
The order on the left is extension of the specified coordinates.
The face corresponding to $(T,\omega)$ has label $*$ in
the coordinates of $T$ and label $\varphi_i(f)$ in the other
coordinates.
\end{definition}

Fix such a complex and a chart at each face. All types occur
since every face lies below a top face.

Tensor-star data attach a local code to each face and each of its
remaining directions. The stalk at a face is the tensor product of the
local message spaces in those directions, and restriction to a coface
evaluates one tensor factor at a coordinate of the local code.

\begin{definition}
\label[definition]{def:tensor-star-data}
\emph{Tensor-star data} on $X$ consist of based $K$-spaces
$\mathcal F(f)$ for $f\in X$ and linear \emph{incidence maps}
$R_{gf}:\mathcal F(f)\to\mathcal F(g)$ for $f\le g$,
satisfying, for every $f\le g\le h$,
$R_{ff}=I_{\mathcal F(f)}$ and $R_{hg}R_{gf}=R_{hf}$,
together with the following maps. We call the spaces $\mathcal F(f)$
\emph{stalks}. For each $f\in X$ and $i\in\operatorname{codir}(f)$, put
$U_{f,i}\coloneqq K^{m_i}$.
There are injective $K$-linear maps
$G_{f,i}:U_{f,i}\to K^{\Omega_{f,i}}$ and, for every $g\ge f$, $K$-linear isomorphisms
\[
 \Psi_{f,g}:\mathcal F(g)\to
       \bigotimes_{i\in\operatorname{codir}(g)}U_{f,i}.
\]
Order tensor factors by $i$. For $g\ge f$,
$j\in\operatorname{codir}(g)$, and a face $h\ge g$ obtained by
adding coordinate $j$ with choice $\omega_j\in\Omega_{f,j}$
in the chart above $f$, require for all $u_i\in U_{f,i}$,
$i\in\codir(g)$, that
\[
 \Psi_{f,h}R_{hg}\Psi_{f,g}^{-1}
   \left(\bigotimes_{i\in\codir(g)}u_i\right)
   =(G_{f,j}u_j)_{\omega_j}\!
                  \bigotimes_{i\in\codir(h)}u_i.
\]
\end{definition}

We compare these definitions with those of Gay and Granha
Jeronimo~\cite[Definitions~4.2 and~4.8]{GJ26} for nondecreasing
degrees. Fix tensor-star data on $X$. The vertex charts give a unique
face through any collection of incident edges in distinct directions
with precisely those directions.
For $f\in X$, $i\in\codir(f)$ and a vertex $x\le f$, the
chart above $x$ identifies the $i$-cofaces of $f$ with the
$i$-edges at $x$ by adjoining that edge to $f$. These bijections
determine the whole chart by the upward-star condition. Thus
our charts agree with theirs up to coordinate permutations,
with $m_{i,0}=m_{i,1}=m_i$.

Order faces for the direct sums and retain each stalk basis.
For integers $0\le j\le t$ define $C^j$ below. For $0\le j<t$,
$x\in C^j$ and $g\in X(j+1)$ define $d^j:C^j\to C^{j+1}$ by
\begin{equation}
 \begin{gathered}
 C^j\coloneqq\bigoplus_{f\in X(j)}\mathcal F(f),\qquad
 (d^jx)(g)\coloneqq\sum_{\substack{f\le g\\\dim f=j}}R_{gf}x(f),
 \end{gathered}
 \label{eq:memory-cochain}
\end{equation}
with the remaining spaces and differentials zero.
Write $d\coloneqq\bigoplus_jd^j=\sum_{i=1}^t\partial_i$ on
$C\coloneqq\bigoplus_j C^j$, where $\partial_i$ retains the
incidences adding direction $i$. Then $\partial_i^2=0$.
For distinct $i,j\in[t]$, each interval adding these directions
has one intermediate face for each order. Both composites from
$f$ to $h$ equal $R_{hf}$, so
$\partial_i\partial_j=\partial_j\partial_i$. Thus $d\circ d=0$
in characteristic two.

Put $n_{\max}\coloneqq\max_i n_i$. For every integer $0\le j<t$,
a row of $d^j$ uses at most $2(j+1)$ facet stalks, a column at
most $(t-j)n_{\max}$ immediate coface stalks. The respective stalk
dimensions are bounded by $n_{\max}^{t-j}$ and $n_{\max}^{t-j-1}$
by the tensor charts. Hence
\begin{equation}
 \operatorname{spr}(d^j)
   \le\max\{2(j+1),t-j\}n_{\max}^{t-j}
   \le2t n_{\max}^t.
 \label{eq:memory-source-spread}
\end{equation}

\subsection{Expansion Inputs}
\label{subsec:memory-expansion-inputs}

Fix tensor-star data as in \Cref{subsec:memory-tensor-data}.
For $J\subseteq[t]$ put $X(J)\coloneqq\{f\in X:\dir(f)=J\}$.
For $i\in[t]\setminus J$, $q\in X(J\cup\{i\})$ and $b\in\{0,1\}$, write
$f_i^b(q)$ for its unique face of direction $J$ and parity
$b$ in direction $i$. For $z\in\R^{X(J)}$ and $f\in X(J)$ define
\[
 M_{J,i}:\R^{X(J)}\to\R^{X(J)},\qquad
 (M_{J,i}z)(f)\coloneqq\frac1{n_i}
   \sum_{\substack{q\in X(J\cup\{i\})\\f\le q}}
                  z\bigl(f_i^{1-\varphi_i(f)}(q)\bigr).
\]
For $b\in\{0,1\}^{[t]\setminus(J\cup\{i\})}$, put
\[
 T_{J,i,b}\coloneqq
 \{f\in X(J):\varphi(f)|_{[t]\setminus(J\cup\{i\})}=b\}.
\]
Put $T\coloneqq T_{J,i,b}$ and view $\R^T$ as a subspace of
$\R^{X(J)}$ by extension by zero. Opposite facets agree on $b$, so
$\R^T$ is invariant and $n_iM_{J,i}|_{\R^T}$ is the adjacency
of the $n_i$-regular graph joining them. The intersection
condition excludes repeated edges. For $f\in T$,
put $\mathbf1_T(f)\coloneqq1$ and $\sigma_T(f)\coloneqq(-1)^{\varphi_i(f)}$.
For a real number $0\le\lambda<1$, call $X$ \emph{$\lambda$-expanding}
if the graph whose adjacency is $n_iM_{J,i}|_{\R^T}$ is
connected for every $J,i,b$ above, and, for every
$z\in\R^T\cap\operatorname{span}\{\mathbf1_T,\sigma_T\}^{\perp}$,
$\|M_{J,i}z\|_2\le\lambda\|z\|_2$.

For a finite nonempty set $\Omega$, a \emph{linear code}
$D\le K^\Omega$ has length $|\Omega|$, rate $\dim_K D/|\Omega|$
and \emph{coordinate dual} $D^\perp$ for the dot product.

\begin{definition}
\label[definition]{def:product-expansion}
Let $I$ be a nonempty finite set, let $\Omega_i$ be finite
nonempty sets, and let $D_i\subseteq K^{\Omega_i}$ be linear
spaces for $i\in I$. Write $D\coloneqq\{D_i\}_{i\in I}$.
Identify tensor factors by their indices in $I$ and put
\[
 \Omega_I\coloneqq\prod_{i\in I}\Omega_i,\qquad
 \mathcal A_i(D_i)\coloneqq D_i\otimes
                  \bigotimes_{j\in I\setminus\{i\}}K^{\Omega_j},
 \qquad
 \mathcal A(D)\coloneqq\sum_{i\in I}\mathcal A_i(D_i).
\]
For $x\in K^{\Omega_I}$ and $i\in I$, define
\[
 \ell_i(x)\coloneqq
 \bigl|\{a\in\textstyle\prod_{j\in I\setminus\{i\}}\Omega_j:
                         x(\,\cdot\,,a)\ne0\}\bigr|.
\]
For a real number $\rho>0$, the family $D$ is
\emph{$\rho$-product-expanding} if every $x\in\mathcal A(D)$
admits vectors $x_i\in\mathcal A_i(D_i)$ such that
\[
 x=\sum_{i\in I}x_i,\qquad
 \rho\sum_{i\in I}|\Omega_i|\ell_i(x_i)\le|x|.
\]
It is \emph{universally $\rho$-product-expanding} if the
same condition holds for $\{D_i\otimes_K E\}_{i\in I}$ over
every field extension $E/K$.
\end{definition}

For a face $f\in X$ and $i\in\codir(f)$, the \emph{local code}
is $D_{f,i}\coloneqq\im G_{f,i}\subseteq K^{\Omega_{f,i}}$.

We follow Gay and Granha Jeronimo~\cite[Sections~6--9]{GJ26}
for the expansion constants, writing $K_*,\zeta$ for $\tau,\eta$.
Fix real numbers $0<\rho\le1$ and $K_*\ge1$. For
integers $1\le r\le t$ and $0\le u<r$ put
\[
 \varkappa_{r,u}\coloneqq
 \rho^{\binom{r-1}{u}}(1+K_*)^{1-\binom{r-1}{u}},
 \qquad \varkappa\coloneqq\min_{r,u}\varkappa_{r,u}.
\]
Indeed the two endpoints are $\rho$, and Pascal's identity gives
$\varkappa_{r,u}=\varkappa_{r-1,u}\varkappa_{r-1,u-1}/(1+K_*)$
for $0<u<r-1$, as in their equation~(6.1).
For integers $1\le j<t$ and $0\le b\le j$ put
$c_{jb}\coloneqq\binom jb2^{j-b}$. Define
\begin{equation}
 \begin{gathered}
 C_{\rm mix}\coloneqq\max_{1\le j<t,\ 0\le b\le j} \binom tb 2^{t-1-b}K_*^j,\\
 L(t,\rho,K_*)\coloneqq\max_{1\le j<t}\sum_{b=0}^j
c_{jb}(t-b)\binom{t-b}{j-b}(j-b)!(K_*/\varkappa)^{j-b+1},\quad
 \zeta\coloneqq(2C_{\rm mix}L(t,\rho,K_*))^{-1}.
 \end{gathered}
 \label{eq:product-metric-constants}
\end{equation}

Write $e_j$ for the $j$th elementary symmetric polynomial.
We specialize their CSS bound to degree two and exchange
the names $H_X,H_Z$ in their equation~(4.5). This
exchange preserves the CSS distance by
\Cref{thm:complex-css-parameters} and interchanges the two
syndrome inequalities.

\begin{proposition}[Adapted from {\cite[Proposition~10.2]{GJ26}}]
\label[proposition]{thm:cubical-expansion-input}
Use $t=6$. Fix real numbers $0<\rho\le1$, $K_*\ge1$ and
$0\le\lambda<1$, a typed face complex $X$ of degrees
$\mathbf n\coloneqq(n_1,\ldots,n_t)$, and tensor-star data over
$K\coloneqq\F_{2^e}$, where $e\ge1$ is an integer.
Choose an ordered binary basis of $K$ and use the complex $C$
in \Cref{eq:memory-cochain}. On its degree-two binary register put
\[
 H_X\coloneqq(d_{C,\rm bin}^1)^\top,\qquad
 H_Z\coloneqq d_{C,\rm bin}^2,\qquad
 \mcQ_0\coloneqq\mcQ(\ker H_Z,\im H_X^\top).
\]
For $j\in\{2,4\}$ put
\[
 Z_j\coloneqq|X(j)|,\qquad
 \alpha_j\coloneqq\min\left\{\frac1{e_j(\mathbf n)},
                \frac{\zeta e_{j+1}(\mathbf n)}{2e_j(\mathbf n)}\right\}.
\]
Suppose $2\le n_1\le\cdots\le n_t\le K_*n_1$, $X$ is
$\lambda$-expanding and $\lambda L(t,\rho,K_*)\le1/2$.
Suppose that for every face $f$ and nonempty
$I\subseteq\codir(f)$ both $\{D_{f,i}\}_{i\in I}$ and
$\{D_{f,i}^\perp\}_{i\in I}$ are universally
$\rho$-product-expanding.
With the constant $M_{\rm h}\ge1$ from Theorem~9.1 of Gay and
Granha Jeronimo, put
\[
 \alpha'_2\coloneqq(M_{\rm h}^2/\alpha_4+M_{\rm h})^{-1},
 \qquad \alpha_{\rm b}\coloneqq\frac{\min\{\alpha_2,\alpha'_2\}}{e n_t^4}.
\]
Then $d(\mcQ_0)\ge\zeta\min\{Z_2,Z_4/M_{\rm h}\}$. For every
pair of binary vectors $x,z$ on the degree-two register,
$|H_Zx|\ge\alpha_{\rm b}\operatorname{dist}(x,\ker H_Z)$ and
$|H_Xz|\ge\alpha_{\rm b}\operatorname{dist}(z,\ker H_X)$.
\end{proposition}

\begin{lemma}
\label[lemma]{lem:cubical-finite-contraction}
Under the hypotheses of \Cref{thm:cubical-expansion-input}, write
$n\coloneqq n_t$. One may take
\begin{equation}
 M_{\rm h}\coloneqq49\cdot3^{120}(1+n)^{42}.
 \label{eq:memory-expansion-constants}
\end{equation}
\end{lemma}
\begin{proof}
In the proof of \cite[Proposition~9.5]{GJ26}, $M_{\rm h}$ bounds
three maps. They act between direct sums indexed by
faces and factor through the sum of the spaces $\mathcal F(u)^*$
indexed by incident pairs $(f,u)$ with $f\le u$.
Use one block per index. Write $|x|_{\rm b}$ for the number of
nonzero blocks of $x$ and $\|T\|_{\rm b}$ for the least $a\ge0$
with $|Tx|_{\rm b}\le a|x|_{\rm b}$ for all inputs $x$ of $T$.
This \emph{block norm} is subadditive and submultiplicative.

Use the notation of that proof and put $B\coloneqq3^6$ and
$A\coloneqq(1+n)^6$. The horizontal inclusion $i_C$ from the
sum over $u$, projection $p_C$ onto it and homotopy $h_C$ on
the sum over pairs preserve $u$. Each input block therefore reaches
at most $B$ blocks by the lower-cube condition.
The differentials $\Delta,\nabla$ on the sum over pairs
add a direction to $f$ inside $u$
or take a facet of $u$ containing $f$, respectively. Each reaches
at most $B$ blocks. The vertical maps $i_K,p_K,h_K$ contract
at each fixed $f$ onto the kernel of $\nabla$ on the sum over
$u\ge f$ of dimension six. They preserve $f$ and reach at most
$A$ blocks by the upward-star condition.
The projection maps $P_C,P_K$ and homotopy $H_K$ thus satisfy
\[
 \begin{aligned}
 \|P_C\|_{\rm b}
  &=\left\|p_C\sum_{i=0}^6(\nabla h_C)^i\right\|_{\rm b}
       \le B\sum_{i=0}^6 B^{2i}\le7B^{13},\\
 \max\{\|P_K\|_{\rm b},\|H_K\|_{\rm b}\}
  &=\max_{a\in\{p_K,h_K\}}
        \left\|a\sum_{i=0}^6(\Delta h_K)^i\right\|_{\rm b}
       \le A\sum_{i=0}^6(AB)^i\le7A^7B^6.
 \end{aligned}
\]
Thus the norms of $P_K i_C$, $P_C i_K$ and $P_C H_K i_C$
are at most $\max\{7A^7B^7,7B^{13}A,49A^7 B^{20}\} =49A^7B^{20}$.
Increasing this common upper bound only weakens the distance
and expansion estimates in \Cref{thm:cubical-expansion-input}.
\end{proof}

\subsection{Local Codes and Quantitative Bounds}
\label{subsec:memory-local-codes}

For a power of two $s\ge2$ and a field $E\supseteq\F_{s^2}$,
put $\Omega_s\coloneqq\{z\in\F_{s^2}:z^{s+1}=1\}$. For an integer $1\le u\le s+1$, define the
\emph{Reed--Solomon code}
\[
 \operatorname{RS}_E(\Omega_s,u)\coloneqq
       \{(P(z))_{z\in\Omega_s}:P\in E[X],\ \deg P<u\}.
\]
Use $\deg 0\coloneqq-\infty$. Codes are \emph{monomially equivalent}
if related by a \emph{monomial change of coordinates}, a permutation
and nonzero coordinate scalings.
For a real number $K_*\ge1$ and integers $1\le d\le4$, define
\[
 a_{\rm int}\coloneqq\lceil6K_*\rceil,\;
 p_0\coloneqq0,\;
 p_d\coloneqq dp_{d-1}+1,\;
 B_{\rm int}\coloneqq12a_{\rm int}
  +1536\sum_{d=1}^4d!(2a_{\rm int})^d6^{d-1},\;
 C_{\rm int}\coloneqq6a_{\rm int}B_{\rm int}^{p_4}.
\]
These are the interpolation constants used by Gay and Granha Jeronimo
in the proof of their Theorem~12.2, specialized to six directions.

\begin{theorem}[Adapted from {\cite[Theorem~13.1]{GJ26}}]
\label{thm:product-rs-input}
Fix real numbers $K_*\ge1$, $0<\epsilon\le1/2$, and distinct powers of
two $2\le s_1<\cdots<s_6$ with $s_6/s_1\le K_*$.
Fix a finite field $E$ containing every $\F_{s_i^2}$ and
integers $u_i$ satisfying
$\epsilon\le u_i/(s_i+1)\le1-\epsilon$ for $i\in[6]$.
Put
\[
 \rho\coloneqq\frac16\left(
             \frac{\epsilon}{64C_{\rm int}K_*}\right)^6.
\]
Every nonempty subfamily of
$\{\operatorname{RS}_E(\Omega_{s_i},u_i)\}_{i\in[6]}$ is
universally $\rho$-product-expanding. The same assertion holds
after independently replacing any factors by their coordinate
duals and applying monomial changes of coordinates to the
individual factors.
\end{theorem}

For $s,E$ as above, use representatives $r_a\coloneqq(a,1)^\top$
for $a\in\F_s$ and $r_\infty\coloneqq(1,0)^\top$ on
$\mathbb P^1(\F_s)$. For each integer $0\le d\le s-1$, write
$E[X,Y]_d$ for the homogeneous forms of degree $d$.
Define the \emph{projective Reed--Solomon code}
\[
 \operatorname{PRS}_{E,s}(d)\coloneqq
 \{(P(r_a))_{a\in\mathbb P^1(\F_s)}:P\in E[X,Y]_d\}.
\]
Evaluation on the affine points is injective since $d<s$,
so the dimension is $d+1$.

\begin{lemma}
\label[lemma]{lem:product-expansion-polynomial}
There is an absolute real constant $C_*\ge1$ with the following
property. Fix a real number $0<\epsilon\le1/2$ and let
$s_i,E,K_*$ satisfy the hypotheses of
\Cref{thm:product-rs-input}, and let $d_i$ be integers with
$0\le d_i\le s_i-1$ and
$\epsilon\le(d_i+1)/(s_i+1)\le1-\epsilon$.
For the value of $\rho$ in that theorem, all its expansion
assertions hold for the projective codes
$\{\operatorname{PRS}_{E,s_i}(d_i)\}_{i\in[6]}$, and
\begin{equation}
 L(6,\rho,K_*)\le C_*\epsilon^{-360}(1+K_*)^{59820}.
 \label{eq:product-polynomial-threshold}
\end{equation}
\end{lemma}
\begin{proof}
Fix one index $i$, and write $s\coloneqq s_i$ and $d\coloneqq d_i$.
Choose $\theta\in\F_{s^2}\setminus\F_s$. Put
$M\coloneqq\left(\begin{smallmatrix}1&\theta\\1&\theta^s\end{smallmatrix}\right)$.
For $a\in\F_s$ put
$\omega_a\coloneqq(a+\theta)/(a+\theta^s)$ and $\omega_\infty\coloneqq1$.
Since $\det M=\theta+\theta^s\ne0$ and $\omega_a^s=\omega_a^{-1}$,
this projective transformation bijects $\mathbb P^1(\F_s)$
with $\Omega_s$. For $P\in E[X,Y]_d$, put $Q\coloneqq P\circ M^{-1}$.
For every $a\in\F_s$, homogeneity gives
$P(r_a)=(a+\theta^s)^dQ(\omega_a,1)$ and $P(r_\infty)=Q(1,1)$.
All multipliers are nonzero and $P\mapsto Q$ is invertible.
Hence $\operatorname{PRS}_{E,s}(d)$ is monomially equivalent
to $\operatorname{RS}_E(\Omega_s,d+1)$, and
\Cref{thm:product-rs-input} proves the expansion assertions.

Since $a_{\rm int}\le7K_*$ and $p_4=41$, the formulas for
$B_{\rm int}$ and $C_{\rm int}$ give
$B_{\rm int}=O(K_*^4)$ and $C_{\rm int}=O(K_*^{1+4\cdot41})=
O(K_*^{165})$, with absolute implicit constants.
Thus $\rho^{-1}=O(\epsilon^{-6}K_*^{996})$. The maximum
of $\binom{r-1}{u}$ for $1\le r\le6$, $0\le u<r$, is ten, so
$\varkappa^{-1}=\rho^{-10}(1+K_*)^9$. Each summand in
\Cref{eq:product-metric-constants} is bounded by an absolute
constant times $(K_*/\varkappa)^6$. The number of summands is
at most six in each sum, and $6(1+10\cdot996+9)=59820$.
Hence $L(6,\rho,K_*)=O(\epsilon^{-360}(1+K_*)^{59820})$.
This proves \Cref{eq:product-polynomial-threshold}.
\end{proof}

\subsection{The Quotient in Six Directions}
\label{subsec:memory-directional-quotients}

\begin{proposition}
\label[proposition]{prop:memory-directional-quotients}
Fix a typed face complex $X$ with $t=6$, tensor-star
data over $K$ on $X$, and an integer $V\ge1$.
Use the complex $C$ of \Cref{eq:memory-cochain}.
For $i\in[6]$ put
\[
 H_i\coloneqq\bigoplus_{g\in X:\varphi_i(g)=0}\mathcal F(g),
 \qquad u_i\coloneqq m_i/n_i,\qquad v_i\coloneqq 1-u_i.
\]
Define
\[
 A\coloneqq V\prod_{i=1}^6n_i,
 \qquad D\coloneqq\sum_{i=1}^6(H_i+\partial_i H_i),
 \qquad C'\coloneqq C/D.
\]
Suppose $X$ has $V$ vertices of each type in $\{0,1\}^6$.
Then $D$ is a subcomplex and, for an indeterminate $z$,
\begin{equation}
 \sum_{j=0}^6 \dim_K{C'}^j z^j
     =A\prod_{i=1}^6(u_i+v_i z).
 \label{eq:reduced-memory-counts}
\end{equation}
There are ordered bases of $C'$ and a cochain map $\iota:C'\to C$
with $\pi\iota=I_{C'}$ for the quotient map $\pi:C\to C'$.
For $B\coloneqq (2n_{\max})^6$ and $w\coloneqq12n_{\max}^6$,
\begin{equation}
 \operatorname{spr}(\pi)\le B,\qquad
 \operatorname{spr}(\iota)\le B(1+2Bw)^7,\qquad
 \operatorname{spr}(d_{C'})\le B^2w .
 \label{eq:memory-reduction-spread}
\end{equation}
\end{proposition}

\begin{proof}
For $i\in[6]$ and $b\in\{0,1\}$, let $\partial_{i,b}$ denote the part of
$\partial_i$ with source label $b$ in direction $i$, and
put $d_{(b)}\coloneqq\sum_i\partial_{i,b}$.
For $i\ne j$ and $b,c\in\{0,1\}$, the lower-cube calculation
for $\partial_i,\partial_j$ preserves the source labels, so
$\partial_{j,c}\partial_{i,b}=\partial_{i,b}\partial_{j,c}$ and
$\partial_{j,c}H_i\subseteq H_i$.
Since $\partial_i|_{H_i}=\partial_{i,0}|_{H_i}$ and
$\partial_{i,b}\partial_i=0$, both $d_{(0)},d_{(1)}$ preserve
the graded subspace $D$. Thus $D$ is a subcomplex.

Assign each face $g$ to the unique vertex $f\le g$ whose
type is obtained from $\varphi(g)$ by replacing every $*$ by $0$.
For each vertex $f$ let $C_f$ be the sum of the stalks assigned
to $f$ and put
$I_f\coloneqq\{i:\varphi_i(f)=0\}$.
Each $H_i$ is a sum of stalks and $\partial_i$ on $H_i$
preserves the assigned vertex, so $D=\bigoplus_f(D\cap C_f)$.
In the chart above $f$ the assigned
faces correspond to $T\subseteq I_f$ and labels in
$\prod_{i\in T}\Omega_{f,i}$. With $E_{f,i}\coloneqq K^{\Omega_{f,i}}$,
the evaluations in direction $i$ assemble into $G_{f,i}$.
Thus $(C_f,d_{(0)}|_{C_f})\cong\bigotimes_{i=1}^6 L_{f,i}$,
where the left terms have degree zero and
\[
 L_{f,i}\coloneqq\begin{cases}
  [\, U_{f,i}\xrightarrow{G_{f,i}} E_{f,i}\,], & i\in I_f,\\
  [\, U_{f,i}\to 0\,], & i\notin I_f.
 \end{cases}
\]
For each $i\in I_f$, choose a complement $F_{f,i}$ of
$\im G_{f,i}$ in $E_{f,i}$
and write its two-term factor as
\[
 [\,U_{f,i}\xrightarrow{\sim}\im G_{f,i}\,]\ \oplus\
 [\,0\to F_{f,i}\,].
\]
For $i\in I_f$, the contribution of $H_i+\partial_iH_i$
to $C_f$ is the first summand, called an \emph{isomorphism
factor}, tensored with all other factors. For $i\notin I_f$
there is no contribution. Thus $D$ consists of the tensor
summands with at least one isomorphism factor. The quotient at
$f$ has degree $|I_f|$ and dimension
$\prod_{i\in I_f}(n_i-m_i)\prod_{i\notin I_f}m_i$.
Summing over $V$ vertices per type gives the polynomial
$V\prod_i(m_i+(n_i-m_i)z)$ of \Cref{eq:reduced-memory-counts}.

On each tensor summand in $D$, use the least index $i$ of an
isomorphism factor. Let $s$ act by $G_{f,i}^{-1}$ on
$\im G_{f,i}$ and zero on $U_{f,i}$ in that factor,
tensored with the identity elsewhere. Extend $s$ by zero
on all other summands. This map of degree $-1$ preserves
each $C_f$ and has image in $D$. In $d_{(0)}s+sd_{(0)}$,
the terms from all directions other than $i$ cancel in pairs
in characteristic two. The term from $i$ is the identity
on both degrees. Therefore $(d_{(0)}s+sd_{(0)})|_D=I_D$.

Set $P\coloneqq I_C-ds-sd$. Since $d\circ d=0$, $sC\subseteq D$
and $dD\subseteq D$,
$dP=Pd$, $\pi P=\pi$, and $P|_D=-(d_{(1)}s+sd_{(1)})|_D$.
On each $C_f$, the number of labels equal to one is $6-|I_f|$.
The map $s$ preserves this count and $d_{(1)}$ decreases it
by one. Thus $P^7D=0$.

Choose quotient bases and a degree-zero linear section
$j_0:C'\to C$ of $\pi$ separately in each $C_f$ and degree.
Put $\iota\coloneqq P^7j_0$. Since $(I_C-j_0\pi)C\subseteq D$,
\[
 \iota\pi=P^7,\qquad \pi\iota=I_{C'},\qquad
 d\iota\pi=dP^7=P^7d=\iota d_{C'}\pi .
\]
Surjectivity of $\pi$ gives $d\iota=\iota d_{C'}$.
Each $C_f$ is spanned by stalk bases, and
\[
 \dim_K C_f=\prod_{i\in I_f}(m_i+n_i)\prod_{i\notin I_f}m_i
             \le\prod_i(2n_i)\le B.
\]
Thus $\pi,j_0,s$ have spread at most
$B$ in the chosen bases. By \Cref{eq:memory-source-spread},
$\operatorname{spr}(P)\le1+2Bw$. The spread bound for compositions gives
\[
 \operatorname{spr}(P^7j_0)\le (1+2Bw)^7 B,\qquad
 \operatorname{spr}(d_{C'})=\operatorname{spr}(\pi d j_0)
                      \le B^2w ,
\]
since $\pi d=d_{C'}\pi$ and $\pi j_0=I_{C'}$.

\end{proof}

\subsection{Dimension and Number of Checks}
\label{subsec:memory-dimension-count}

\begin{lemma}
\label[lemma]{lem:memory-concentration}
Use the hypotheses and notation of
\Cref{prop:memory-directional-quotients}. Fix a real number
$0<\eta\le1/2$ and an integer $q\ge64/\eta$.
Suppose $u_i\le1/q$ for $i\in\{1,2\}$ and
$1-u_i\le1/q$ for $3\le i\le6$.
For integers $0\le j\le6$ put $c_j\coloneqq\dim_K{C'}^j$. Set
$N\coloneqq ec_2$, $M\coloneqq e(c_1+c_3)$, and
$k\coloneqq\dim_{\F_2}H^2(C'_{\rm bin})$.
Then $N,M,k$ are positive, $k\le N$ and $N+M\le(1+\eta)k$.
\end{lemma}
\begin{proof}
All coefficients in \Cref{eq:reduced-memory-counts} are positive.
At $z=1$ their sum is $A$. The term indexed by $\{1,2\}$ gives
\[
 c_2\ge A(1-u_1)(1-u_2)\prod_{i=3}^6u_i
       \ge A(1-1/q)^6\ge A(1-6/q).
\]
Thus $M\le6eA/q$. By rank-nullity,
\[
 N\ge k\ge N-M\ge eA(1-12/q)>0,\qquad
 \frac{N+M}{k}\le\frac{1}{1-12/q}\le1+\eta,
\]
where $12(1+\eta)/q\le18\eta/64\le\eta$.
\end{proof}

\subsection{The Family of Complexes}
\label{subsec:memory-lengths}

The following lemma is proved in \Cref{subsec:product-covers}.

\begin{lemma}
\label[lemma]{lem:memory-tower-description}
Fix an integer $A_0>5$. For every sufficiently large positive
integer $h$ divisible by four put $q\coloneqq2^h$.
For $i\in[6]$ set
$\mu_i\coloneqq2h(A_0+i-1)$, $s_i\coloneqq2^{\mu_i}$, $n_i\coloneqq s_i+1$, and
$e_i\coloneqq(s_i-1)/(q+1)$.
Put $e\coloneqq\operatorname{lcm}_{i\in[6]}(2\mu_i)$ and
$K\coloneqq\F_{2^e}$. For every $i\in[6]$ fix an integer $0\le d_i\le s_i-1$
divisible by $e_i$ and put $m_i\coloneqq d_i+1$.
For every sufficiently large even integer $j$, put $R\coloneqq2^j$.
There is a typed face complex $X$ with these directional degrees
and tensor-star data over $K$ with local dimensions $m_i$.
For every face $f$ and $i\in\codir(f)$ the local code $D_{f,i}$ is a
coordinate permutation of $\operatorname{PRS}_{K,s_i}(d_i)$.
There are $V$ vertices of each type and the complex is
$\lambda_*$-expanding, where
\[
 V\coloneqq3R(R^2-1),\qquad
 \lambda_*\coloneqq\max_{i\in[6]}\frac{2\sqrt{s_i}}{s_i+1}.
\]
\end{lemma}

\begin{lemma}
\label[lemma]{lem:memory-unreduced-parameters}
Use $A_0\coloneqq600000$. For every sufficiently large positive
multiple $h$ of four, take the parameters and any complex of
\Cref{lem:memory-tower-description}. Put $\epsilon_0\coloneqq1/(q+1)$.
Suppose that for every $i\in[6]$,
\begin{equation}
 \epsilon_0\le m_i/n_i\le1-\epsilon_0.
 \label{eq:memory-endpoint-threshold}
\end{equation}
Then the hypotheses of \Cref{thm:cubical-expansion-input} hold with
$\lambda\coloneqq\lambda_*$, $K_*\coloneqq q^{10}$ and $\rho$ from
\Cref{thm:product-rs-input} for $\epsilon=\epsilon_0$ and $u_i=m_i$.
For $n\coloneqq n_6$, uniformly in $j$ and $\{d_i\}_{i\in[6]}$,
$\zeta^{-1}=O(n)$, $M_{\rm h}=O(n^{42})$, and $\alpha_{\rm b}^{-1}=O(n^{94})$.
\end{lemma}
\begin{proof}
We have $\F_{s_i^2}\subseteq K$ since $2\mu_i$ divides $e$.
The powers $s_i=q^{2(A_0+i-1)}$ are strictly increasing and
$n_6/n_1\le s_6/s_1=q^{10}$. By
\Cref{lem:product-expansion-polynomial}, with the permitted
permutations and coordinate duals, the product expansion conditions
hold. Since $\lambda_*\le2q^{-A_0}$,
\[
 L(6,\rho,K_*)\le C_*(q+1)^{360}(1+q^{10})^{59820}
      =O(q^{598560}),\qquad
 \lambda_* L(6,\rho,K_*)=O(q^{-1440}).
\]
Thus $\lambda_*L\le1/2$ for sufficiently large $h$.
By \Cref{eq:product-metric-constants},
$C_{\rm mix}=O(q^{50})$, so $\zeta^{-1}=O(q^{598610})=O(n)$.
Use \Cref{lem:cubical-finite-contraction} for $M_{\rm h}$.
For $a\in\{2,4\}$ we have $e_a(\mathbf n)\le\binom6a n^a$
and $e_{a+1}(\mathbf n)\ge1$, giving
\[
 \alpha_a^{-1}\le e_a(\mathbf n)\max\{1,2/\zeta\}=O(n^5),
 \qquad
 (\alpha'_2)^{-1}=M_{\rm h}^2/\alpha_4+M_{\rm h}=O(n^{89}).
\]
As $e=4h\operatorname{lcm}_{i\in[6]}(A_0+i-1)=O(n)$,
we obtain $\alpha_{\rm b}^{-1}=O(n^{94})$.
\end{proof}

\begin{lemma}
\label[lemma]{lem:memory-length-gaps}
Fix the local parameters in \Cref{lem:memory-tower-description}.
For each sufficiently large even $j$ take the complex there and
apply \Cref{prop:memory-directional-quotients}.
Write $N_R$ for the binary dimension in degree two of its quotient,
with $R\coloneqq2^j$. There is a fixed positive integer $b$ such that
$N_R=bR(R^2-1)$ and $N_{4R}\le84 N_R$.
\end{lemma}
\begin{proof}
By \Cref{eq:reduced-memory-counts}, $b$ is $3e$ times the
coefficient of $z^2$ in
$\prod_{i=1}^6(m_i+(n_i-m_i)z)$. Since $R\ge2$,
\[
 \frac{N_{4R}}{N_R}=\frac{4(16R^2-1)}{R^2-1}
                   =64+\frac{60}{R^2-1}\le84 .
\]
\end{proof}

\subsection{Proof of the Code-Family Theorem}
\label{subsec:memory-family-proof}

\begin{proof}[Proof of \Cref{thm:memory-code-family}]
Use $A_0\coloneqq600000$. Fix a positive multiple $h_0$ of four
so that \Cref{lem:memory-tower-description,lem:memory-unreduced-parameters}
apply for all multiples $h\ge h_0$ of four. For a real number
$0<\eta\le1/2$ take the least such $h$ with $q\coloneqq2^h\ge64/\eta$.
Then $q\le\max\{2^{h_0},1024/\eta\}$. For the parameters of
\Cref{lem:memory-tower-description}, choose
$d_i\coloneqq e_i$ for $i\in\{1,2\}$ and $d_i\coloneqq qe_i$ for $3\le i\le6$.
These choices are integral since $q+1$ divides $q^2-1$ and
$s_i$ is a power of $q^2$. Both degrees lie between $0$ and
$s_i-1$. For each $i\in[6]$ put $\ell_i\coloneqq(e_i+1)/(s_i+1)$.
Since $s_i\ge q^2$,
\[
 \ell_i=\frac{1}{q+1}+\frac{q-1}{(q+1)(s_i+1)}
        \le\frac1q,\qquad
 \frac{m_i}{n_i}=
 \begin{cases}
 \ell_i,&i\in\{1,2\},\\
 1-\ell_i,&3\le i\le6.
 \end{cases}
\]
Thus \Cref{eq:memory-endpoint-threshold} and the hypotheses
of \Cref{lem:memory-concentration} hold.

Fix a sufficiently large even $j_0\ge2$ for these local data.
For every integer $\nu\ge1$ use the level
$j\coloneqq j_0+2(\nu-1)$, put $R\coloneqq2^j$ and take
$X,C,V$ from \Cref{lem:memory-tower-description,eq:memory-cochain}.
Write $n\coloneqq n_6$, $B\coloneqq(2n)^6$, $w\coloneqq12n^6$
and let $C'$ be the quotient in \Cref{prop:memory-directional-quotients}.
Fix an ordered binary basis of $K$.
Binary restriction preserves the cochain maps and
$\pi_{\rm bin}\iota_{\rm bin}=I_{C'_{\rm bin}}$.
By \Cref{lem:restriction-scalars,eq:memory-reduction-spread},
with $D_{\rm b}\coloneqq eB(1+2Bw)^7=O(n^{91})$, we have
\[
 \operatorname{spr}(\pi_{\rm bin}),\ \operatorname{spr}(\iota_{\rm bin})\le
  D_{\rm b},\qquad
 \operatorname{spr}(d_{C',\rm bin})\le eB^2w .
\]
Use the constants of \Cref{lem:memory-unreduced-parameters}.
By \Cref{thm:cubical-expansion-input} and the binary CSS distance
formula both coordinate distances in degree two of $C_{\rm bin}$
are at least $\zeta\min\{Z_2,Z_4/M_{\rm h}\}$. Each of the
two binary checks has filling constant at most $\alpha_{\rm b}^{-1}$.
Every all-zero vertex has cofaces of dimensions two and four,
and each such face contains only one all-zero vertex.
Hence $Z_2,Z_4\ge V$. By \Cref{lem:memory-length-gaps} and
\Cref{eq:reduced-memory-counts} at $z=1$,
\[
 N_R=e\dim_K{C'}^2\le eV\prod_{i=1}^6n_i\le eVn^6.
\]

Apply \Cref{lem:metric-transfer} over $\F_2$ in degree two
for the distances, and in degrees two and one for the
differential and transpose fillings, respectively. Put
$\delta'\coloneqq\zeta/(e n^6 M_{\rm h}D_{\rm b})$. We obtain
\[
 d^2(C'_{\rm bin}),d_2(C'_{\rm bin}) \ge \zeta V/(M_{\rm h}D_{\rm b})
  \ge \delta' N_R,\qquad
 \operatorname{fill}(d_{C',\rm bin}^2),\ \operatorname{fill}((d_{C',\rm bin}^1)^\top)
  \le D_{\rm b}^2/\alpha_{\rm b}.
\]
Choose a rational $\delta_\eta$ between $\delta'/2$ and $\delta'$
and put
$a_\eta\coloneqq\lceil D_{\rm b}^2/\alpha_{\rm b}\rceil$ and $w_\eta\coloneqq2eB^2w$.
All are independent of $\nu$ and $0<\delta_\eta\le1$.
Apply \Cref{thm:complex-css-parameters} to $C'_{\rm bin}$ in
degree two. Relabel its positions by $[N_R]$. With $k,M$ from
\Cref{lem:memory-concentration}, this gives a pair in
$\mathfrak C(N_R,k,\delta_\eta N_R;M,w_\eta,a_\eta)$ with
$N_R+M\le(1+\eta)k$.
By \Cref{lem:memory-length-gaps}, $N_R\to\infty$ with the stated
ratio bound.

The estimates give $(\delta_\eta)^{-1}=O(n^{141})$,
$a_\eta=O(n^{276})$ and $w_\eta=O(n^{19})$. Since
$n=q^{2(A_0+5)}+1$ and $q=O(\eta^{-1})$, the uniform bounds hold
with $C_0\coloneqq552(A_0+5)$ and some absolute $0<c_0\le1$.

For computability choose once a rational $\eta'$ with
$12/(q-12)\le\eta'\le\eta$, possible since $q\ge64/\eta$.
The proof of \Cref{lem:memory-concentration} gives
$N_R+M\le(1+\eta')k$.
Store $\eta',j_0,b,\delta_\eta,a_\eta,w_\eta$, with $b$ from
\Cref{lem:memory-length-gaps}. Given $\nu$, compute $N_R$
using $R\coloneqq2^{j_0+2(\nu-1)}$ and $N_R=bR(R^2-1)$.
Enumerate lexicographically the pairs of binary check matrices
with $N_R$ columns and one to $2N_R$ total rows. Test
$H_ZH_X^\top=0$, the width inequality with $\eta'$, and
the bounds of \Cref{def:code-parameters}. Row reduction gives
the dimension and ordered quotient basis. Counting entries
gives weights and incidences, and enumeration of Pauli labels
gives distance and minimum weights for all attainable syndromes.
The construction supplies a passing pair with $M<2N_R$ checks.
Use the first passing pair to define $(\mcQ_\nu,\mathscr S_\nu)$
with its own numbers of logical qubits and checks. The length
remains $N_R$. Output its matrices and quotient basis.
\end{proof}

\section{CSS Codes with Trilinear Forms}
\label{sec:product-code-construction}

The same covers serve two purposes. Their expansion completes the
memory construction in \Cref{lem:memory-tower-description}. Their
coordinate actions and cup products supply the operations needed by
the processor. We construct these operations here and prove the
rank bound in \Cref{sec:source-rank-construction}.

\paragraph{Relation to LLHL.}
The coefficient systems with their polynomial and array charts, the
seed cocycles, the scalar sections and the algebra of a single cyclic
column come from the construction of addressable transversal
$\mathrm{CCZ}$ gates by Li, Li, Han and Liu~\cite[Section~3]{LLHL26}. We need
different properties of the same objects, namely a source of bounded
dimension that can be prepared in bounded depth and a value rank
linear in the block length. Four ingredients of
\Cref{sec:product-code-construction,sec:source-rank-construction}
serve this purpose. First, we work on the principal cover
$\widehat X_R$ itself and prove its expansion
(\Cref{lem:product-principal-expansion}). Second, we take the image of
the group norm as the source and express the norm through the actions
of three group elements (\Cref{lem:source-norm-factorization}). Third,
we pass from single cyclic columns to frames, that is, to ordered
pairs of columns of determinant one, on which the deck group acts
simply transitively
(\Cref{lem:source-frame-torsor,lem:source-frame-indicators}). Fourth,
we bound the sums over determinant-one frames
(\Cref{lem:source-determinant-trace}) and deduce the rank bound
(\Cref{lem:source-norm-rank}). The statements that we take
from~\cite{LLHL26} are restated in \Cref{sec:llhl-input}, except for
four short ones that are stated where they are used
(\Cref{thm:source-cyclic-input,thm:source-one-column-input,thm:source-function-indicators,thm:source-weighted-apolarity}).

Use the notation of
\Cref{subsec:memory-tensor-data,subsec:memory-expansion-inputs}.
A \emph{cubical incidence poset} satisfies
\Cref{def:typed-face-complex} with the intersection condition
omitted. The \emph{parallel graph} for $I,i$,
where $I\subsetneq[6]$ and $i\in[6]\setminus I$, has vertex set $X(I)$
and one edge for each $Q\in X(I\cup\{i\})$, joining $f_i^0(Q)$
to $f_i^1(Q)$. For $b\in\{0,1\}^{[6]\setminus(I\cup\{i\})}$
its restriction to $T_{I,i,b}$ is the graph in
the definition of $\lambda$-expansion.

Fix an integer $e\ge1$ and an ordered binary basis $\beta$ of
$E\coloneqq\F_{2^e}$.
Write $\beta_r$ for its $r$th vector, $r\in[e]$.
For $b_1,\ldots,b_e\in\F_2$ define the \emph{first coordinate}
\[
 \psi_\beta:E\to\F_2,\qquad
 \psi_\beta\left(\sum_{r=1}^e b_r\beta_r\right)\coloneqq b_1 .
\]

\begin{definition}
\label[definition]{def:processor-coefficients}
A \emph{coefficient system} on
a cubical incidence poset $X$ consists of finite-dimensional based
$E$-spaces $\mathcal F(f)$, called \emph{stalks}, and $E$-linear
\emph{restriction maps}
$R^{\mathcal F}_{gf}:\mathcal F(f)\to\mathcal F(g)$ for
$f\le g$, satisfying, for every $f\le g\le h$,
\[
 R^{\mathcal F}_{ff}=I,\qquad
 R^{\mathcal F}_{hg}R^{\mathcal F}_{gf}
       =R^{\mathcal F}_{hf}.
\]
\end{definition}

For a coefficient system $\mathcal F$ use the based complex
$C^*(X,\mathcal F)$ and differential $d_{\mathcal F}$ of
\Cref{eq:memory-cochain}. The proof that $d_{\mathcal F}\circ
d_{\mathcal F}=0$ uses only the lower cubes and composition
of restrictions. For each integer $q$ write
$Z^q(X,\mathcal F)\coloneqq\ker d_{\mathcal F}^q$,
$B^q(X,\mathcal F)\coloneqq\im d_{\mathcal F}^{q-1}$ and
$H^q(X,\mathcal F)\coloneqq Z^q(X,\mathcal F)/B^q(X,\mathcal F)$.
Denote the class of a cocycle $x$ by $[x]$.

For coefficient systems $\mathcal F,\mathcal G,\mathcal H$
on $X$, a \emph{coefficient multiplication} consists of
$E$-bilinear maps
$m_f:\mathcal F(f)\times\mathcal G(f)\to\mathcal H(f)$
satisfying, for every $f\le g$, $v\in\mathcal F(f)$,
and $w\in\mathcal G(f)$,
$R^{\mathcal H}_{gf}m_f(v,w) =m_g(R^{\mathcal F}_{gf}v,R^{\mathcal G}_{gf}w)$.
Fix integers $p,q\ge0$ with $p+q\le6$. For $g\in X(p+q)$
and an ordered partition
$\dir(g)=I\sqcup J$ with $|I|=p$, $|J|=q$, let
$g_I^0,g_J^1\le g$ be the faces obtained by fixing $J$ at zero
and $I$ at one, respectively.
For $x\in C^p(X,\mathcal F)$ and $y\in C^q(X,\mathcal G)$,
the multiplication defines the \emph{cup product}
$\smile:C^p(X,\mathcal F)\times C^q(X,\mathcal G) \to C^{p+q}(X,\mathcal H)$ by
\begin{equation}
 (x\smile y)(g) \coloneqq\sum_{\substack{I\sqcup J=\dir(g)\\|I|=p,\ |J|=q}}
m_g\bigl(R^{\mathcal F}_{g,g_I^0}x(g_I^0),
R^{\mathcal G}_{g,g_J^1}y(g_J^1)\bigr).
 \label{eq:product-cup-formula}
\end{equation}
Set the product to zero if $p+q>6$. All iterated products are
left-associated. In particular,
systems $\mathcal F_1,\mathcal F_2,\mathcal F_3,
\mathcal F_{12},\mathcal F_{123}$ with multiplications
$\mathcal F_1\times\mathcal F_2\to\mathcal F_{12}$ and
$\mathcal F_{12}\times\mathcal F_3\to\mathcal F_{123}$
specify $x_1\smile x_2\smile x_3$.
For any system $\mathcal F$ on $X$, a \emph{top cycle}
is an $E$-linear functional $\xi:C^6(X,\mathcal F)\to E$
with $\xi d_{\mathcal F}^5=0$. For a top cycle $\xi$ for
$\mathcal F_{123}$ and $x_a\in C^2(X,\mathcal F_a)$ for each
$a\in[3]$, put $T_\xi(x_1,x_2,x_3)\coloneqq\xi(x_1\smile x_2\smile x_3)$.

\begin{definition}
\label[definition]{def:processor-cover}
For a finite group $G$, a \emph{$G$-cover} $p:X\to Y$ consists
of a surjective order- and type-preserving map of cubical
incidence posets and a free left \emph{deck action} of $G$
on $X$ by type-preserving poset automorphisms. Require that
$p^{-1}(p(f))=Gf$ for each $f\in X$ and that the restrictions
$p:X_{\le f}\to Y_{\le p(f)}$ and $p:X_{\ge f}\to Y_{\ge p(f)}$
are poset isomorphisms.
\end{definition}

The \emph{pullback} $p^*\mathcal F$ of a coefficient system
$\mathcal F$ on $Y$ has the space $\mathcal F(p(f))$ at $f$ and
restriction $R^{\mathcal F}_{p(g),p(f)}$ at $f\le g$, in the same bases.

For an integer $0\le q\le6$, $x\in C^q(X,p^*\mathcal F)$, $g\in G$ and $f\in X(q)$
define the \emph{cochain action} by
$(g\cdot x)(f)\coloneqq x(g^{-1}f)$.
We omit $p^*$ from the names of pulled-back systems.

Use the constants of \Cref{eq:product-metric-constants} with $t=6$.

\paragraph{Setting of \Cref{thm:product-codes}.}
Fix $E$, $\beta$, a finite cubical incidence poset $Y$, and
five coefficient systems and two multiplications on $Y$ as
above. Suppose that the spaces $C^q(Y,\mathcal F_a)$ are
nonzero for $a\in[3]$ and $q\in\{1,2,3\}$.
Fix integers $2\le n_1\le\cdots\le n_6$, real numbers
$0<\rho\le1$, $K_*\ge n_6/n_1$, $0\le\lambda<1$, and a
sequence, indexed by integers $\nu\ge1$, of $G_\nu$-covers $p_\nu:X_\nu\to Y$ such that
each $X_\nu$ is a $\lambda$-expanding typed face complex
with directional degrees $n_i$.
Suppose that, for each $a\in[3]$, the pulled-back system
$\mathcal F_a$ has tensor-star data over $E$ for every $\nu$,
with the dimensions $m_i$ allowed to depend on $a,\nu$. For each
$a,\nu$, every $f\in X_\nu$ and every nonempty
$I\subseteq\codir(f)$, require that $\{D_{f,i}\}_{i\in I}$ and
$\{D_{f,i}^\perp\}_{i\in I}$ for this system are universally
$\rho$-product-expanding. Assume $\lambda L(6,\rho,K_*)\le1/2$.
For each $a\in[3]$ and integer $\nu\ge1$, write $d_{a,\nu}$ for the differential of
$C^*(X_\nu,\mathcal F_a)$, and $d_{a,\nu,\rm bin}$ for
its binary restriction. Let $\{\epsilon_{a,\nu,u}\}_{u\in I_{a,\nu}}$
be the ordered $E$-basis of $C^2(X_\nu,\mathcal F_a)$ obtained by
concatenating the pulled-back stalk bases, and put
\[
 \begin{gathered}
 \Gamma_{a,\nu}\coloneqq\{a\}\times I_{a,\nu}\times[e],\quad
 H_{X,a,\nu}\coloneqq(d_{a,\nu,\rm bin}^1)^\top,\quad
 H_{Z,a,\nu}\coloneqq d_{a,\nu,\rm bin}^2,\quad
 A_{a,\nu}\coloneqq\ker H_{Z,a,\nu},\\
 B_{a,\nu}\coloneqq\im H_{X,a,\nu}^\top,\quad
 H_{a,\nu}\coloneqq A_{a,\nu}/B_{a,\nu},\quad
 n_{a,\nu}\coloneqq|\Gamma_{a,\nu}|,\quad
 k_{a,\nu}\coloneqq\dim_{\F_2}H_{a,\nu},\\
 N_\nu\coloneqq\max_a n_{a,\nu},\quad
 M_{a,\nu}\coloneqq e\bigl(\dim_E C^1(X_\nu,\mathcal F_a) +\dim_E
C^3(X_\nu,\mathcal F_a)\bigr).
 \end{gathered}
\]
Let $\mathscr S_{a,\nu}$ be the CSS presentation with
matrices $H_{X,a,\nu}$ and $H_{Z,a,\nu}$.
This notation is used in \Cref{thm:product-codes} and its proof.

\begin{theorem}
\label{thm:product-codes}
In the setting above, there are $c,\delta>0$ and $C\ge1$, independent of $\nu$,
such that, for every $a\in[3]$ and $\nu\ge1$, these
presentations satisfy
$(\mcQ(A_{a,\nu},B_{a,\nu}),\mathscr S_{a,\nu})
\in\mathfrak C(n_{a,\nu},k_{a,\nu},\delta N_\nu; M_{a,\nu},C,C)$, $cN_\nu\le
n_{a,\nu}$, and $M_{a,\nu}\le CN_\nu$.
The same assertions hold for the physical duals with their
exchanged check matrices. Moreover, $n_{a,\nu}=e\dim_E C^2(Y,\mathcal F_a)|G_\nu|$.

Define the binary coordinate map
$\phi_{a,\nu}:C^2(X_\nu,\mathcal F_a)\to\F_2^{\Gamma_{a,\nu}}$
by requiring, for every $x\in C^2(X_\nu,\mathcal F_a)$,
\[
 x=\sum_{u\in I_{a,\nu}}\sum_{r=1}^e
        (\phi_{a,\nu}x)_{(a,u,r)}\beta_r\epsilon_{a,\nu,u}.
\]
For every $\nu$ and every top cycle
$\xi_\nu:C^6(X_\nu,\mathcal F_{123})\to E$, there is a
set $\mathcal T_{\xi_\nu}\subseteq
\Gamma_{1,\nu}\times\Gamma_{2,\nu}\times\Gamma_{3,\nu}$
with at most $C$ triples containing any fixed coordinate in
any position, such that, for every $x_a\in C^2(X_\nu,\mathcal F_a)$
with $a\in[3]$,
\[
 \psi_\beta(T_{\xi_\nu}(x_1,x_2,x_3))
  =\sum_{(i_1,i_2,i_3)\in\mathcal T_{\xi_\nu}}
        (\phi_{1,\nu}x_1)_{i_1}(\phi_{2,\nu}x_2)_{i_2}
        (\phi_{3,\nu}x_3)_{i_3}.
\]
On the product of the $A_{a,\nu}$, this form descends to
$H_{1,\nu}\times H_{2,\nu}\times H_{3,\nu}$. Each $g\in G_\nu$ gives a coordinate
automorphism of every $(A_{a,\nu},B_{a,\nu})$, and its
logical action is the binary restriction of its action on
$H^2(X_\nu,\mathcal F_a)$.
All the displayed finite matrices, the set
$\mathcal T_{\xi_\nu}$, quotient bases, and coordinate
permutations are computable from the covering, coefficient,
multiplication, and cycle data.
\end{theorem}

We prove \Cref{thm:product-codes} in \Cref{subsec:product-code-proof}
and choose the parameters and top cycles of the construction
in \Cref{sec:source-rank-construction}.

\subsection{Distance, Filling, and the Expansion Parameters}
\label{subsec:product-metrics}

\begin{lemma}
\label[lemma]{lem:product-metric-parameters}
Fix the data in \Cref{thm:product-codes}, including its
expansion hypotheses. For $a\in[3]$ and $q\in\{1,2,3\}$,
put $D_{a,q}\coloneqq\dim_E C^q(Y,\mathcal F_a)$ and
$D_2\coloneqq\max_aD_{a,2}$. With the constants of
\Cref{thm:cubical-expansion-input}, taking $M_{\rm h}$ from
\Cref{lem:cubical-finite-contraction}, define
\[
 \begin{gathered}
 b_0\coloneqq\zeta\min\{|Y(2)|,|Y(4)|/M_{\rm h}\},\qquad
 c\coloneqq\frac{\min_aD_{a,2}}{D_2},\qquad
 \delta\coloneqq\min\{1,b_0/(eD_2)\},\\
 C_0\coloneqq\max\left\{1,24en_6^6,\alpha_{\rm b}^{-1},
             \max_{a\in[3]}\frac{D_{a,1}+D_{a,3}}{D_2}\right\}.
 \end{gathered}
\]
Then the metric assertions of \Cref{thm:product-codes} hold
with $c,\delta,C_0$. Moreover,
$n_{a,\nu}=eD_{a,2}|G_\nu|$ and $M_{a,\nu}=e(D_{a,1}+D_{a,3})|G_\nu|$.
\end{lemma}
\begin{proof}
Fix $a\in[3]$ and $\nu\ge1$, and write
$C\coloneqq C^*(X_\nu,\mathcal F_a)$. For $q\in\{1,2,3\}$
and integers $0\le j\le6$, pullback of the stalk bases gives
$\dim_E C^q=D_{a,q}|G_\nu|$ and $|X_\nu(j)|=|Y(j)||G_\nu|$.
Thus $N_\nu=eD_2|G_\nu|$, giving the stated size bounds.
Every type occurs, so $b_0>0$.
By \Cref{thm:cubical-expansion-input} and the CSS distance formula,
$d^2(C_{\rm bin}),d_2(C_{\rm bin})\ge b_0|G_\nu|\ge\delta N_\nu$.
The syndrome inequalities give $\operatorname{fill}(H)\le\alpha_{\rm b}^{-1}$
for $H\in\{H_{X,a,\nu},H_{Z,a,\nu}\}$, and
\Cref{eq:memory-source-spread,lem:restriction-scalars} give
$\operatorname{spr}(H)\le12en_6^6$.
Apply \Cref{thm:complex-css-parameters} in degree two for
both presentations.
\end{proof}

\subsection{Covers of Products of Trees}
\label{subsec:product-covers}

Put $K\coloneqq\F_2(t)$. For each place $v$ use the normalized
valuation, completion $K_v$, valuation ring $\mathcal O_v$,
uniformizer $\pi_v$, and residue field
$k_v\coloneqq\mathcal O_v/\pi_v\mathcal O_v$ of cardinality
$s_v\coloneqq|k_v|$. Take $\pi_v\coloneqq p$ at the finite place of a
monic irreducible $p$ and $\pi_v\coloneqq1/t$ at infinity.
For a quaternion division algebra $\mathcal B/K$ write
$\mathcal B_F\coloneqq\mathcal B\otimes_K F$ for $F/K$ and
$\operatorname{nrd}$ for the reduced norm, given by the
determinant in any splitting. Put
\[
 H(K)\coloneqq\{b\in\mathcal B^\times:\operatorname{nrd}(b)=1\},
 \qquad P(K)\coloneqq\mathcal B^\times/K^\times,
\]
and similarly over completions, using the local and quotient
topologies. At each split place $v$ choose a splitting, so
$H(K_v)=\operatorname{SL}_2(K_v)$ and
$P(K_v)=\operatorname{PGL}_2(K_v)$. Use the $(s_v+1)$-regular
Bruhat--Tits tree $T_v$ of homothety classes of
$\mathcal O_v$-lattices in $K_v^2$. Neighbors of $[L]$ are
represented by the inverse images in $L$ of lines in $L/\pi_vL$.
For $M\in\operatorname{GL}_2(K_v)$ the \emph{parity} of
$[M\mathcal O_v^2]$ is $v(\det M)\bmod2$.
Adjacent vertices have opposite parities and $H(K_v)$ preserves parity.

Choose local $\mathcal O_v$-orders in $\mathcal B_{K_v}$,
spanned by a common $K$-basis of $\mathcal B$ outside finitely
many places. Write $H(\mathcal O_v)$ for the norm-one units
and call the image of all units in $P(K_v)$ the
\emph{projective units}. These subgroups are compact open.

As a form of $\operatorname{SL}_2$,
the norm-one group is connected, simply connected and absolutely
almost simple. It is noncompact at the omitted split place $v_0$.
The local conditions away from $v_0$ give an open set in the
restricted product since the orders use a common basis at almost
all places.

\begin{theorem}[Adapted from {\cite[Theorem~3.1]{LSV05}}]
\label{thm:product-approximation-input}
Let $K\coloneqq\F_2(t)$, let $\mathcal B/K$ be
a quaternion division algebra, and let $v_0$ be a split
place. For every finite set $S$ of places not containing
$v_0$ and every choice of nonempty open subsets
$\mathcal U_v\subseteq H(K_v)$ for $v\in S$, there is
$b\in H(K)$ such that $b_v\in\mathcal U_v$ for every $v\in S$ and
$b_v\in H(\mathcal O_v)$ for every $v\notin S\cup\{v_0\}$.
\end{theorem}

For the quotients and their residue coordinates we follow
Li, Li, Han and Liu~\cite[Sections~3.1.2--3.1.4, Lemmas~3.6 and~3.12]{LLHL26}.
We use the algebra of Rungtanapirom, Stix and
Vdovina~\cite[Sections~2.1--2.2]{RSV19} over $\F_2(t)$.
The following calculation allows the six places to have different
even degrees.

\begin{lemma}
\label[lemma]{lem:product-arithmetic}
Fix six distinct monic irreducibles $p_i\in\F_2[t]$ of positive
even degrees $\mu_i$, put $s_i\coloneqq2^{\mu_i}$ and
$n_i\coloneqq s_i+1$, and let $v_i$ be the corresponding places.
For the \emph{cyclic algebra}
$\mathcal B\coloneqq\F_4(t)\oplus\F_4(t)U$ with $U^2=t$ and
$U\alpha=\alpha^2U$ for $\alpha\in\F_4$ over
$K\coloneqq\F_2(t)$ these are split
places. There is a type-preserving subgroup
$\Lambda\le P(K)$ acting freely on the vertices of
$T\coloneqq\prod_{i=1}^6T_{v_i}$. Its faces are products of
vertices and unoriented edges ordered by inclusion, with an edge
assigned $*$ and a vertex assigned its parity in each factor.
For a subgroup $D\le\Lambda$, write $D\backslash T$ for the set
of face orbits ordered by incidence of representatives.
The quotient $Y\coloneqq\Lambda\backslash T$
is finite. The group $\Lambda$ consists of the elements
preserving all six parities, satisfying projective unit conditions
away from the six places and additional residue conditions at
zero and infinity specified below.

For any other finite place $\mathfrak p_R$ of positive even
degree $j$, put $R\coloneqq 2^j$. This place is split and reduction
gives a surjective homomorphism $\vartheta_R:\Lambda\to G_R$ with
$G_R\coloneqq\operatorname{SL}_2(\F_R)$. Put
\[
 U_R\coloneqq\left\{\begin{pmatrix}1&a\\0&1\end{pmatrix}:
                                                   a\in\F_R\right\},
 \quad \Lambda_R\coloneqq\ker\vartheta_R,\quad
 \Lambda_R^U\coloneqq\vartheta_R^{-1}(U_R),\quad
 \widehat X_R\coloneqq\Lambda_R\backslash T,
 \quad X_R\coloneqq\Lambda_R^U\backslash T.
\]
The map $\widehat X_R\to Y$, called the \emph{principal cover},
is a $G_R$-cover of cubical incidence posets, and
$X_R=U_R\backslash\widehat X_R$.
Put $\nu_0\coloneqq3$. For every
$I\subseteq[6]$,
\begin{equation}
 |\widehat X_R(I)| =\nu_0|G_R|2^{6-|I|}\prod_{i\in I}n_i,\qquad
 |X_R(I)| =\nu_0(R^2-1)2^{6-|I|}\prod_{i\in I}n_i.
 \label{eq:product-cover-counts}
\end{equation}
Here $X(I)\coloneqq\{f:\dir(f)=I\}$ for either complex.

\end{lemma}
\begin{proof}
Write $L\coloneqq\F_4(t)$ and let $\sigma$ be the automorphism of
$L$ fixing $t$ and squaring the constants. Take the algebra and
order given, for $a\in L$, by
$\mathcal B\coloneqq L\oplus LU$, $U^2=t$, $Ua=\sigma(a)U$, and
$\mathcal R\coloneqq\F_4[t]\oplus\F_4[t]U$.
For $a,b\in L$ the splitting over $L$ and the reduced norm are
\[
 a+bU\mapsto
 \begin{pmatrix}a&tb\\\sigma(b)&\sigma(a)\end{pmatrix},
 \qquad \operatorname{nrd}(a+bU)=a\sigma(a)+tb\sigma(b).
\]
The matrices satisfy the relations and the images of
$1,\omega,U,\omega U$ span $M_2(L)$ over $L$ for
$\omega\in\F_4\setminus\F_2$. At $t=0$ the nonzero norm
terms have opposite valuation parities, so $\mathcal B$ is a
division algebra. At every even-degree place $\F_4$ embeds
in $K_v$ by Hensel lifting the roots of $X^4-X$.
The same matrices identify the order over $\mathcal O_v$
with $M_2(\mathcal O_v)$, since $t$ and
$\omega+\omega^2$ are units there.

Write $\mathcal R$ also as the polynomials
$\sum_k a_kU^k$ with coefficients $a_k\in\F_4$ on the left.
For nonzero $x\in\mathcal R$,
$\deg_t\operatorname{nrd}(x)=\deg_U x$ by the two distinct degree
parities. Define $\Delta\le P(K)$ by the local projective unit
conditions for $\mathcal R$ at every finite place except the six
$v_i$, requiring in addition residue $1$ modulo $U$ at $t=0$. At infinity take the
order with basis $1,\omega,U^{-1},\omega U^{-1}$ over the
valuation ring. Its residue modulo $U^{-1}$ is again $\F_4$.
At $t=0$ the unit residue lies in $\F_4^\times$ and the central
unit residue is $1$, so this normalization is projectively defined.
Use the unique \emph{primitive representative} $x\in\mathcal R$
of each projective class, with relatively prime coordinates
over $\F_2[t]$ in the basis $1,\omega,U,\omega U$.
At a finite place the minimum coordinate valuation is zero,
so $[x]$ is a projective unit exactly when
$\operatorname{nrd}(x)$ is a unit.

Let $o$ be the tuple of standard lattice classes. A member of
$\Delta$ fixing $o$ satisfies the unit conditions at the six
remaining finite places as well. Its primitive representative
has norm a polynomial with no finite zeros, hence has $U$-degree
zero. Its constant term is $1$, so the stabilizer of $o$ is trivial.

To reach the neighbors in direction $i$, write $p\coloneqq p_i$,
$s\coloneqq s_i$, and let $\ell'$ be any line in $\F_s^2$. Under
$\mathcal R/p\mathcal R\simeq M_2(\F_s)$, the inverse image of
the matrices with image in $\ell'$ is a right ideal of index
$s^2$. Choose a nonzero element $x$ of least $U$-degree in it.
Right division in the skew polynomial ring $\mathcal R$ gives
the ideal $x\mathcal R$ and index $4^{\deg_U x}$ by remainders.
Indeed the leading coefficient of $x(cU^k)$ is that of $x$
times $\sigma^{\deg_U x}(c)$ for $c\in\F_4^\times$.
It follows that $\deg_U x=\mu_i$. Its monic norm is divisible by
$p$ and has degree $\mu_i$, so equals $p$. The reduction of $x$
has rank one, since divisibility of every entry by $p$ would
give valuation at least two for the determinant. The corresponding
lattice is therefore the neighbor determined by $\ell'$.
Right multiplication by an element of $\F_4^\times$ normalizes
the constant term to $1$, preserving that lattice, the norm and
every other standard lattice. This gives an element of $\Delta$.
Connectedness and triviality of the stabilizer of $o$ now give
simple transitivity on vertices.

The norm of a primitive representative in $\Delta$ has only the factors
$p_i$, so its $U$-degree is even. For such representatives the
leading coefficient of a product is the product of the leading
coefficients. Removing a common central factor does not affect it.
Consequently the leading coefficient defines a homomorphism
$\chi_\infty:\Delta\to\F_4^\times$. Locally at infinity, dividing
by $t^{\deg_U x/2}$ makes $x$ a unit in the order with parameter
$U^{-1}$, of residue $\chi_\infty([x])$ modulo $U^{-1}$.
Thus $\ker\chi_\infty$ is cut out on $\Delta$ by the projective
image of the local units of residue $1$. Both residue conditions
at zero and infinity define compact open subgroups.
For $i\in[6]$ write $\varepsilon_i([x])\coloneqq
v_i(\operatorname{nrd}x)\bmod2$ and put
\[
 \Delta^+\coloneqq\bigcap_{i=1}^6\ker(\varepsilon_i|_\Delta),
 \qquad \Lambda\coloneqq\Delta^+\cap\ker\chi_\infty .
\]
The $\Delta^+$-orbits of vertices are precisely the parity
classes by transitivity. To see that $\chi_\infty(\Delta^+)$
is all of $\F_4^\times$, fix $a\in\F_4^\times$.
Apply \Cref{thm:product-approximation-input} omitting $v_1$.
At zero prescribe norm-one units of residue $1$ and at infinity
norm-one units of residue $a$. These sets are open and contain
$1$ and $a$ respectively, since $a^3=1$. Take norm-one units at
all other places except $v_1$. The resulting class is in
$\Delta^+$ with leading coefficient $a$. Hence $\Lambda$ has
exactly three vertex orbits of each parity.

At $\mathfrak p_R$ use projective reduction followed by the
isomorphism $\operatorname{PGL}_2(\F_R)\to G_R$ sending
$[M]\mapsto(\det M)^{-1/2}M$, using bijectivity of squaring in
the residue field. Each $g\in G_R$ lifts to an integral
determinant-one matrix by scaling one row of any integral
lift. Thus reduction to $g$ is a nonempty open condition
on the local norm-one group. Apply
\Cref{thm:product-approximation-input} as before with this extra
condition and $a=1$. The result belongs projectively to $\Lambda$
and maps to $g$, proving surjectivity of $\vartheta_R$.

Order the orbits of faces by incidence of representatives. In
each of the three quotients, a lower face of a given type in a
fixed cube is unique. For cofaces of a fixed lift $f$, two
equivalent cofaces must be related by an element fixing $f$,
since each contains exactly one lower face of type $\varphi(f)$. Such an element fixes a vertex of $f$ by type
preservation and hence is the identity. Every incident pair lifts
by translating the smaller face to the chosen lift. This proves
the lower and upper isomorphisms, including for the maps between
quotients. Normality of $\Lambda_R$ gives the left action of
$\Lambda/\Lambda_R\simeq G_R$, free by the same stabilizer argument
and transitive on each fiber. Taking $U_R$-orbits gives $X_R$.
In $Y$ the number of type-$I$ faces is
$3\cdot2^{6-|I|}\prod_{i\in I}n_i$, by counting incidences at the
unique vertex of each such face with parities zero on $I$.
Over each face of $Y$ the fiber sizes in $\widehat X_R$ and
$X_R$ are $|G_R|$ and $|G_R|/|U_R|=R^2-1$, respectively.
This proves \Cref{eq:product-cover-counts}.
\end{proof}

To specify the residue coordinates, keep the notation
$\mathcal R,\sigma,\Delta,o,\omega$ of the proof.
For $x=a+bU\in\mathcal R$ denote its splitting matrix above by
$M_x(t)$. At each finite even-degree place choose a residue-field
identification and write the residue of $t$ as $z^2$. Choose
the embedding of $\F_4$ in the local field so that $\omega$
reduces to the specified $\omega\in\overline{\F}_2$. Here
$z\ne0$ and the square root is unique. Put
\[
 S_0\coloneqq\begin{pmatrix}1&\omega\\1&\omega^2\end{pmatrix},
 \qquad S_{\rm fr}(z)\coloneqq\operatorname{diag}(1,z)S_0,
 \quad
 E_x(z)\coloneqq S_0^{-1}\operatorname{diag}(1,z)
    M_x(z^2)\operatorname{diag}(1,z^{-1})S_0 .
\]
The middle conjugation gives entries $a,zb,z\sigma(b),\sigma(a)$
in row order, evaluated at $z^2$ in the polynomials $a,b$ and
their conjugates. Applying $\sigma$ to coefficients exchanges both
rows and columns of this middle matrix and exchanges the rows of
$S_0$. Thus $E_x$ has entries in $\F_2[z]$, and evaluation at
$z^2$ gives the entrywise square of its value at $z$. Moreover,
\[
 S_{\rm fr}(z)E_x(z)S_{\rm fr}(z)^{-1}
   =\begin{pmatrix}a&b\\z^2\sigma(b)&\sigma(a)\end{pmatrix}_{t=z^2}.
\]
This gives the column coordinates of Li et al. in our bases.
Conjugation by the
fixed change of basis preserves the reduction kernel. Use $E_x(z)$
with determinant normalized to one for the varying-place map
$\vartheta_R$ on $\Lambda$, and take $U_R$ in these coordinates.

At each fixed place $v_i$ write $z_i^2$ for the residue of $t$.
Lift $\operatorname{diag}(1,z_i^{-1})S_0$ to a matrix
$L_i\in\operatorname{GL}_2(\mathcal O_{v_i})$.
At a vertex $\delta o$, $\delta\in\Delta$, use the lattice basis
$M_\delta L_i$ in direction $i$, writing $M_\delta$ for the
splitting matrix of any representative of $\delta$. This choice
is equivariant up to homothety by simple transitivity.
Write a lifted oriented edge in direction $i$ as
$\delta o\to\delta[x]o$ with $x=a+bU$ a normalized neighbor
representative of norm $p_i$. Put $x^\#\coloneqq\sigma(a)+bU$,
so $M_{x^\#}=\operatorname{adj}(M_x)$.
In a transverse direction $k\in[6]\setminus\{i\}$, the change from the first
vertex basis to the second is represented by $L_k^{-1}M_x^{-1}L_k$.
Its determinant-normalized reduction is
$E_{x^\#}(z_k)/\sqrt{p_i(z_k^2)}$.
In direction $i$, the two edge labels are the lines
$\operatorname{im}E_x(z_i)=\ker E_{x^\#}(z_i)$ and
$\operatorname{im}E_{x^\#}(z_i)=\ker E_x(z_i)$, respectively,
since the two matrices have rank one and both products vanish.
Since $\deg_U x$ is even, the leading coefficient of $x^\#$ is
$\chi_\infty([x])^2=\chi_\infty([x])^{-1}$ in $\F_4^\times$.
Thus the edge factor is
$\chi_\infty(\delta)/\chi_\infty(\delta[x])$. The vertex value $\chi_\infty(\delta)$
is well defined on $Y$ because $\Lambda\subseteq\ker\chi_\infty$.
Finally $U_R$ is the stabilizer of the first coordinate vector
$e_1$. The map $U_Rg\mapsto g^{-1}e_1$ therefore identifies the
fiber of $X_R\to Y$ with $\F_R^2\setminus\{0\}$.

We use these vertex bases for the polynomial and array charts
of Li et al.
For each top face choose, in every direction $i$, a basis
$(u,v)$ adapted to its edge, so the endpoints of parities zero
and one have bases $(u,v)$ and $(u,\pi_{v_i}v)$, respectively.
Make these choices once per $\Lambda$-orbit and transport them
by $\Lambda$. This is unambiguous up to homothety because the
face stabilizers are trivial. Normalizing the determinant removes
homotheties.
Thus the coordinate data are defined on $Y$ and pull back along
both covers. Their construction uses the lower cubes and
upper stars, which are preserved by these maps.

The coefficient systems on $Y$ are those of Li, Li, Han and
Liu~\cite{LLHL26}. \Cref{thm:product-cover-input} in
\Cref{sec:llhl-input} restates their construction in the coordinates
just fixed, and we use its notation from now on. We recall what the
statement involves. Fix an integer $A_0>5$ and a sufficiently large
positive integer $h$ divisible by four. For $i\in[6]$ and $a\in[3]$
put
\[
 \begin{gathered}
 \mu_i\coloneqq2h(A_0+i-1),\quad s_i\coloneqq2^{\mu_i},\quad n_i\coloneqq s_i+1,
 \quad e_i\coloneqq\frac{s_i-1}{2^h+1},\\
 \ell\coloneqq\frac{2^h-4}{6},\qquad
 B_1\coloneqq\{1,2\},\quad B_2\coloneqq\{3,4\},\quad B_3\coloneqq\{5,6\},\qquad
 d_{a,i}\coloneqq
 \begin{cases}(\ell+1)e_i,&i\in B_a,\\
               (\ell+3)e_i,&i\notin B_a.
       \end{cases}
 \end{gathered}
\]
The fixed places of \Cref{lem:product-arithmetic} are chosen with the
degrees $\mu_i$. The theorem provides a finite field $E_0$ containing
$\F_{s_i^2}$ for every $i$, and coefficient systems $\mathcal F_a$,
$\mathcal F_{12}$ and $\mathcal F_{123}$ on $Y$ with coefficient
multiplications as in \Cref{eq:product-cup-formula}. The system
$\mathcal F_a$ has degree profile $\{d_{a,i}\}_{i\in[6]}$, and the
profiles of $\mathcal F_{12}$ and $\mathcal F_{123}$ are the
componentwise sums. More generally, there is a system for every
profile $\{d_i\}_{i\in[6]}$ of integers with $0\le d_i\le s_i-1$ and
$e_i\mid d_i$. Each stalk has a polynomial chart at every vertex of
its face, in which restriction to a coface is a substitution and
multiplication is polynomial multiplication. It also has array
coordinates on the top faces above its face, in which restrictions are
coordinate restrictions and multiplication is coordinatewise.

To obtain tensor-star data from \Cref{thm:product-cover-input},
choose one vertex $v\le f$ for each
$f$. For all $g\ge f$ take $\Psi_{f,g}$ to be the inverse of
the polynomial-to-array chart based at this same $v$, using
the monomials in increasing order of the exponent of $X_i$.
Label the $i$-cofaces of $f$ by their $i$-edges at $v$.
For $i\in\codir(f)$ and $P\in E_0[X_i,Y_i]_{d_i}$ set
\[
 G_{f,i}P\coloneqq
 \bigl(P(r_z^{[2^{h\varphi_i(v)}]})\bigr)_{z\in\mathbb P^1(\F_{s_i})}.
\]
The substitution formula gives exactly the immediate restriction
identity in \Cref{subsec:memory-tensor-data}. The power permutes
the representatives, so the local image is a permutation of
$\operatorname{PRS}_{E_0,s_i}(d_i)$ of dimension $d_i+1$.
For the three code profiles the largest summed degree in direction $i$ is
$(3\ell+7)e_i=(2^{h-1}+5)e_i\le s_i-1$ for $h\ge4$.
A cover identifies the stars at corresponding faces. Pull back
the same chart matrices and ordered bases along these
identifications. The inverse matrices, incidence identities and
multiplication identities persist over any extension $E/E_0$.

We fix the congruence convention of \cite[Sections~3 and~5]{LSV05}.
Choose a $K$-basis of $\mathcal B$ and use the embedding $\iota$
of $P(K)$ on $M_4(K)$ by conjugation. For $x\in\mathcal B^\times$
let $L_x$ be left multiplication on $\mathcal B$. For $M\in M_4(K)$ set
$\iota([x])(M)\coloneqq L_x M L_x^{-1}$.
The kernel before passage to $P(K)$ is $K^\times$ since
$L_x(1)=x$. Use the same definition over $K_w$ at each place
$w$. For each integer $m\ge1$ put
\[
 D_w(0)\coloneqq\{g\in P(K_w):\iota(g)\in
  \operatorname{GL}_{16}(\mathcal O_w)\},\qquad
 D_w(m)\coloneqq\{g\in D_w(0):\iota(g)\equiv I_{16} \pmod{\pi_w^m}\}.
\]
For a split place $v$ and a family of nonnegative integers
$\{m_w\}_{w\ne v}$ of finite support, the
\emph{principal congruence subgroup} with tree place $v$ is
\[
 \Gamma\coloneqq\{g\in P(K):g_w\in D_w(m_w)
                                    \text{ for all }w\ne v\}.
\]
These are the congruences of \cite[equations (1.2)--(1.3) and
(3.2)]{LSV05}, since each entry of $\iota(g)-I_{16}$ must have
valuation at least $m_w$ at each $w\ne v$.

Put $L\coloneqq\mathcal O_w^4$ in the chosen basis. Then
$[x]\in D_w(0)$ exactly when $L_xL=\pi_w^kL$ for some integer
$k$, since any lattice stable under all matrix units is a scalar
multiple of $L$. Thus $D_w(0)$ is the projective unit group
whenever $L$ is the chosen order, in particular at almost all $w$.

Rescale $x$ so that $L_x\in\operatorname{GL}_4(\mathcal O_w)$.
For $m\ge1$, membership in $D_w(m)$ is equivalent to $L_x$
commuting with every matrix unit modulo $\pi_w^m$, hence to
being scalar modulo $\pi_w^m$. After division by a unit lifting
the scalar we have $L_x\equiv I_4\bmod\pi_w^m$.
Thus these open subgroups form a neighborhood basis at the
identity since $L_x(1)=x$.

For the spectrum we use
\cite[Theorem~1.2 and Proposition~5.2]{LSV05} in prime
degree two, with the correspondence assumed there supplied by
\cite[Theorem~3.2]{BR17}. At the split tree place that
correspondence leaves the local representation unchanged.
The extra condition on the embedding in \cite[equation~(5.1)]{LSV05}
is for Theorem~1.3(b) there. The prime-degree result applies
to the embedding above.

\begin{theorem}[Adapted from \cite{LSV05,BR17}]
\label{thm:product-spectrum-input}
Let $K\coloneqq\F_2(t)$, let $\mathcal B/K$ be
a quaternion division algebra, and let $v$ be a split place
of residue cardinality $s$. Assume that $\mathcal B_{K_w}$
is a division algebra at each nonsplit place $w$.
Let $\Gamma$ be a principal congruence subgroup with $v$
as its tree place and suppose that
$\Gamma\backslash T_v$ is finite and that $\Gamma$ acts
freely on vertices and no element exchanges the endpoints of an edge.
The \emph{adjacency operator} $A_\Gamma$ of
this quotient graph, summing a function over the neighbors
of each vertex with edge multiplicities and counting each loop
twice, has spectrum satisfying
$\operatorname{Spec}(A_\Gamma) \subseteq\{-(s+1),s+1\}\cup[-2\sqrt s,2\sqrt s]$.
\end{theorem}

For a closely related reduction of the parallel-graph spectrum to
a quotient of a single tree, see Chen et al.~\cite[Proposition~4.3
and Appendix~A]{CHLT26}. We verify the congruence and parity
conditions for our principal cover below.

\begin{lemma}
\label[lemma]{lem:product-principal-expansion}
Fix the data of \Cref{lem:product-arithmetic,thm:product-cover-input}. After
discarding finitely many even levels $j$, each
$\widehat X_R$ is a typed face complex. It is
$\lambda_*$-expanding, where
\begin{equation}
 \lambda_*\coloneqq\max_{i\in[6]}\frac{2\sqrt{s_i}}{s_i+1}.
 \label{eq:product-principal-lambda}
\end{equation}
For $I\subsetneq[6]$, $i\in[6]\setminus I$, and
$b\in\{0,1\}^{[6]\setminus(I\cup\{i\})}$, the
corresponding parallel component has two bipartite halves,
each of cardinality
$\nu_0|G_R|\prod_{q\in I}n_q$.
\end{lemma}
\begin{proof}
Let $d_T$ be the sum of the six tree distances. Take
$x_1,\ldots,x_N$ representing the vertex orbits under $\Lambda$.
Fix $D\coloneqq24$. Only finitely many
$\gamma\in\Lambda\setminus\{1\}$ satisfy
$d_T(x_a,\gamma x_a)\le2D$ for some $a\in[N]$, by local
finiteness and trivial vertex stabilizers. Each such $\gamma$
has a primitive representative with a nonzero coefficient of
$\omega,U$ or $\omega U$, so it reduces to a nonscalar outside
finitely many even-degree places. For sufficiently large $j$,
normality of $\Lambda_R$ therefore gives, for $x=\lambda x_a$
with $\lambda\in\Lambda$ and $\gamma\in\Lambda_R\setminus\{1\}$,
\[
 d_T(x,\gamma x)
   =d_T(x_a,\lambda^{-1}\gamma\lambda x_a)>2D.
\]
Thus the quotient is injective on each ball of radius $D$.
Fix a lifted face $F$ with vertex $x$. Every face meeting
its image lifts to one meeting $F$ by lifting a common vertex.
All such lifts lie within distance $12$ of $x$ since cubes have
diameter at most six. They are unique by injectivity on this
ball and determination of a face by its vertices in $T$.
Thus intersections descend from intersections in $T$, which are
faces when nonempty. The other conditions follow from the cover.

Fix $I,i$ as in the statement. A type-$I$ face of $T$ is
a vertex of $T_{v_i}$ together with a transverse tuple
\[
 \mathbf z\in\mathcal U_{I,i}\coloneqq
       \prod_{q\in I}T_{v_q}(1)
           \times\prod_{q\notin I\cup\{i\}}T_{v_q}(0).
\]
Here $T_v(0)$ and $T_v(1)$ denote vertices and edges, with
each edge oriented from parity zero to parity one.
The parallel graph $\widehat G_{I,i}$ of $\widehat X_R$
decomposes as
\[
 \widehat G_{I,i}
   =\coprod_{[\mathbf z]\in\Lambda_R\backslash\mathcal U_{I,i}}
        \operatorname{Stab}_{\Lambda_R}(\mathbf z)
                       \backslash T_{v_i}.
\]
Each edge in direction $i$ preserves the transverse tuple.
Fixing an orbit representative leaves precisely its stabilizer
acting on the tree, giving one connected summand per orbit.

Let $\mathbf z,\mathbf z'\in\mathcal U_{I,i}$ have the
same vertex parities outside $I\cup\{i\}$. For $q\in[6]\setminus\{i\}$
let
\[
 \mathcal V_q\coloneqq
   \{g\in H(K_{v_q}):g z_q=z'_q\}.
\]
These sets are open by openness of vertex and edge stabilizers.
For nonemptiness choose a matrix $g\in\operatorname{GL}_2(K_{v_q})$
mapping $z_q$ to $z'_q$ using lattice bases adapted to the
corresponding vertex or oriented edge. Since their parities agree,
$\det g=\pi_{v_q}^{2r}u$ for $r\in\mathbb Z$ and
$u\in\mathcal O_{v_q}^\times$. Let $k$ act by
$\operatorname{diag}(u^{-1},1)$ in the adapted target basis.
It fixes $z'_q$, so $\pi_{v_q}^{-r}kg\in\mathcal V_q$.
Apply \Cref{thm:product-approximation-input} with omitted
place $v_i$, with the conditions $\mathcal V_q$, the fixed
conditions at zero and infinity defining $\Lambda$, and identity
reduction at $\mathfrak p_R$. For the last three conditions take
the preimages in the local norm-one groups, which are open and
contain the identity. The omitted factor at $v_i$ automatically
preserves parity because its determinant is one. The resulting element has projective
image $\gamma\in\Lambda_R$ and
$\gamma\mathbf z=\mathbf z'$. Conversely, every element
of $\Lambda_R$ preserves the inactive parities. Thus
$\Lambda_R\backslash\mathcal U_{I,i} \simeq\{0,1\}^{[6]\setminus(I\cup\{i\})}$.

For each parity vector there are $\nu_0$ vertices in $Y$
by \Cref{lem:product-arithmetic}, hence $\nu_0|G_R|$ vertices
in $\widehat X_R$.
Every type-$I$ face has exactly one vertex with prescribed
active parities, and each such vertex belongs to
$\prod_{q\in I}n_q$ type-$I$ faces. This proves the
bipartite-half count and the directional degree $n_i$.

Fix $\mathbf z$ and use the basis $1,\omega,U,\omega U$ for
$\iota$. Stabilizing each transverse vertex imposes a conjugate
of a projective unit group, and stabilizing an oriented edge
imposes two such conditions. These force the transverse parities.
Together with the conditions at zero, infinity and $\mathfrak p_R$,
they give compact open subgroups away from $v_i$, equal to
$D_w(0)$ except at finitely many $w$. Choose $m_w\ge0$ of finite
support so that $D_w(m_w)$ lies in the prescribed subgroup with
finite index, taking $m_w\ge\mu_i+1$ at zero. We show that the
resulting principal congruence subgroup $\Gamma_0$ also preserves
parity at $v_i$.

Take a primitive representative $x$ of an element of $\Gamma_0$.
The polynomial $\operatorname{nrd}(x)$ is a unit at zero
and has even valuation at every finite place except possibly
$v_i$. This follows from the projective unit conditions and,
at the transverse places, from stabilization of a vertex or
an oriented edge. Thus for some integer $a\ge0$ and
$b\in\F_2[t]$ with $b(0)=1$, $\operatorname{nrd}(x)=p_i^a b^2$.
At zero, a unit multiple of $x$ is congruent to $1$ modulo
$t^{\mu_i+1}$ in the order, by the matrix-unit calculation
and primitivity. The norm formula therefore makes
$\operatorname{nrd}(x)$ a square modulo $t^{\mu_i+1}$.
If $a$ were odd, $p_i$ would be a square there as well, since
$p_i(0)=1$. Squares have no terms of odd degree in this
quotient. As $\deg p_i=\mu_i$, this would make $p_i$ a
square in $\F_2[t]$, contradicting irreducibility.
Thus $a$ is even, as required.

Thus $\Gamma_0\subseteq\operatorname{Stab}_{\Lambda_R}(\mathbf z)$
with index bounded by the product of the local indices.
The stabilizer acts freely on vertices of $T_{v_i}$, since
a fixed vertex together with the transverse vertices and
parity-zero endpoints would give a fixed vertex of $T$.
It preserves parity and its quotient is the finite parallel
component, so $\Gamma_0$ acts freely without inversions and
has finite quotient.

By the structure theorem for central simple algebras, each
quaternion algebra $\mathcal B_{K_w}$ is split or a division
algebra. Thus \Cref{thm:product-spectrum-input} applies to $\Gamma_0$.
Let $\mathsf A_0$ and $\mathsf A$ be the unnormalized adjacencies of
$\Gamma_0\backslash T_{v_i}$ and the transverse-stabilizer
quotient, and let $p$ be the map of quotient graphs induced by inclusion.
Freeness on vertices and absence of edge inversions make $p$
a graph covering. Since $p^*$ is injective and
$\mathsf A_0p^*=p^*\mathsf A$, \Cref{thm:product-spectrum-input} gives
$\operatorname{Spec}(\mathsf A) \subseteq\{-n_i,n_i\}\cup[-2\sqrt{s_i},2\sqrt{s_i}]$.
Since the graph is connected, bipartite and $n_i$-regular, the
extreme eigenspaces are spanned by the constant function and
the parity sign, respectively, for eigenvalues $n_i$ and
$-n_i$. Division by $n_i=s_i+1$ proves
\Cref{eq:product-principal-lambda} and the expansion assertion.
\end{proof}

\begin{proof}[Proof of \Cref{lem:memory-tower-description}]
Use \Cref{thm:product-cover-input} for the prescribed $A_0,h$
and profile $\{d_i\}_{i\in[6]}$. At each sufficiently large
even degree $j$ choose a finite place outside the fixed set.
Put $E_{\rm m}\coloneqq\F_{2^e}$ for
$e=\operatorname{lcm}_{i\in[6]}(2\mu_i)$. Since $E_0$ contains
each $\F_{s_i^2}$, we have $\F_{s_i}\subseteq E_{\rm m}\subseteq E_0$.

For each face $f$ take the $E_{\rm m}$-span of the monomial
columns of an array chart at $f$. Their entries lie in $E_{\rm m}$
since $c_i(v,Q)$ and both coordinates of $r_{z_i}$ lie in
$\F_{s_i}$. By invariance of matrix rank under field extension,
the columns are independent, span the same $E_{\rm m}$-space for
every vertex of $f$, and are mapped into the corresponding
spans under coordinate restriction. Choose one ordered monomial
basis per stalk. The substitution formula and the maps
$\Psi_{f,g},G_{f,i}$ of \Cref{subsec:product-covers}
now hold over $E_{\rm m}$, giving local dimensions $d_i+1$
and the stated permutations of projective Reed--Solomon codes.

For each sufficiently large even $j$ pull this system back
to $X\coloneqq\widehat X_R$. The star identifications preserve
these tensor-star data. By \Cref{lem:product-principal-expansion}
this is a typed face complex with the required expansion
and $\nu_0|G_R|=3R(R^2-1)$ vertices of each type.
\end{proof}

\subsection{Trilinear Forms and Coordinate Actions}
\label{subsec:product-forms}

For a $G$-cover $p:X\to Y$ and a coefficient system
$\mathcal F$ on $Y$, define the \emph{pullback} on cochains.
For an integer $0\le q\le6$, $x\in C^q(Y,\mathcal F)$
and $f\in X(q)$ define
$p^*:C^q(Y,\mathcal F)\to C^q(X,\mathcal F)$ by $(p^*x)(f)\coloneqq x(p(f))$.
The lower-face bijections and pulled-back restriction maps give
$d_Xp^*=p^*d_Y$ for the respective differentials on $X,Y$.

We prove the analogues of \cite[Propositions~2.7, 2.10
and~2.11]{LLHL26} for the cubical formula
\Cref{eq:product-cup-formula}.

\begin{theorem}
\label{thm:product-cup-input}
Use the same definitions over any field $E$ of characteristic two.
Fix a cubical incidence poset $X$ and a coefficient multiplication
$\mathcal F\times\mathcal G\to\mathcal H$.
For integers $p,q\ge0$ with $p+q\le5$,
$x\in C^p(X,\mathcal F)$,
and $y\in C^q(X,\mathcal G)$, the cup product in
\Cref{eq:product-cup-formula} satisfies
$d_{\mathcal H}(x\smile y) =(d_{\mathcal F}x)\smile y+x\smile(d_{\mathcal G}y)$.
Suppose that the five systems and two multiplications
defining $T_\xi$ are fixed, and that $\xi$ is a top cycle.
Write $d_a\coloneqq d_{\mathcal F_a}$ for $a\in[3]$. Then, for every $x_a\in Z^2(X,\mathcal F_a)$ and
$y_a\in C^1(X,\mathcal F_a)$, $a\in[3]$,
$T_\xi(x_1+d_1y_1,x_2+d_2y_2,x_3+d_3y_3) =T_\xi(x_1,x_2,x_3)$.
Consequently it induces the $E$-trilinear form
\[
 \overline T_\xi:\prod_{a=1}^3H^2(X,\mathcal F_a)\to E,
 \qquad
 \overline T_\xi([x_1],[x_2],[x_3])\coloneqq T_\xi(x_1,x_2,x_3).
\]
If $G$ is a finite group, $\pi:X\to Y$ is a $G$-cover,
and the coefficient systems and multiplications on $X$
are pulled back from $Y$, then, for integers $p,q\ge0$
with $p+q\le6$, $x\in C^p(Y,\mathcal F)$, and
$y\in C^q(Y,\mathcal G)$, $\pi^*(x\smile y)=(\pi^*x)\smile(\pi^*y)$.
\end{theorem}
\begin{proof}
Fix $g\in X(p+q+1)$. For each ordered partition
$\dir(g)=I\sqcup J\sqcup\{k\}$ with $|I|=p$, $|J|=q$ and
each $b,c\in\{0,1\}$, let $f_b$ have free directions $I$,
zeros on $J$ and label $b$ at $k$. Let $h_c$ have free
directions $J$, ones on $I$ and label $c$ at $k$. Both are
faces of $g$ and inherit its labels outside $\dir(g)$. Put
$U_{bc}\coloneqq m_g\bigl(R^{\mathcal F}_{g f_b}x(f_b), R^{\mathcal G}_{g
h_c}y(h_c)\bigr)$,
suppressing $g,I,J,k$. By restriction compatibility, fixing $k$
in $d_{\mathcal H}(x\smile y)$ gives $U_{00}+U_{11}$.
In $(d_{\mathcal F}x)\smile y$ the second factor fixes $k$
at one, giving $U_{01}+U_{11}$. In $x\smile(d_{\mathcal G}y)$
the first fixes it at zero, giving $U_{00}+U_{01}$.
The $U_{01}$ terms cancel, proving the identity after summation.

For the descent put $x'_a\coloneqq x_a+d_ay_a$ for $a\in[3]$.
Since $x_a,x'_a$ are cocycles, the identity just proved gives
$x'_1\smile x'_2\smile x'_3-x_1\smile x_2\smile x_3 =d_{\mathcal F_{123}}\bigl(
y_1\smile x_2\smile x_3+x'_1\smile y_2\smile x_3 +x'_1\smile x'_2\smile
y_3\bigr)$.
Applying $\xi$ gives zero. Finally, pullback preserves each term
of \Cref{eq:product-cup-formula} since $\pi$ identifies lower
cubes by type and pulls back the restriction and multiplication maps.
\end{proof}

\begin{lemma}
\label[lemma]{lem:product-coordinate-form}
Fix $\nu$ and the cochain and multiplication data of
\Cref{thm:product-codes}. For every top cycle $\xi$ on
$X_\nu$, there is a binary coefficient set
$\mathcal T_\xi$ with the asserted binary coefficient identity and
quotient descent. For every $a\in[3]$ and $i\in\Gamma_{a,\nu}$,
\[
 \bigl|\{(i_1,i_2,i_3)\in\mathcal T_\xi:i_a=i\}\bigr|
       \le90e^2n_6^{12}.
\]
The set is computable from the finite cochain,
multiplication, and cycle matrices.
\end{lemma}
\begin{proof}
Write $X\coloneqq X_\nu$ and $\phi_a\coloneqq\phi_{a,\nu}$ for $a\in[3]$.
For $a\in[3]$, let
$\{\epsilon_{a,u}\}_{u\in I_{a,\nu}}$ be the specified
$E$-basis of $C^2(X,\mathcal F_a)$, and let $f_a(u)$ be
the face supporting $\epsilon_{a,u}$.
For $u\in I_{1,\nu}$, $v\in I_{2,\nu}$ and $w\in I_{3,\nu}$ put
$c_{u,v,w}\coloneqq T_\xi(\epsilon_{1,u},\epsilon_{2,v},\epsilon_{3,w})$.
By two applications of \Cref{eq:product-cup-formula}, a nonzero
coefficient requires a top face $Q$ and an ordered partition
$[6]=I_1\sqcup I_2\sqcup I_3$ into pairs. The supporting faces
$f_1(u),f_2(v),f_3(w)$ must be the subfaces of $Q$ with respective
free directions $I_a$, ones on earlier pairs and zeros on later
pairs. Each fixed support face lies in at most $n_6^4$ top faces.
For each $Q$ there are $6!/(2!)^3=90$ ordered partitions, and each
other supporting face has stalk dimension at most $n_6^4$ by the
tensor-star data. Thus fixing any index leaves at most
$90n_6^{12}$ nonzero coefficients.

For $u\in I_{1,\nu}$, $v\in I_{2,\nu}$, $w\in I_{3,\nu}$ and $r,s,t\in[e]$, put
$b_{(u,r),(v,s),(w,t)}\coloneqq \psi_\beta (c_{u,v,w}\beta_r\beta_s\beta_t)$.
Let $\mathcal T_\xi$ consist of all triples
$((1,u,r),(2,v,s),(3,w,t))$ for which this coefficient is one.
Trilinear expansion in the specified binary bases gives the
asserted identity. Each nonzero field coefficient contributes
at most $e^2$ triples through a fixed binary coordinate, giving
the bound. The coefficients are computable by field arithmetic.
For $a\in[3]$ we have
$\phi_a(Z^2(X,\mathcal F_a))=A_{a,\nu}$ and
$\phi_a(B^2(X,\mathcal F_a))=B_{a,\nu}$.
Thus \Cref{thm:product-cup-input} gives quotient descent.
\end{proof}

\begin{lemma}
\label[lemma]{lem:product-cover-operators}
Fix a $G$-cover $p:X\to Y$ and a based coefficient system
$\mathcal F$ on $Y$. For every integer $0\le q\le6$,
$x\in C^q(X,\mathcal F)$ and $f\in X(q)$,
\begin{equation}
 \left(\sum_{g\in G}g\cdot x\right)(f)=\sum_{u:p(u)=p(f)}x(u).
 \label{eq:product-cover-norm}
\end{equation}
In particular the sum on the left is constant on each fiber.

For the binary restrictions, any integer $0\le q\le6$, $g\in G$, $f\in X(q)$,
$r\in[\dim_E\mathcal F(p(f))]$, and $s\in[e]$, define
$\pi_g(f,r,s)\coloneqq(gf,r,s)$.
At degree two, put $A\coloneqq\ker d^2_{\rm bin}$ and
$B\coloneqq\im d^1_{\rm bin}$. Then $\pi_g$ is a coordinate
automorphism of $(A,B)$ and $(B^\perp,A^\perp)$. The induced map
on $A/B$ is the binary restriction of the
cohomology action, and $\pi_g\pi_h=\pi_{gh}$ for $g,h\in G$.
\end{lemma}
\begin{proof}
Freeness and transitivity make $g\mapsto g^{-1}f$ a bijection
onto the fiber, proving \Cref{eq:product-cover-norm}. The deck
action preserves incidences and restrictions, hence commutes
with the differential. In the pulled-back binary bases this
action is by $\pi_g$, leaving the tag $a$ in $\Gamma_{a,\nu}$
unchanged. Thus it preserves $A,B$ and their orthogonal complements,
and induces the stated cohomology action.
\end{proof}

\subsection{Proof of the Construction Theorem}
\label{subsec:product-code-proof}

\begin{proof}[Proof of \Cref{thm:product-codes}]
Take $c,\delta,C_0$ from \Cref{lem:product-metric-parameters}
and put $C\coloneqq\max\{C_0,90e^2n_6^{12}\}$.
\Cref{lem:product-coordinate-form,lem:product-cover-operators}
give the remaining bounds, quotient descent and coordinate
actions. The binary matrices and quotient bases follow by
restriction in $\beta$ and Gaussian elimination. The triple
set and permutations are computed by coefficient evaluation
and the given action on faces.
\end{proof}

\section{Source Spaces and Product Rank}
\label{sec:source-rank-construction}

We now prove the remaining assertion of
\Cref{thm:processor-code-family}. One input of the logical product
must range over a space of bounded dimension while the values span
a space of dimension linear in the block length. Summing over the
deck group forces the first property. For the second, we construct
an identity matrix indexed by the elements of the group. The
determinant-one condition on a pair of columns is what gives this
matrix the required size.

\begin{definition}
\label[definition]{def:source-group-norm}
For a representation $\rho:G\to\operatorname{GL}_F(M)$ of a
finite group $G$ on a finite-dimensional $F$-space $M$ over
a field $F$, the \emph{group norm} is
\[
 N_{G,M}\coloneqq\sum_{g\in G}\rho(g).
\]
\end{definition}

Use the finite subfields of $\overline{\F}_2$.
For each even integer $j\ge2$, put $R\coloneqq2^j$ and
$G_R\coloneqq\operatorname{SL}_2(\F_R)$.
Fix a generator $\theta_R$ of $\F_R^\times$ and define
\[
 t_R\coloneqq\begin{pmatrix}\theta_R&0\\0&\theta_R^{-1}\end{pmatrix},
 \qquad
 u_R\coloneqq\begin{pmatrix}1&1\\0&1\end{pmatrix},
 \qquad
 w_R\coloneqq\begin{pmatrix}0&1\\1&0\end{pmatrix}.
\]
For a finite field $E$ of characteristic two and a finite-dimensional
$E$-space $H$, write $H^*\coloneqq\Hom_E(H,E)$,
$H^\vee\coloneqq\Hom_{\F_2}(H,\F_2)$ and
$\operatorname{Res}_{E/\F_2}H$ for the restriction of scalars.

On $H^2(\widehat X_R,\mathcal F_3)$ the norm will have image of
bounded dimension. Contracting the trilinear form against this
image and $H^2(\widehat X_R,\mathcal F_2)$ will give a map of
rank at least $|G_R|$ over $E$.

\subsection{An Expression for the Group Norm}
\label{subsec:source-norm}

\begin{lemma}
\label[lemma]{lem:source-norm-factorization}
Fix an even integer $j\ge2$, put $R\coloneqq2^j$, and let $F$ be a field
of characteristic two. Fix a finite-dimensional $F$-space $M$ and
a representation $\rho:G_R\to\operatorname{GL}_F(M)$.
Set
\[
 T\coloneqq\rho(t_R),\qquad U\coloneqq\rho(u_R),\qquad W\coloneqq\rho(w_R),
 \qquad
 P\coloneqq\sum_{i=0}^{R-2}T^i,\qquad S\coloneqq P+PUP.
\]
Then
\[
 T^{R-1}=U^2=W^2=I_M,\qquad
 P^2=P,\qquad S+SWS=N_{G_R,M},\qquad N_{G_R,M}^2=0.
\]
\end{lemma}

\begin{proof}
For $a\in\F_R^\times$ and $b\in\F_R$, write
\[
 D(a)\coloneqq\begin{pmatrix}a&0\\0&a^{-1}\end{pmatrix},
 \qquad
 B(a,b)\coloneqq\begin{pmatrix}a&b\\0&a^{-1}\end{pmatrix},
 \qquad
 \mathcal B_R\coloneqq\{B(a,b):a\in\F_R^\times,\ b\in\F_R\}.
\]
The three power identities follow from the matrices. Since
$\theta_R$ generates $\F_R^\times$ and $R-1$ is odd,
\[
 P=\sum_{a\in\F_R^\times}\rho(D(a)),\qquad P^2=(R-1)P=P.
\]
For $a,b\in\F_R^\times$ we have $D(a)u_RD(b)=B(ab,ab^{-1})$.
The map $(a,b)\mapsto(ab,ab^{-1})$ has inverse
$(c,d)\mapsto(\sqrt{cd},\sqrt{c/d})$. Consequently
\[
 PUP=\sum_{\substack{c,d\in\F_R^\times}}\rho(B(c,d)),
 \qquad
 S=\sum_{g\in\mathcal B_R}\rho(g).
\]

By the Bruhat decomposition,
$G_R=\mathcal B_R\sqcup\mathcal B_R w_R\mathcal B_R$.
Each element of the second cell occurs among the products
$g w_R h$ for $g,h\in\mathcal B_R$ with multiplicity
$|\mathcal B_R\cap w_R\mathcal B_R w_R^{-1}|=R-1$,
the order of the diagonal subgroup. Thus
\[
 SWS
  =(R-1)\sum_{\substack{g\in G_R\\g_{21}\ne0}}\rho(g)
  =\sum_{\substack{g\in G_R\\g_{21}\ne0}}\rho(g),
 \qquad
 S+SWS=\sum_{g\in G_R}\rho(g).
\]
Finally, $N_{G_R,M}^2=|G_R|N_{G_R,M}=0$ since $|G_R|=R(R^2-1)$.
\end{proof}

\subsection{The Input from LLHL}
\label{subsec:source-llhl-summary}

The seed cocycles and the scalar sections used in the rest of this
section are those of Li, Li, Han and Liu~\cite[Section~3]{LLHL26}.
\Cref{sec:llhl-input} restates what we use in the coordinates of
\Cref{sec:product-code-construction}, checks the change of
coordinates, and derives the identities among scalar sections that we
need. \Cref{subsec:source-traces,subsec:source-fixed-parameters,subsec:source-frame-pairing,subsec:source-rank}
use that construction only through the statements made there, and we
use its notation throughout. The following list says where each object
is introduced.
\begin{itemize}
 \item \emph{Scalar sections} (\Cref{subsec:source-scalars}). Fix
       $A_0>5$ and $h$ as in \Cref{thm:product-cover-input}. For a
       cover $p:Q\to Y$ and an integer $0\le d\le2^h-6$, the space
       $Z_d^0(Q)$ consists of the scalar sections of degree $d$. They
       multiply, with degrees adding, and each $P\in Z_d^0(Q)$ defines
       a cap functional $\operatorname{cap}_{Q,\mathcal D}(P)$ on top
       cochains.
 \item \emph{Seeds} (\Cref{thm:source-scalar-input}(a) and
       \Cref{lem:source-cap}). A section $A\in Z_1^0(Y)$ and seed
       cocycles $\gamma_a\in Z^2(Y,\mathcal E_a)$ for $a\in[3]$, whose
       product $\Gamma=(\gamma_1\smile\gamma_2)\smile\gamma_3$ pairs
       nontrivially with $A^{2^h-6}$. Multiplying the seeds by scalar
       sections gives cocycles of the code systems $\mathcal F_a$, and
       the cap identity of \Cref{lem:source-cap} evaluates their
       triple products.
 \item \emph{Charts} (\Cref{thm:source-scalar-input}(b) and
       \Cref{subsec:llhl-charts}). The auxiliary orbit
       $\mathcal O_{\rm aux}$ and its subset $\mathcal I$, the sections
       $K_\kappa,J_\kappa,C$, the polynomial $B$ and the integer $b_0$,
       the polynomial $S$, and the coefficient sections
       $Z_{\kappa,p,q,v}$ with the identities that they satisfy, among
       them \Cref{eq:source-chart-cover}.
 \item \emph{Nodes, cyclic columns and frames}
       (\Cref{thm:source-scalar-input}(c), (d) and~(f)). At level $j$,
       with $R=2^j$, the nodes $\tau_r$ for $r\in\mathbb Z/j\mathbb Z$.
       A \emph{cyclic column} is a tuple of columns satisfying
       \Cref{eq:source-cyclic-equations}, and a \emph{frame} is a pair
       $(w,z)$ of cyclic columns with $\det(w_0,z_0)=1$. For a tuple
       $w$ of columns, $\mathsf K(w)$ is the matrix whose minors
       $\det\mathsf K(w)[I,J]$ enter the sections below.
 \item \emph{Sections on the covers}
       (\Cref{thm:source-scalar-input}(g) and
       \Cref{subsec:llhl-admissible}). At an admissible level $j$ and
       for a parameter $v\in\F_R^2$, the scalar sections
       $f_r(v),t_r(v),D_{I,J}(v)$ on $\widehat X_R$, of degrees
       $1,3,8$. Their values on the lifts of a top face are given by a
       frame, and $\rho_gs(v)=s(gv)$ for $g\in G_R$ and each such
       section $s$.
 \item \emph{Relations} (\Cref{subsec:llhl-relations}). The weighted
       polynomial ring $\mathcal S$, its evaluation maps
       $r_d:\mathcal S_d\to Z_d^0(Y)$, the condition of
       \Cref{eq:source-scalar-relations} on a point $\zeta$, and
       algebraic points.
\end{itemize}

\subsection{A Bound on Determinant-One Fiber Sums}
\label{subsec:source-traces}

Fix scalar data of \Cref{thm:source-scalar-input}, one chart,
and an admissible even level $j$. Put $R\coloneqq2^j$.
Let $F_0$ be a field containing $E_0$, $\F_R$, and the nodes
$\tau_r$. The node scalars have degree zero in what follows.
Take independent variables $a_{[i]},c_{[i]},d_{[i]}$ for $0\le i\le b_0$
and $b_{[i]}$ for $0\le i<b_0$, and define
\[
 a(t)\coloneqq\sum_{i=0}^{b_0}a_{[i]}t^i,\qquad
 d(t)\coloneqq\sum_{i=0}^{b_0}d_{[i]}t^i,\qquad
 b(t)\coloneqq t^{b_0}+\sum_{i=0}^{b_0-1}b_{[i]}t^i,\qquad
 c(t)\coloneqq t^{b_0+1}+\sum_{i=0}^{b_0}c_{[i]}t^i.
\]
Let $\mathscr P$ be the polynomial ring over $F_0$ in these
variables. With $S(t)$ as in \Cref{subsec:llhl-charts}, define
\[
 \mathscr R\coloneqq
 \mathscr P\big/
 \bigl([t^v](a(t)d(t)+b(t)c(t)-S(t)):0\le v\le2b_0\bigr).
\]
The leading terms of $ad+bc$ and $S$ are both $t^{2b_0+1}$,
so $ad+bc=S$ in $\mathscr R[t]$. For an integer $q\ge0$, let
$\mathscr R_{\le q}$ be the image
of the polynomials of total degree at most $q$ in the displayed
variables. For $0\ne f\in\mathscr R$, put
\[
 \deg_{\mathscr R}f\coloneqq\min\{q\ge0:f\in\mathscr R_{\le q}\}.
\]
Set $\deg_{\mathscr R}0\coloneqq-\infty$.
Let $\mathcal R(z)$ be the matrix in
\Cref{eq:source-cyclic-equations} formed using $a,b,c,d$ in
place of $a_\kappa,b_\kappa,c_\kappa^{\,\prime},d_\kappa$.
Its determinant is $S(z^2)/(z^2B(z)^2)=1$.
For pairs of indeterminates $w_r\coloneqq(U_r,V_r)^{\mathsf T}$ set
\[
 \mathscr A\coloneqq
 \mathscr R[U_r,V_r:r\in\mathbb Z/j\mathbb Z]\big/
       (w_r^{[2]}-\mathcal R(\tau_{r+1})w_{r+1})_r.
\]
Each denominator $\tau_r^2B(\tau_r)$ is a nonzero element of
$F_0$, so every coefficient of these relations belongs to
$\mathscr R$.
For a finite free $\mathscr R$-algebra $\mathscr D$ and
$x\in\mathscr D$ write $\operatorname{tr}_{\mathscr D/\mathscr R}(x)$
for the trace of multiplication by $x$.
The \emph{coordinate degree} of a polynomial is its total degree
in the entries of the cyclic columns, with coefficients in
$\mathscr R$. Its \emph{coefficient degree} is the maximum
$\deg_{\mathscr R}$ of its coefficients.

\begin{theorem}[Adapted from {\cite[Lemma~3.14 and Eqs.~(3.160)--(3.166)]{LLHL26}}]
\label{thm:source-cyclic-input}
For the ring $\mathscr R$ and algebra $\mathscr A$ just defined,
and every $0\ne f\in\mathscr R$, $\deg_{\mathscr R}(f^2)=2\deg_{\mathscr R}f$.
The $R^2$ squarefree monomials
in the $2j$ coordinates $U_r,V_r$
are an $\mathscr R$-basis of $\mathscr A$. If
$\operatorname{NF}(T)$ is the representative of $T\in\mathscr A$
in this basis, then
\[
 \operatorname{tr}_{\mathscr A/\mathscr R}(T)
       =\left[\prod_r U_rV_r\right]\operatorname{NF}(T).
\]
For every algebraically closed extension $L/F_0$ and every
$F_0$-algebra homomorphism $\varphi:\mathscr R\to L$, the specialized cyclic equations have
exactly $R^2$ solutions, and evaluation identifies
$L\otimes_\varphi\mathscr A$ with the algebra of $L$-valued
functions on that solution set.
Replacing a coordinate square using a cyclic relation increases
coefficient degree by at most one for a nonzero polynomial.

For every pair $I,J\subseteq\mathbb Z/j\mathbb Z$ with $|I|=|J|$,
there are a finite set $\mathcal E_{I,J}$ and, for each
$\varepsilon\in\mathcal E_{I,J}$, subsets
$I_\varepsilon,J_\varepsilon\subseteq\mathbb Z/j\mathbb Z$,
an element $a_\varepsilon\in\mathscr R_{\le4d_{\rm conn}}$,
and a polynomial
$q_\varepsilon\in F_0[U_r,V_r:r\in\mathbb Z/j\mathbb Z]$
of coordinate degree at most $4d_{\rm conn}$, such that
\[
 |I_\varepsilon|=|J_\varepsilon|,
 \qquad
 \det\mathsf K(w)[I,J]^2
  =\sum_{\varepsilon\in\mathcal E_{I,J}}
      a_\varepsilon q_\varepsilon(w)
                  \det\mathsf K(w)[I_\varepsilon,J_\varepsilon]
       \quad\text{in }\mathscr A.
\]
All these assertions remain valid after any extension of $F_0$.
\end{theorem}

\begin{lemma}
\label[lemma]{lem:source-determinant-trace}
Fix the data of \Cref{thm:source-cyclic-input}, and set
$\mathscr D\coloneqq\mathscr A\otimes_{\mathscr R}\mathscr A$.
Denote the two cyclic columns in $\mathscr D$ by $w=(w_r)_r$
and $z=(z_r)_r$. For $v=(v_1,v_2)^{\mathsf T}\in\F_R^2$ set
\[
 w^v\coloneqq(w_r^v)_r,\qquad
 w_r^v\coloneqq v_1^{2^r}w_r+v_2^{2^r}z_r
              =(U_r^v,V_r^v)^{\mathsf T}.
\]
We use this \emph{mixed column} notation also for pairs of solutions
over fields.
For $r\in\mathbb Z/j\mathbb Z$ and $T\in\mathscr D$, put
$q_r\coloneqq\det(w_r,z_r)$, $e_{\det}\coloneqq1+(q_0+1)^{R-1}$, and
$\mathcal L(T)\coloneqq\operatorname{tr}_{\mathscr D/\mathscr R}(e_{\det}T)$.
For integers $m,s\ge0$, let $\mathscr W_{m,s}$ be the
$F_0$-linear span in $\mathscr D$ of
\[
 p(w,z)\prod_{\nu=1}^{m'}\det\mathsf K(w^{v_\nu})[I_\nu,J_\nu].
\]
Here $0\le m'\le m$ is an integer and $p$ is a polynomial over
$F_0$ in the $4j$ coordinates of $w,z$ of total degree at most $s$.
For each $\nu\in[m']$, the sets $I_\nu,J_\nu\subseteq\mathbb Z/j\mathbb Z$
and vector $v_\nu\in\F_R^2$ range over all choices with
$|I_\nu|=|J_\nu|$.
Then $e_{\det}^2=e_{\det}$. For every algebraically closed extension
$L/F_0$, every $F_0$-algebra homomorphism
$\varphi:\mathscr R\to L$, and every $T\in\mathscr D$,
\[
 \varphi(\mathcal L(T))
   =\sum_{\substack{(w,z)\ {\rm cyclic}\\\det(w_0,z_0)=1}}
                \varphi(T)(w,z).
\]
The sum runs over all frames for the equations specialized by
$\varphi$, and $\varphi(T)$ denotes $1\otimes T$ in
$L\otimes_\varphi\mathscr D$. For every $T\in\mathscr W_{m,s}$,
\begin{equation}
 \deg_{\mathscr R}\mathcal L(T)
       \le s+8m d_{\rm conn}.
 \label{eq:source-trace-bound}
\end{equation}
\end{lemma}

\begin{proof}
The determinant of the two cyclic relations gives
$q_r^2=q_{r+1}$ and $q_0^R=q_0$.
Modulo $X^R-X$, the polynomial $1+(X+1)^{R-1}$ represents
the indicator of $1$ on $\F_R$, so $e_{\det}$ is idempotent.
By \Cref{thm:source-cyclic-input}, $L\otimes_\varphi\mathscr D$
is the function algebra on pairs of solutions, where $e_{\det}$
selects frames. Since trace commutes with base change, this gives
the stated sum over frames.
For $v\in\F_R^2$, the mixed column satisfies the same relations
since $(v_i^{2^r})^2=v_i^{2^{r+1}}$ for $i\in[2]$ with indices
modulo $j$. Thus the minor identity also holds for $w^v$.

We adapt the degree argument of~\cite[Eq.~(3.167)]{LLHL26}
to the trace over determinant-one frames.
Fix an integer $m\ge0$. For every integer $s\ge0$, let
\[
 M_s\coloneqq\max\bigl(\{0\}\cup
       \{\deg_{\mathscr R}\mathcal L(T):
                         T\in\mathscr W_{m,s},\
                         \mathcal L(T)\ne0\}\bigr).
\]
The finite spanning set suffices for the maximum. Every minor
has coordinate degree at most $2j$ and $e_{\det}$ has a
representative of coordinate degree at most $2(R-1)$.
By multiplicativity on pure tensors and
\Cref{thm:source-cyclic-input}, the trace on $\mathscr D$
extracts the coefficient of the product of all $4j$ coordinates
in the squarefree basis.
In each monomial a square replacement lowers coordinate degree by
one and adds at most one to coefficient degree. Thus
$M_s\le2mj+2(R-1)+s$.
For every $T\in\mathscr D$, the identity
$\operatorname{Tr}(M^2)=\operatorname{Tr}(M)^2$ in
characteristic two, applied to multiplication by $e_{\det}T$,
gives $\mathcal L(T)^2=\mathcal L(T^2)$ by idempotence.

Put $c_m\coloneqq4m d_{\rm conn}$.
For a spanning product $T$ defining $\mathscr W_{m,s}$,
square each monomial of $p$ and replace each squared factor
once by a cyclic relation. A monomial with $k\le s$ factors
then has coordinate and coefficient degrees at most $k$.
Each squared minor contributes at most one new minor and
at most $4d_{\rm conn}$ to each of these two degrees outside
that minor by \Cref{thm:source-cyclic-input}. Thus by additivity
of squaring every $T\in\mathscr W_{m,s}$ satisfies
\[
 T^2\in\operatorname{span}_{F_0}\{aT':
      a\in\mathscr R_{\le s+c_m},\ T'\in\mathscr W_{m,s+c_m}\}.
\]
Applying $\mathcal L$ and using the degree-doubling identity
of \Cref{thm:source-cyclic-input} for nonzero traces gives
$2M_s\le M_{s+c_m}+s+c_m$.
The integers $M_s-s$ are bounded above by $2mj+2(R-1)$.
Subtracting $2s$ and maximizing over integers $s\ge0$ gives
\[
 2\max_{s\ge0}(M_s-s)\le\max_{s\ge0}(M_s-s)+2c_m.
\]
Hence $M_s\le s+2c_m=s+8m d_{\rm conn}$.
\end{proof}

\begin{lemma}
\label[lemma]{lem:source-frame-torsor}
For any specialization $\varphi:\mathscr R\to L$ as in
\Cref{lem:source-determinant-trace}, let $\Omega^0$ be the
solution set of the specialized cyclic equations. Then $\Omega^0$
is a two-dimensional $\F_R$-space under coordinatewise addition
and $t\cdot (w_r)_r\coloneqq(t^{2^r}w_r)_r$ for $t\in\F_R$.
Frames exist. For each fixed frame $(w,z)$, a bijection
from $G_R$ to the set of frames is given by
$g\mapsto\bigl((w_r,z_r)g^{[2^r]}\bigr)_r$.
\end{lemma}

\begin{proof}
The cyclic equations are closed under the stated operations.
Thus $\dim_{\F_R}\Omega^0=2$ by the count $|\Omega^0|=R^2$
in \Cref{thm:source-cyclic-input}.
The initial column determines the entire tuple by the recurrence
\[
 w_{r+1}=\varphi(\mathcal R(\tau_{r+1}))^{-1}w_r^{[2]}.
\]
If $w$ is a nonzero solution and $z_0=cw_0$ for another
solution and $c\in L$, this recurrence gives
$z_r=c^{2^r}w_r$, and its closing equation gives
$c^R=c$. Hence $c\in\F_R$.
Thus any $\F_R$-basis $w,z$ has independent initial columns
over $L$. Their determinant is in $\F_R^\times$ by
$\det(w_{r+1},z_{r+1})=\det(w_r,z_r)^2$ and cyclicity.
Rescale $z$ to make it one. The frames are then precisely the
determinant-one changes of this basis, acting at index $r$ by
the $2^r$-th powers of their entries.
\end{proof}

\subsection{Words and the Choice of Fixed Parameters}
\label{subsec:source-fixed-parameters}

We use the sections and normalizations of~\cite[Eqs.~(3.151)--(3.152)]{LLHL26}
with a mixed column $w^v$ in place of a single column.
Put $d_*\coloneqq140$. Take $h$ large enough that $2^h-6\ge d_*$.
Fix $\kappa\in\mathcal I$ and an admissible level $j$, with
$R=2^j$ and field $L_R$ as in \Cref{thm:source-scalar-input}.
Let $\mathscr I_j$ be the finite set of tuples
\[
 \mathfrak e\coloneqq
 \bigl(u,p,q,(I_\nu,J_\nu)_{\nu=1}^u,
                  (r_\alpha)_{\alpha=1}^p,(s_\beta)_{\beta=1}^q\bigr)
\]
where $u,p,q$ are nonnegative integers with $u\le7$ and
$p+q\le28$. For each $\nu\in[u]$, the subsets
$I_\nu,J_\nu\subseteq\mathbb Z/j\mathbb Z$ satisfy
$|I_\nu|=|J_\nu|$. The indices $r_\alpha$ belong to
$\mathbb Z/j\mathbb Z$ for every $\alpha\in[p]$, and the
indices $s_\beta$ belong to $\mathbb Z/j\mathbb Z$ for every $\beta\in[q]$.
For $\mathfrak e\in\mathscr I_j$ and a parameter $v\in\F_R^2$,
define the scalar section
\begin{equation}
 Q_{\mathfrak e,v}
  \coloneqq A^{d_*-8u-p-3q}
       \prod_{\nu=1}^u D_{I_\nu,J_\nu}(v)
       \prod_{\alpha=1}^p f_{r_\alpha}(v)
       \prod_{\beta=1}^q t_{s_\beta}(v).
 \label{eq:source-basic-words}
\end{equation}
Every exponent in \Cref{eq:source-basic-words} is nonnegative,
since $8u+p+3q\le56+84=140$.
The section belongs to
$L_R\otimes_{E_0}Z_{d_*}^0(\widehat X_R)$.
At a top face in the chart and a lift with frame $(w,z)$
as in \Cref{thm:source-scalar-input}, division by $A^{d_*}$
gives the following value at that lift.
\begin{equation}
 \left(\frac{K_\kappa}{A^3}\right)^{2u+q}
       \prod_{\nu=1}^u\det\mathsf K(w^v)[I_\nu,J_\nu]
       \prod_{\alpha=1}^p U_{r_\alpha}^v
       \prod_{\beta=1}^q V_{s_\beta}^v.
 \label{eq:source-normalized-words}
\end{equation}
The factor $(K_\kappa/A^3)^2$ per minor comes from dividing
$(AK_\kappa)^2$ by $A^8$. Each $t$ factor contributes
$K_\kappa/A^3$.

Let $\zeta$ be an algebraic point satisfying
\Cref{eq:source-scalar-relations} with $D=28$, and choose
$\kappa$ with $\mathsf k_\kappa(1,\zeta)\ne0$.
Take $L\coloneqq\overline{\F}_2$. Write $\Omega_{R,\zeta}^0$ for the
set of cyclic columns over $L$ at $(1,\zeta)$ and put
$\Omega_{R,\zeta}\coloneqq\Omega_{R,\zeta}^0\setminus\{0\}$,
suppressing $\kappa$ in the notation. For $\mathfrak e\in\mathscr I_j$,
let $q_{\mathfrak e}(w)$ be \Cref{eq:source-normalized-words}
with $K_\kappa/A^3$ replaced by $k_\zeta$ and $w^v$ by the single
column $w\in\Omega_{R,\zeta}$. Put
\[
 \mathcal U_{R,\zeta}
       \coloneqq\operatorname{span}_L
             \{q_{\mathfrak e}:\mathfrak e\in\mathscr I_j\}
             \subseteq L^{\Omega_{R,\zeta}}.
\]
In the next estimate the place and nodes may depend on $\zeta$.
We use the sections of Proposition~3.13 of Li et al. and give
the change of coordinates below.

\begin{theorem}[Adapted from {\cite[Eqs.~(3.191)--(3.208) and the following discussion]{LLHL26}}]
\label{thm:source-one-column-input}
Fix the scalar data in \Cref{thm:source-scalar-input}. Let
$\mathcal R^\circ$ be a determinant-one matrix of rational functions
over $L\coloneqq\overline{\F}_2$, obtained by the change of coordinates
in their equation~(3.174) at an algebraic point satisfying
the coefficient, determinant and origin identities there.
Assume that the numerator entries and common denominator have
degree at most $d_{\rm conn}$, the denominator does not vanish at
zero and $\mathcal R^\circ(0)=J_{\rm sp}$. For each sufficiently
large even integer $j$, put $R\coloneqq2^j$ and
$M\coloneqq2^{\lfloor(j-13)/3\rfloor}$. There is a choice of
an element of degree $j$ over $\F_2$ giving the varying place
and nodes of \Cref{thm:source-scalar-input} such that on the
nonzero cyclic columns for $\mathcal R^\circ$ the span over $L$
of products of seven minors of $\mathsf K$ has dimension at
least $(R/8)M^3$.
\end{theorem}

\begin{proof}
We follow Li et al.~\cite[Eqs.~(3.191)--(3.208)]{LLHL26}, giving
a direct valuation argument for the independence step. Work first
with an indeterminate $\lambda$ and $\tau_i=\lambda^{2^{i+1}}$,
before imposing the cyclic closing relation. For $\omega^2+\omega+1=0$
put
\[
 Q_0=\begin{pmatrix}1&\omega\\1&\omega^2\end{pmatrix},\qquad
 Q_{i+1}=\mathcal R^\circ(\tau_{i+1})^{-1}Q_i^{[2]},\qquad
 w_i=Q_i(x^{2^i},y^{2^i})^{\mathsf T}.
\]
Since $J_{\rm sp}Q_0^{[2]}=Q_0$, induction gives
$Q_i=Q_0+O(\lambda^{2^{i+1}})$. Write $a_i=2^i$ and $Q=x^2+xy+y^2$.
The diagonal entry $\mathsf K(w)_{ii}$ reduces to $Q^{a_i}$ modulo
$\lambda$. For $i\ne l$ the entry in position $(i,l)$ has valuation
at least $|a_i-a_l|$, with coefficient at that power equal to
$x^{a_i}y^{a_l}+x^{a_l}y^{a_i}$, by the formula for $\mathsf K$ and
$\det Q_0=1$.

For the binary support $I_n$ of $n$, write $P_n$ and $G_n$ for the
minors with row set $I_n$ and column sets $I_n$ and $I_n+1$,
respectively, shifting indices without wraparound.
Then $P_n\bmod\lambda=Q^n$. Every term of $G_n$ has valuation at least
\[
 \sum_{i\in I_n}|a_{\pi(i)}-a_i|
 \ge\sum_{i\in I_n}(a_{\pi(i)}-a_i)=n,
\]
where $\pi:I_n\to I_n+1$ is the corresponding bijection.
Equality in the inequality requires $\pi(i)\ge i$ for every $i$.
At $(x,y)=(\omega,1)$ the diagonal contributions to the coefficient
of $\lambda^n$ vanish. Thus $\pi(i)>i$ is necessary, forcing
$\pi(i)=i+1$ by descending induction. Each of these entries contributes
leading coefficient one. Hence $(\lambda^{-n}G_n\bmod\lambda)(\omega,1)=1$.
For $b=3M-3$, the reductions modulo $\lambda$ of
\[
 \lambda^{-(4t+2)}P_{2b-6t}G_{4t+2},\qquad 0\le t<M,
\]
have distinct vanishing orders $2b-6t$ at $x=\omega$ after setting
$y=1$, since $Q(x,1)$ has a simple root there. This proves independence
of the $M$ products of two minors over $L(\lambda)$.

Put $m_0=\log_2 M$ and $B=16M$. Shift the indices by
$s=0,m_0+4,2m_0+8$ in turn. The largest index is at most
$3m_0+10\le j-3$. For each shift first apply inverse $s$-fold Frobenius
to the coefficients of $\mathcal R^\circ$, preserving the hypotheses
at zero. The preceding argument gives a nonzero $M$-row coefficient
minor for the unshifted products $P_{2b-6t}G_{4t+2}$ with these
coefficients. Raising to the power $2^s$ gives the shifted construction
up to an invertible change of starting frame, which preserves
independence by linear substitution.

For clarity, in the denominator estimate of~\cite[Eqs.~(3.202)--(3.204)]{LLHL26},
the numerator and common denominator degrees of $Q_i$ are bounded by
$h_0=0$, $h_{i+1}=2h_i+2^{i+2}d_{\rm conn}$. Thus
$\sum_{i=0}^{m_0+2}h_i=O(d_{\rm conn}jM)$. Each index occurs at most
four times in a term of a product of two minors. The fourth power
of the product of the pairwise node differences clears the remaining
denominators and has degree $O(jM)$. The coefficient determinant
therefore excludes $O((d_{\rm conn}+1)jM^2)$ values per interval,
including poles. Even with Frobenius conjugates this costs $o(R)$
values, and proper subfields exclude only $O(\sqrt R)$ more. We can
take $\lambda$ of degree $j$ in $\F_R$, with $t$ at the varying place
represented by $\lambda^4$.

The three spaces consist of forms of degree $12M-6<B$ in the
respective pairs $(x^{B^i},y^{B^i})$, $i=0,1,2$. Multiplication is
injective on their tensor product by uniqueness of base-$B$ digits.
This gives $M^3$ independent products of degree
$(12M-6)(1+B+B^2)<3R/8$. By~\cite[Eqs.~(3.206)--(3.208) and the
following discussion]{LLHL26}, the principal minors indexed by even
subsets $I\subseteq\{0,\ldots,j-3\}$ are nonzero of distinct degrees
$2\sum_{i\in I}2^i<R/2$. Multiplying by each gives $R/8$ spaces in
distinct positive degrees below $R$. Finally the closing equations
have the form $X^{[R]}=AX$ for $X=(x,y)^{\mathsf T}$ and an invertible
matrix $A$. Their leading monomials $x^R,y^R$ in graded order are
coprime, so the two relations form a Gr\"obner basis. The invertible
Jacobian makes the quotient reduced. Thus evaluation on the solutions
preserves independence in degrees below $R$, and all the forms vanish
at zero.
\end{proof}

\begin{lemma}
\label[lemma]{lem:source-one-column}
Put $c_*\coloneqq2^{-18}$ and $L\coloneqq\overline{\F}_2$.
Fix scalar data of
\Cref{thm:source-scalar-input} and an algebraic point $\zeta$
satisfying \Cref{eq:source-scalar-relations} with $D=28$.
Fix a chart $\kappa\in\mathcal I$ with $\mathsf k_\kappa(1,\zeta)\ne0$.
For every sufficiently large even integer $j$, an admissible
place of residue degree $j$ and its nodes can be chosen so
that
$|\Omega_{R,\zeta}|=R^2-1$, $1\in\mathcal U_{R,\zeta}$, and
$\dim_L\mathcal U_{R,\zeta}\ge c_*R^2$.
For distinct $w,w'\in\Omega_{R,\zeta}$, there is a
$q\in\mathcal U_{R,\zeta}$ with $q(w)\ne q(w')$.
\end{lemma}
\begin{proof}
We first make the change of coordinates of~\cite[Eqs.~(3.174)--(3.176)]{LLHL26}.
Write $F\coloneqq F_\kappa$ and $v\coloneqq v_\kappa$ at the point. Since
$[t]\det F(t)=B(0)^2\ne0$, the origin identities imply $v\ne0$.
Choose $D\in\operatorname{SL}_2(L)$ with $Dv=(1,0)^{\mathsf T}$.
Let
$H_D(z)\coloneqq\operatorname{diag}(1,z^{-1})D\operatorname{diag}(1,z)$ and
$F^\circ\coloneqq D^{[2]}FD^{-1}$.
Then $F^\circ(0)$ has only one nonzero entry, namely $B(0)$ in
position $(0,1)$, since $D^{\mathsf T}J_{\rm sp}D=J_{\rm sp}$.
The coefficient of $t$ in its determinant gives
$[t]F^\circ_{10}(t)=B(0)$. Substituting $F^\circ$ in
\Cref{eq:source-cyclic-equations} replaces $\mathcal R_\kappa(z)$ by
$H_{D^{[2]}}(z)\mathcal R_\kappa(z)H_D(z)^{-1}$.
The preceding coefficients show that after cancellation of $z^2$
this matrix is defined at zero with value $J_{\rm sp}$.
Indeed the four numerator entries after cancellation are
$F^\circ_{00}(z^2)/z$, $F^\circ_{01}(z^2)$,
$F^\circ_{10}(z^2)/z^2$ and $F^\circ_{11}(z^2)/z$.
The common denominator is $B(z)$ with $B(0)\ne0$.
Every entry of $F^\circ$ has degree at most $b_0+1$, so the
four numerator degrees and the denominator degree are at most
$d_{\rm conn}$.
Applying $w_r\mapsto H_D(\tau_r)w_r$ at every $r$ bijects the two cyclic
solution sets since $H_D(\tau_r)^{[2]}=H_{D^{[2]}}(\tau_{r+1})$.
It fixes the zero solution.

By \Cref{thm:source-one-column-input}, one can choose the place
so that products of seven minors on nonzero solutions span a space
of dimension at least
$(R/8)M^3\ge2^{-18}R^2$, where $M\coloneqq2^{\lfloor(j-13)/3\rfloor}$.
Indeed $3\lfloor(j-13)/3\rfloor\ge j-15$.
To transfer the estimate, write
$D=\left(\begin{smallmatrix}p&q\\r&s\end{smallmatrix}\right)$
and for each $i\in\mathbb Z/j\mathbb Z$ let the $i$th row
of $X$ be $(U_i/\sqrt{\tau_i},\sqrt{\tau_i}V_i)$. Substitution into the diagonal and off-diagonal
entries and $ps+qr=1$ give
\[
 \mathsf K((H_D(\tau_i)w_i)_i)=
 \mathsf K(w)+X\begin{pmatrix}pr&qr\\qr&qs\end{pmatrix}X^{\mathsf T}.
\]
The added matrix has rank at most two and quadratic entries.
Expanding a minor in columns and then along the columns taken
from this matrix leaves only terms using at most two of them.
Each term is an original minor times a polynomial of degree at
most four. A product of seven therefore uses at most seven
original minors and twenty-eight coordinate factors. These
expressions lie in $\mathcal U_{R,\zeta}$ since the factors
$k_\zeta^{2u+q}$ are nonzero. The empty product and individual
coordinates give the constant and separation assertions, and
\Cref{thm:source-cyclic-input} gives the cardinality.
\end{proof}

Fix a finite set $\Omega$, a field $L$, and a subspace
$\mathcal U\subseteq L^\Omega$. For an integer $s\ge1$ and
$\omega\in\Omega$, let $\delta_\omega$ denote the point indicator
and define
\[
 \mathcal U^{(s)}
  \coloneqq\operatorname{span}_L\{f_1\cdots f_s:
                            f_1,\ldots,f_s\in\mathcal U\}
\]
using coordinatewise products.

\begin{theorem}[Adapted from {\cite[Lemma~3.16]{LLHL26}}]
\label{thm:source-function-indicators}
Fix a field $L$, a finite set $\Omega$
with $n\coloneqq|\Omega|$, and a subspace $\mathcal U\subseteq L^\Omega$
of dimension $d$. Suppose that $1\in\mathcal U$ and that
for every pair of distinct elements $x,y\in\Omega$ there is
an $f\in\mathcal U$ with $f(x)\ne f(y)$.
For every integer $s\ge2$,
\[
 \bigl|\{\omega\in\Omega:\delta_\omega\in\mathcal U^{(s)}\}\bigr|
       \ge d-\frac{2(n-d)}s.
\]
\end{theorem}

Fix an integer $s_*\ge\max\{2,\lceil4/c_*\rceil\}$ and put
$d_{\rm one}\coloneqq d_*s_*$ and $d'\coloneqq2d_{\rm one}$.
In the definitions that follow assume $3d'\le 2^h-6$.
This holds for all sufficiently large $h$ since $s_*$ is fixed.
Fix a chart $\kappa\in\mathcal I$, an admissible even level $j$ and
its field $L_R$. Let $\mathcal W_{R,\kappa}$ be the $L_R$-space with basis
the \emph{words}
$[\,v,v';\mathfrak e_1,\ldots,\mathfrak e_{s_*}; \mathfrak e'_1,\ldots,\mathfrak
e'_{s_*}\,]$
as $v,v'$ range over $\F_R^2$ and each
$\mathfrak e_i,\mathfrak e'_i$ ranges over $\mathscr I_j$,
for $i\in[s_*]$.
Its \emph{realization map} is
\[
 \mathfrak r_R:\mathcal W_{R,\kappa} \to
  L_R\otimes_{E_0}Z_{d'}^0(\widehat X_R),\qquad
 [v,v';\mathfrak e_1,\ldots;\mathfrak e'_1,\ldots] \mapsto
  \left(\prod_{i=1}^{s_*}Q_{\mathfrak e_i,v}\right)
  \left(\prod_{i=1}^{s_*}Q_{\mathfrak e'_i,v'}\right).
\]
Put $L\coloneqq\overline{\F}_2$. For an algebraic point $\zeta$
satisfying \Cref{eq:source-scalar-relations} with $D=28$ and
$\mathsf k_\kappa(1,\zeta)\ne0$, put
\[
 \mathcal T_{R,\zeta}
  \coloneqq\{(w,z)\in(\Omega_{R,\zeta}^0)^2:
                                  \det(w_0,z_0)=1\}.
\]
Define the $L$-linear \emph{evaluation map}
$\mathfrak e_\zeta:L\otimes_{L_R}\mathcal W_{R,\kappa} \to
L^{\mathcal T_{R,\zeta}}$
on each basis word by replacing every factor $Q_{\mathfrak e,v}$
in the realization formula by \Cref{eq:source-normalized-words}
at $(1,\zeta)$, with $w^v$ the mixed column of the input frame.
This also covers $v=0$ since the expression is polynomial in
the coordinates. For $P\in L\otimes_{L_R}\mathcal W_{R,\kappa}$
write $f_P\coloneqq\mathfrak e_\zeta(P)$. We use $\mathfrak r_R$
also for its $L$-linear extension.

For $g\in G_R$, define its action on the formal symbols by
$(v,v')\mapsto(gv,gv')$, fixing the remaining indices and extending
linearly.
On the frame set define
$g\cdot(w_r,z_r)_r \coloneqq\bigl((w_r,z_r)(g^{-1})^{[2^r]}\bigr)_r$.
The induced action on functions is $(g\cdot f)(x)\coloneqq f(g^{-1}\cdot x)$.
For any frame $x$ and parameter $v\in\F_R^2$, taking the mixed column
of $g^{-1}\cdot x$ with parameter $v$ gives the mixed column
of $x$ with parameter $gv$. This and \Cref{thm:source-scalar-input}
give, for $g\in G_R$ and $P\in L\otimes_{L_R}\mathcal W_{R,\kappa}$,
\begin{equation}
 \mathfrak r_R(gP)=\rho_g\mathfrak r_R(P),\qquad
 f_{gP}=g\cdot f_P.
 \label{eq:source-word-equivariance}
\end{equation}

\begin{lemma}
\label[lemma]{lem:source-fixed-choice}
There are fixed data as in \Cref{thm:source-scalar-input},
nonnegative integers $a_0,e_0$, and an integer
$d_{\rm alg}\ge28$ with the following properties. Put
$d_{\rm ch}\coloneqq3d'+a_0+3e_0+4$.
Then $\lambda_*L(6,\rho,K_*)\le1/2$ and $\ell\ge\max\{d',d_{\rm alg}\}$,
where $\lambda_*$ is the bound in
\Cref{lem:product-principal-expansion}, and $\rho,K_*$
are the parameters of \Cref{thm:product-rs-input} for
$\epsilon=1/10$ and $K_*=s_6/s_1$.
For every chart $\kappa\in\mathcal I$, every admissible even level $j$, and
every $\mathbf P=(P_1,P_2,P_3)\in\mathcal W_{R,\kappa}^3$,
define the array $\Sigma_R(\mathbf P)\in L_R^{Y(6)}$ by
setting, for $f\in Y(6)$,
\[
 \Sigma_R(\mathbf P)(f)
   \coloneqq\sum_{\widetilde f\in p_R^{-1}(f)}
                 \prod_{a=1}^3\mathfrak r_R(P_a)(\widetilde f).
\]
There is a polynomial
$Q_{\kappa,\mathbf P}\in L_R\otimes_{E_0}\mathcal S_{d_{\rm ch}}$
such that, with sections evaluated on $Y(6)$ and products
taken coordinatewise,
\begin{equation}
 A^{a_0+1}K_\kappa^{e_0+1}\Sigma_R(\mathbf P)
  =r_{d_{\rm ch}}(Q_{\kappa,\mathbf P}),\qquad
 d_{\rm ch}\le d_{\rm alg}.
 \label{eq:source-cleared-trace}
\end{equation}
For every algebraic point $\zeta$ satisfying
\Cref{eq:source-scalar-relations} with $D=28$ and
$k_\zeta\coloneqq\mathsf k_\kappa(1,\zeta)\ne0$,
the same polynomial satisfies
\begin{equation}
 Q_{\kappa,\mathbf P}(1,\zeta)
 =k_\zeta^{e_0+1}
      \sum_{x\in\mathcal T_{R,\zeta}}\prod_{a=1}^3f_{P_a}(x).
 \label{eq:source-cleared-point}
\end{equation}
Both identities extend trilinearly in $\mathbf P$ to $L$.
In addition, for
$D_0\coloneqq2^{h-1}-4+3d'$,
\begin{equation}
 D_0\ge d_{\rm alg}+(N+1)d_{\rm alg}^{N+1}.
 \label{eq:source-apolar-budget}
\end{equation}
The parameters $h,N,d',a_0,e_0,d_{\rm ch},d_{\rm alg},D_0$
and the ring $\mathcal S$ are independent of $j$.
\end{lemma}

\begin{proof}
Set $A_0\coloneqq600000$ and
$\mu_i\coloneqq2h(A_0+i-1)$ for $i\in[6]$.
Then
\[
 b_0=6A_0+15,\qquad
 K_*\coloneqq\frac{\max_i s_i}{\min_i s_i}=2^{10h},\qquad
 \max_i\mu_i<2\min_i\mu_i,\qquad
 \lambda_*=\max_i\frac{2\sqrt{s_i}}{s_i+1} \le2^{1-hA_0}.
\]
We have $K_*\ge n_6/n_1$. For $a\in[3]$ and $i\in[6]$
let $b_{a,i}'$ equal $1$ on $B_a$ and $3$ off $B_a$. As
$h\to\infty$ through multiples of four,
\[
 \frac{d_{a,i}+1}{s_i+1}
 =\frac{\ell+b_{a,i}'}{2^h+1}\frac{s_i-1}{s_i+1}
       +\frac{1}{s_i+1}\to\frac16.
\]
Thus for sufficiently large $h$, the code and dual rates lie
between $1/10$ and $9/10$, and $0\le d_{a,i}\le s_i-1$.
Apply \Cref{lem:product-expansion-polynomial} with $\epsilon=1/10$.
Since $A_0-10\cdot59820=1800$,
\[
 \lambda_*L(6,\rho,K_*)
   \le 2^{1-hA_0}C_*10^{360}(1+2^{10h})^{59820}
   =O(2^{-1800h}).
\]
For $h\ge b_0+2$ the orbit in \Cref{thm:source-scalar-input}
has size $2h\ge2b_0+4$. The choice $|\mathcal I|=2b_0+3$
therefore gives the bound, independent of $h$,
\[
 N\le N_{\max}\coloneqq
          1+(2b_0+3)\bigl(2+4(b_0+2)\bigr).
\]

A triple of basis words uses $6s_*$ factors of
\Cref{eq:source-normalized-words}. Each contributes at most
seven minors, twenty-eight coordinate factors and a power
$2u+q\le42$ of $K_\kappa/A^3$. Set
$D_{\rm tr}\coloneqq168s_*+336s_*d_{\rm conn}$, $q_{\max}\coloneqq252s_*$,
$a_0\coloneqq3D_{\rm tr}+3q_{\max}$, $e_0\coloneqq3D_{\rm tr}$,
$d_{\rm ch}\coloneqq3d'+a_0+3e_0+4$, and
$d_{\rm alg}\coloneqq\max\{28,d_{\rm ch}\}$.
The quantities $s_*,d',N,d_{\rm alg}$ are bounded
independently of $h$. Choose a positive multiple $h$ of four
sufficiently large that $h\ge b_0+2$, the scalar-section
input applies, the metric inequality holds,
$(2^h-4)/6\ge\max\{d',d_{\rm alg}\}$, and $2^{h-1}-4+3d' \ge
d_{\rm alg}+(N_{\max}+1)d_{\rm alg}^{N_{\max}+1}$.
Fix the auxiliary polynomial, the nodes in $\mathcal I$, the charts and the coefficient
field for this value of $h$.
In particular $3d'\le3\ell=2^{h-1}-2\le2^h-6$.
We now clear denominators as in~\cite[Eqs.~(3.178)--(3.184)]{LLHL26},
using the sum over frames on our principal cover.
Fix a chart $\kappa$ and an admissible level $j$.
Take $F_0=L_R$ and $L=\overline{\F}_2$ in \Cref{lem:source-determinant-trace}.
For each triple of basis words, use \Cref{eq:source-normalized-words}
with $K_\kappa/A^3$ replaced by an indeterminate $X$ and mixed
columns taken in $\mathscr D$. Extend products of three such
realizations trilinearly in $\mathbf P$, obtaining
\[
 \sum_{q=0}^{q_{\max}}X^q T_q,\qquad
 T_q\in\mathscr W_{42s_*,168s_*}.
\]
By \Cref{eq:source-trace-bound}, $F_q\coloneqq\mathcal L(T_q)$
belongs to $\mathscr R_{\le D_{\rm tr}}$.

For each top face $f$ in the chart, substitution of the coefficients
of $F_\kappa$ at $f$ defines a homomorphism
$\varphi_f:\mathscr R\to L$ by the determinant identity.
Choose a lift $\widetilde f$ and a frame $\{\mathsf Q_r\}_r$ as in
\Cref{thm:source-scalar-input}. For each $g\in G_R$ we may use
$\mathsf Q_r(g^{-1})^{[2^r]}$ at $g\widetilde f$, since for every
$g'\in G_R$ the evaluation there at $g'$ equals that at $g'g$
from $\widetilde f$. These choices enumerate all frames exactly
once by \Cref{lem:source-frame-torsor}. Summing the normalized
products and applying the trace formula gives
\[
 \frac{\Sigma_R(\mathbf P)(f)}{A(f)^{3d'}}
  =\sum_{q=0}^{q_{\max}}\left(\frac{K_\kappa(f)}{A(f)^3}\right)^q
                       \varphi_f(F_q).
\]

Write $\mathbf x$ for the variables of $\mathscr P$ and
$\mathbf z_\kappa$ for the corresponding $\mathsf z_{\kappa,p,q',v}$
in the same order of matrix entries and powers of $t$.
For each integer $0\le q\le q_{\max}$ choose a representative
$\widetilde F_q(\mathbf x)$ of total degree at most $D_{\rm tr}$,
linearly in $F_q$ by lifting a basis of $\mathscr R_{\le D_{\rm tr}}$.
Put $F(\mathbf x,X)\coloneqq\sum_{q=0}^{q_{\max}}\widetilde F_q(\mathbf x)X^q$
and define
\[
 Q_{\kappa,\mathbf P}\coloneqq
 \mathsf A^{3d'+a_0+1}\mathsf k_\kappa^{e_0+1}
 F\left(\frac{\mathbf z_\kappa}{\mathsf A^3\mathsf k_\kappa^3},
                       \frac{\mathsf k_\kappa}{\mathsf A^3}\right).
\]
The denominators of each term use powers at most
$3D_{\rm tr}+3q_{\max}=a_0$ of $\mathsf A$ and
$3D_{\rm tr}=e_0$ of $\mathsf k_\kappa$. Thus this is a polynomial
divisible by $\mathsf A\mathsf k_\kappa$. Its weight is
$d_{\rm ch}$ since each ratio has weight zero. On the chart
the ratios substitute the coefficients of $F_\kappa$ and
$K_\kappa/A^3$, so the preceding fiber sum gives
\Cref{eq:source-cleared-trace}. Off the chart both sides vanish.
At $(1,\zeta)$ the coefficient substitutions define
$\varphi_\zeta:\mathscr R\to L$ by the relations of degree at most
twenty-eight. Thus
\[
 k_\zeta^{-e_0-1} Q_{\kappa,\mathbf P}(1,\zeta)
   =\sum_{q=0}^{q_{\max}} k_\zeta^q\varphi_\zeta(F_q).
\]
Applying the trace formula to this specialization sums the same
normalized products over all frames in $\mathcal T_{R,\zeta}$,
giving \Cref{eq:source-cleared-point}. The chosen linear lifts
make $Q_{\kappa,\mathbf P}$ trilinear in $\mathbf P$, so both
identities persist over $L$.
\end{proof}

\subsection{A Pairing on the Cyclic Frames}
\label{subsec:source-frame-pairing}

\begin{theorem}[Adapted from {\cite[Lemma~3.15]{LLHL26}}]
\label{thm:source-weighted-apolarity}
Fix an integer $N\ge0$, a finite field $F$ of characteristic two,
and a weighted polynomial ring
$S\coloneqq F[\mathsf A,\mathsf Z_1,\ldots,\mathsf Z_N]$ with
$\deg\mathsf A\coloneqq1$ and positive integer weights for the other
variables. Let $S_d$ denote its homogeneous degree-$d$ part.
Fix integers $D\ge d\ge1$ and an $F$-linear functional
$\Lambda_{\rm sc}:S_D\to F$ such that
$\Lambda_{\rm sc}(\mathsf A^D)\ne0$ and $D\ge d+(N+1)d^{N+1}$.
There are a finite field extension $F'/F$, a point
$\zeta\in(F')^N$, and a polynomial
$g_\zeta\in F'\otimes_F S_{D-d}$ such that, for every
$f\in F'\otimes_F S_d$, $\Lambda_{\rm sc}(fg_\zeta)=f(1,\zeta)$,
where $\Lambda_{\rm sc}$ on the left denotes its $F'$-linear extension.
\end{theorem}

\begin{proposition}
\label[proposition]{prop:source-frame-pairing}
Fix the data in \Cref{lem:source-fixed-choice}.
There are a fixed finite extension $E/E_0$, a point
$\zeta\in E^N$ satisfying
\Cref{eq:source-scalar-relations} with $D=d_{\rm alg}$,
a chart $\kappa\in\mathcal I$ with $\mathsf k_\kappa(1,\zeta)\ne0$,
and a section
$G_0\in E\otimes_{E_0}Z^0_{2^{h-1}-4}(Y)$
with the following properties.
Extend the coefficient systems and their maps to $E$.
The functionals
$\xi_Y\coloneqq\operatorname{cap}_{Y,\mathcal F_{123}}(G_0)$ and
$\xi_R\coloneqq\operatorname{cap}_{\widehat X_R,\mathcal F_{123}}(p_R^*G_0)$
are top cycles over $E$, for every cover $p_R$ in
\Cref{thm:product-cover-input}.
For every sufficiently large even $j$, choose the place
as in \Cref{lem:source-one-column}, at this
point and chart, and put $R\coloneqq2^j$.
Enlarge $L_R$ to contain $E$ and take $L=\overline{\F}_2$.
Extend all maps and products by scalars to $L$.
For $a\in[3]$ and $P\in L\otimes_{L_R}\mathcal W_{R,\kappa}$, define
\[
 u_a(P)\coloneqq A^{\ell-d'}\mathfrak r_R(P)\gamma_a
      \in L\otimes_E Z^2(\widehat X_R,\mathcal F_a).
\]
For all $P_1,P_2,P_3\in L\otimes_{L_R}\mathcal W_{R,\kappa}$,
\begin{equation}
 \xi_R\bigl(u_1(P_1)\smile u_2(P_2)\smile u_3(P_3)\bigr)
   =\sum_{x\in\mathcal T_{R,\zeta}}
              f_{P_1}(x)f_{P_2}(x)f_{P_3}(x).
 \label{eq:source-trilinear-pairing}
\end{equation}
The field $E$, the point, the chart, and $G_0$ are chosen
before $j$.
\end{proposition}

\begin{proof}
We adapt the apolarity argument of~\cite[Eqs.~(3.185)--(3.190)]{LLHL26}
to the three factors in \Cref{eq:source-trilinear-pairing}.
Define the functional on scalar sections
$\widehat\Lambda:Z_{D_0}^0(Y)\to E_0$ by $H\mapsto
\operatorname{cap}_{Y,\mathcal E_{123}} \bigl(A^{3(\ell-d')}H\bigr)(\Gamma)$.
Put $\Lambda_{\rm sc}\coloneqq\widehat\Lambda\circ r_{D_0}$.
Since $d'\le\ell$ and $3(\ell-d')+D_0=2^h-6$, the seed identity gives
\[
 \Lambda_{\rm sc}(\mathsf A^{D_0})
  =\operatorname{cap}_{Y,\mathcal E_{123}}
                         (A^{2^h-6})(\Gamma)\ne0.
\]
Apply \Cref{thm:source-weighted-apolarity} with
$F=E_0$, $D=D_0$, and $d=d_{\rm alg}$, using
\Cref{eq:source-apolar-budget}.
Let $E$ be a finite extension containing the resulting
point $\zeta$ and all coefficients of $g_\zeta$.
Extend the maps $r_q$, $\Lambda_{\rm sc}$ and $\widehat\Lambda$ to $E$.
For each integer $0\le q\le d_{\rm alg}$ and $f\in\ker r_q$,
\[
 f(1,\zeta) =\Lambda_{\rm sc}(\mathsf A^{d_{\rm alg}-q}f g_\zeta)
  =\widehat\Lambda\! \left(A^{d_{\rm alg}-q}
  r_q(f)\,r_{D_0-d_{\rm alg}}(g_\zeta)\right) =0.
\]
Thus \Cref{eq:source-scalar-relations} holds up to $d_{\rm alg}$.
By \Cref{eq:source-chart-cover} choose $\kappa\in\mathcal I$ with
$k_\zeta\coloneqq\mathsf k_\kappa(1,\zeta)\ne0$ and put
\[
 G_0\coloneqq k_\zeta^{-(e_0+1)}
       A^{a_0+1+d_{\rm alg}-d_{\rm ch}}
       K_\kappa^{e_0+1}
       r_{D_0-d_{\rm alg}}(g_\zeta).
\]
All exponents are nonnegative, and its degree is
\[
 a_0+1+d_{\rm alg}-d_{\rm ch}
   +3(e_0+1)+D_0-d_{\rm alg}
       =D_0-3d'=2^{h-1}-4.
\]
Thus \Cref{lem:source-cap} applied to $G_0$ and $p_R^*G_0$
gives both top cycles over $E$.

Choose an admissible place at $\zeta$ using
\Cref{lem:source-one-column}. For a triple
$\mathbf P=(P_1,P_2,P_3)$ over $L$, each
$A^{\ell-d'}\mathfrak r_R(P_a)$ has degree $\ell$.
Apply the cap identity in \Cref{lem:source-cap}
then sum over each top-face fiber. The factors pulled back
from $Y$ are constant in that fiber, so
\[
 \begin{split}
 \xi_R
        \bigl(u_1(P_1)\smile u_2(P_2)\smile u_3(P_3)\bigr)
 &=\operatorname{cap}_{\widehat X_R,\mathcal E_{123}}
    \left(A^{3(\ell-d')}
       \prod_{i=1}^3\mathfrak r_R(P_i)\,p_R^*G_0\right)
                                                (p_R^*\Gamma)\\
 &=\sum_{f\in Y(6)}
       \Gamma(f) A(f)^{3(\ell-d')}\Sigma_R(\mathbf P)(f)G_0(f).
 \end{split}
\]
In this sum the product of the last two factors equals the
top-face value of a degree-$D_0$ section, by the definition of
$G_0$ and \Cref{eq:source-cleared-trace}. Thus the sum equals
\[
 k_\zeta^{-(e_0+1)} \widehat\Lambda\left( A^{d_{\rm alg}-d_{\rm ch}}
  r_{d_{\rm ch}}(Q_{\kappa,\mathbf P}) r_{D_0-d_{\rm alg}}(g_\zeta)\right) =
  k_\zeta^{-(e_0+1)} \Lambda_{\rm sc}\bigl(\mathsf A^{d_{\rm alg}-d_{\rm ch}}
  Q_{\kappa,\mathbf P}g_\zeta\bigr)
  =k_\zeta^{-(e_0+1)}Q_{\kappa,\mathbf P}(1,\zeta).
\]
The last equality uses weighted apolarity extended to $L$,
since $\mathsf A^{d_{\rm alg}-d_{\rm ch}}Q_{\kappa,\mathbf P}$
has weight $d_{\rm alg}$. Now \Cref{eq:source-cleared-point}
gives \Cref{eq:source-trilinear-pairing}.
\end{proof}

\begin{lemma}
\label[lemma]{lem:source-frame-indicators}
Fix the data, point, and places chosen in
\Cref{prop:source-frame-pairing}.
For every sufficiently large even level $j$,
the image of the evaluation map
$\mathfrak e_\zeta:L\otimes_{L_R}\mathcal W_{R,\kappa}
 \to L^{\mathcal T_{R,\zeta}}$ is all of
$L^{\mathcal T_{R,\zeta}}$ for $L=\overline{\F}_2$.
The $G_R$-action on $\mathcal T_{R,\zeta}$ is simply transitive.
\end{lemma}

\begin{proof}
Simple transitivity follows from \Cref{lem:source-frame-torsor}.

Let $\mathcal U\coloneqq\mathcal U_{R,\zeta}$ and
$\Omega\coloneqq\Omega_{R,\zeta}$.
\Cref{lem:source-one-column,thm:source-function-indicators}
give
\[
 \bigl|\{w\in\Omega:\delta_w\in\mathcal U^{(s_*)}\}\bigr| \ge \dim_L\mathcal U
  -\frac{2(|\Omega|-\dim_L\mathcal U)}{s_*} \ge c_*R^2-\frac{2R^2}{s_*}
  \ge\frac{c_*}{2}R^2.
\]
Put $\mathcal J\coloneqq\{w\in\Omega:\delta_w\in\mathcal U^{(s_*)}\}$.
For sufficiently large $R$,
$|\mathcal J|\ge(c_*/2)R^2>R-1$.
Each $\F_R$-line contains $R-1$ nonzero columns. Thus there
are $w,z\in\mathcal J$ on distinct lines. They are a basis,
so by the proof of \Cref{lem:source-frame-torsor},
$\Delta\coloneqq\det(w_0,z_0)\in\F_R^\times$.
By multilinearity, using the parameters $(1,0)^{\mathsf T}$
and $(0,\Delta)^{\mathsf T}$ in the word symbols puts every
function $(x,y)\mapsto f(x)f'(\Delta\cdot y)$ for
$f,f'\in\mathcal U^{(s_*)}$ in the evaluation image.
In particular, for $(x,y)\in\mathcal T_{R,\zeta}$ we obtain
\[
 \delta_w(x)\delta_z(\Delta\cdot y)
   =\delta_{(w,\Delta^{-1}\cdot z)}(x,y).
\]
Here $\Delta\cdot y=(\Delta^{2^r}y_r)_r$ and the indicated pair
is a frame since $\det(w_0,\Delta^{-1}z_0)=1$.
By \Cref{eq:source-word-equivariance} the image is $G_R$-invariant,
so transitivity gives all point indicators.
\end{proof}

\subsection{The Norm Image and the Bilinear Rank}
\label{subsec:source-rank}

\begin{lemma}
\label[lemma]{lem:source-norm-rank}
Fix the field $E$, the scalar data, and the top cycles of
\Cref{prop:source-frame-pairing}, and an admissible level
for which \Cref{lem:source-frame-indicators} holds.
For $a\in[3]$, define
\[
 \widetilde H_{a,R} \coloneqq H^2(\widehat X_R,\mathcal F_a),\qquad
 \widetilde V_R\coloneqq\im N_{G_R,\widetilde H_{3,R}}.
\]
The cochain form $T_{\xi_R}$ induces the trilinear form
$\overline T_{\xi_R}$ on cohomology and hence an $E$-linear map
\[
 M_R:\widetilde V_R\otimes_E\widetilde H_{2,R} \to\widetilde H_{1,R}^*,\qquad
 M_R(v\otimes x)(y)\coloneqq\overline T_{\xi_R}(y,x,v).
\]
It satisfies
\[
 1\le\dim_E\widetilde V_R
       \le\dim_E C^2(Y,\mathcal F_3),\qquad
 \rank_E M_R\ge |G_R|.
\]
Moreover, $\dim_E\widetilde H_{a,R}\ge |G_R|$ for every $a\in[3]$.
\end{lemma}

\begin{proof}
The form descends by \Cref{thm:product-cup-input}.
For $x\in Z^2(\widehat X_R,\mathcal F_3)$ the norm of $[x]$
is represented by $\sum_{g\in G_R}\rho_gx$, constant on fibers
by \Cref{lem:product-cover-operators}. Thus $\widetilde V_R$
is contained in the quotient image of
$Z^2(\widehat X_R,\mathcal F_3)\cap p_R^*C^2(Y,\mathcal F_3)$,
giving the upper bound on
$\dim_E\widetilde V_R$.

Extend scalars to $L=\overline{\F}_2$. This preserves ranks
and commutes with cohomology, the norm image and linear duals.
For each $x\in\mathcal T_{R,\zeta}$ choose
$P_x\in L\otimes_{L_R}\mathcal W_{R,\kappa}$ with $f_{P_x}=\delta_x$
using \Cref{lem:source-frame-indicators}.
By \Cref{eq:source-trilinear-pairing},
\[
 \overline T_{\xi_R}([u_1(P_x)],[u_2(P_y)],[u_3(P_z)])
   =\mathbf1_{x=y=z}.
\]
For each $a\in[3]$, pairing a linear relation among the $[u_a(P_x)]$
with the two classes indexed by $y$ in the other factors extracts
the coefficient at $y$. Thus these classes are independent,
giving $\dim_E\widetilde H_{a,R}\ge|\mathcal T_{R,\zeta}|=|G_R|$.

Fix $x_0\in\mathcal T_{R,\zeta}$ and put
\[
 P_{\rm norm}\coloneqq\sum_{g\in G_R}gP_{x_0},\qquad
 v\coloneqq[u_3(P_{\rm norm})]\in L\otimes_E\widetilde V_R.
\]
The last membership follows from
\Cref{eq:source-word-equivariance} and the invariance of the
pullbacks of $A$ and $\gamma_3$, which give
\[
 u_3(P_{\rm norm})=\sum_{g\in G_R}\rho_g u_3(P_{x_0}).
\]
Simple transitivity gives, for every $x\in\mathcal T_{R,\zeta}$,
\[
 f_{P_{\rm norm}}(x)
    =\sum_{g\in G_R}\delta_{x_0}(g^{-1}\cdot x)=1.
\]
For $x,y\in\mathcal T_{R,\zeta}$,
\Cref{eq:source-trilinear-pairing} gives
\[
 \bigl((L\otimes_E M_R)
         (v\otimes[u_2(P_y)])\bigr)([u_1(P_x)])
 =\sum_{z\in\mathcal T_{R,\zeta}}\delta_x(z)\delta_y(z)
 =\mathbf1_{x=y}.
\]
Thus these functionals are independent, so by simple transitivity
\[
 \rank_E M_R=\rank_L(L\otimes_E M_R)
                 \ge|\mathcal T_{R,\zeta}|=|G_R|>0.
\]
In particular $\widetilde V_R\ne0$.
\end{proof}

\subsection{Proof of the Code-Family Theorem}
\label{subsec:processor-family-proof}

\begin{proof}[Proof of \Cref{thm:processor-code-family}]
Choose the local data by \Cref{lem:source-fixed-choice}, then
$E/E_0$, $\zeta$, the chart and $G_0$ by
\Cref{prop:source-frame-pairing}. Fix an ordered binary basis
$\beta$ of $E$ and put $e\coloneqq[E:\F_2]$.
For $a\in[3]$ the tensor-star data of \Cref{thm:product-cover-input}
extend to $E$, with nonzero stalks in every degree.
The required expansion of each nonempty subfamily and its dual
follows from \Cref{lem:product-expansion-polynomial} over $E$
with $\epsilon=1/10$, $d_i=d_{a,i}$ and $K_*=2^{10h}$.
Choose an even $j_0\ge2$ so that at every even $j\ge j_0$
we can take the place of \Cref{lem:source-one-column} at this
point and chart, with
\Cref{lem:product-principal-expansion,lem:source-frame-indicators}
both applicable. Since $\lambda_*L(6,\rho,K_*)\le1/2$ by
\Cref{lem:source-fixed-choice}, apply \Cref{thm:product-codes}
to these principal covers and the top cycles $\xi_R$ of
\Cref{prop:source-frame-pairing}, indexing the output by
$R$ in place of $\nu$. Write
$H_{a,R}\coloneqq A_{a,R}/B_{a,R}$ and
$n_R\coloneqq\max_{a\in[3]}|\Gamma_{a,R}|$.
For $a\in[3]$ and $q\in\{1,2,3\}$, set
\[
 b_{a,q}\coloneqq e\dim_E C^q(Y,\mathcal F_a),\qquad
 b_*\coloneqq\max_{a\in[3]}b_{a,2}.
\]
By \Cref{lem:product-metric-parameters},
$n_{a,R}=b_{a,2}|G_R|$, $M_{a,R}=(b_{a,1}+b_{a,3})|G_R|$, and $n_R=b_*|G_R|$.
The tags $a$ make the registers pairwise disjoint.
By \Cref{thm:product-codes} take rational lower bounds
$0<c,\delta\le1$ and an integer upper bound $C\ge1$ for
the metric parameters and incidences, including for the duals.
Write $\mathcal T_R\coloneqq
\mathcal T_{\xi_R}$ and let $\overline\tau_R$ denote the
form induced on the three quotients by
$\tau_R\coloneqq\psi_\beta\circ T_{\xi_R}$ in
binary coordinates. Put $V_R\coloneqq\im N_{G_R,H_{3,R}}$.
For $v\in V_R$, $x\in H_{2,R}$ and $y\in H_{1,R}$ define
$\mu_R:V_R\times H_{2,R}\to H_{1,R}^\vee$ by
$\mu_R(v,x)(y)\coloneqq\overline\tau_R(y,x,v)$.

Restriction of scalars identifies $H_{a,R}$ with
$\operatorname{Res}_{E/\F_2}\widetilde H_{a,R}$ and commutes
with the deck norm, so by \Cref{lem:source-norm-rank},
\[
 V_R=\operatorname{Res}_{E/\F_2}\widetilde V_R,\qquad
 \dim_{\F_2}V_R=e\dim_E\widetilde V_R
                              \le b_{3,2}.
\]
Put $d_0\coloneqq b_{3,2}$.
For $\lambda\in\widetilde H_{1,R}^*$ and $y\in H_{1,R}$ define
$\Theta:\widetilde H_{1,R}^*\to H_{1,R}^\vee$ by
$\Theta(\lambda)(y)\coloneqq\psi_\beta(\lambda(y))$.
This binary linear map is injective since every nonzero
$\lambda$ takes the value $\beta_1$ and $\psi_\beta(\beta_1)=1$.
For $v\in\widetilde V_R$ and $x\in\widetilde H_{2,R}$,
$\mu_R(v,x)=\Theta(M_R(v\otimes x))$.
Moreover, for $\lambda\in E$,
$M_R((\lambda v)\otimes x)=\lambda M_R(v\otimes x)$.
Consequently
\[
 \begin{split}
 \operatorname{span}_{\F_2}
           \{\mu_R(v,x):v\in V_R,\ x\in H_{2,R}\}
     &=\Theta(\im M_R),\\
 \dim_{\F_2}\operatorname{span}_{\F_2}\mu_R(V_R,H_{2,R})
     &=e\rank_E M_R
      \ge e|G_R|=\frac{e}{b_*}n_R.
 \end{split}
\]
Take $\alpha\coloneqq e/b_*$, with $0<\alpha\le1$. The rank bound
also gives $\dim_{\F_2}V_R\ge1$. By \Cref{lem:source-norm-rank},
$k_{a,R}=e\dim_E\widetilde H_{a,R}\ge e|G_R|=\alpha n_R$
for every $a\in[3]$.

By \Cref{thm:product-codes}, $t_R,u_R,w_R$ induce coordinate
automorphisms $t,u,w$ of $(A_{3,R},B_{3,R})$ satisfying
$t^{R-1}=u^2=w^2=1$.
Apply \Cref{lem:source-norm-factorization} to the quotient
action on $H_{3,R}$. With $P,S,W$ as there, the operator
$S+SWS=N_{G_R,H_{3,R}}$ has image $V_R$ and uses the odd
exponent $R-1$. Since $|G_R|=R(R^2-1)$,
\[
 n_R=b_*R(R^2-1)\to\infty,\qquad
 \frac{n_{4R}}{n_R}
    =\frac{4(16R^2-1)}{R^2-1}
    =64+\frac{60}{R^2-1}\le84.
\]
For each integer $\nu\ge1$, put
$j_\nu\coloneqq j_0+2(\nu-1)$, $R_\nu\coloneqq2^{j_\nu}$, and $h_\nu\coloneqq
R_\nu-1$.
The witnesses at $R=R_\nu$ therefore give the asserted bounds
with $n_\nu=b_*R_\nu(R_\nu^2-1)$ and $R_{\nu+1}=4R_\nu$.

For computability, store the fixed integers $j_0,b_{a,q},C,d_0$
and rationals $c,\delta,\alpha$. Given $\nu$, compute
$R\coloneqq R_\nu$, $h_\nu$ and $n_{a,R},M_{a,R},n_R$ as above.
On registers $\{a\}\times[n_{a,R}]$ enumerate all pairs of
binary check matrices with $M_{a,R}$ total rows, all subsets
of the product of the three registers, and all triples of
permutations of the third register, in lexicographic order.
Test the CSS parameters for each matrix pair and its exchange
by row reduction, incidence counts and enumeration of Pauli
labels as in the proof of \Cref{thm:memory-code-family}.
Check also that $k_{a,\nu}\ge\alpha n_\nu$ for each $a\in[3]$.
Count triple incidences and test quotient descent on all
representatives and shifts by coboundaries. Check that the
permutations preserve the prescribed subspaces and satisfy
the power identities. From their quotient matrices compute
$P_\nu,S_\nu,\mathsf N_\nu$ and test $1\le\dim V_\nu\le d_0$.
Contracting the induced form on basis pairs of $V_\nu,H_{2,\nu}$
tests the rank bound $\alpha n_R$ by row reduction.

Relabeling the data above gives a passing candidate. Output
the first such candidate, its ordered quotient bases and $h_\nu$.
\end{proof}

\section*{AI Disclosure}
The authors proposed using quantum locally testable codes with
local Reed--Solomon codes to achieve universal fault tolerance against
adversarial errors. They developed the results through several rounds
of interaction with ChatGPT Astra 6 Pro and Astra 6.2 Ultra. These results were obtained several weeks ago. They also used ChatGPT and Claude Fable 5.2 for editorial assistance. ChatGPT assisted with integrating the manuscripts and developing
additional arguments in this version. More recently, they also used ChatGPT 6.3 Pro for additional proofreading. The authors take responsibility for the contents of the paper.

\begingroup
\small
\setstretch{0.95}
\patchcmd{\thebibliography}{\section*{\refname}}%
  {\section*{\phantomsection\refname}%
   \addcontentsline{toc}{section}{\refname}\nobreak}%
  {}{\errmessage{Could not patch the bibliography heading}}
\newcommand{\etalchar}[1]{$^{#1}$}

\endgroup

\clearpage
\appendix
\addtocontents{toc}{\protect\setcounter{tocdepth}{1}}
\section{The LLHL Construction in Our Coordinates}
\label{sec:llhl-input}

This appendix collects the input from Li, Li, Han and Liu~\cite{LLHL26}
that is used in \Cref{sec:product-code-construction,sec:source-rank-construction}.
The two statements marked as adapted are theirs. We restate them in the
coordinates and bases fixed in \Cref{subsec:product-covers}, check the
change of coordinates, and derive the identities among scalar sections
that \Cref{sec:source-rank-construction} uses. We keep the notation of
\Cref{sec:product-code-construction} and of the beginning of
\Cref{sec:source-rank-construction}.

\subsection{Coefficient Systems on the Quotient}
\label{subsec:llhl-cover}

\begin{theorem}[Adapted from {\cite[Propositions~3.1, 3.3, 3.4 and~3.10, Lemma~3.6]{LLHL26}}]
\label{thm:product-cover-input}
Fix an integer $A_0>5$. For each sufficiently large positive
integer $h$ divisible by four, and for $i\in[6]$ and $a\in[3]$, put
\[
 \begin{gathered}
 \mu_i\coloneqq2h(A_0+i-1),\quad s_i\coloneqq2^{\mu_i},\quad n_i\coloneqq s_i+1,
 \quad e_i\coloneqq\frac{s_i-1}{2^h+1},\\
 \ell\coloneqq\frac{2^h-4}{6},\qquad
 B_1\coloneqq\{1,2\},\quad B_2\coloneqq\{3,4\},\quad B_3\coloneqq\{5,6\},\qquad
 d_{a,i}\coloneqq
 \begin{cases}(\ell+1)e_i,&i\in B_a,\\
               (\ell+3)e_i,&i\notin B_a.
       \end{cases}
 \end{gathered}
\]
Here $e_i$ is integral since $2^{2h}-1$ divides $s_i-1$, and
$\ell$ is integral since $2^h\equiv4\bmod6$.
Since $A_0>5$, the degrees are distinct multiples of $2h$ and
$\mu_6<2\mu_1$. Choose the places in \Cref{lem:product-arithmetic}
with these degrees as in Proposition~3.10 of Li et al.
Use the notation $Y,\widehat X_R,X_R,p_i,\Lambda$
of the lemma with the residue coordinates fixed in
\Cref{subsec:product-covers}. Let $j$ vary
over sufficiently large even degrees at places outside the fixed
set.
There are a finite coefficient field $E_0$ containing
$\F_{s_i^2}$ for every $i$, and coefficient systems
$\mathcal F_a$, $\mathcal F_{12}$, and
$\mathcal F_{123}$ on $Y$ with coefficient multiplications
as in \Cref{eq:product-cup-formula}. For $a\in[3]$ the
\emph{degree profile} of $\mathcal F_a$ is
$\{d_{a,i}\}_{i\in[6]}$. The profiles of
$\mathcal F_{12}$ and $\mathcal F_{123}$ are the componentwise
sums of the corresponding profiles.

The same construction gives a system for each profile
$\{d_i\}_{i\in[6]}$ of integers satisfying
$0\le d_i\le s_i-1$ and $e_i\mid d_i$ for $i\in[6]$.
For each such profile, every face $f$ and every vertex $v\le f$,
the stalk at $f$ has a \emph{polynomial chart}
identifying it with
$\bigotimes_{i\in\codir(f)} E_0[X_i,Y_i]_{d_i}$.
The edges at $v$ in direction $i$ are labeled by
$\mathbb P^1(\F_{s_i})$. In the charts at the same vertex $v$,
restriction from $f$ to an immediate coface $g$ adding
direction $i$ substitutes
$r_z^{[2^{h\varphi_i(v)}]}$ for $(X_i,Y_i)^{\mathsf T}$,
where $z$ labels the $i$-edge of $g$ at $v$ and the superscript
raises both entries to the indicated power.
For two profiles whose sum satisfies the same bounds, multiplication
into the system for the sum is polynomial multiplication in these
charts. In \emph{array coordinates}, the stalk at $f$ is a
space of arrays on the top faces above $f$, restrictions are
coordinate restrictions, and multiplication is coordinatewise.
In particular all top stalks are $E_0$. For a top face $Q\ge f$
and the labels $z_i$ of its edges at $v$, the array entry of a
polynomial $M$ is
\[
 \left(\prod_{i=1}^6 c_i(v,Q)^{2^{h\varphi_i(v)}d_i}\right)
 M\left(\bigl(r_{z_i}^{[2^{h\varphi_i(v)}]}\bigr)_{i\in\codir(f)}\right),
\]
where $c_i(v,Q)\in\F_{s_i}^{\times}$ are independent of the
degree profile.
\end{theorem}

\subsection{Scalar Sections and Seeds}
\label{subsec:source-scalars}

Fix an integer $A_0>5$ and a sufficiently large positive integer
$h$ divisible by four.
Use the parameters $\mu_i,s_i,n_i,e_i,\ell$ of
\Cref{thm:product-cover-input} for $i\in[6]$.
We work first over its finite field $E_0$. The extension $E/E_0$
in \Cref{subsec:source-frame-pairing} will be fixed before the
even integer $j$ varies. At \emph{level} $j$, write
$p_R:\widehat X_R\to Y$ for the $G_R$-cover of
\Cref{lem:product-arithmetic} associated to the chosen place
$\mathfrak p_R$, with $R\coloneqq2^j$. We use $p:Q\to Y$ for
such a cover or the identity of $Y$. The pullback formulas also
apply to the intermediate map $\pi_R:X_R\to Y$ since it identifies
lower and upper intervals by \Cref{lem:product-arithmetic}.
We suppress pullback where the domain is given. For $g\in G_R$,
a cochain $z$ of degree $u$ on the principal cover and
$q\in\widehat X_R(u)$, write $(\rho_gz)(q)\coloneqq z(g^{-1}q)$.

Write $[t^v]F$ for the coefficient of $t^v$ in a polynomial or
polynomial matrix $F$. For an integer $r\ge0$, the superscript
$[2^r]$ on a vector or matrix raises its entries to the $2^r$-th power.
Represent indices in $\mathbb Z/j\mathbb Z$ by $0,\ldots,j-1$.
For entries in $\F_R$, the power depends only on the residue class.

For every integer $0\le d\le2^h-6$ define $\mathcal A_d$ to
be the \emph{scalar system} of profile $\{de_i\}_{i\in[6]}$ on $Y$
in \Cref{thm:product-cover-input}. These degrees are multiples of
$e_i$ and satisfy $0\le de_i\le s_i-1$. Use the same notation
for the pullbacks to $Q$. An element of
$Z_d^0(Q)\coloneqq Z^0(Q,\mathcal A_d)$ is a
\emph{scalar section of degree $d$}.
The multiplications of \Cref{thm:product-cover-input} induce,
for nonnegative integers $d,d'$ with $d+d'\le2^h-6$,
the map $Z_d^0(Q)\times Z_{d'}^0(Q)\to Z_{d+d'}^0(Q)$ given by $(P,P')\mapsto
PP'$,
with coordinatewise multiplication and unit the constant array
$1$ in degree zero. For $P\in Z_d^0(Q)$ and a face $q$ of $Q$ put
$P(q)\coloneqq R^{\mathcal A_d}_{qv}P(v)$ for any vertex $v\le q$.
The cocycle equation identifies these values along edges and
hence throughout the cube below $q$. The top-face values
determine $P$ since the array chart of every vertex embeds its
stalk into the arrays of incident top-face values, also after
scalar extension.

For a system $\mathcal D$ on $Q$ with top stalks $E_0$ in array
coordinates, an integer $0\le d\le2^h-6$ and $P\in Z_d^0(Q)$,
define the \emph{cap functional}
on $C^6(Q,\mathcal D)$ by setting, for $z\in C^6(Q,\mathcal D)$,
\[
 \operatorname{cap}_{Q,\mathcal D}(P)(z)
   \coloneqq\sum_{q\in Q(6)}z(q)P(q).
\]
Use the same pairing over extensions of $E_0$.

In this appendix we follow Li, Li, Han and Liu~\cite[Section~3]{LLHL26}
for the seed cocycles and scalar sections. We specify the fixed
data on $Y$ and check how the pairings and varying-place coordinates
transform under our choice of bases. The charts just constructed,
the six fixed places, and the vertex function $\chi_\infty$
are all defined there. Consequently the seed formulas are
constant over the fibers of $\pi_R$ in pulled-back coordinates.
Their local identities descend because every face has a lift
and the face incidences at a lift map bijectively to those below.
The same holds for the empty and contracted auxiliary expressions,
which have no varying-place parameter.
For scalar sections $A,K_\kappa$ on $Y$, the \emph{chart}
$AK_\kappa\ne0$ consists of the top faces
$f$ with $A(f)K_\kappa(f)\ne0$, and of their lifts when evaluating
on a cover. Ratios of sections on a chart are ratios of these
scalar values. The \emph{weight} of a section is its degree.
Use these weights for weighted degrees of monomials.
For the connection and the identities at the origin in parts (d) and (e)
below, see~\cite[Eqs.~(3.150)--(3.155), (3.168)--(3.173)]{LLHL26}.

\begin{theorem}[Adapted from {\cite[Propositions~3.4, 3.10 and~3.13, Lemmas~3.7, 3.8 and~3.12]{LLHL26}}]
\label{thm:source-scalar-input}
Fix an integer $A_0>5$. For every sufficiently large
positive integer $h$ divisible by four, put
$\mu_i\coloneqq2h(A_0+i-1)$ for $i\in[6]$.
The fixed data in \Cref{thm:product-cover-input} can be
chosen with the following additional properties.

\smallskip\noindent\emph{(a) Seeds.}
There is a section $A\in Z_1^0(Y)$ and for each $a\in[3]$ a coefficient
system $\mathcal E_a$ with a \emph{seed cocycle}
$\gamma_a\in Z^2(Y,\mathcal E_a)$ supported on faces of
direction set $B_a$. The local polynomial degree
of $\mathcal E_a$ in direction $i\in[6]$ is $e_i$ for $i\in B_a$
and $3e_i$ otherwise. For products with sections and between seed
systems, add the local degrees and use polynomial multiplication
whenever each summed degree is at most $s_i-1$ in direction $i$.
In array coordinates this is coordinatewise multiplication.
Let $\mathcal E_{123}$ be the system with the sum of the
three seed profiles. Put
$\Gamma\coloneqq(\gamma_1\smile\gamma_2)\smile\gamma_3$.

\smallskip\noindent\emph{(b) Auxiliary orbit and charts.}
Put $b_0\coloneqq\sum_{i=1}^6\mu_i/(2h)$ and
$d_{\rm conn}\coloneqq2b_0+2$.
The fixed data include an auxiliary irreducible polynomial
$\pi_{\rm aux}\in\F_2[z]$ of degree $2h$.
Choose a root $\omega_{\rm aux}\in E_0$ and define
\[
 \mathcal O_{\rm aux}\coloneqq
       \{\omega_{\rm aux}^{2^r}:0\le r<2h\}.
\]
One has $h\ge b_0+2$, and thus
$|\mathcal O_{\rm aux}|=2h\ge2b_0+4$.
Index the charts by $\kappa\in\mathcal O_{\rm aux}$, using the
adjacent pair $(\kappa,\kappa^2)$.
There are sections $K_\kappa,J_\kappa\in Z_3^0(Y)$,
$C\in Z_1^0(Y)$ and a monic
polynomial $B(z)\in E_0[z]$ of degree $2b_0$, with
$B(0)\ne0$ and $B(\omega')\ne0$ for every
$\omega'\in\mathcal O_{\rm aux}$.

\smallskip\noindent\emph{(c) The varying place and its nodes.}
For every sufficiently large even integer $j$, put $R\coloneqq2^j$.
The following properties hold for every place $\mathfrak p_R$
of degree $j$ and residue-field identification as in
\Cref{lem:product-arithmetic}, using the coordinates fixed there.
Write $\pi_R:X_R\to Y$ for the quotient map. On $X_R$,
the three seed cocycles and $A$ are the pullbacks of these data,
and their pairing satisfies
\[
 \operatorname{cap}_{X_R,\mathcal E_{123}}
               ((\pi_R^*A)^{2^h-6})(\pi_R^*\Gamma)\ne0.
\]
The \emph{nodes} are $\tau_r\coloneqq\tau_0^{2^r}$ for
$r\in\mathbb Z/j\mathbb Z$, where $\tau_0\in\F_R$ is the unique
square root of the residue of $t$ at $\mathfrak p_R$. Thus the
residue identification sends $t$ to $\tau_0^2$. The node
$\tau_0$ has degree $j$ over $\F_2$. The nodes are distinct,
nonzero and satisfy $B(\tau_r)\ne0$.

\smallskip\noindent\emph{(d) Cyclic columns.}
Fix $\kappa\in\mathcal O_{\rm aux}$. At each top face in the chart
$AK_\kappa\ne0$ there are polynomials $a_\kappa,b_\kappa,
c_\kappa^{\,\prime},d_\kappa\in E_0[t]$ independent of the level.
We call a tuple $w=(w_r)_{r\in\mathbb Z/j\mathbb Z}$
of columns $w_r=(U_r,V_r)^{\mathsf T}$
over a field containing $E_0$ and $\F_R$ a \emph{cyclic column} if it satisfies
the first equation below at every $r\in\mathbb Z/j\mathbb Z$,
with the indicated rational matrix $\mathcal R_\kappa$.
\begin{equation}
 w_r^{[2]}=\mathcal R_\kappa(\tau_{r+1})w_{r+1},
 \enspace \tau_{r+1}=\tau_r^2,\enspace
                  \det\mathcal R_\kappa(z)=1,\enspace
 \mathcal R_\kappa(z)\coloneqq
 \frac1{z^2B(z)}
 \begin{pmatrix}
 z a_\kappa(z^2)&z^2b_\kappa(z^2)\\
 c_\kappa^{\,\prime}(z^2)&z d_\kappa(z^2)
 \end{pmatrix}.
 \label{eq:source-cyclic-equations}
\end{equation}
The degrees of $a_\kappa,d_\kappa$ are
at most $b_0$, and $b_\kappa,c_\kappa^{\,\prime}$ are monic of degrees
$b_0,b_0+1$, respectively.
For each $y\in\mathcal O_{\rm aux}$ there is a matrix
$W_\kappa(y)$ with rows and columns indexed by $\{0,1\}$
and entries in $Z_{12}^0(Y)$ such that on the chart
$W_\kappa(y)=A^3K_\kappa^3\mathcal R_\kappa(y)$.
We index the row pairing by the second node $y$ of $(\sqrt y,y)$.

\smallskip\noindent\emph{(e) Origin identities.}
For each chart put $\upsilon_\kappa\coloneqq\kappa^2\in E_0^\times$.
On $AK_\kappa\ne0$, put
\[
 F_\kappa(t)\coloneqq
 \begin{pmatrix}a_\kappa(t)&b_\kappa(t)\\
 c_\kappa^{\,\prime}(t)&d_\kappa(t)\end{pmatrix},
 \qquad
 v_\kappa\coloneqq
       (C/A,\upsilon_\kappa J_\kappa/K_\kappa)^{\mathsf T},
 \qquad J_{\rm sp}\coloneqq
       \begin{pmatrix}0&1\\1&0\end{pmatrix}.
\]
At $t=0$ we have
\[
 F_\kappa(0)=B(0)v_\kappa^{[2]}v_\kappa^{\mathsf T}J_{\rm sp},
 \qquad
 (v_\kappa^{[2]})^{\mathsf T}J_{\rm sp}F_\kappa'(0)v_\kappa=B(0),
\]
where $F_\kappa'$ denotes entrywise formal differentiation in $t$.

\smallskip\noindent\emph{(f) Minors and frames.}
For any tuple $w=(w_r)_r$ of columns
$w_r=(U_r,V_r)^{\mathsf T}$ over a field containing $\F_R$,
define a matrix $\mathsf K(w)$
with rows and columns indexed by $\mathbb Z/j\mathbb Z$.
For each $r$ and each $s\ne r$ in this set, put
\[
 \mathsf K(w)_{rr}\coloneqq U_rV_r,\qquad
 \mathsf K(w)_{rs}\coloneqq
      \frac{\sqrt{\tau_r\tau_s}}{\tau_r+\tau_s}(U_rV_s+V_rU_s).
\]
For subsets $I,J\subseteq\mathbb Z/j\mathbb Z$ with $|I|=|J|$,
write $\mathsf K(w)[I,J]$ for the submatrix on those rows and
columns, ordered by their representatives. The empty determinant
is one. A \emph{frame} is a pair of cyclic columns $(w,z)$ for
which $\det(w_0,z_0)=1$. Then $\det(w_r,z_r)=1$ for all $r$
by taking determinants in \Cref{eq:source-cyclic-equations}.

\smallskip\noindent\emph{(g) Sections on the covers.}
There is a finite field $L_R$ containing $E_0$ and $\F_R$.
For $r\in\mathbb Z/j\mathbb Z$ and $I,J\subseteq\mathbb Z/j\mathbb Z$
with $|I|=|J|$, the construction gives scalar sections
$f_r,t_r,D_{I,J}$ on $X_R=U_R\backslash\widehat X_R$ over $L_R$
of degrees $1,3,8$, respectively, with the dependence on $\kappa$
suppressed. Write $\mathbf e_1\coloneqq(1,0)^{\mathsf T}\in\F_R^2$.
Denote their pullbacks to $\widehat X_R$ by
$f_r(\mathbf e_1),t_r(\mathbf e_1),D_{I,J}(\mathbf e_1)$. For each top face $f$ in the chart and each
$\widetilde f\in p_R^{-1}(f)$, there is a frame with matrices
$\mathsf Q_r=(w_r,z_r)$ over $L_R$ such that the evaluations at
$g\widetilde f$, for $g\in G_R$, are given by
\[
 \begin{gathered}
 \binom{U_r'}{V_r'}=w_r'\coloneqq\mathsf Q_r(g^{-1}\mathbf e_1)^{[2^r]},\quad
 w'\coloneqq(w'_r)_r,\\
 f_r(\mathbf e_1)(g\widetilde f)=A(f)U_r',\quad
 t_r(\mathbf e_1)(g\widetilde f)=K_\kappa(f)V_r',\quad
 D_{I,J}(\mathbf e_1)(g\widetilde f)=(A(f)K_\kappa(f))^2 \det\mathsf K(w')[I,J].
 \end{gathered}
\]
\end{theorem}

\subsection{Verification in Our Coordinates}
\label{subsec:llhl-verification}

The three paragraphs of this subsection check that the statements
of~\cite{LLHL26} cited in \Cref{thm:source-scalar-input} take the form given there in the
coordinates and bases fixed in \Cref{sec:product-code-construction}.
They refer to equation numbers of~\cite{LLHL26}.

\paragraph{Transport of the split determinant.}
We verify the edge factors of Li et al.~\cite[Eqs.~(3.72), (3.74) and (3.130)]{LLHL26}
in our coordinates using the split determinant of their equation~(3.45).
For $N$ columns its rows are the evaluations $r(t)l$ of the first $N$
row vectors
\[
 (1,0),\ (0,1),\ (t,0),\ (0,t),\ldots,\qquad
 l=S_{\rm fr}(\sqrt t)(X,Y)^{\mathsf T}
   =(X+\omega Y,\sqrt t\,(X+\omega^2Y))^{\mathsf T}.
\]
Fix a positive edge in direction $i$ represented by $x=a+bU$
as in \Cref{sec:product-code-construction}. Write $p=p_i=P_0P_1$,
where $P_0,P_1$ are the monic factors with root sets $T_0,T_1$
of size $d=\mu_i/2$ in~\cite[Eqs.~(3.46)--(3.48)]{LLHL26}.
Put $\chi=[t^d]a$ and $\rho=\chi^{-1}$. In these coordinates a
transverse column at $t$ is multiplied by $G(t)/\sqrt{p(t)}$, where
\[
 G(t)=\begin{pmatrix}\sigma(a)&b\\t\sigma(b)&a\end{pmatrix},
 \qquad \det G=p,\quad a(0)=1,\quad \deg b<d.
\]
For $\alpha=z_i^{2^{r+1}}$, $0\le r<2d$, let $l_\alpha,m_\alpha$ be the source and
target columns at $\alpha$. Apply $S_{\rm fr}(\sqrt\alpha)$ to the
$2^r$-th powers of the respective edge representatives, including
their chart scalars $c_i$ before taking powers. This incorporates
the endpoint Frobenius in \Cref{thm:product-cover-input}.
With $J=\left(\begin{smallmatrix}0&1\\1&0\end{smallmatrix}\right)$,
\[
 G(\alpha)=m_\alpha l_\alpha^{\mathsf T}J/\sqrt\alpha .
\]
Indeed, in the vertex bases put $M=L_i^{-1}M_xL_i$. The adapted
bases $W$ and $W'=M^{-1}W\operatorname{diag}(1,p)$ have equal
determinant and $\adj(M)W=W'\operatorname{diag}(p,1)$.
After determinant normalization and reduction, the first column
of $W$ and the second of $W'$ give the two representatives.
Take the $2^r$-th powers in these coordinates, using that $E_{x^\#}$
has binary coefficients. Conjugating by $S_{\rm fr}(\sqrt\alpha)$
contributes the factor $1/\det S_{\rm fr}(\sqrt\alpha)=1/\sqrt\alpha$.

Let $D$ be the split determinant on all $2d$ source columns.
It is nonzero since a row $r$ in the span of the first $2d$ rows
annihilating them would make $r\adj(G)$ vanish at all roots of $p$
in degree less than $2d$, forcing $r=0$. Here the columns of
$\adj(G(\alpha))$ lie in $\ker G(\alpha)=\langle l_\alpha\rangle$.
Since squaring interchanges
$\omega$ and $\omega^2$, squaring row $k$ (starting at zero) gives
row $k+1$ at the squared roots divided by the new square roots. These divisors have product one.
The first row of $G(\alpha)l_\alpha=0$ expresses row $2d$ in the
preceding rows with coefficient $1/\sigma(\chi)=\chi$ on row zero.
Thus $D^2=\chi D$, so $D=\chi$.

Let $D_0,D_1$ denote the determinants using respectively the $l_\alpha$ on $T_0$ and the
$m_\beta$ on $T_1$, together with the transverse columns before
and after transport. On the span of the first $N$ rows the map $r\mapsto r'$
taking the polynomial part of $rG/P_1$ is triangular with
alternating diagonal $\rho,\chi$. Interpolating the remainder
$rG-P_1r'$ on $T_1$ gives, for $\alpha\in T_0$,
\[
 r'(\alpha)l_\alpha=\sum_{\beta\in T_1}
 \frac{l_\beta^{\mathsf T}J l_\alpha}
      {(\alpha+\beta)\sqrt\beta\,P_1'(\beta)}\,r(\beta)m_\beta .
\]
For a transverse column $l$ at $t$, $r'(t)l$ equals
$\sqrt{p(t)}/P_1(t)$ times $r(t)G(t)l/\sqrt{p(t)}$ up to a linear
combination of the same $r(\beta)m_\beta$. The determinant of
$[l_\beta^{\mathsf T}J l_\alpha/(\alpha+\beta)]_{\alpha\in T_0,\beta\in T_1}$
is $D/\prod_{\beta\in T_1}P_0(\beta)$. Indeed, expanding in the two
coordinates of each column gives two complementary Cauchy
determinants for each choice of $d$ first coordinates. Clearing
the displayed denominator leaves the two Vandermonde products
in the corresponding coefficient of $D$. Comparing determinants
and using $p'(\beta)=P_0(\beta)P_1'(\beta)$ gives
\[
 D_1=\rho^{1+(N\bmod 2)}
 \prod_{\beta\in T_1}\bigl(\sqrt\beta\,p'(\beta)\bigr)
 \prod_{t\ {\rm transverse}}\frac{P_1(t)}{\sqrt{p(t)}}\,D_0 .
\]
The fixed columns give the factors in~\cite[Eq.~(3.56)]{LLHL26},
and each auxiliary node $\tau_r$ contributes $P_1(\tau_r^2)/\sqrt{p(\tau_r^2)}$.
The comparison allows either determinant to vanish. The substitution
$(X,Y)\mapsto(X+Y,Y)$ conjugates $G$ by
$\left(\begin{smallmatrix}0&1/\sqrt t\\\sqrt t&0\end{smallmatrix}\right)$,
replacing $\rho$ by $\rho^2$. Each fixed half has even size, so the
auxiliary columns determine the parity of $N$. For the seeds in their
equation~(3.52), the squared determinant and the last determinant give $\rho^3$ or
$\rho^4$, and in each active direction the exponent
$(2+2^h)e_i=e_i+s_i-1$ gives the required chart weight.

\paragraph{Choice of the varying place.}
The fixed data, including the connection and origin formulas
of~\cite[Eqs.~(3.150)--(3.155), (3.168)--(3.173)]{LLHL26}, are
independent of $j$. In Lemma~3.12 and Proposition~3.13 there,
the varying orbit needs distinct nodes disjoint from the fixed
orbits and poles. The polynomial $B$ divides the product of the
fixed-place root polynomial and its coefficientwise square.
Thus its roots have degrees among the $\mu_i$. Every degree-$j$
orbit with $j>\mu_6$ avoids these roots and the auxiliary orbit
of degree $2h$. In their equation~(3.140) one may use a temporary
prime of even degree $j+2$ and interpolate on its entire orbit,
since the polynomial has degree at most $j$. Hence we can impose
the additional rank conditions of \Cref{thm:source-one-column-input}
when we choose the varying place.

\paragraph{The seed pairing.}
We check that our cup product gives the seed pairing of Li et al.
in equations~(3.78) and~(3.90).
Fix a top face $q$ of $X_R$. By the supports
of the three seeds only the ordered partition $(B_1,B_2,B_3)$
contributes to \Cref{eq:product-cup-formula} iterated twice.
For each $a\in[3]$ the value at $q$ of $\pi_R^*\gamma_a$ restricted
from a $B_a$-face of $q$ is independent of that face. Indeed, on
a three-face of directions $B_a\cup\{i\}$ with $i\in[6]\setminus B_a$,
the cocycle equation equates the restrictions from the two opposite
$B_a$-faces, and such moves change the complementary labels one at
a time. Thus we may take all three values at the faces through
the vertex of type zero. Multiplying their product by
$(\pi_R^*A)^{2^h-6}$ gives the corresponding summand in that pairing.

\subsection{The Seed Pairing on Covers}
\label{subsec:llhl-cap}

\begin{lemma}
\label[lemma]{lem:source-cap}
Fix the systems, $A$ and $\gamma_a$ of \Cref{thm:source-scalar-input}.
Then $\operatorname{cap}_{Y,\mathcal E_{123}}(A^{2^h-6})(\Gamma)\ne0$.
For every cover $Q$ as above, $a\in[3]$, integer $0\le d\le\ell$
and $P\in Z_d^0(Q)$, multiplication of sections and seed cochains
defines
$u_{a,Q,d}:Z_d^0(Q)\to Z^2(Q,\mathcal F_a)$ by $u_{a,Q,d}(P)\coloneqq
A^{\ell-d}P\gamma_a$,
where $A$ and $\gamma_a$ on $Q$ denote their pullbacks.
For every cover $Q$ and every
$H\in Z^0_{2^{h-1}-4}(Q)$,
$\operatorname{cap}_{Q,\mathcal F_{123}}(H)$ is a top cycle.
For the same $Q,H$ and every $P_1,P_2,P_3\in Z_\ell^0(Q)$,
the scalar multiplications and top pairings satisfy
$\operatorname{cap}_{Q,\mathcal F_{123}}(H)
\bigl((P_1\gamma_1)\smile(P_2\gamma_2) \smile(P_3\gamma_3)\bigr) =
\operatorname{cap}_{Q,\mathcal E_{123}}(P_1P_2P_3H)(\Gamma)$.
\end{lemma}
\begin{proof}
In the charts of \Cref{thm:product-cover-input}, multiplication
by a scalar section $P$ at a face $q$ uses $P(q)$.
For each cochain $x$ with compatible degrees, every term in the
differential of $Px$ at $q$ has the common factor $P(q)$, so
$d(Px)=P\,dx$.
A degree-$\ell$ section adds $\ell e_i$ to the seed degree
in direction $i$, giving $d_{a,i}$. The three section values
factor out of every top-face cup summand, giving the cap identity.
By \Cref{lem:product-arithmetic}, $\pi_R$ preserves lower cubes
and has odd fiber size $R^2-1$. Thus the nonzero pairing on
$X_R$ in \Cref{thm:source-scalar-input} is the corresponding
pairing on $Y$ multiplied by $R^2-1=1$ in $E_0$.

Let $q$ be a five-face missing direction $i$. For each $k\in[6]$
the degree profiles of $\mathcal F_{123}$ and $H$ sum to
$(3\ell+7+2^{h-1}-4)e_k=(2^h+1)e_k=s_k-1$.
Frobenius permutes the projective points, and for every vertex
$v\le q$ and top face $Q'\ge q$ the chart scalars in
\Cref{thm:product-cover-input} cancel since
\[
 \prod_{k=1}^6 c_k(v,Q')^{2^{h\varphi_k(v)}(s_k-1)}=1.
\]
The sum of the pairings over all top cofaces of $q$ is
the projective sum of a homogeneous polynomial
of degree $s_i-1$, hence zero. Indeed the affine power sums
of orders $0,\ldots,s_i-2$ vanish, and the sum of order $s_i-1$
cancels the value at infinity. Summing over all $q$ gives
$\operatorname{cap}_{Q,\mathcal F_{123}}(H)d_{\mathcal F_{123}}^5=0$.

\end{proof}

\subsection{Charts and Coefficient Sections}
\label{subsec:llhl-charts}

Restrict to $\mathcal I\subseteq\mathcal O_{\rm aux}$ of size
$2b_0+3$ to bound the number of variables independently of $h$.
For $\kappa\in\mathcal I$ put
\[
 c_\kappa\coloneqq
 \frac{\kappa^4 B(\kappa^2)}
      {\prod_{\eta\in\mathcal I\setminus\{\kappa\}}(\kappa^2-\eta^2)} .
\]
We claim that
\begin{equation}
 A\left(\sum_{\kappa\in\mathcal I}c_\kappa K_\kappa-A^3\right)=0.
 \label{eq:source-chart-cover}
\end{equation}
We adapt the interpolation argument of Li et al. to our indexing
of the nodes.
At a top face with $A\ne0$, use its vertex of type zero.
Let $D(z)$ denote the determinant-one matrix $Q_{\rm fix}(z)$
of their equation~(3.137) at this vertex and let $\sigma D$
square its coefficients while fixing $z$. Put
$R_D(z)\coloneqq(\sigma D)(z)D(z)^{-1}$. For an auxiliary node $y$,
$R_D(y)=D(\sqrt y)^{[2]}D(y)^{-1}$.
For any two determinant-one matrices $V,W$,
$(VW^{-1})_{01}$ is the alternating pairing
$V_{00}W_{01}+V_{01}W_{00}$ of their first rows. Hence
the defining row pairing gives
$K_\kappa/A^3=R_D(\kappa^2)_{01}$. The polynomial
$z^2B(z)R_D(z)_{01}$ is monic of degree $2b_0+2$ by
their equations~(3.154)--(3.155). Extracting its
leading coefficient by Lagrange interpolation at the $\kappa^2$
gives \Cref{eq:source-chart-cover}, with the prefactor $A$
covering the case $A=0$.
On $AK_\kappa\ne0$, replacing $D$ by the matrix in their
equation~(3.138) leaves the first row unchanged.
Denote the resulting matrix by $D_\kappa(z)$. Put
$V\coloneqq D_\kappa(\sqrt y)^{[2]}$ and $W\coloneqq D_\kappa(y)$.
The matrix of alternating row pairings is $VJ_{\rm sp}W^{\mathsf T}$.
The final factor $J_{\rm sp}$ in their equation~(3.169)
therefore gives
\[
 VJ_{\rm sp}W^{\mathsf T}J_{\rm sp}=VW^{-1}=\mathcal R_\kappa(y).
\]
The covariant rows are the two rows of $D_\kappa$ scaled by
$A,K_\kappa$, respectively. Including the prefactors in the row
pairing, each entry thus acquires the
common factor $A^3K_\kappa^3$, giving $W_\kappa(y)$ at the second
node of $(\sqrt y,y)$.

Now fix $\kappa\in\mathcal I$.
Define the matrix polynomial
\[
 \widehat N_\kappa(z)\coloneqq
 \sum_{\omega'\in\mathcal I}
       (\omega')^2B(\omega')W_\kappa(\omega')
       \prod_{\substack{\omega''\in\mathcal I\\
                        \omega''\ne\omega'}}
                    \frac{z-\omega''}{\omega'-\omega''}.
\]
Every coefficient belongs to $Z_{12}^0(Y)$. On the chart,
the interpolant equals $A^3K_\kappa^3 z^2B(z)\mathcal R_\kappa(z)$
by the entrywise degree bound $2b_0+2$ in
\Cref{eq:source-cyclic-equations}.
Put $\epsilon_{00}\coloneqq\epsilon_{11}\coloneqq1$,
$\epsilon_{01}\coloneqq2$, and $\epsilon_{10}\coloneqq0$.
For $\kappa\in\mathcal I$, $p,q\in\{0,1\}$, and
$0\le v\le b_0+1$, the
\emph{coefficient sections} are defined by
$Z_{\kappa,p,q,v}\coloneqq [z^{2v+\epsilon_{pq}}]\widehat N_\kappa(z)_{pq}$.
For every $\kappa\in\mathcal I$, define
\[
 \widehat F_\kappa(t)\coloneqq
       \sum_{v=0}^{b_0+1}(Z_{\kappa,p,q,v})_{p,q\in\{0,1\}}t^v,
 \qquad
 \widehat v_\kappa\coloneqq
       (K_\kappa C,\upsilon_\kappa A J_\kappa)^{\mathsf T}.
\]
Their entries have scalar degrees twelve and four, respectively.
On the chart, the coefficient extraction and the definition of
$v_\kappa$ give
$\widehat F_\kappa(t)=A^3K_\kappa^3F_\kappa(t)$ and $\widehat v_\kappa=AK_\kappa
v_\kappa$.
The two identities at $t=0$ therefore give identities of scalar
sections in degrees sixteen and twenty-eight, respectively.
\[
 AK_\kappa\bigl(\widehat F_\kappa(0) -B(0)\widehat v_\kappa^{[2]}
  \widehat v_\kappa^{\mathsf T}J_{\rm sp}\bigr)=0,\qquad
 AK_\kappa\bigl((\widehat v_\kappa^{[2]})^{\mathsf T}
  J_{\rm sp}\widehat F_\kappa'(0)\widehat v_\kappa -B(0)A^6K_\kappa^6\bigr)=0.
\]
For $B(z)=\sum_{v=0}^{2b_0}b_v z^v$, put
$S(t)\coloneqq\sum_{v=0}^{2b_0}b_v^2t^{v+1}$, so
$S(z^2)=z^2B(z)^2$.
It is monic of degree $2b_0+1$. Since $\det\mathcal R_\kappa(z)=1$,
$\det F_\kappa(t)=S(t)$ on the chart. Thus for
$(p,q)\in\{(0,0),(0,1),(1,1)\}$ we have
$AK_\kappa(\det\widehat F_\kappa(t)-A^6K_\kappa^6 S(t))=0$, $AK_\kappa
Z_{\kappa,p,q,b_0+1}=0$, $AK_\kappa(Z_{\kappa,0,1,b_0}-A^3K_\kappa^3)=0$, and
$AK_\kappa(Z_{\kappa,1,0,b_0+1}-A^3K_\kappa^3)=0$.
All these identities hold on the chart by substitution and off
it by the common factor $AK_\kappa$. Injectivity of top-face
evaluation gives the identities of sections coefficientwise.

\subsection{Admissible Levels and Equivariant Sections}
\label{subsec:llhl-admissible}

We call a choice of place $\mathfrak p_R$, residue identification
and nodes at level $j$ \emph{admissible} if it supplies the data
and identities of \Cref{thm:product-cover-input,thm:source-scalar-input}
at that level. The same place is used for the cover and the cyclic
equations. We may enlarge $L_R$ by any finite extension.

In the coordinates of Li et al.,
the element $\theta\in\F_R$ of degree $j$ gives nodes
$\tau_r=\theta^{2^{r+1}}$. Replacing $t\mapsto\theta$ by
$t\mapsto\tau_0^2=\theta^4$ applies two squarings at the same
place, preserving $U_R,\mathbf e_1$ and hence $\Lambda_R,\Lambda_R^U$.
In the bases of \Cref{sec:product-code-construction} Frobenius
commutes with determinant normalization. More precisely, extend
$\vartheta_R$ to $\Delta$ by the same projective reduction.
The level coordinate of a vertex $u$ of $\widehat X_R$ represented
by $\delta o$ is $g_u\coloneqq\vartheta_R(\delta)$, well defined
since $\Lambda_R$ is the kernel on $\Lambda$. For $g\in G_R$,
$g_{gu}=gg_u$. Since $E_x$ has binary coefficients, its evaluation
at $\tau_r$ is its evaluation at $\tau_0$ raised entrywise to
$2^r$. Thus for $v\in\F_R^2$ the input at $gu$ in
their equation~(3.127) is
$(g_u^{-1})^{[2^r]}(g^{-1}v)^{[2^r]}$.

The sections with parameter $\mathbf e_1$ in \Cref{thm:source-scalar-input}
are $U_R$-invariant by pullback from $U_R\backslash\widehat X_R$.
For $v\in\F_R^2\setminus\{0\}$ choose $b\in G_R$ with $b\mathbf e_1=v$.
For $r\in\mathbb Z/j\mathbb Z$ and $I,J\subseteq\mathbb Z/j\mathbb Z$
with $|I|=|J|$, let $s$ denote one of $f_r,t_r,D_{I,J}$ and put
$s(v)\coloneqq\rho_b s(\mathbf e_1)$. This is independent of $b$ since
$U_R$ is the stabilizer of $\mathbf e_1$. For every $g\in G_R$ this gives
$\rho_gs(v)=\rho_{gb}s(\mathbf e_1)=s(gv)$ on the whole cover. At $g\widetilde f$ the input is
$(b^{-1}g)^{-1}\mathbf e_1=g^{-1}v$, with its $2^r$-th power
at node $r$, so all parameters use the same frame. For $v=0$
set all sections to zero except
$D_{\varnothing,\varnothing}(0)\coloneqq(AK_\kappa)^2$,
preserving the frame formulas and equivariance.

\subsection{Relations among Scalar Sections}
\label{subsec:llhl-relations}

Enumerate the sections
$C$, $K_\kappa$, $J_\kappa$ and $Z_{\kappa,p,q,v}$, with
$\kappa\in\mathcal I$, $p,q\in\{0,1\}$ and $0\le v\le b_0+1$,
as $Z_1,\ldots,Z_N$ of weights
$d_1,\ldots,d_N\in\{1,3,12\}$. Use a separate variable for
each index even if two sections coincide. Define
$\mathcal S\coloneqq E_0[\mathsf A,\mathsf Z_1,\ldots,\mathsf Z_N]$.
Assign $\mathsf A$ weight one and $\mathsf Z_i$ weight $d_i$
for every $i\in[N]$. For an integer $d\ge0$, let $\mathcal S_d$
be the span of monomials of weighted degree $d$. For $d\le2^h-6$ and
$f\in\mathcal S_d$, define
$r_d:\mathcal S_d\to Z_d^0(Y)$ by $r_d(f)\coloneqq f(A,Z_1,\ldots,Z_N)$.
For a field extension $L/E_0$, the same symbols denote the
$L$-linear extensions of these maps. For $\zeta\in L^N$ and
an integer $0\le D\le2^h-6$, consider the condition that
for every integer $0\le d\le D$ and every $f\in\ker r_d$,
\begin{equation}
 f(1,\zeta)=0.
 \label{eq:source-scalar-relations}
\end{equation}
Write $\mathsf k_\kappa$ and $\mathsf z_{\kappa,p,q,v}$ for the
variables corresponding to $K_\kappa$ and $Z_{\kappa,p,q,v}$.
An \emph{algebraic point} means $\zeta\in\overline{\F}_2^N$.
If \Cref{eq:source-scalar-relations} holds with $D\ge28$, then
$\sum_{\kappa\in\mathcal I}c_\kappa\mathsf k_\kappa(1,\zeta)=1$
by \Cref{eq:source-chart-cover}. For any $\kappa$ with
$k_\zeta\coloneqq\mathsf k_\kappa(1,\zeta)\ne0$, specialize
$F_\kappa$ by taking, for $p,q\in\{0,1\}$ and integers $0\le v\le b_0+1$,
$[t^v](F_\kappa)_{pq} \coloneqq\mathsf z_{\kappa,p,q,v}(1,\zeta)/k_\zeta^3$.
Specialize $v_\kappa$ by the same substitution into its ratios.
The degree-sixteen and degree-twenty-eight identities lie in
the corresponding kernels. Dividing their values at $(1,\zeta)$
by powers of $k_\zeta$ gives the degrees, leading coefficients,
determinant and origin identities, even when $\zeta$ does not
come from a face.

\end{document}